\documentclass[12pt, a4paper, twoside, openright]{report}
\usepackage{amsthm,mathptmx,cite,textcase,ifthen}
\usepackage{amssymb}
\usepackage{amsmath}
\usepackage{amsfonts}
\usepackage{lscape}
\usepackage{latexsym}
\usepackage{graphicx,subcaption}
\usepackage{graphics}
\usepackage{epsfig}
\usepackage{float}
\usepackage{tikz}
\usetikzlibrary{shapes,arrows,positioning}
\usepackage{setspace}
\usepackage[T1]{fontenc}
\usepackage{color}
\UseRawInputEncoding
\usepackage{enumitem}
\setlist{itemsep=-0.5pt, topsep=-0.5pt, parsep=-0.5pt, partopsep=-0.5pt}
\newcommand{\properpagestyle}{\pagestyle{myheadings}\markboth{}{}\markright{}}

\makeatletter
\def\cleardoublepage{\clearpage\if@twoside\ifodd\c@page\else
	\hbox{}
	\vspace*{\fill}
	\begin{center}
		
	\end{center}
	\vspace{\fill}
	\thispagestyle{empty}
	\newpage
	\if@twocolumn\hbox{}\newpage\fi\fi\fi}
\makeatother

\usepackage[outer=.85in, top=.85in, bottom=.85in, inner=1.2in, ]{geometry}
\usepackage{titlesec}
\titlespacing{\section}{0pt}{12pt}{12pt}
\titlespacing{\subsection}{0pt}{10pt}{10pt}
\titlespacing{\subsubsection}{0pt}{10pt}{10pt}
\usepackage{multirow}
\usepackage{bm}
\usepackage{epstopdf}
\NewDocumentCommand{\vb}{s m}{%
	\IfBooleanTF{#1}{{\bm{#2}}}{\bm{#2}}%
}

\usepackage{xparse}
\newlength{\arrow}
\newcommand{\bra}[1]{\langle#1|} % Bra
\newcommand{\ket}[1]{|#1\rangle} % Ket
\newcommand{\braket}[2]{ \langle #1 | #2 \rangle} %BraKet
\newcommand{\normsq}[1]{||#1||^2} %normed square
\newcommand{\norm}[1]{||#1||}%norm
\newcommand{\modsq}[1]{|#1|^2}

\def\execute{%
	\begingroup
	\catcode`\%=12
	\catcode`\\=12
	\executeaux}
\def\executeaux#1{\immediate\write18{#1}\endgroup}
\execute{makeindex Main.nlo -s nomencl.ist -o Main.nls}
\newtheoremstyle{same_size}
{6pt}  % Space above (adjust as needed, e.g., 3pt, 0pt)
{6pt}  % Space below (adjust as needed, e.g., 3pt, 0pt)
{\normalsize}% Body font (e.g., \normalfont, \itshape)
{}% Indent amount
{\bfseries\normalsize}% Head font and size (use \normalsize to match main text size)
{.}% Punctuation after head
{.5em}% Space after head
{}% Head spec
\theoremstyle{same_size}
\newtheorem{theorem}{Theorem}

\newtheorem{definition}{Definition}

\newtheorem{example}{Example}[chapter]
\newtheorem{note}{Note}[chapter]
\newtheorem*{example*}{Example}
\newtheorem{corollary}{Corollary}
\numberwithin{equation}{section}
\numberwithin{section}{chapter}
\numberwithin{subsection}{section}
\numberwithin{subsubsection}{subsection}
\numberwithin{figure}{chapter}
\numberwithin{table}{chapter}
\numberwithin{theorem}{chapter}
\numberwithin{result}{chapter}
\numberwithin{corollary}{chapter}
\numberwithin{lemma}{chapter}
\numberwithin{definition}{chapter}
\numberwithin{example}{chapter}

\numberwithin{equation}{section}
\numberwithin{section}{chapter}
\numberwithin{figure}{chapter}
\numberwithin{table}{chapter}

\newcommand{\ThesisTitle}{Design and Analysis of Quantum Key Distribution Protocols}
\newcommand{\Student}{Rashi Jain}
\newcommand{\Enrollment}{23/PHDAM/07}
\newcommand{\Supervisor}{Dr.\ Satyabrata Adhikari}

\newcommand{\SubmissionDate}{2026}

\begin{document}
	
	\newcommand{\TitlePage}{\thispagestyle{empty} \fontfamily{phv}\selectfont
%\textcolor{blue}{
\begin{center} \large
\textbf{\MakeTextUppercase{\ThesisTitle}}
\end{center}
%}
%\vfill

\begin{center}

\emph{A thesis submitted} \\
%\textbf{\large\MakeTextUppercase{\Institute}}\\ \ \\
\emph{in partial fulfillment of the requirements}\\
\emph{for the degree of}\\ \ \\

  \textbf{\large DOCTOR OF PHILOSOPHY }\\ \ \\
\emph{in}\\ \ \\
\textbf{\large MATHEMATICS } \\ \ \\
\emph{by}\\
\vspace{.3cm}
  \textbf{\large\MakeTextUppercase \Student}\\
  \textbf{\Enrollment} \\ \ \\
\emph{Under the Supervision of }  \\
\large \textbf{\MakeTextUppercase \Supervisor} \\
 \end{center}
\begin{figure}[h]
	\centering
	\includegraphics[width=0.35\linewidth]{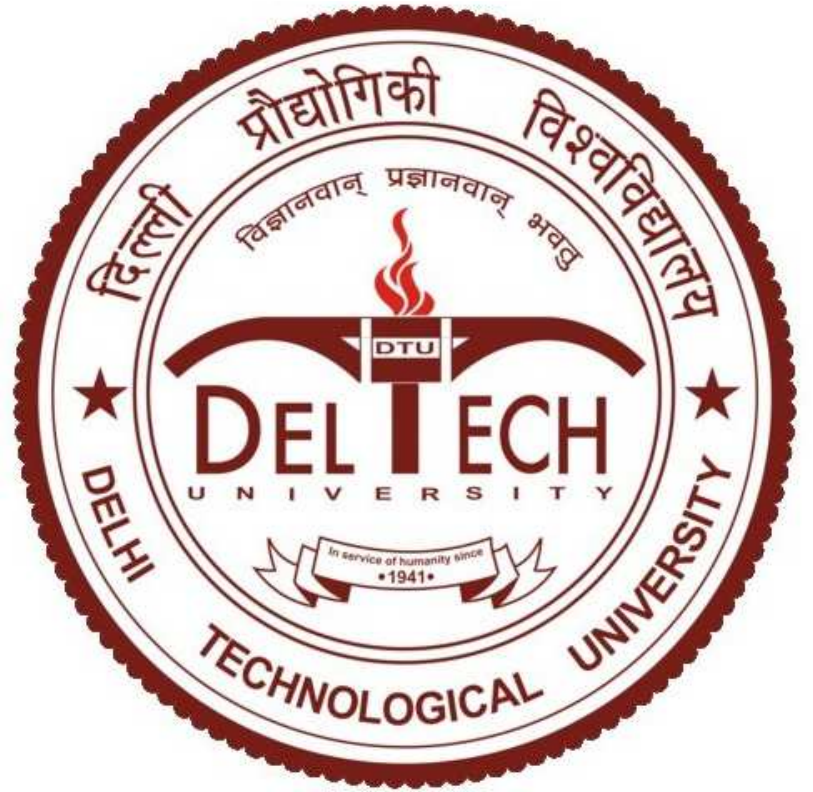}
\end{figure}

%\vfill

\begin{center}\large
DEPARTMENT OF APPLIED MATHEMATICS \\
DELHI TECHNOLOGICAL UNIVERSITY\\
(Formerly Delhi College of Engineering)\\
\small BAWANA ROAD, DELHI-110 042, INDIA. \\
\textbf{\SubmissionDate}
\end{center}
%\begin{flushleft}
%\noindent\includegraphics{figure/Sign-Virendra}\\
%\textbf{\SubmissionDate\hfill Enroll. No. : \Enrollment}\\
%\end{flushleft}
}

\TitlePage
\newpage

\thispagestyle{empty}
\
\newpage

\setcounter{page}{1}

%\TitlePage
%
%\thispagestyle{empty}
%\
%\newpage
%\thispagestyle{empty}\
%
%\ \\

	%\fontfamily{rm}\selectfont
	
	\newpage
	%\addcontentsline{toc}{chapter}{Title page}
	\thispagestyle{empty}
\text{}
    \vspace{8cm}
    \begin{center}
   \large\bf $\copyright$  DELHI TECHNOLOGICAL UNIVERSITY, DELHI, 2026\\ ALL RIGHTS RESERVED.
   \end{center}

	\newpage
	\
	\thispagestyle{empty}
	\newpage
	\pagenumbering{roman}
	\setcounter{page}{1}
	\addcontentsline{toc}{chapter}{Declaration page}
%\chapter*{Acknowledgements}
%\thispagestyle{empty}

%\thispagestyle{empty}
\begin{center}
	{ \bf \large CANDIDATE'S DECLARATION\\ \ \\}
\end{center}

%\noindent I declare that the research work reported in this thesis entitled ``\textbf{{\ThesisTitle}}'' for the award of the degree of \emph{Doctor of Philosophy in Mathematics} has been carried out by me under the supervision of \ifthenelse{\isundefined{\SupervisorTwo}}{\emph{\Supervisor}}{{\emph{\Supervisor }} and \emph{\SupervisorTwo}}, Department of Applied Mathematics, Delhi Technological University, Delhi, India.\\
%
%\indent The research work embodied in this thesis, except where otherwise indicated,   is my original research. This thesis has not been submitted by me earlier in part or full to any other University or Institute for the award of any degree or diploma. This thesis does not contain other person's data, graphs, or other information unless specifically acknowledged. \\ \ \\

\noindent I, \textbf{\Student}, hereby certify that the work which is being presented in the thesis entitled "\textbf{\ThesisTitle}" in partial fulfillment of the requirements for the award of the Degree of \textbf{Doctor of Philosophy} in Mathematics, submitted in the Department of Applied Mathematics, Delhi Technological University is an authentic record of my own work carried out during the period from 07th August, 2023 to 23rd February 2026 under the supervision of \Supervisor.\\
The matter presented in the thesis has not been submitted by me for the award of any other degree
of this or any other Institute.
\\ \ \\
\begin{flushright}
	%\noindent\includegraphics{figure/Sign-Virendra}\\
	{\bf Date : \hfill{\bf \Student}\\
		\hfill{Roll No.:\bf\Enrollment}
	}
\end{flushright}

	\newpage
	
	\thispagestyle{empty}
	\
	\newpage
	\
	\addcontentsline{toc}{chapter}{Certificate page}
\\ \ \\
\begin{center}{ \bf \large
		\underline{CERTIFICATE}\\ \ \\}
\end{center}
Certified that {\bf Ms. \Student} (\Enrollment) has carried out their research work presented in this thesis entitled {\bf``\ThesisTitle''} for the award of \textbf{Doctor of Philosophy} from Department of Applied Mathematics. Delhi Technological University, Delhi, under my supervision. The thesis embodies results of original
work, and studies are carried out by the student herself and the contents of the thesis do not form
the basis for the award of any other degree to the candidate or to anybody else from this or any other
University/Institution.
%\indent On the basis of a declaration submitted by {\bf Ms. \Student}, Ph.D. scholar, I hereby certify that the thesis titled {\bf``\ThesisTitle''} submitted to the Department of Applied Mathematics, Delhi Technological University, Delhi, India for the award of the degree of \emph{Doctor of Philosophy in Mathematics}, is a record of bonafide research work carried out by her under my supervision.
%
%I have read this thesis and, in my opinion, it is fully adequate in scope and quality as a thesis for the degree of Doctor of Philosophy.
%
%To the best of my knowledge, the work reported in this thesis is original and has not been submitted to any other Institution or University in any form for the award of any Degree or Diploma.
\\ \ \\

\begin{flushleft}
	 \begin{tabular}{cc}
		\textbf{Date:} ~~~~~~~~~~~~~~~~~~~~~~~~~~~~~~~~~~~~~~~~~~~~~~~~~~~~~~~~~~~~&\bf Dr. Satyabrata Adhikari	\\
		&(Supervisor)	\\
		&Assistant Professor	\\
		&Department of Applied Mathematics	\\
		&Delhi Technological University	\\
		&Delhi	\\
		&	\\
		&	\\
		&	\bf Prof. R. Srivastava	\\
		&	(Head)	\\
		&	Professor	\\
		&	Department of Applied Mathematics	\\
		&  Delhi Technological University	\\
		&	Delhi	\\
		\end{tabular}

%			{\bf Dr. Satyabrata Adhikari }\\
%		\hfill \\
%		\hfill Assistant Professor\\
%		\hfill Department of Applied Mathematics\\
%		\hfill \\
%		\hfill Delhi\\
%		\ \\
%		\hfill {\bf Prof. R. Srivastava}\\
%	 \hfill{(Head)}\\ 
%	 \hfill {Professor}\\
%	 \hfill{Department of Applied Mathematics}\\
% \hfill{Delhi Technological University} \\
%\hfill{Delhi}\\

\end{flushleft}

	\newpage
	\thispagestyle{empty}
	\
	\newpage
	%{\fontfamily{sf}\selectfont
		\addcontentsline{toc}{chapter}{Acknowledgements}
\begin{center}
	{\bf \large  ACKNOWLEDGEMENTS}
\end{center}
{{It would not have been possible to write this doctoral thesis without the kind support and help of many individuals around me, to only some of whom it is possible to give a particular mention here. I would like to extend my sincere thanks to all of them.}}

{{First and foremost, praises and thanks to the GOD, the almighty, for his showers of blessings throughout my research work to complete the it successfully.}}

{{I would like to express thanks to my supervisor \Supervisor, Assistant Professor, Department of Applied Mathematics, Delhi Technological University (DTU), Delhi.}}

{{Besides my supervisor, I would like to thank Prof. R. Srivastava, Head and DRC Chairperson, Department of Applied Mathematics, DTU for providing me the necessary facilities in the Department. I am grateful to all faculty members of the Department of Applied Mathematics, DTU for their constant support and encouragement.  }}

%{\textsf{My sincere thanks also goes to Prof. Sangita Kansal, DRC chairperson, Department of Applied Mathematics, DTU for her everlasting support and guidance. }}

%{\textsf{I also wish to extend my gratitude to Prof. Tabish Qureshi, Professor and Hony. Director, Centre for Theoretical Physics, Jamia Millia Islamia University, Delhi, India and Prof. Sibasish Ghosh, Institue of Mathematical Sciences, Chennai, India for their valuable guidance from the beginning of my Ph.D. research work.}}

{{I would like to acknowledge the academic and technical support of the Delhi Technological University, Delhi, and its staff, particularly the Academic-PG section for their all kinds of support. I also thank everyone in the Department of Applied Mathematics for their support and assistance.}}

{{I am extremely grateful to my family and friends for their love, prayers, care, and sacrifices for educating me and preparing me for my future. Special thanks to my parents, grandparents, uncle and my brother, they were the pillar of strength and support for me in this entire journey.}}

{{I place my appreciation to my friends cum family, Sonia and Nishchal for  biggest support throughout my Ph.D journey. I also place on record, my sense of gratitude to one and all who, directly or indirectly, have lent their helping hand in this journey. }}\\

%{\textsf{My acknowledgements would not be complete without thanking the Council of Scientific and Industrial Research (CSIR), Ministry of Science and Technology, Government of India, for providing fellowship (JRF and SRF) that made my Ph.D. work possible.}}\\\\

\noindent {\bf Date : 23.02.2026} \hfill {\bf (\MakeTextUppercase\Student)}
\\ \noindent {\bf Place : DTU, Delhi, India.}
%\newpage\null
%\newpage
%\end{sloppypar}

		\newpage
		\newpage
		\thispagestyle{empty}
		\
		\newpage
		\newpage
\text{}
\vspace{6cm}
\begin{center}
	\bf{\Huge{ \emph{
				Dedicated}}}\\
	\vspace{1cm}
	\bf{\Huge{ \emph{to}}}\\
	\vspace{1cm}
	\bf{\Huge{ \emph{My Family
			}
		}
	}
\end{center}

		{\singlespacing\tableofcontents}
		\newpage
		
		%{\fontfamily{sf}\selectfont
			
			\addcontentsline{toc}{chapter}{Preface}
\chapter*{Preface}
%\thispagestyle{empty}
%\noindent\hrulefill
Over the last decade, there has been a significant rise in online transactions, e-commerce activities and digital communication. Along with these, cyber-attacks  have also observed a rapid increase. This has questioned the security of sensitive information such as PINs, credit card numbers, etc. being exchanged over the public channel using the methods of classical cryptography, ensuring the security of the key responsible for secure communications. But with the recent development of quantum computers, the classical community has had a shakedown, emphasizing on the urgent need of new cryptographic methods that stand strong against both classical and quantum attackers. The distribution of the secret key which is used for secure communication over a classical channel is the one of the most challenging tasks. The most developed field of quantum information theory today is quantum cryptography, in particular, quantum key distribution (QKD). \\
In this thesis, we investigate a few extensions and modifications of existing QKD protocols and analyze their performance under different eavesdropping conditions. We begin by studying the modified version of the six-states cryptographic scheme, which is commonly known as an extension of the prepare-and-measure BB84 protocol. The protocol is modified in such a way that the eavesdropper uses entangled ancilla states to extract information about the secret key from the transmitted qubits. We compare our work with the originally proposed six-states protocol where separable states as the ancilla are used, and find the regions ensuring the successful key distribution.\\
Further, we have derived the achievable lower bound of the key rate in the variant of a BB84 protocol, where the eavesdropper uses a quantum cloning machine (QCM) to intercept the transmitted states. the derived lower bound guarantees the successful completion of the key distribution scheme in case of cloning-based eavesdropping attacks in a prepare-and-measure protocol. \\
Moreover, we proposed a controlled quantum secure direct communication (QSDC) protocol based on the prepare-and-measure strategy, where a controller assists the communication, i.e., distribution of the secret between two distant parties. The secret is obtained by the receiver after employing an appropriate QCM. We have analyzed the probability of success of the scheme and discussed both the inside and the outside attacks possible on the proposed controlled QSDC protocol. We have also established a connection between the efficiency of the QCM and the probability of success of the protocol.\\
We have further derived an analytical expression for geometric quantum discord in $d_1\otimes d_2$ dimensional systems. We have incorporated the concept of private states, which uses pre-shared entangled states among the communicating parties for key generation. We have extended the study of the lower bound of the distillable key rate to quantum correlations, that go beyond entanglement, such as geometric quantum discord. This highlights the effect of quantum correlations other than entanglement as a valuable resource in secure quantum communications.
\\ \ \\ \ \\

\noindent {\bf Date : February 23, 2026} \hfill {\bf (\MakeTextUppercase\Student)}
\\\noindent {\bf Place : Delhi, India}

			%}
		\newpage
		%\
		%\thispagestyle{empty}
		%list of symbols
		%\printnomenclature
		%\newpage
		%\
		%\newpage
		%\input{Abreviation/abrvn}
		\addcontentsline{toc}{chapter}{List of figures}
		{\singlespacing\listoffigures}
		
		\newpage
		
		\addcontentsline{toc}{chapter}{List of tables}
		{\singlespacing\listoftables}
		
		\newpage
		\
		\thispagestyle{empty}
		\newpage
		\properpagestyle
		%\setcounter{page}{1}
		%\fontfamily{sf}\selectfont
		\pagenumbering{arabic}
		%\subfile{Rashi_ch1}
		%!TeX root = Rashi_Main.tex
\chapter{General Introduction}\label{ch1}
\vspace{1.5cm}
\noindent\hrulefill

\noindent\emph{The introductory chapter lays the foundation of the study. We begin with the fundamental definitions, basic concepts of information theory and linear algebra, and the preliminaries of the results obtained in the literature. The chapter then includes the theory of entanglement including a discussion on various measures of entanglement. Additionally, we examine the measures of closeness between quantum states. We then provide a brief review of cryptography with a focus on quantum cryptography with its security. In this regard, we discuss several prepare-and-measure and entanglement-based cryptographic protocols used for quantum key distribution. }
%We then provide a brief review of the theory of bipartite and multipartite entanglement. In the theory of bipartite entanglement, we have discussed various entanglement detection criteria for the two-qubit system as well as the higher dimensional bipartite quantum system. In the case of multipartite entanglement, we have specifically considered a three-qubit system and studied different schemes for the classification of different classes that may exist in the tripartite entangled system.}\\%Finally, the motivation and plan of the research are discussed.}
\noindent
\newpage
%\noindent \textbf{Introduction}\\

\date{}
\setlength{\parskip}{3pt}
% --------------------------------------------------------------
\noindent

\section{Linear Algebra for Quantum Mechanics}
\noindent Linear algebra deals with the study of vectors and linear operators \cite{lowdin_1998,cherney_2013_book}. In quantum theory, they represent a physical system. Therefore, linear algebra in quantum mechanics is a basic requirement to understand the quantum theory. In quantum mechanics, the vectors are represented by \textit{ket} and \textit{bra} notation. The notation $\ket{.}$ and $\bra{.}$ denotes ket and bra, which usually represent a column and row vector, respectively. The ket and bra notations were introduced by Paul Dirac and are known as Dirac notations \cite{dirac_book}. In general, a vector and its dual may be represented by $\ket{v}$ and $\bra{v}$ respectively.

\begin{definition}
\textbf{Vector Space}\\
A vector space $(V,+,\cdot)$, also known as a linear space over the field $\mathcal{F}$, is a non-empty set of vectors $V=\{\ket{v_1},\ket{v_2},\dots, \ket{v_n}\}$, which is closed under vector addition and scalar multiplication, and satisfies the following properties:
\begin{enumerate}
\item[(i)] $\ket{v_1}+\ket{v_2} \in V$ $\forall$ $\ket{v_1},\ket{v_2} \in V$
\item[(ii)] $\ket{v_1}+\ket{v_2}=\ket{v_2}+\ket{v_1}$ $\forall$ $\ket{v_1},\ket{v_2} \in V$
\item[(iii)] $(\ket{v_1}+\ket{v_2})+\ket{v_3}=\ket{v_1}+(\ket{v_2}+\ket{v_3})$ $\forall$ $\ket{v_1},\ket{v_2},\ket{v_3} \in V$
\item[(iv)] There is a zero element (additive identity), denoted by, $\textbf{0}$ in $\ket{v_1}$ such that $\ket{v_1}+\textbf{0}=\ket{v_1},~\forall \ket{v_1}\in V$
\item[(v)] $\forall$ $\ket{v_1}\in V, \exists~\text{additive inverse} -\ket{v_1}\in V$ such that $\ket{v_1}+(-\ket{v_1})=\textbf{0}=-\ket{v_1}+\ket{v_1}$
\item[(vi)] For every $\alpha \in \mathcal{F}$ and $\ket{v_1}\in V$, $\alpha \ket{v_1}\in V$
\item[(vii)] For every $\alpha,\beta \in \mathcal{F}$ and $\ket{v_1},\ket{v_2}\in V$:\\
\indent(a) $\alpha(\beta \ket{v_1})=(\alpha \beta)\ket{v_1}$\\
\indent(b) $(\alpha+\beta)\ket{v_1}=\alpha \ket{v_1}+\beta \ket{v_1}$\\
\indent(c) $\alpha(\ket{v_1}+\ket{v_2})=\alpha \ket{v_1}+\alpha \ket{v_2}$
\item[(viii)] There is a unit element (multiplicative identity), denoted by $\textbf{1}$, in $\mathcal{F}$ such that $\textbf{1}.\ket{v_1}=\ket{v_1},~\forall \ket{v_1}\in V$.
\end{enumerate}
\end{definition}

\begin{definition}
\textbf{Linearly independent and dependent vectors}\\
Let $(V,+,\cdot)$ be a vector space over the field $\mathcal{F}$.
\begin{enumerate}
\item[(i)] The vectors $\ket{v_1},\ket{v_2},\dots, \ket{v_n}\in V$ are said to be linearly independent if there exist scalars $a_1,a_2,....,a_n\in \mathcal{F}$, such that $a_1\ket{v_1}+a_2\ket{v_2}+\dots +a_n\ket{v_n}=0$ holds, which implies that $a_1=a_2=\dots=a_n=0$.
\item[(ii)] The vectors $\ket{v_1},\ket{v_2},\dots, \ket{v_n}\in V$ are said to be linearly dependent if there exist at least one non-zero scalars $a_1,a_2,....,a_n\in \mathcal{F}$, such that $a_1\ket{v_1}+a_2\ket{v_2}+\dots +a_n\ket{v_n}=0$ holds.
\end{enumerate}
\end{definition}

\begin{definition}
\textbf{Basis and dimension of a vector space}
\begin{enumerate}
\item[(i)] A set of vectors $\ket{v_1},\ket{v_2},\dots, \ket{v_n}\in V$  is said to form a basis if the following conditions holds:\\
(a) The vectors $\ket{v_1},\ket{v_2},\dots, \ket{v_n}$ are linearly independent.\\
(b) The vectors $\ket{v_1},\ket{v_2},\dots, \ket{v_n}\in V$ span the whole vector space $V$.
\item[(ii)] The number of elements in the basis set may be defined as the dimension of the vector space $V$.
\end{enumerate}
\textbf{Illustration:} In particular, let us consider a two dimensional vector space $V$ over the field $\mathcal{F}$ spanned by the orthonormal vectors $\ket{0}$ and $\ket{1}$, which are given by
\begin{align}
\ket{0}\equiv\begin{pmatrix}
	1\\
	0
\end{pmatrix},~\ket{1}\equiv\begin{pmatrix}
	0\\
	1
\end{pmatrix}
\label{ket0ket1}
\end{align}
$\ket{0}$ and $\ket{1}$ serve as a basis vector in a two dimensional vector space. Thus, any vector in $V$ can be expressed as a linear combination of $\ket{0}$ and $\ket{1}$, given as
\begin{align}
a\ket{0}+b\ket{1}=\begin{pmatrix}
	a\\
	b
\end{pmatrix}, ~ a,b\in \mathcal{F}
\end{align}
%is known as \textit{superposition}, where $a,b\in\mathbb{C}$.
In quantum mechanics, the standard basis $\{\ket{0},\ket{1}\}$ is also termed as \textit{computational basis}, where $\ket{0}$ and $\ket{1}$ are the column vectors, defined in (\ref{ket0ket1}).\\
In general, a vector space may have more than one basis. For instance, if we consider a two dimensional vector space, then we may define another basis as $\{\ket{+},\ket{-}\}$ where 
\begin{align}
\ket{+}=\frac{\ket{0}+\ket{1}}{\sqrt{2}},~~&~~ \ket{-}=\dfrac{\ket{0}-\ket{1}}{\sqrt{2}}
\end{align} 
The basis $\{\ket{+},\ket{-}\}$ is also known as the \textit{conjugate basis}.
\end{definition}

\begin{definition}
\textbf{Complete vector space}\\
A vector space is said to be a complete vector space if every Cauchy sequence is convergent and converges to a vector in the same space. 
\end{definition}

\begin{definition}
\textbf{Norm}\\
Norms are basically used to find the distance between two vectors in arbitrary vector space. If $\ket{v}\in V$, then the norm $\norm{.}$, or the length of the vector $\ket{v}$ is represented as $\norm{\ket{v}}$. The norm may be defined as a mapping
\begin{align}
\norm{.}:V\longrightarrow \mathbb{R}^+
\end{align}
which satisfies the following properties:
\begin{enumerate}
\item[(i)]  Positive semi-definiteness: $\norm{\ket{v}}\geq0$ and equality holds if and only if $\ket{v}$ is a zero vector.
\item[(ii)] Positive scalability: $\norm{a\ket{v}}=|a|.\norm{\ket{v}},~\forall \ket{v}\in V$.
\item[(iii)] The triangular inequality: $\norm{\ket{v_1}+\ket{v_2}}\leq \norm{\ket{v_1}}+\norm{\ket{v_2}}$, $\forall \ket{v_1},\ket{v_2}\in V$.
\end{enumerate}
\begin{note}
If $\ket{v}\in V$ is such that $\norm{\ket{v}}=1$, then $\ket{v}$ is called a unit vector or normalized vector. If $\ket{v}$ is a non-zero vector and $\norm{\ket{v}}\neq 1$, then the normalized form of $\ket{v}$ is given by $\ket{v}/\norm{\ket{v}}$.
\end{note}
\end{definition}

\begin{definition}
\textbf{Normed linear space}\\
If a norm is defined on the vector (linear) space over the field $\mathcal{F}$, then the vector space is known as a normed linear space. 
\end{definition}

\begin{example}\label{lp def ex}
Suppose that we consider a set consisting of all sequences of real and complex number $x=\{\xi_i\}$ such that \cite{lahiri_book}
\begin{align}
\sum_{i=1}^{\infty} |\xi_i|^p<\infty, ~~p\geq 1
\label{l_p def}
\end{align}
This set is denoted by the symbol $l_p$ with norm defined as
\begin{align}
\norm{x}_p=\left(\sum_{i=1}^{\infty}|\xi_i|^p\right)^\frac{1}{p},~~ p\geq 1
\end{align}
\end{example}
\begin{definition}
\textbf{Banach space}\\
A complete normed linear space is known as a Banach space.
\begin{example}
Recalling Example \ref{lp def ex}, the series $\sum_{i=1}^{\infty} |\xi_i|^p$ is convergent and forms a complete space. Therefore, $l_p$ is a Banach space for $p\geq 1$.
\end{example}
\end{definition}

\begin{definition}
\textbf{Inner Product}\\
Let $V(\mathcal{F})$ be a vector space over the field $\mathcal{F}$. An inner product on $V$, denoted by $\braket{.}{.}$ may be defined as a map:
\begin{align}
	\vspace*{-1mm}
\braket{.}{.}: V\times V \longrightarrow \mathcal{F}
\vspace*{-1mm}
\end{align}
i.e., for every $\ket{v_1},\ket{v_2}\in V$ there exists a scalar $\braket{v_1}{v_2}$ in $\mathcal{F}$, called the inner product of $\ket{v_1}$ and $\ket{v_2}$, such that the following properties holds:
\begin{enumerate}
\item[(i)] Conjugate symmetry: $\braket{v_1}{v_2}=\braket{v_2}{v_1}^*$, where $\braket{v_2}{v_1}^*$ is the complex conjugate of $\braket{v_1}{v_2}$.
\item[(ii)] Linearity: $\braket{av_1+bv_2}{v_3}=a\braket{v_1}{v_3}+b\braket{v_2}{v_3}$, where $\ket{v_1},\ket{v_2},\ket{v_3}\in V$ and $a,b\in \mathcal{F}$.
\item[(iii)] Non-negativity:$\braket{v_1}{v_1}\geq0$ and $\braket{v_1}{v_1}=0$ if and only if $\ket{v_1}$ is a zero vector. 
\end{enumerate} 
\begin{note}
Two vectors $\ket{v_1}$ and $\ket{v_2}$ are said to be \textit{orthogonal} if their inner product is zero, i.e., $\braket{v_1}{v_2}=0$.
\end{note}
\end{definition}

\begin{definition}
\textbf{Inner product space}\\
A vector space $V$ equipped with a specified inner product defined on it is known as an inner product space. \\
If $V(\mathcal{F})$ is an inner product space over a finite-dimensional field $\mathcal{F}$ then
\begin{enumerate}
\item[(i)] It is called an Euclidean space if $\mathcal{F}$ is the field of real numbers ($\mathbb{R}$).
\item[(ii)] It is called Unitary space if $\mathcal{F}$ is the field of complex numbers ($\mathbb{C}$). 
\end{enumerate}
\begin{example}
An inner product can be defined on the vector space of continuous real-values functions on the interval $[-1,1]$ by
\begin{align}
	\left<f,g\right>=\int_{-1}^{1} f(x)g(x)~dx
\end{align}
\end{example}
\begin{note}
Every inner product space is a normed linear space  \cite{axler_1995}.
\end{note}
\end{definition}

\begin{definition}
\textbf{Hilbert space}\\
A Hilbert space $\mathbf{H}$ is a complete inner product space (complete in the metric defined by the inner product).
\begin{example}
The space $l_p$ is a Hilbert space only when $p=2$.
\end{example}
\begin{corollary}
\textbf{Parallelogram law:}\\
If $\ket{v_1}$ and $\ket{v_2}$ are two vectors of a vector space $V$ defined over the field $\mathcal{F}$, then
\begin{align}
	\normsq{\ket{v_1}+\ket{v_2}}+\normsq{\ket{v_1}-\ket{v_2}}=2(\normsq{\ket{v_1}}+\normsq{\ket{v_2}})
\end{align}
\end{corollary}
\begin{corollary}
A Banach space is a Hilbert space if and only if the parallelogram law holds. 
\end{corollary}
\begin{note}
\textbf{Cauchy-Schwarz inequality:}\\
For any two vectors $\ket{v_1}$ and $\ket{v_2}$ in the Hilbert space $\mathbf{H}$, we have
\begin{align}
	\vspace*{-1mm}
	|\bra{v_1}v_2\rangle |^2\leq \norm{\ket{v_1}}~\norm{\ket{v_2}}
	\label{cauchy_schwarz}
	\vspace*{-1mm}
\end{align}
It is important to note here that the equality holds in (\ref{cauchy_schwarz}) only if $\ket{v_1}$ and $\ket{v_2}$ are linearly dependent vectors.
\end{note}
\end{definition}

\subsection{Linear Transformation and Linear Operator}
\begin{definition}\textbf{Linear Transformation}\\
Let $V$ and $W$ be two vector spaces over the same field $\mathcal{F}$. A linear transformation on $V$ can be defined as a function $T:V\rightarrow W$ such that
\begin{align}
T\left(\sum_i a_i \ket{v_i}\right)=\sum_i a_i T\ket{v_i},~ i\in \Delta
\end{align} 
for all $\ket{v_i}\in V$, $a_i\in \mathcal{F}$ and $\Delta$ denotes the index set.
\end{definition} 
\begin{definition}\textbf{Linear Operator}\\
If $V$ is a vector space over the field $\mathcal{F}$, a linear operator on $V$ is a linear transformation from $V$ into $V$.
\end{definition}

\begin{definition}\textbf{Ordered basis}\\
Let $V(\mathcal{F})$ be a finite dimensional vector space over the field $\mathcal{F}$. Let $B=\{\ket{v_1},\ket{v_2},\dots, \ket{v_n}\}$ be a basis for $V$. If the vectors of $B$ have been enumerated in some well-defined way, i.e., the vectors occupying the first, second and the $n$th positions in the set $B$ is fixed, then $B$ is said to be an ordered basis.
\end{definition}
\begin{definition}\textbf{{Co-ordinates}}\\
Let $B=\{\ket{v_1},\ket{v_2},\dots, \ket{v_n}\}$ be an ordered basis for the vector space $V$ over the field $\mathcal{F}$. Consider a vector $\ket{v}\in V$. Then there exists a unique $n$ tuple $(a_1,a_2,\dots, a_n)$ of scalars such that \vspace*{-4mm}
\begin{align}
\ket{v}=a_1\ket{v_1}+a_2\ket{v_2}+\dots +a_n\ket{v_n}
\end{align} 
The $n$ tuple $(a_1,a_2,\dots, a_n)$ is called the $n$ tuple of co-ordinates of $\ket{v}$ relative to the ordered basis $B$.
\begin{note}
A basis set $B$ can be ordered in several ways. Therefore, the coordinates of $\ket{v}$ may change with a change in the ordering of $B$.
\end{note} 
\end{definition}

%If $V$ is a finite dimensional vector space, an ordered basis for $V$ is a finite sequence of vectors which is linearly independent and spans $V$.

\subsubsection{Matrix representation of the operator $T$}
\noindent Let $V$ be an $n$-dimensional vector space over the field $\mathcal{F}$ and let $W$ be an $m$-dimensional vector space over $\mathcal{F}$. Let $B=\{\ket{v_1},\ket{v_2}\dots, \ket{v_n}\}$ and $B'=\{\ket{w_1},\ket{w_2},\dots, \ket{w_m}\}$ be the ordered basis for vector spaces $V$ and $W$ respectively. If $T$ is any linear transformation from $V$ into $W$, then it is determined by its action on the vectors $\ket{v_i}, i=1,2,...,n$. Each of the $n$ vectors $T\ket{v_i}$ is uniquely expressible as a linear combination of $\ket{w_j}, j=1,2,...,m$ which is given by
\begin{align}
T\ket{v_i}=\sum_{j=1}^{m}M_{ij}\ket{w_j}
\label{matrix_rep}
\end{align}
where the scalars $M_{1j}, M_{2j},..., M_{nj}$ being the coordinates of $T\ket{v_i}$ in the ordered basis $B'$. Accordingly, the transformation $T$ is determined by the $nm$ scalars $M_{ij}$. The matrix $M$ of order $n\times m$, the entries of which are defined as $M(i,j)=M_{ij}$, is called the \textit{matrix representation of the operator $T$}.
%Suppose $A:V\rightarrow W$ is a linear operator, such that $\{\ket{v_1},\ket{v_2}\dots, \ket{v_m}\}$ and $\{\ket{w_1},\ket{w_2},\dots, \ket{w_n}\}$ be the basis for $V$ and $W$ respectively. Then for each $j=1,2,\dots, m$, there exists $A_{ij}\in \mathbb{C}$, such that 
%\begin{align}
%A\ket{v_j}=\sum_{i} A_{ij}\ket{w_i}
%\end{align}
%The $m\times n$ matrix whose each entry is represented by $A_{ij}$, $i=1,2,\dots, m$ and $j=1,2,\dots, m$ is said to be the \textit{matrix representation of the operator $A$}.
\begin{definition}
\textbf{Transpose of a matrix}\\
Let $A$ be a matrix of order $m\times n$. The transpose of $A$ can be obtained by interchanging the rows and columns of $A$, resulting in a $n \times m$ matrix, denoted by $A^T$. 
\end{definition}

\begin{definition}
\textbf{Conjugate transpose  of a matrix}\\
Let $A$ be a matrix of order $m\times n$. The conjugate transpose of $A$ can be obtained by applying transpose operation on $A$ and then applying complex conjugate on each entry of $A^T$. For a given matrix $A$, the conjugate transpose of the matrix $A$ is represented by $A^{\dagger}$.
\end{definition}

\subsubsection{Different types of matrices}
\begin{enumerate}
\item[(i)] \textbf{Symmetric operator:} An operator $A$ is said to be symmetric if and only if \vspace*{-3mm}
\begin{align}
A=A^T
\end{align} \vspace*{-5mm}
\item[(ii)] \textbf{Orthogonal operator:} An operator $A$ is said to be orthogonal if and only if \vspace*{-3mm}
\begin{align} 
AA^T=A^T A=I
\end{align} \vspace*{-5mm}
\item[(iii)] \textbf{Normal operator:} An operator $A$ is said to be normal if and only if \vspace*{-3mm}
\begin{align} 
AA^{\dagger}=A^{\dagger}A
\end{align} \vspace*{-5mm}
\item[(iv)] \textbf{Unitary operator:} An operator $U$ is said to be unitary if and only if \vspace*{-3mm}
\begin{align} 
UU^{\dagger}=U^{\dagger}U=I
\end{align} \vspace*{-5mm}
\item[(v)] \textbf{Hermitian operator:} An operator $H$ is said to be Hermitian if and only if \vspace*{-3mm}
\begin{align} 
H^{\dagger}=H
\end{align} \vspace*{-5mm}
\begin{note}
A Hermitian operator has its all eigenvalues real.
\end{note}
\item[(vi)] \textbf{Projection operator:} The projection operator is denoted by $P$ and satisfies the following properties:\\
(a) Each $P$ is a Hermitian operator, i.e., $P^\dagger=P$.\\
(b) The projector satisfies $P^2=P$.\\
(c) It has eigenvalues 0 and 1.
\end{enumerate}

\begin{definition}
\textbf{Eigenvalues and Eigenvectors}\\
Let $T$ be the linear operator on a $n$-dimensional vector space $V(\mathcal{F})$. A scalar $\lambda\in \mathcal{F}$ is called an eigenvalue of $T$ if there is a non-zero vector $\ket{v_1}\in V$ such that $T\ket{v_1}=\lambda \ket{v_1}$. The non-zero vector $\ket{v_1}$ corresponding to the eigenvalue $\lambda$ is known as the eigenvector of $T$.
\begin{note}
The eigenvalues of symmetric and Hermitian matrix are real.
\end{note}
\end{definition}

\begin{definition}
\textbf{Singular values}\\
Singular values of a matrix $A$ is the positive square root of an eigenvalue of the symmetric matrix $AA^T$ or $A^TA$.\\
\textbf{Singular value decomposition (SVD):} If $A$ denote a matrix of order $m\times n$, then there exists unitary matrices $U$ and $V$ of order $m\times m$ and $n\times n$ respectively, a positive semi-definite diagonal matrix $D_{m\times n}$, such that
\begin{align}
A_{m\times n}=U_{m\times m}D_{m\times n}V^T_{n\times n}
\end{align}
The $i^{th}$ diagonal entry of the matrix $D$ is equal to the $i^{th}$ singular value of $A$ which is denoted by $s_i(A)$ All other entries of $D$ are zero. 

\end{definition}

\begin{definition}
\textbf{Partial transpose of a matrix \cite{hou_2008}}\\
Let $M$ be an $n\times n$ matrix with real entries. Let us assume that $n=pq$, where $p$ and $q$ are chosen arbitrarily. Under this assumption, we can look at the matrix $M$ as partitioned into $p^2$ blocks each of order $q\times q$. The partial transpose of $M$, denoted by $M^{T_p}$, is the matrix obtained from $M$, by transposing independently each of its $p^2$ blocks. Formally, if
\begin{align}
M=\begin{pmatrix}
	B_{1,1} & \dots & B_{1,p} \\
	\vdots & \dots & \vdots\\
	B_{p,1} & \dots & B_{p,p}
\end{pmatrix}
\end{align}
then 
\begin{align}
M^{T_p}=\begin{pmatrix}
	B_{1,1}^T & \dots & B_{1,p}^T \\
	\vdots & \dots & \vdots\\
	B_{p,1}^T & \dots & B_{p,p}^T
\end{pmatrix}
\end{align}
where $B_{i,j}^T$ denotes the transpose of the block $B_{i,j}$ for $1\leq i,j\leq p$. It may be noted that the partial transpose of the matrix $M$ is defined with respect to the parameter $p$. We can also define the partial transpose with respect to the parameter $q$, by treating the blocks of $M$ as matrices of order $p\times p$. Formally, 
\begin{align}
M^{T_q}=\begin{pmatrix}
	B_{1,1} & \dots & B_{p,1} \\
	\vdots & \dots & \vdots\\
	B_{1,p} & \dots & B_{p,p}
\end{pmatrix}
\end{align}
%
%	Let us consider a block matrix $A$ of order $m\times m$ defined as
%
%where $A_{i,j}, i,j=1,2,\dots, m$ are block matrices of same order. The partial transpose of the matrix $A$ is defined as
%\begin{align}
%A^\tau=\begin{bmatrix}
%A_{1,1}^T & \dots & A_{1,m}^T \\
%\vdots & \dots & \vdots\\
%A_{m,1}^T & \dots & A_{m,m}^T
%\end{bmatrix}
%\end{align}
\end{definition}

\begin{definition}
\textbf{Positive partial transpose and negative partial transpose }\\
A positive semi-definite operator is said to have a positive partial transpose (PPT) if its partial transposed matrix has all non-negative eigenvalues. Otherwise, it is said to have a negative partial transpose (NPT).
\end{definition}

\subsection{Schatten p-Norm}
\noindent We will now discuss an important family of norms known as \textit{Schatten p-norms} \cite{horn_1999, huang_2020}. For any operator $A$ and any real number $p\geq 1$, the Schatten p-norms can be defined as
\begin{align}
%\norm{A}_p:=\left(\text{Tr}((A^*A)^{\frac{p}{2}})\right)^{\frac{1}{p}}
\norm{A}_p:=\begin{cases}
	[\sum_{i=1}^{n}(s_i(A))^p]^\frac{1}{p} & 1\leq p< \infty\\
	s_1(A) & p=\infty
\end{cases}
\label{norm_def}
\end{align}
where $s_1(A)\geq s_2(A)\geq \dots \geq s_n(A)$ denotes the singular values of $A$. \\
For different values of $p$, the Schatten p-norm can be majorly classified as trace norm, Frobenius norm, and supremum norm, which can be defined as
\begin{enumerate}
\item[1.] \textbf{Trace norm:} Substituting $p=1$ in (\ref{norm_def}) we obtain the trace norm which is denoted by $\norm{.}_1$. The trace norm is defined as
\begin{align}
	\norm{A}_1=\sum_{i=1}^{n}s_i(A)
\end{align}
\item[2.] \textbf{Frobenius norm:} At $p=2$, the Schatten norm is known as the Frobenius norm denoted by $\norm{.}_2$, and is given by
\begin{align}
	\norm{A}_2=\left(\sum_{i=1}^{n}(s_i(A))^2\right)^\frac{1}{2}
	%\norm{A}_2=\left(\text{Tr}(A^*A)\right)^{\frac{1}{2}}=\sqrt{\braket{A}{A}}
\end{align}
The Frobenius norm is also known as Hilbert Schmidt norm.
\item[3.] \textbf{Supremum norm:} At $p=\infty$, the Schatten norm is known as the supremum norm which is defined as
\begin{align}
	\norm{A}_\infty=\max_{1\leq i\leq n}|s_i(A)|
\end{align}
\end{enumerate}

\subsubsection{A few useful results based on norms}
\noindent\textbf{Result 1:} The relationship between trace norm and Frobenius norm can be expressed as \cite{loan_1983,horn_1999,raussouli_2010}
\begin{align}
\norm{A}_2\leq \norm{A}_1
\label{frobenius_trace_rel}
\end{align}
\textbf{Result 2:} For any pair of vectors $\xi$ and $\eta$, and for any positive real numbers $p$ and $q$ satisfying the relationship $\frac{1}{p}+\frac{1}{q}=1$, Holder's inequality gives \cite{rudin_1987}
\begin{align}
\sum_{i=1}^{n} |\xi_i \eta_i|\leq \norm{\xi}_p~\norm{\eta}_q
\end{align}
where $\norm{\xi}_p=\left(\sum_{i=1}^{n}|\xi_i|^p\right)^\frac{1}{p}$ and $\norm{\eta}_q=\left(\sum_{i=1}^{n}|\eta_i|^q\right)^\frac{1}{q}$. 
\begin{definition}
\textbf{Tensor product}\\
Let $\mathbf{H}_A$ and $\mathbf{H}_B$ be two Hilbert spaces. The tensor product between two vectors $\ket{v}\in \mathbf{H}_A$ and $\ket{w}\in \mathbf{H}_B$ may be defined by the map \cite{nielsen_2000_book}
\begin{align}
	\otimes: (\ket{v},\ket{w})\rightarrow \ket{v}\otimes \ket{w}\equiv\ket{vw}
\end{align}
To extend the definition of tensor product of two vectors to two operators, let us consider the following two linear operators given by $A\in \mathbf{H}_A$ and $B\in \mathbf{H}_B$. Therefore, the tensor product between the operators $A$ and $B$ can be defined by a linear operator $A\otimes B$ defined on $\mathbf{H}_A\otimes \mathbf{H}_B$ by the equation
\begin{align}
	(A\otimes B)(\ket{v}\otimes \ket{w})\equiv A\ket{v}\otimes B\ket{w}
\end{align}
The Hilbert space $\mathbf{H}_A\otimes \mathbf{H}_B$ describes the composite system of two subsystems $A\in \mathbf{H}_A$ and $B \in \mathbf{H}_B$.\\
\textbf{Properties of tensor products:}
\begin{enumerate}
	\item[(i)] $I_m\otimes I_n=I_{mn}$, where $I_m$ and $I_n$ are identity matrices of order $m$ and $n$ respectively.
	\item[(ii)] $\text{Tr}[A\otimes B]=\text{Tr}[A].\text{Tr}[B]$, $\forall ~A\in \mathbf{H}_A, B\in \mathbf{H}_B$.
	\item[(iii)] $\text{det}(A\otimes B)=(\text{det}~A)^{d_2} (\text{det}~B)^{d_1}$, $\forall ~A\in \mathbf{H}_A, B\in \mathbf{H}_B$, where  $\text{dim}(\mathbf{H}_A)=d_1$ and $\text{dim}(\mathbf{H}_B)=d_2$.
	\item[(iv)] $(A\otimes B)^T=A^T \otimes B^T$.
	\item[(v)] $(A\otimes B)^{-1}=A^{-1} \otimes B^{-1}$.
	\item[(vi)] For four operators, $A,B,C$ and $D$, we have $(A\otimes B)(C \otimes D)=(AC) \otimes (BD)$.
	\item[(vii)] Commutative property doesn't hold in tensor products, in general.
\end{enumerate}
It may be noted that $\mathbf{H}_A\otimes\mathbf{H}_B$ represent a bigger Hilbert space in comparison to its subspaces $\mathbf{H}_A$ and $\mathbf{H}_B$. Thus, if dim $\mathbf{H}_A=d_1$ and dim $\mathbf{H}_B=d_2$, then dim $(\mathbf{H}_A\otimes\mathbf{H}_B)=d_1d_2$.\\
%The tensor product of two matrices $A_{d_1\times d_2}$ and $B_{d_3\times d_4}$ can be given by $(A\otimes B)_{d_1d_3\times d_2d_4}$. The elements of $\mathbf{H}_1\otimes \mathbf{H}_2$ are the linear combinations of tensor products of elements of $\mathbf{H}_1$ and $\mathbf{H}_2$. 
\textbf{Matrix representation of the tensor product of two matrices}\\
Let us consider the two matrices $A$ and $B$, which can be represented by the matrix of the form
\begin{align}
	A=\begin{pmatrix}
		A_{11} & A_{12} & \dots & A_{1d_1}\\
		A_{21} & A_{22} & \dots & A_{2d_1}\\
		\vdots & \vdots & \vdots & \vdots \\
		A_{d_1 1} & A_{d_1 2} & \dots & A_{d_1 d_1}\\
	\end{pmatrix}, ~~~ B=\begin{pmatrix}
		B_{11} & B_{12} & \dots & B_{1d_1}\\
		B_{21} & B_{22} & \dots & B_{2d_1}\\
		\vdots & \vdots & \vdots & \vdots \\
		B_{d_2 1} & B_{d_2 2} & \dots & B_{d_2 d_2}\\
	\end{pmatrix}
\end{align} 
The matrix representation of $A\otimes B$ and $B \otimes A$ are given by
\begin{align}
	A\otimes B\equiv \begin{pmatrix}
		A_{11}B & A_{12}B & \dots & A_{1 d_2}B\\
		A_{21}B & A_{22}B & \dots & A_{2 d_2}B\\
		\vdots & \vdots & \vdots & \vdots \\
		A_{d_1 1}B & A_{d_1 2}B & \dots & A_{d_1 d_2}B\\
\end{pmatrix}	\end{align}
\begin{align}
	B\otimes A\equiv \begin{pmatrix}
		B_{11}A & B_{12}A & \dots & B_{1 d_1}A\\
		B_{21}A & B_{22}A & \dots & B_{2 d_1}A\\
		\vdots & \vdots & \vdots & \vdots \\
		B_{d_2 1}A & B_{d_2 2}A & \dots & B_{d_2 d_1}A\\
	\end{pmatrix}
\end{align}

%	For instance, let us consider the tensor product of $2\times 2$ matrices $A$ and $B$
%	\begin{align}
	%		A=\begin{pmatrix}
		%			a_1 & a_2\\ a_3 & a_4
		%		\end{pmatrix}~~& ~~B=\begin{pmatrix}
		%			b_1 &b_2\\ b_3 & b_4
		%		\end{pmatrix}
	%	\end{align}
%	The tensor product of $A$ and $B$ results in
%	\begin{align}
	%		A\otimes B=\begin{pmatrix}
		%			a_1b_1 & a_1 b_2 & a_2b_1 & a_2b_2\\
		%			a_1b_3 & a_1b_4 & a_2b_3 & a_2b_4\\
		%			a_3b_1 &a_3b_2 &a_4b_1 &a_4b_2\\
		%			a_3b_3 &a_3b_4 &a_4b_3 & a_4b_4
		%		\end{pmatrix}
	%	\end{align}

\end{definition}

\section{Quantum Mechanics}
\noindent In 1920's, Heisenberg \cite{heisenberg_1927}, Schr\"ondinger \cite{schrodinger_1935} and Dirac \cite{dirac_book} originated the idea of quantum mechanics which cannot be explained using the existing theories of classical physics. It deals with particles at atomic scale, where the laws of classical mechanics fail. Quantum mechanics is a probabilistic theory and explains the non-classical phenomenons such as superposition and quantum entanglement \cite{horodecki_2009}, which have widespread applications in the fields of quantum computation \cite{nielsen_2000_book}, quantum communication \cite{gisin_2007} and quantum cryptography \cite{gisin_2002,bb84,bruss_1998}.\\
In this section, we will discuss the postulates of quantum mechanics along with some basic tools, which forms the conceptual foundation for the work presented in this thesis.
%Measurement of dynamical constants such as position, momentum, velocity and energy can be done with accuracy in classical mechanics. If one knows the position, acceleration and velocity of a particle at a particular time, the position and momentum can be predicted later. Therefore, the future can be predicted in classical physics. The element of certainty is missing in quantum physics. 
\subsection{Postulates of Quantum Mechanics\cite{nielsen_2000_book}}
\noindent\textbf{Postulate-1:} Associated to any isolated physical system is a Hilbert space known as the state space of the system. The physical system is completely described by its state vector with unit norm. \\
%The most important quantum mechanical system in two dimension is known as a qubit. Suppose $\{\ket{0},\ket{1}\}$ is an orthonormal basis for the state space. Then, any arbitrary vector in the space can be expressed as
%\begin{align}
%\ket{\psi}=\alpha\ket{0}+\beta \ket{1}
%\end{align} 
%where $\alpha,\beta \in \mathbb{C}$. Since $\ket{\psi}$ is a unit vector, it satisfies, $\braket{\psi}{\psi}$=1, and thus, we have $|\alpha|^2+|\beta|^2=1$.\\
\textbf{Postulate-2:} The state space of a composite physical system is described by the tensor product of the state spaces of the component subsystems. That is, if a physical system is made up of $n$ subsystems and if $i^{th}$ system is prepared in the state $\ket{\psi_i}$, then the composite system may be expressed in the form $\ket{\psi_1}\otimes \ket{\psi_2}\otimes\dots \otimes \ket{\psi_n}$.\\
\textbf{Postulate-3:} Quantum measurements are described by a collection $\{M_m\}$ of \textit{measurement operators}. These are operators acting on the state space of the system being measured. The index $m$ refers to the measurement outcomes that may occur in the experiment. If the state of the quantum system is $\ket{\psi}$ immediately before the measurement then the probability that result $m$ occurs is given by
\begin{align}
p(m)=\bra{\psi}M_m^\dagger M_m\ket{\psi}
\end{align}
and the state of the system after measurement is given by
$\frac{M_m\ket{\psi}}{\sqrt{p(m)}}$.\\
The measurement operators satisfy a completeness relation, which is given by
\begin{align}
\sum_m M_m^\dagger M_m=I
\end{align}
\textbf{Postulate-4:} The evolution of a closed quantum system is described by a unitary transformation. That is, the state $\ket{\psi(t_1)}$ of the system at time $t_1$ is related to the state $\ket{\psi(t_2)}$ of the system at time $t_2$ by a unitary operator $U(t_1,t_2)$. Mathematically, the relationship may be expressed as
\begin{align}
\ket{\psi(t_2)}=U(t_1,t_2)\ket{\psi(t_1)}
\end{align}
\begin{note}
In realistic situations, the system may interact with the environment and as a result, it introduces noise in the system and may no longer be closed.
\end{note} 
%Postulate-3 tells us about the measurements that are performed on quantum systems using experimental equipments to extract the information about the system. Let us a consider a physical system in a $d$-dimensional Hilbert space $\mathbf{H}_d$. Any quantum state belongs to $\mathbf{H}_d$ can be represented using spectral decomposition. Therefore, when a quantum measurement is performed on a quantum system, the system collapses into one of its eigenstates.\\
\subsection{Projection measurement and Positive operator valued measurements} 
\begin{enumerate}
\item[(i)] \textbf{Projective measurements:}\\
A projective measurements are often described in terms of an observable. An \textit{observable} is a Hermitian operator $M$, which acts on the state space of the system and has the following spectral decomposition
\begin{align}
	M=\sum_m mP_m
\end{align}
where $P_m$ are the orthogonal projectors on the eigenspace of $M$ with real eigenvalues $m$. The possible outcomes of the measurement are corresponding to the eigenvalues $m$. \\
In particular, when the projective measurement described by the projectors $P_m$ is performed on the state $\ket{\psi}$, the post-measurement state is given by
\begin{align}
	\frac{P_m\ket{\psi}}{\sqrt{p(m)}}
\end{align}
where $p(m)$ is the probability of the measurement outcome being $m$, and is given by
\begin{align}
	p(m)=\bra{\psi}P_m\ket{\psi}
\end{align}
To illustrate, let us consider the state $\ket{\psi}=\alpha\ket{0}+\beta\ket{1}$ with $|\alpha|^2+|\beta^2|=1$. Further assume that, the two projective measurement operators on the two-dimensional Hilbert space are described by $P_0=\ket{0}\bra{0}$ and $P_1=\ket{1}\bra{1}$. Then, the post measurement state of $\ket{\psi}$ when $P_0$ acts upon it is given by 
\begin{align}
	\frac{P_0\ket{\psi}}{\sqrt{|\alpha|^2}}=\frac{\alpha}{|\alpha|}\ket{0}
\end{align}
and the probability of collapsing the state $\ket{\psi}$ onto $\ket{0}$ is denoted by $p(0)$ and is given by
\begin{align}
	p(0)=\bra{\psi}P_0^\dagger P_0\ket{\psi}=|\alpha|^2
\end{align}
Similarly, when $P_1$ acts upon the state $\ket{\psi}$, the post measurement state can be described by
\begin{align}
	\frac{P_1\ket{\psi}}{\sqrt{|\beta|^2}}=\frac{\beta}{|\beta|}\ket{0}
\end{align}
and the probability of collapsing the state $\ket{\psi}$ onto $\ket{1}$ is denoted by $p(1)$ and is given by
\begin{align}
	p(1)=\bra{\psi}P_1^\dagger P_1\ket{\psi}=|\beta|^2
\end{align}
%\textbf{General measurements:}\\
%A general measurement can be described by a collection of measurement operators $M_m$ which satisfies the completeness relation $\sum_{m}M_m^\dagger M_m=I$. The probability of getting an outcome $m$ when a general measurement is performed on the state $\ket{\psi}$ is given by $p(m)=\bra{\psi}M_m^\dagger M_m\ket{\psi}$. 
\item[(ii)] \textbf{Positive operator valued measurements (POVMs):}\\
A POVM is described by a collection of positive semi-definite operators, $\{E_m=M_m^\dagger M_m\}$, where $M_m$ are the measurement operators. The set of operators $\{E_m\}$ is known as a POVM if it satisfies the following properties:
\begin{enumerate}
	\item[(i)] $\sum_{m}E_m=I$, where $I$ is the identity operator.
	\item[(ii)] Each operator $E_m$, for $m=1,2,\dots$ is positive.
\end{enumerate}
In POVM, the probability of getting outcome $m$ is $p(m)=\bra{\psi}E_m\ket{\psi}$. In case, all the POVM elements are measurement operators themselves, i.e., $E_m=P_m$, then POVM reduces to projective measurement. \\
The difference between the projective measurement and POVM is that the orthogonal projection operators are commutative in case of projective measurement, but they may or may not commute in case of POVM. Further, for $d$-dimensional Hilbert space, there are exactly $d$ projection operators in projective measurement, but the number of elements in POVM may be greater than $d$ \cite{pathak_2013}.
\end{enumerate}

\subsection{Different Matrix Bases for $2$-dimensional and $d$-dimensional quantum systems}
\noindent A physical system can be expressed in terms of particular bases such as Pauli basis and generalized Gell-Mann basis. Generally, Pauli basis is used to describe the 2-dimensional system and generalized Gell-Mann basis is used to describe the $d$-dimensional ($d\geq3$) system.
\begin{enumerate}
\item[1.] \textbf{Pauli Basis}\\
The Pauli matrices with the identity matrix of order 2 form a basis for a vector space of $2\times 2$ Hermitian matrices over the field of complex numbers. This basis is known as Pauli basis. Pauli matrices can be represented as
\begin{align}
	\sigma_x\equiv
	\begin{pmatrix}
		0 & 1\\
		1 & 0
	\end{pmatrix},
	\sigma_y\equiv
	\begin{pmatrix}
		0 & -i\\
		i & 0
	\end{pmatrix},\sigma_z\equiv
	\begin{pmatrix}
		1 & 0\\
		0 & -1
	\end{pmatrix}
	\label{paulimatrices}
\end{align}
The matrices $\sigma_x,\sigma_y$ and $\sigma_z$ are also known as spin flip, phase-spin flip and phase-flip operators respectively.\\
\textbf{Properties of Pauli matrices:}
\begin{enumerate}
	\item[(i)] $\sigma_i^\dagger=\sigma_i$, ~~$i=x,y,z$.
	\item[(ii)] $\sigma_x^2=\sigma_y^{2}=\sigma_z^2=I_2$, where $I_2$ is the identity matrix of order 2.
	\item[(iii)] $\sigma_x\sigma_y=i\sigma_z$, $\sigma_y\sigma_z=i\sigma_x$ and $\sigma_z\sigma_x=i\sigma_y$.
	\item[(iv)] Eigenvalues of $\sigma_x,\sigma_y$ and $\sigma_z$ are $\pm$ 1.
	\item[(v)] det$(\sigma_i)=-1$,~~$i=x,y,z$.
	\item[(vi)] Tr$(\sigma_i)=0$,~~$i=x,y,z$.
\end{enumerate}
\item[2.] \textbf{Generalized Gell-Mann Basis}\label{gellmann_basis}\\
For $d$-dimensional ($d\geq3$) system, generalized Gell-Mann (GGM) basis may be described by symmetric GGM, anti-symmetric GGM and diagonal GGM matrices. They are defined as \cite{Bertlmann_2008}
\begin{enumerate}
\item[a.]  $\frac{d(d-1)}{2}$ symmetric GGM matrices denoted by $\Lambda_s\equiv\{\Lambda_s^{(12)},\Lambda_s^{(13)},\dots, \Lambda_s^{((d-1)d)}\}$, where $\Lambda_s^{(jk)}$ is defined as
\begin{align}
	\Lambda_s^{jk}=|j\rangle \langle k|+|k\rangle \langle j|,~~1\leq j< k \leq d
	\label{gell_mann_symm}
\end{align}
\item[b.] $\frac{d(d-1)}{2}$ antisymmetric GGM matrices denoted by $\Lambda_a\equiv\{\Lambda_a^{(12)},\Lambda_a^{(13)},\dots, \Lambda_a^{((d-1)d)}\}$, where $\Lambda_a^{(jk)}$ is defined as
\begin{align}
	\Lambda_{a}^{jk}=-i|j\rangle \langle k|+i|k\rangle \langle j|,~~1\leq j< k \leq d
\end{align}
\item[c.] $d-1$ diagonal GGM matrices denoted by $\Lambda^l$, where $\Lambda^l$ is defined as
\begin{align}
	\Lambda^{l}=\sqrt{\frac{2}{l(l+1)}}\bigg(\sum_{j=1}^{l}\ket{j}\bra{j}-l\ket{l+1} \bra{l+1}\bigg),~~ 1\leq l \leq d-1
	\label{gell_mann_diag}
\end{align}
\end{enumerate}  
\textbf{Important facts related to generalized Gell-Mann basis:}
\begin{enumerate}
	\item[(i)] The GGM matrices are Hermitian.
	\item[(ii)] They are traceless, i.e., $\text{Tr}[\Lambda_s^{jk}]=0$, $\text{Tr}[\Lambda_a^{jk}]=0$ and $\text{Tr}[\Lambda^l]=0$.
	\item[(iii)] Every component of $\Lambda_s, \Lambda_a$ and $\Lambda^l$ are orthonormal.
	\item[(iv)] $\text{Tr}[(\Lambda_s^{jk})^2]=2$, $\text{Tr}[(\Lambda_a^{jk})^2]=2$ and $\text{Tr}[(\Lambda^l)^2]=2$.
	\item[(v)] The number of GGM matrices is $d^2-1$.
\end{enumerate}
In particular, for $d=3$, i.e., for three-dimensional systems, there are eight Gell-Mann matrices (GMM), defined as follows:\\
(i) Three symmetric Gell-Mann matrices:
\begin{align}
	\Lambda^{(1)}=\begin{pmatrix}
		0 & 1 & 0\\
		1 &0 &0\\
		0& 0&0
	\end{pmatrix}; ~ \Lambda^{(2)}=\begin{pmatrix}
		0 & 0 & 1\\
		0 &0 &0\\
		1& 0&0
	\end{pmatrix}; ~ \Lambda^{(3)}=\begin{pmatrix}
		0 & 0 & 0\\
		0 &0 &1\\
		0& 1&0
	\end{pmatrix};
\end{align} 
(ii) Three anti-symmetric Gell-Mann matrices:
\begin{align}
	\Lambda^{(4)}=\begin{pmatrix}
		0 & -i & 0\\
		i &0 &0\\
		0& 0&0
	\end{pmatrix}; ~ \Lambda^{(5)}=\begin{pmatrix}
		0 & 0 & -i\\
		0 &0 &0\\
		i& 0&0
	\end{pmatrix}; ~ \Lambda^{(6)}=\begin{pmatrix}
		0 & 0 & 0\\
		0 &0 &-i\\
		0& i&0
	\end{pmatrix};
\end{align} 
(iii) Two diagonal Gell-Mann matrices:
\begin{align}
	\Lambda^{(7)}=\begin{pmatrix}
		1 & 0& 0\\
		0 &-1 &0\\
		0 & 0&0 
	\end{pmatrix}; ~ \Lambda^{(8)}=\frac{1}{\sqrt{3}}\begin{pmatrix}
		1 &0 & 0\\
		0 & 1& 0\\
		0 & 0 & -2
	\end{pmatrix}
\end{align}
Similarly, for $d=4$, i.e., for a four-dimensional system, there are fifteen GMM given as follows:\\
(i) Six symmetric GGM matrices:
\begin{align}
	\begin{split} \Lambda^{(1)}=
		\begin{pmatrix}
			0 & 1 & 0 &0\\
			1 & 0 & 0 & 0\\
			0 & 0 & 0 & 0\\
			0 & 0 & 0 & 0
		\end{pmatrix};~ \Lambda^{(2)}=\begin{pmatrix}
			0 & 0 & 1 & 0\\
			0 & 0 & 0 & 0\\
			1 & 0 & 0 & 0 \\
			0 & 0 & 0 & 0
		\end{pmatrix};~ \Lambda^{(3)}=\begin{pmatrix}
			0 & 0 & 0 & 1\\
			0 & 0 & 0 & 0\\
			0 & 0 & 0 & 0\\
			1 & 0 & 0 & 0\\
		\end{pmatrix}\\
		\Lambda^{(4)}=
		\begin{pmatrix}
			0 & 0 & 0 & 0\\
			0 & 0 & 1 & 0\\
			0 & 1 & 0 & 0\\
			0 & 0 & 0 & 0\\
		\end{pmatrix};~ \Lambda^{(5)}=
		\begin{pmatrix}
			0 & 0 & 0 & 0\\
			0 & 0 & 0 & 1\\
			0 & 0 & 0 & 0\\
			0 & 1 & 0 & 0\\
		\end{pmatrix};~ \Lambda^{(6)}=
		\begin{pmatrix}
			0 & 0 & 0 & 0\\
			0 & 0 & 0 & 0\\
			0 & 0 & 0 & 1\\
			0 & 0 & 1 & 0\\
		\end{pmatrix}
	\end{split}
\end{align}

(ii) Six anti-symmetric GGM matrices
\begin{small}
	\begin{align}
		\begin{split}
			\Lambda^{(7)}=
			\begin{pmatrix}
				0 & -i & 0 &0\\
				i & 0 & 0 & 0\\
				0 & 0 & 0 & 0\\
				0 & 0 & 0 & 0
			\end{pmatrix};~ \Lambda^{(8)}=\begin{pmatrix}
				0 & 0 & -i & 0\\
				0 & 0 & 0 & 0\\
				i & 0 & 0 & 0 \\
				0 & 0 & 0 & 0
			\end{pmatrix};~ \Lambda^{(9)}=\begin{pmatrix}
				0 & 0 & 0 & -i\\
				0 & 0 & 0 & 0\\
				0 & 0 & 0 & 0\\
				i & 0 & 0 & 0\\
			\end{pmatrix}\\
			\Lambda^{(10)}=	\begin{pmatrix}
				0 & 0 & 0 & 0\\
				0 & 0 & -i & 0\\
				0 & i & 0 & 0\\
				0 & 0 & 0 & 0\\
			\end{pmatrix};~ \Lambda^{(11)}=
			\begin{pmatrix}
				0 & 0 & 0 & 0\\
				0 & 0 & 0 & -i\\
				0 & 0 & 0 & 0\\
				0 & i & 0 & 0\\
			\end{pmatrix};~ \Lambda^{(12)}=
			\begin{pmatrix}
				0 & 0 & 0 & 0\\
				0 & 0 & 0 & 0\\
				0 & 0 & 0 & -i\\
				0 & 0 & i & 0\\
			\end{pmatrix}
		\end{split}
	\end{align}
\end{small}
(iii) Three diagonal GGM matrices
\begin{small}
	\begin{align}
		\begin{split}
			\Lambda^{(13)}=
			\begin{pmatrix}
				1 & 0 & 0 & 0\\
				0 & -1 & 0 & 0\\
				0 & 0 & 0 & 0 \\
				0 & 0 & 0 & 0
			\end{pmatrix};~ \Lambda^{(14)}=\frac{1}{\sqrt{3}}\begin{pmatrix}
				1 & 0 & 0&0\\
				0 & 1 & 0 &0\\
				0 & 0 & -2 &0\\
				0 & 0 & 0 & 0
			\end{pmatrix};\Lambda^{(15)}=\frac{1}{\sqrt{6}}\begin{pmatrix}
				1 & 0 & 0&0\\
				0 & 1 & 0 &0\\
				0 & 0 & 1 &0\\
				0 & 0 & 0 & -3
			\end{pmatrix} 
		\end{split}
	\end{align}
\end{small}
\end{enumerate}

\section{Information Theory}
\noindent The science of operations on data such as storage and transmission is known as information theory \cite{alber_2001_book}. In other words, it is an art of managing information. The concept of information theory was developed in 1948 by Claude E. Shannon \cite{shannon_1984}. Generally, information is referred to as a collection of data that is usually uncertain to the receiver. Mathematically, the amount of information associated with an event $E$ can be represented by $I(p_E)$, which is defined as 
\begin{align}
I(p_E)=-\log p_E
\label{information_eq}
\end{align} 
where $p_E\in (0,1]$ is the probability of occurrence of the event $E$. It can be observed from (\ref{information_eq}) that $I(p_E)=0$, when $p_E=1$. This means that any known fact is certainly non-informative. \\
Now, if we consider finite number of events $\{E_i,i\in \Delta\}$, where $\Delta$ denotes the index set, then the average information over all possible information of individual events $E_i,~ i\in \Delta$, can be defined as
\begin{align}
S_2=-\sum_{i\in \Delta} p_{E_i} \log_2 p_{E_i}
\label{shannon entropy_2}
\end{align}
where $p_{E_i}\in [0,1]$ denote the probability of occurring of the event $E_i$. It may be noted here that the base of the logarithm is $2$, which indicates that the random experiment has two possible outcomes. It can be taken $0 \log_2 0=0$, by convention, which is justified by continuity. The quantity $S_2$ is known as Shannon's entropy defined for two possible outcomes of the random experiment. It is measured in bits \cite{shannon_1984, cover_1999_book}.\\
Now, extending to the case of \textquotedblleft$d$\textquotedblright ~possible outcomes of the random experiment, Shannon's entropy which is measured in \textit{dits}, may be expressed as
\begin{align}
S_d= -\sum_{i\in \Delta} p_{E_i} \log_d p_{E_i}
\end{align}

\subsection{Mutual Information}
\noindent Mutual information is a special case of a more general quantity called relative entropy, which is a measure of the distance between two probability distributions. If $p(x,y)$ denotes the joint probability mass function of the random variables $X$ and $Y$, and $p(x)$ and $p(y)$ denote the marginal probability mass functions corresponding to $X$ and $Y$ respectively, then the mutual information between $X$ and $Y$ can be defined as the relative entropy between the joint probability distribution $p(x,y)$ and the product of the marginal distributions $p(x)$ and $p(y)$. Mathematically, it can be expressed as \cite{cover_1999_book}
\begin{align}
I^{XY}=\sum_{x}\sum_{y} p(x,y) \log_2 \frac{p(x,y)}{p(x)p(y)}
\end{align}
Mutual information between two random variables quantifies the amount of information that one random variable contains about the other random variable.

\subsection{Classification of Information Theory}
\noindent The motivation of information theory is to provide a mathematical framework for the theory of communication by establishing the fundamental limits on the performance of various communication systems. The concept of information theory can be broadly divided into two categories: (i) Classical information theory and, (ii) quantum information theory. Classical information theory is the mathematical theory of information processing tasks such as storage and transmission of information \cite{cover_1999_book}. The fundamental units of classical information theory are known as bits, whereas quantum information is that kind of information which is carried by quantum systems from the preparation device to the measuring  apparatus in a quantum mechanical experiment \cite{alber_2001_book}. Qubits are the fundamental units of quantum information theory. The two theories differ significantly due to the features of quantum physics that have no counterpart in classical physics, such as quantum entanglement \cite{horodecki_2009}.

\section{Basics of Quantum Information Theory}
\noindent Quantum information theory deals with the representation and transmission of information encoded in quantum systems. It provides an extension to the classical information theory by incorporating the states defined on Hilbert spaces, linear operators and measurements. Quantum information theory plays a vital role in understanding the tasks related to communication. In this section, we will discuss about the representation of quantum states, classification of quantum states and their geometrical interpretation along with the quantum gates used in this thesis. Then we take into account for the discussion on the non-classical phenomenon, known as entanglement. Furthermore, the distances such as trace distance, Hilbert-Schmidt distance and fidelity, between the two probability distributions described by the two density operators is also discussed.

\subsection{Qubit}
\noindent Quantum states are described by quantum bits or in short, qubits. It is either represented by a vector or an operator in a Hilbert space. In a two-dimensional Hilbert space, the basis states $\ket{0}$ and $\ket{1}$ are commonly known as computational basis states, which can be considered as the analogous part of the classical bits 0 and 1. A linear combination of $\ket{0}$ and $\ket{1}$ can be expressed as
\begin{align}
\ket{\psi}=a\ket{0}+b\ket{1},~~a,b\in \mathbb{C},~|a|^2+|b|^2=1
\label{qubit_representation}
\end{align}
where $|a|^2$ or $|b|^2$ denote the corresponding probability of collapsing the state $\ket{\psi}$ onto $\ket{0}$ or $\ket{1}$ respectively, when measurement is performed on the system. The state vector $\ket{\psi}$ is popularly known as a \textit{qubit}.
%$a,b\in \mathbb{C}$. The qubits exits in continuum of states between $\ket{0}$ and $\ket{1}$, until an observation is made. When measurement is performed on a qubit, the result is either $\ket{0}$ or $\ket{1}$, which happens with the probability $|a|^2$ and $|b|^2$ respectively. This naturally gives the condition $|a|^2+|b|^2=1$. \\

\subsection{Density Matrix}
\noindent A physical system described by the operator $\rho$ is said to be a density matrix if it satisfies the following properties:
\begin{enumerate}
\item[(i)] \textbf{Hermitian property:} $\rho$ must be a Hermitian operator, i.e., $\rho=\rho^\dagger$. It means all eigenvalues of $\rho$ must be real. 
\item[(ii)] \textbf{Positive semi-definiteness property:} $\rho$ must be positive semi-definite, i.e., $\rho\geq 0$. It implies that all the eigenvalues of $\rho$ must be non-negative.
\item[(iii)] \textbf{Normalization property:} The diagonal entries of $\rho$ represents the probability of collapsing the physical system into one of its eigenstates after performing measurement on it. Therefore, it can be expressed as $\text{Tr}(\rho)=1$.
\end{enumerate}

\subsection{Pure and Mixed States}
\noindent Generally, a quantum state described by the density operator $\rho$ can be represented either by a pure state or by a mixed state.
\begin{enumerate}
\item[(i)] \textbf{Pure state} \\
An arbitrary state vector in the $d$-dimensional state space is said to be a pure quantum state if it can be expressed in the following form
\begin{align}
	\rho=\ket{\psi}\bra{\psi}, ~\text{where}~\ket{\psi}=\sum_{i=0}^{d-1} a_i\ket{i}, ~\text{with}~ \sum_i |a_i|^2=1
	\label{pure_state}
\end{align}
It is clear from (\ref{pure_state}) that $\rho^2=\rho$. This implies that $\rho$ is a projector, and it has eigenvalues $0$ and $1$. Also, we have $\text{Tr}(\rho^2)=\text{Tr}(\rho)=1$. Therefore, a pure state can be considered as a projector. \\
The density matrix of a pure quantum state $\ket{\psi}$ given in (\ref{qubit_representation}) can be represented as 
\begin{align}
	\rho_{\psi}=\ket{\psi}\bra{\psi}=\begin{pmatrix}
		|a|^2& ab^*\\
		a^*b & |b|^2
	\end{pmatrix}
\end{align}
\item[(ii)] \textbf{Mixed state}\\
A system is in a mixed state if it can be expressed as a convex combination of more than one pure states $\ket{\psi_i}$, $i=0,1,\dots$. Therefore, a mixed state can be defined as
\begin{align}
	\varrho=\sum_i p_i \ket{\psi_i}\bra{\psi_i},~p_i\geq 0,~\sum_i p_i=1
	\label{mixed_gen}
\end{align} 
In particular, for two orthonormal pure states $\ket{\psi_0}$ and $\ket{\psi_1}$, the mixed state described by the density operator $\varrho$ given in (\ref{mixed_gen}) reduces to
\begin{align}
	\varrho_1=p_0 \ket{\psi_0}\bra{\psi_0}+p_1 \ket{\psi_1}\bra{\psi_1}
	\label{var1_mixed}
\end{align}
Squaring both sides of equation (\ref{var1_mixed}), we get
\begin{align}
	\varrho_1^2&=p_0^2 \ket{\psi_0}\bra{\psi_0}+p_1^2 \ket{\psi_1}\bra{\psi_1}\notag \\
	&< p_0 \ket{\psi_0}\bra{\psi_0}+p_1 \ket{\psi_1}\bra{\psi_1}\notag \\
	&=\varrho_1
	\label{var1_mixed1}
\end{align}
In the second line of (\ref{var1_mixed1}), the inequality has been obtained by using $p_i^2< p_i$, $i=0,1$ as $p_i\in(0,1)$. It can be easily seen that the inequality (\ref{var1_mixed1}) holds for any mixed state given in (\ref{mixed_gen}). Therefore, for any general mixed state described by the density operator $\varrho$, we have $\text{Tr}(\rho^2)<1$.
\end{enumerate}

\subsection{Geometry of Quantum States}
\begin{figure}[h]
\centering
\includegraphics[width=0.45\linewidth]{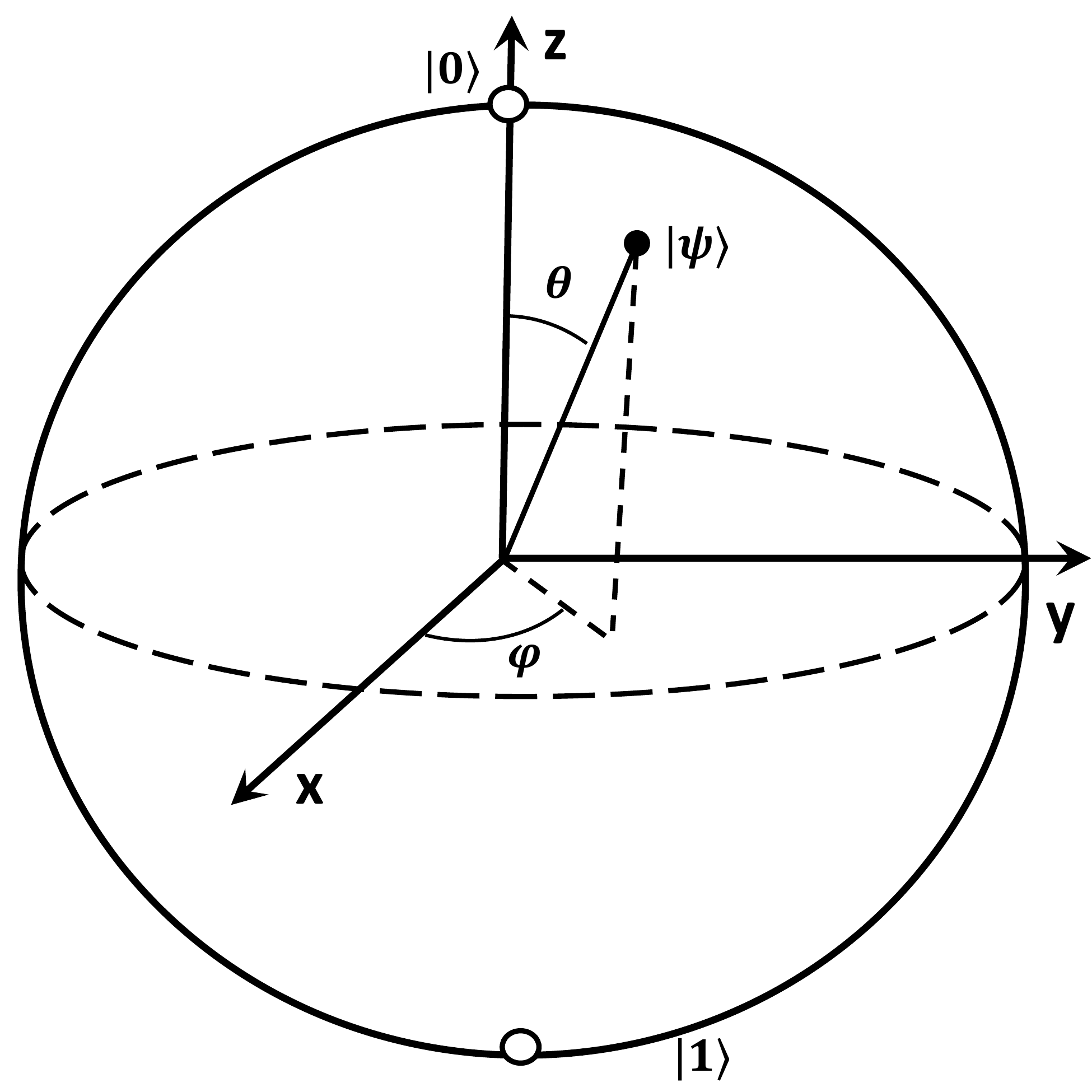}
\caption{Bloch sphere representation of a qubit}
\label{fig:bloch1}
\end{figure}

\noindent Upon substituting $a=e^{i\gamma}\cos \frac{\theta}{2}$ and $b=e^{i(\gamma+\phi)}\sin \frac{\theta}{2}$ in (\ref{qubit_representation}), the qubit $\ket{\psi}$ can also be expressed as \cite{nielsen_2000_book}
\begin{align}
\ket{\psi}=e^{i\gamma}\bigg(\cos \frac{\theta}{2}\ket{0}+e^{i\phi}\sin \frac{\theta}{2}\ket{1}\bigg)
\label{geometry_psi}
\end{align}
where $\gamma,\phi,\theta \in \mathbb{R}$. The factor $e^{i\gamma}$ denotes the global phase factor.\\
Geometrically, for different values of the parameters $\theta \in[0,\pi]$ and $\phi \in[0,2\pi]$, we can find different states that may lie either within or on an unit-sphere. This unit sphere is known as \textit{Bloch sphere}.\\
Recalling (\ref{geometry_psi}), and eliminating the global phase factor $e^{i\gamma}$, the state described by the density operator $\rho=\ket{\psi}\bra{\psi}$ can be re-expressed in the computational basis $\{\ket{0},\ket{1}\}$ as
\begin{align}
\rho=\cos^2\frac{\theta}{2}\ket{0}\bra{0}+\frac{e^{-i\phi}}{2}\sin \theta \ket{0}\bra{1}+\frac{e^{i\phi}}{2}\sin \theta\ket{1}\bra{0}+\sin^2\frac{\theta}{2}\ket{1}\bra{1}
\label{geometry_psi1}
\end{align}
Alternatively, the state $\rho$ given in (\ref{geometry_psi1}) can be expressed in terms of Pauli matrices as
\begin{align}
\rho=\frac{1}{2}(I_2+q_x\sigma_x+q_y\sigma_y+q_z\sigma_z)\equiv \frac{I+\vb*{q}.\vb*{\sigma}}{2}
\end{align}
where $(q_x,q_y,q_z)\equiv (\cos\phi\sin\theta,-i\sin\phi\cos\theta,\cos\theta)$. It can be easily seen that 
\begin{align}
|q_x|^2+|q_y|^2+|q_z|^2=1
\label{geometry_psi2}
\end{align} 
The geometrical interpretation of (\ref{geometry_psi2}) is that it represents a Bloch sphere, given in Figure \ref{fig:bloch1}, and all pure states lie on the surface of it. \\
In general, a single qubit state may be expressed in terms of Pauli matrices as
\begin{align}
\rho=\frac{I+\vb*{r}.\vb*{\sigma}}{2}
\label{gen_two_qubit}
\end{align}
where $\vb*{r}=(r_x,r_y,r_z)$ is the Bloch vector and $\vb*{\sigma}=(\sigma_x,\sigma_y,\sigma_z)$, where $\sigma_x,\sigma_y$ and $\sigma_z$ are the Pauli matrices. For any state $\rho$ given in (\ref{gen_two_qubit}), it can be shown that the following inequality $|r_x|^2+|r_y|^2+|r_z|^2\leq1$ holds. Therefore, the state described by the density operator $\rho$ represent a pure state or mixed state according as $|\vb*{r}|=1$ or $|\vb*{r}|<1$. This implies that any mixed state lies inside the Bloch sphere. Furthermore, if $(r_x,r_y,r_z)\equiv (0,0,0)$, then the state given in (\ref{gen_two_qubit}) reduces to $\rho=\frac{I}{2}$. This indicates the fact that at the center of the Bloch sphere, lies the identity operator which is known as the maximally mixed state.
\\
\noindent Moreover, a $d$-dimensional quantum system, also known as a qudit, can be described by the density operator 
\begin{align}
\rho^{(d)}=\frac{1}{d}I_d+\vb*{v}.\vb*{\Lambda}
\end{align}
where $\vb*{\Lambda}$ denote the GGM matrices, $I_d$ denote the identity matrix of order $d$ and $\vb*{v}=(v_1,v_2,\dots,v_{d^2-1})$ is the Bloch vector. The elements of the Bloch vector can be calculated as
\begin{align}
v_i=\text{Tr}[\rho\Lambda^{(i)}],~i=1,2,\dots,d^2-1
\end{align}
The Bloch vector $\vb*{v}=(v_1,v_2,\dots,v_{d^2-1})$ for $d$-dimensional system satisfies $|\vb*{v}|\leq \sqrt{(d-1)/2d}$ \cite{Bertlmann_2008}.

\subsection{Quantum Mutual Information}
In classical information theory, mutual information quantifies the amount of information that one random variable contains about another random variable. Extending this concept to quantum information theory, quantum mutual information provides a measure of the total information shared between two subsystems of a composite quantum system \cite{wilde_2017}.\\
Let us consider a bipartite quantum system $\rho_{AB}$, described by the density operator $\rho_{AB}$, acting on the composite Hilbert space $\mathbb{H}_A\otimes\mathbb{H}_B$. The reduced density operators corresponding to the subsystems $\rho_A$ and $\rho_B$ belong to the Hilbert spaces $\mathbb{H}_A$ and $\mathbb{H}_B$ respectively. The von-Neumann entropy of a quantum state described by the density operator $\rho$ is defined as
\begin{align}
S(\rho)=-\text{Tr}(\rho\log_2\rho)
\end{align}
It represents the uncertainty associated with a quantum state and serves as the quantum analogue of Shannon entropy.\\
Using the von-Neumann entropy, the quantum mutual information between the subsystems $\rho_A$ and $\rho_B$ is defined as
\begin{align}
I(A,B)=S(\rho_A)+S(\rho_B)-S(\rho_{AB})
\end{align}
Quantum  mutual information quantifies the total information shared between the subsystems and, in general, includes both classical and quantum contributions.

\subsection{Quantum Gates}
\begin{enumerate}
%\item[1.] \textbf{NOT gate:} Analogous to the NOT gate used in classical computers, quantum mechanics also possesses a NOT gate with a similar transformation. The NOT gate is a single qubit gate denoted by $X$ and is defined as
%\begin{align}
%X\equiv \begin{pmatrix}
	%0 & 1\\
	%1 & 0
	%\end{pmatrix}
	%\label{not_gate}
	%\end{align}
	%NOT gate transforms $X\ket{0}\equiv \ket{1}$ and $X\ket{1}\equiv \ket{0}$.\\
	%\textcolor{red}{Optimal manipulations with qubits: Universal-NOT gate buzek 1999 pra}
	
	\item[1.] \textbf{Hadamard gate:} The Hadamard gate is a unitary operator, denoted by $H$. It is a single qubit gate which transforms the computational basis $\{\ket{0},\ket{1}\}$ as
	\begin{align}
		H\ket{0}= \frac{\ket{0}+\ket{1}}{\sqrt{2}},~~~H\ket{1}=\frac{\ket{0}-\ket{1}}{\sqrt{2}}
	\end{align}
	The operator form of $H$ is given by
	\begin{align}
		H=\frac{1}{\sqrt{2}}(\ket{0}+\ket{1})\bra{0}+\frac{1}{\sqrt{2}}(\ket{0}-\ket{1})\bra{1}
	\end{align}
	Therefore, the matrix representation of the Hadamard gate is given by
	\begin{align}
		H=\frac{1}{\sqrt{2}}\begin{pmatrix}
			1 & 1\\
			1 & -1
		\end{pmatrix}
		\label{hadamard_gate}
	\end{align} 
	Geometrically, Hadamard operation is a rotation of a sphere about $Y$ axis by $90^\circ$, followed by a rotation about $X$ axis by $180^\circ$.
	
	\item[2.] \textbf{Controlled-NOT gate:} A controlled-NOT gate or in short the CNOT gate is a two-qubit gate. It takes two qubits as input where the former qubit is known as the control qubit, while the later one is termed as the target qubit. If the control qubit is 0, then no changes occur in the target qubit, but if the control qubit is 1, then the target qubit is flipped. The action can be described by the following transformation:
	\begin{align}
		\begin{split}
			\ket{00}\rightarrow \ket{00};~~~ \ket{01} \rightarrow \ket{01};\\
			\ket{10} \rightarrow \ket{11};~~~ \ket{11} \rightarrow \ket{10}
		\end{split}
		\label{cnot_gate}
	\end{align}
	The operator form of the CNOT gate is given by
	\begin{align}
		\text{CNOT}=\ket{00}\bra{00}+\ket{01}\bra{01}+\ket{11}\bra{10}+\ket{10}\bra{11}
	\end{align}
	Thus, the matrix representation of the CNOT gate is given as
	\begin{align}
		\text{CNOT}=\begin{pmatrix}
			1 &0 &0 &0\\
			0& 1 & 0 &0\\
			0 & 0 &0 & 1\\
			0 &0 &1 &0
		\end{pmatrix}
	\end{align}
\end{enumerate}

\section{Measures of Closeness between Quantum States}
\noindent An important question may be asked in the theory of quantum information processing: How close are the two quantum states? \cite{nielsen_2000_book}. There are many situations where we can ask this question. One example of such a situation may be found in case of quantum cloning, where it is required to measure the efficiency of the quantum cloning machine and thus, we need to measure the closeness between the input and the output state of the cloning transformation \cite{buzek_1996}. Therefore, it is natural to ask how we can measure the closeness of two quantum states. To do this, various measures have been introduced which provides a mathematical prescription for the quantification of similarity of a pair of quantum states.

\subsection{Trace Distance}
\noindent The trace distance between two quantum states described by the density operators $\rho_1$ and $\rho_2$ respectively, may be defined as \cite{coles_2019}
\begin{align}
	D_{Tr}(\rho_1,\rho_2)=\frac{1}{2}\text{Tr}[|\rho_1-\rho_2|]=\frac{1}{2}\norm{\rho_1-\rho_2}_1
\end{align}
where $|A|=\sqrt{A^\dagger A}$ denotes the positive square root of $A^\dagger A$ and $\norm{.}_1$ denotes the trace norm. 
\begin{example}\label{example_trace_dis}
	Consider the density operators $\rho_a$ and $\rho_b$ given by
	\begin{align}
		\rho_a=&\frac{3}{4}\ket{0}\bra{0}+\frac{1}{4}\ket{1}\bra{1}\\
		\rho_b=&\frac{2}{3}\ket{0}\bra{0}+\frac{1}{4}\ket{0}\bra{1}+\frac{1}{4}\ket{1}\bra{0}+\frac{1}{3}\ket{1}\bra{1}
		\label{tracedistance_ex1}
	\end{align}
	The operators $\rho_a$ and $\rho_b$ can be expressed in the form of Bloch vectors $\vb*{r_a}=(r_{a1},r_{a2},r_{a3})$ and $\vb*{s_b}=(s_{b1},s_{b2},s_{b3})$, respectively, such that
	\begin{align}
		\rho_a=\frac{I+\vb*{r_a}.\vb*{\sigma}}{2};~~ \rho_b=\frac{I+\vb*{s_b}.\vb*{\sigma}}{2},~~ \text{with}~|\vb*{r_a}|\leq1, |\vb*{s_b}|\leq1
		\label{tracedistance_ex1_form}
	\end{align}
	where $\vb*{\sigma}=(\sigma_x,\sigma_y,\sigma_z)$; $\sigma_x,\sigma_y$ and $\sigma_z$ denotes the Pauli matrices.\\
	Upon comparing (\ref{tracedistance_ex1}) with (\ref{tracedistance_ex1_form}), we obtain $\vb*{r_a}=(0,0,\frac{1}{2})$ and $\vb*{s_b}=(\frac{1}{2},0,\frac{1}{3})$.\\
	The trace distance between $\rho_a$ and $\rho_b$ then can be calculated as
	\begin{align}
		D_{Tr}(\rho_a,\rho_b)=\frac{1}{2}\text{Tr}[|\rho_a-\rho_b|]=\frac{1}{4}\text{Tr}[|(\vb*{r_a}-\vb*{s_b}).\vb*{\sigma}|]
	\end{align}
	The eigenvalues of $(\vb*{r_a}-\vb*{s_b}).\vb*{\sigma}$ are $\pm|(\vb*{r_a}-\vb*{s_b})|$. Therefore, we have
	\begin{align}
		D_{Tr}(\rho_a,\rho_b)=\frac{|\vb*{r_a}-\vb*{s_b}|}{2}
		\label{tracedisex1}
	\end{align}
	Upon substituting $\vb*{r_a}=(0,0,\frac{1}{2})$ and $\vb*{s_b}=(\frac{1}{2},0,\frac{1}{3})$ in (\ref{tracedisex1}), we get
	\begin{align}
		D_{Tr}(\rho_a,\rho_b)=\frac{2}{3}
		\label{tracedistance_ex1_sol}
	\end{align}
\end{example}

\subsection{Hilbert-Schmidt Distance}
\noindent The Hilbert-Schmidt distance can be defined as \cite{bistron_2025}
\begin{align}
	D_{HS}(\rho_1,\rho_2)=\text{Tr}(\rho_1-\rho_2)^2=\normsq{\rho_1-\rho_2}_2
\end{align}
where $\norm{\rho_1-\rho_2}_2=\sqrt{\text{Tr}((\rho_1-\rho_2)^\dagger (\rho_1-\rho_2))}$ denotes the Frobenius norm. The benefit of using Hilbert-Schmidt distance over trace distance is that it can be calculated easily even for higher dimensional systems described by the density operators $\rho_1$ and $\rho_2$. \\
Recalling (\ref{frobenius_trace_rel}) and taking $A=\rho_1-\rho_2$, the inequality (\ref{frobenius_trace_rel}) reduces to
\begin{align}
	\frac{1}{4}D_{HS}(\rho_1,\rho_2)\leq (D_{Tr}(\rho_1,\rho_2))^2
	\label{hs and tr relation}
\end{align}
To verify the inequality (\ref{hs and tr relation}), let us recall the above example-\ref{example_trace_dis}. For this example, we calculate the Hilbert Schmidt distance between the density operators $\rho_a$ and $\rho_b$, which can be given as 
\begin{align}
	D_{HS}(\rho_a,\rho_b)=\frac{5}{36}
	\label{hsdistance_ex1_sol}
\end{align}
Therefore, we have shown that for the example-\ref{example_trace_dis}, the inequality (\ref{hs and tr relation}) holds.

\subsection{Fidelity} 
\noindent The closeness between two quantum states can also be measured by fidelity. Unlike trace distance, the fidelity is not a metric on density operators \cite{nielsen_2000_book}. But we can find that it still can be considered as a useful metric. Therefore, in this section, we define the fidelity between two pure states, a pure and a mixed state, and two mixed states. 
\begin{definition}
	The fidelity between two pure states $\ket{\psi_1}$ and $\ket{\psi_2}$ is defined as \cite{nielsen_2000_book}
	\begin{align}
		F(\ket{\psi_1},\ket{\psi_2})=|\braket{\psi_1}{\psi_2}|^2
	\end{align}
\end{definition}
\begin{definition}
	For the case of a pure state $\ket{\psi_1}$ and a mixed state described by the density operator $\rho_2$, the definition of fidelity may be expressed as \cite{jozsa_1994}
	\begin{align}
		F(\ket{\psi_1}\bra{\psi_1},\rho_2)=\bra{\psi_1}\rho_2\ket{\psi_1}
	\end{align}
\end{definition}
\begin{definition}
	Uhlmann-Josza defined the fidelity between the two mixed states $\rho_1$ and $\rho_2$ as \cite{uhlmann_1976,jozsa_1994,liang_2019}
	\begin{align}
		F(\rho_1,\rho_2)=\max_{\ket{\psi_1},\ket{\psi_2}}|\braket{\psi_1}{\psi_2}|^2=\left(\text{Tr}\sqrt{\sqrt{\rho_1}\rho_2\sqrt{\rho_1}}\right)^2
		\label{fid_intro}
	\end{align}
	where $\ket{\psi_1}$ and $\ket{\psi_2}$ are the purifications of $\rho_1$ and $\rho_2$ respectively and $\sqrt{\rho_1}$ denotes the positive square root of the density matrix $\rho_1$.\
\end{definition}
\begin{definition}
	Fidelity can also be defined in terms of trace norm as follows \cite{wilde_2017}
	\begin{align}
		F(\rho_1,\rho_2)=\norm{\sqrt{\rho_1}\sqrt{\rho_2}}_1
	\end{align}
	where $\norm{.}_1$ denotes the trace norm.
\end{definition}
\noindent\textbf{Axioms of fidelity}\\
Josza proposed the following set of axioms for fidelity of a pair of mixed states \cite{jozsa_1994, mendonca_2008}:
\begin{enumerate}
	\item[(i)] $0\leq F(\rho_1,\rho_2)\leq 1$.
	\item[(ii)] $F(\rho_1,\rho_2)=1$ iff $\rho_1=\rho_2$.
	\item[(iii)] $F(\rho_1,\rho_2)=F(\rho_2,\rho_1)$.
	\item[(iv)] $F(\rho_1,\rho_2)=\text{Tr}(\rho_1\rho_2)$ if either $\rho_1$ or $\rho_2$ is a pure state.
	\item[(v)] For all unitary $U$, $F(U\rho_1U^\dagger,U\rho_2U^\dagger)=F(\rho_1,\rho_2)$.
\end{enumerate}
\begin{note}
	It is often difficult to compute the square root of a matrix in case of higher dimensional density matrices. To overcome this problem, in 2023, Muller proposed an efficient method for calculating quantum fidelity which can be expressed in terms of eigenvalues. It is given as \cite{muller_2023}
	\begin{align}
		F(\rho_1,\rho_2)=\sum_{i}\sqrt{\lambda_i(\rho_1\rho_2)}
	\end{align}
	where $\lambda_i(\rho_1,\rho_2)$ denote the $i^{\text{th}}$ eigenvalue of the product of the density matrices $\rho_1$ and $\rho_2$. 
\end{note}

\section{Quantum Entanglement}
\noindent Entanglement is a quantum mechanical feature that has no classical analogue. It can be used as a resource for computational and communication purposes. The term entanglement was coined by Schr\"ondiger \cite{schrodinger_1935}. In 1935, the three physicists, Einstein, Podolsky and Rosen, in short EPR, observed that quantum mechanics lacks an important property known as element of reality, and thus they considered the quantum theory as an incomplete theory \cite{epr_paper}. But, in the later years, several experiments \cite{kocher_1967,freedman_1972,aspect_1982,ou_1992} were performed that support the theory of quantum mechanics and hence, experimental results invalidate the EPR argument. In 1965, Bell \cite{bell_1964} derived a mathematical inequality, popularly known as Bell's inequality, which supports the experimental results and it is based on the local-realism assumption, which is as follows:
\begin{enumerate}
	\item[(i)] Locality: It is assumed that measurement upon a particle at one end does not influence the result of measurement of the particle at the other end.
	\item[(ii)] Reality: It is assumed that all physical properties have definite values, existing irrespective of observation.
\end{enumerate}
Let us consider the observables $(A_1, A_2)$ and $(B_1,B_2)$, which belongs to spatially separated two parties, say, Alice and Bob, respectively. These observables $A_1, A_2, B_1$ and $B_2$ have two eigenvalues, either $+1$ or $-1$. If the expectation value of the operators $B_{CHSH}$ and $A_iB_j$, $i,j=1,2$ with respect to the state $\rho$ is defined as $<B_{CHSH}>_\rho=\text{Tr}[B_{CHSH}.\rho]$ and $<A_iB_j>_\rho=\text{Tr}[A_iB_j.\rho]$, $i,j=1,2$, then the Bell's inequality may be expressed in the form as \cite{clauser_1969}
\begin{align}
	|<B_{CHSH}>_\rho|=|<A_1B_1>_\rho+<A_1B_2>_\rho+<A_2B_1>_\rho-<A_2B_2>_\rho|\leq 2
	\label{bell chsh}
\end{align}
The inequality (\ref{bell chsh}) is also known as Bell-CHSH inequality. If for any state $\rho$, the inequality (\ref{bell chsh}) is violated, then the state $\rho$ may be detected as an entangled state.\\
Entanglement may be considered as the heart of quantum information theory and therefore it plays a very crucial role in many quantum information processing tasks such as quantum cryptography \cite{gisin_2002}, quantum teleportation \cite{benett_1995, verstraete_2003} and superdense coding \cite{bennett_1992a}. It has been observed that the characterization of the two-qubit entangled state is much simpler than the characterization of three-qubit or multi-qubit entangled state. Therefore, the detection and characterization of entanglement can be considered as one of the most important problems in quantum information theory \cite{peres_1996,nielsen_2001, rudolph_2003,rohira_2021,scala_2024}.\\
Let us now start our discussion with the most simplest entangled system which is bipartite entangled system and then we proceed with the discussion of multipartite entangled system, specifically for three-qubit system.
\subsection{Bipartite Entanglement}
\noindent Let us consider two physical systems described by the density operators $\rho_A$ and $\rho_B$ belonging to the Hilbert spaces $\mathbf{H}_A$ and $\mathbf{H}_B$, respectively. The composite system $\rho_{AB}\in\mathbf{H}_A\otimes \mathbf{H}_B$ consisting of two individual subsystems may be defined as a bipartite system. The bipartite composite system may be classified into three classes: (i) product state, (ii) separable state, and (iii) entangled state.
\begin{definition}
	\textbf{Product state}\\
	A quantum state $\rho_{AB}\in \mathbf{H}_{A}\otimes \mathbf{H}_B$ is said to be a product state if it can be expressed as the tensor product of two subsystems $\rho_A$ and $\rho_B$ as
	\begin{align}
		\rho_{AB}=\rho_A \otimes \rho_B
	\end{align}  
\end{definition}
\begin{definition}
	\textbf{Separable state} \\
	A bipartite state described by the density operator $\rho_{AB}$ is called separable if it can be expressed as a convex combination of the product states as
	\begin{align}
		\rho_{AB}=\sum_{i} p_i (\rho_A^i\otimes \rho_B^i), ~0\leq p_i \leq 1,~\sum_{i}p_i=1
		\label{separable_state}
	\end{align}
\end{definition}
\begin{definition}
	\textbf{Entangled state}\\
	If the state $\rho_{AB}$ cannot be expressed in the form (\ref{separable_state}), then it is called an \textbf{entangled state}.
\end{definition}
%The subsystems $\rho_A$ and $\rho_B$ can be extracted using the concept of partial trace. the operators $\rho_A$ and $\rho_B$ are known as the reduced density matrices. 
\subsection{A Two-Qudit System}
\subsubsection{A pure two-qudit state}
\noindent Let us consider two $d$-dimensional Hilbert spaces $\mathbf{H}_A$ and $\mathbf{H}_B$, each spanned by the computational basis $\{\ket{0},\ket{1},\dots \ket{d-1}\}$. If the composite system is described by the Hilbert space $\mathbf{H}_A\otimes \mathbf{H}_B$ then any vector $\ket{\psi}_{AB}\in \mathbf{H}_A\otimes \mathbf{H}_B$ can be expressed as
\begin{align}
	\ket{\psi}_{AB}=\sum_{i=0}^{d-1}\sum_{j=0}^{d-1} \alpha_{ij}\ket{i}_A\otimes \ket{j}_B, ~~ \sum_{i,j=0}^{d-1}|\alpha_{ij}|^2=1, ~\alpha_{ij}\in \mathbb{C}, \forall i,j=1,2,\dots ,d-1
\end{align}
%The bipartite system is described by the Hilbert space $\mathbf{H}_{A}\otimes \mathbf{H}_B$ spanned by the computational basis $\{\ket{00},\ket{01},\ket{10},\ket{11}\}$. We note that dim$(\mathbf{H}_{A}\otimes \mathbf{H}_B)=4$.\\
For two-qubit bipartite system, each qubit can be expressed in the computational basis $\{\ket{0},\ket{1}\}$. Therefore, in this case, we have $d=2$ and the composite two-qubit pure state can be expressed in the computational basis $\{\ket{00},\ket{01},\ket{10},\ket{11}\}$ as
%5\textbf{General two-qubit pure state}\\
%Since the Hilbert space $\mathbf{H}_{A}\otimes \mathbf{H}_B$ spanned by $\{\ket{00},\ket{01},\ket{10},\ket{11}\}$ so any vector $\ket{\psi}_{AB}\in \mathbf{H}_{A}\otimes \mathbf{H}_B$ can be expressed as   
\begin{align}
	\ket{\psi}_{AB}=\alpha_{00}\ket{00}_{AB}+\alpha_{01}\ket{01}_{AB}+\alpha_{10}\ket{10}_{AB}+\alpha_{11}\ket{11}_{AB}, ~~ \sum_{i,j=0}^{1}|\alpha_{ij}|^2=1
	\label{two_qubit_pure}
\end{align}
It may be noted here that for different values of $\alpha_{ij}$'s, $i,j=0,1$, we may obtain either product state or an entangled state, which is evident from the examples given below.
\begin{example}
	Let $\alpha_{00}=1$ and $\alpha_{01}=\alpha_{10}=\alpha_{11}=0$. Then (\ref{two_qubit_pure}) reduces to
	\begin{align*}
		\ket{\psi_1}_{AB}=\ket{00}_{AB}\equiv\ket{0}_A\otimes \ket{0}_B
	\end{align*} 
	where $\ket{0}_A\in \mathbf{H}_A$ and $\ket{0}_B\in \mathbf{H}_B$. Therefore, $\ket{\psi_1}_{AB}$ is a product state.
\end{example}
\begin{example}
	If we choose $\alpha_{00}=\alpha_{01}=\alpha_{10}=\alpha_{11}=\frac{1}{2}$, then (\ref{two_qubit_pure}) can be expressed as
	\begin{align*}
		\ket{\psi_2}_{AB}=&\frac{1}{2}(\ket{00}_{AB}+\ket{01}_{AB}+\ket{10}_{AB}+\ket{11}_{AB})\\
		=&\frac{1}{2}(\ket{0}_A\otimes (\ket{0}_B+\ket{1}_B)+\ket{1}_A
		\otimes (\ket{0}_B+\ket{1}_B))\\
		=&\frac{1}{2}(\ket{0}_A+\ket{1}_A)\otimes (\ket{0}_B+\ket{1}_B)
	\end{align*}
	Thus, $\ket{\psi_2}_{AB}$ is a product state.
\end{example}
\begin{example}
	Suppose $\alpha_{00}=\frac{1}{2}$, $\alpha_{01}=\alpha_{10}=0$, and $\alpha_{11}=\frac{\sqrt{3}}{2}$, then we have
	\begin{align*}
		\ket{\psi_3}_{AB}=\frac{1}{2}\ket{00}_{AB}+\frac{\sqrt{3}}{2}\ket{11}_{AB}
	\end{align*}
	Since the state $\ket{\psi_3}_{AB}$ cannot be factored into the two subsystems $A$ and $B$ individually, so it represents an entangled state. 
\end{example}
\begin{example}
	Let $\alpha_{01}=\sqrt{\frac{1}{3}}$, $\alpha_{10}=\sqrt{\frac{2}{3}}$ and $\alpha_{00}=\alpha_{11}=0$, then we have
	\begin{align*}
		\ket{\psi_4}_{AB}=\sqrt{\frac{1}{3}}\ket{01}_{AB}+\sqrt{\frac{2}{3}}\ket{10}_{AB}
	\end{align*}
	The state $\ket{\psi_4}_{AB}$ is an entangled state. 
\end{example}
\noindent\textbf{Bell State:}\\
In $d\otimes d$ dimensional system, the bipartite entangled state can be expressed as \cite{bennett_1993, scholin_2025}
\begin{align}
	\ket{\beta_{nm}}_{AB}=\frac{1}{\sqrt{d}}\sum_{k=0}^{d-1}e^{\frac{2\pi ikn}{d}}\ket{k}_A\otimes \ket{(k+m)~\text{mod}~d}_{B}, ~n,m=0,1,\dots,d-1
\end{align}
The set of states $\{\ket{\beta_{nm}}_{AB}\}$ forms an orthonormal basis of dimension $d^2$, and the elements of the set, i.e., $\ket{\beta_{nm}}_{AB}$, $n,m=0,1,\dots, d-1$ are called two-qudit Bell states. \\
In case of qubits, i.e., for $d=2$, the form of Bell states can be defined as
\begin{align}
	\ket{\beta_{nm}}_{AB}=\frac{1}{\sqrt{2}} (\ket{0,m}_{AB}+(-1)^n\ket{1,(m+1)~\text{mod}~2}_{AB})
	\label{betamn_bell}
\end{align} 
where $n,m=0,1$.\\
The two-particle states given in (\ref{betamn_bell}) are also known as two-qubit Bell states and can be given by
\begin{align}
	\begin{split}
		\ket{\beta_{00}}_{AB}\equiv\ket{\phi^+}_{AB}=\frac{1}{\sqrt{2}}(\ket{00}_{AB}+\ket{11}_{AB})\\
		\ket{\beta_{01}}_{AB}\equiv\ket{\psi^+}_{AB}=\frac{1}{\sqrt{2}}(\ket{01}_{AB}+\ket{10}_{AB})\\
		\ket{\beta_{10}}_{AB}\equiv\ket{\phi^-}_{AB}=\frac{1}{\sqrt{2}}(\ket{00}_{AB}-\ket{11}_{AB})\\
		\ket{\beta_{11}}_{AB}\equiv\ket{\psi^-}_{AB}=\frac{1}{\sqrt{2}}(\ket{01}_{AB}-\ket{10}_{AB})
	\end{split}
	\label{bell_states}
\end{align} 
The two-qubit states $\ket{\phi^+}_{AB},\ket{\psi^+}_{AB}$ and $\ket{\phi^-}_{AB}$ forms a triplet and the state $\ket{\psi^-}_{AB}$ is known as a singlet state. In a singlet state, the net angular momentum of the two particles is zero.  
\subsubsection{A mixed two-qudit state}
\noindent A general two-qudit mixed state $\rho_{AB}\in \mathbf{H}_A\otimes \mathbf{H}_B$ can be expressed as \cite{ferraro_2010}
\begin{align}
	\rho_{AB}=&\frac{1}{d^2}\bigg(I_d\otimes I_d+\sum_{i=1}^{d^2-1}x_i\Lambda^{(i)}\otimes I_d+\sum_{i=1}^{d^2-1}y_i I_d \otimes \Lambda^{(i)}+\sum_{i,j=1}^{d^2-1}T_{ij}\Lambda^{(i)}\otimes \Lambda^{(j)}\bigg)
	\label{two_qudit_gen}
\end{align} 
where $\Lambda^{(i)}$'s are the orthogonal trace-less matrices defined in (\ref{gellmann_basis}), $I_d$ is the identity matrix of order $d$, $\vb*{x}=(x_1,x_2,\dots, x_{d^2-1})^T$ and $\vb*{y}=(y_1,y_2,\dots, y_{d^2-1})^T$ are the Bloch vectors of the subsystems $A$ and $B$ respectively. The matrix $T=[T_{ij}]$ denotes the correlation matrix,  where the matrix elements $T_{ij}$ can be calculated as $T_{ij}=\text{Tr}[\rho_{AB}(\Lambda^{(i)}\otimes \Lambda^{(j)})]$. The elements of the Bloch vectors $\vb*{x}$ and $\vb*{y}$ can also be calculated as $x_i=\text{Tr}[\rho_{AB}(\Lambda^{(i)}\otimes I_d)]$ and $y_i=\text{Tr}[\rho_{AB}(I_d\otimes \Lambda^{(i)})]$ respectively. It is important to note that $|\vb*{x}|\leq\sqrt{\frac{d(d-1)}{2}}$ and $|\vb*{y}|\leq \sqrt{\frac{d(d-1)}{2d}}$ \cite{loubenets_2024}.\\
In particular, the general form of two-qubit mixed state can be written as
\begin{align}
	\rho_{AB}=&\frac{1}{4}\bigg(I_2\otimes I_2+\sum_{i=1}^{3}x_i \sigma_i\otimes I_2+\sum_{i=1}^{3}y_i I_2 \otimes \sigma_i+\sum_{i,j=1}^{3}T_{ij}\sigma_i\otimes \sigma_j\bigg)
	\label{two_qubit_gen}
\end{align} 
where $\sigma_i$'s are the Pauli matrices, $I_2$ is the identity matrix of order 2, and $\vb*{x}=(x_1,x_2,x_3)^T$ and $\vb*{y}=(y_1,y_2,y_3)^T$ are the Bloch vectors of the subsystems $A$ and $B$ respectively, and $T=[T_{ij}]$ is the $3\times 3$ correlation matrix. It is important to note that $|\vb*{x}|\leq1$ and $|\vb*{y}|\leq 1$.\\
%A general two-qubit state $\rho_{AB}$ belonging to the Hilbert space $\mathbf{H}_A\otimes \mathbf{H}_B$ can be expressed as
%\begin{align}
%	\rho_{AB}=&\frac{1}{4}\bigg(I_2\otimes I_2+\sum_{i=1}^{3}x_i \sigma_i\otimes I_2+\sum_{i=1}^{3}y_i I_2 \otimes \sigma_i+\sum_{i,j=1}^{3}T_{ij}\sigma_i\otimes \sigma_j\bigg)
%	\label{two_qubit_gen}
%\end{align} 
%where $\sigma_i$'s are the Pauli matrices and $I_2$ is the identity matrix of order 2, and $\vb*{x}=(x_1,x_2,x_3)^T$ and $\vb*{y}=(y_1,y_2,y_3)^T$ are the Bloch vectors of the subsystems $A$ and $B$ respectively, and $T=[T_{ij}]$ is the corresponding correlation matrix.
Let us now give some examples of the bipartite mixed states.
%\begin{example}
%	Let $\vb*{x}=\vb*{y}=(0,0,0)^T$ and $T_{ij}=0,~\forall i,j=1,2,3$. Thus, we get
%	\begin{align}
	%		\varrho_{1_{AB}}=&\frac{1}{4}(\ket{00}_{AB}\bra{00}+\ket{01}_{AB}\bra{01}+\ket{10}_{AB}\bra{10}+\ket{11}_{AB}\bra{11})\\
	%		=&\frac{1}{4}(\ket{0}_A\bra{0}+\ket{1}_A\bra{1})\otimes (\ket{0}_B\bra{0}+\ket{1}_B\bra{1})
	%	\end{align}
%\end{example}
\begin{example}
	For a $2\otimes 2$ dimensional system, let us consider that $\vb*{x}=(0,0,1)$, $\vb*{y}=(0,0,-1)$ and $T_{ij}=0,~\forall i,j=1,2,3$, except $T_{33}=1$. Then the two qubit mixed state (\ref{two_qubit_gen}) reduces to
	\begin{align}
		\varrho_{AB}^{(m1)}=&\frac{1}{4}(I_2\otimes I_2+\sigma_z\otimes I_2-I_2\otimes \sigma_z+\sigma_z\otimes \sigma_z)
		\label{m1_ex1}
	\end{align}
	In the computational basis, (\ref{m1_ex1}) can be re-expressed as
	\begin{align*}
		\varrho_{{AB}}^{(m1)}=&\frac{1}{2}(\ket{00}_{AB}\bra{00}+\ket{11}_{AB}\bra{11})\\
		=&\frac{1}{2}(\ket{0}_A\bra{0}\otimes \ket{0}_B\bra{0}+\ket{1}_A\bra{1}\otimes\ket{1}_B\bra{1})
	\end{align*}
	
\end{example}

\begin{example}
	If for a two-qutrit system, the Bloch vectors and the correlation matrix elements are given by $\vb*{x}=(0,0,0,0,0,0,0,0)$, $\vb*{y}=(0,0,0,0,0,0,0,0)$, $T_{ij}=0$, $i\neq j,~i,j=1,2,\dots,8$ and $T_{11}=T_{33}=T_{44}=T_{66}=T_{88}=\frac{3}{2}$, $T_{22}=T_{55}=T_{77}=-\frac{3}{2}$ respectively, then re-writing (\ref{two_qudit_gen}) for $d=3$ as
	\begin{align}
		\begin{split}
			\rho_{AB}^{(m2)}=\frac{1}{9}&\bigg(I_3\otimes I_3+\frac{3}{2}\big(\Lambda^{(1)}\otimes \Lambda^{(1)}-\Lambda^{(2)}\otimes \Lambda^{(2)}+\Lambda^{(3)}\otimes \Lambda^{(3)}+\\
			&\Lambda^{(4)}\otimes \Lambda^{(4)}-\Lambda^{(5)}\otimes \Lambda^{(5)}+\Lambda^{(6)}\otimes \Lambda^{(6)}-\Lambda^{(7)}\otimes \Lambda^{(7)}+\Lambda^{(8)}\otimes \Lambda^{(8)}\big)\bigg)
		\end{split}
		\label{m2_ex2}
	\end{align}
	In the computational basis, (\ref{m2_ex2}) can be re-expressed as
	\begin{align}
		\begin{split}
			\rho_{AB}^{(m2)}=\frac{1}{3}&\bigg(\ket{00}_{AB}\bra{00}+\ket{00}_{AB}\bra{11}+\ket{00}_{AB}\bra{22}+\ket{11}_{AB}\bra{00}+\\
			&\ket{11}_{AB}\bra{11}+\ket{11}_{AB}\bra{22}+\ket{22}_{AB}\bra{00}+\ket{22}_{AB}\bra{11}+\ket{22}_{AB}\bra{22}\bigg)
		\end{split}
	\end{align}
\end{example}

%\begin{example}
%	Suppose we have $\vb*{x}=(0,0,-1)^T$, $\vb*{y}=(0,0,1)^T$ and  $T_{ij}=0,~\forall i,j=1,2,3$, except $T_{22}=-2$ and $T_{33}=1$. The state (\ref{two_qubit_gen}) can be expressed as
%	\begin{align*}
	%	\varrho_{1_{AB}}=&\frac{1}{4}(I_2\otimes I_2+\sigma_z\otimes I_2-I_2\otimes \sigma_z+\sigma_z\otimes \sigma_z)
	%\end{align*}
	%	\begin{align*}
		%		\varrho_{3_{AB}}=&\frac{1}{2}(\ket{00}_{AB}\bra{00}+\ket{00}_{AB}\bra{11}+\ket{11}_{AB}\bra{00}+\ket{11}_{AB}\bra{11})
		%	\end{align*}
	%	The state $\varrho_{3_{AB}}$ cannot be written as a convex combination of product states, and thus, is an entangled state.
	%\end{example}
	%
	%\begin{example}
	%qutrit
	%\end{example}
	%\begin{example}
	%	Suppose we have $\vb*{x}=(0,0,1)^T$, $\vb*{y}=(0,0,1)^T$ and  $T_{ij}=0,~\forall i\neq j$, $i,j=1,2,3$, with $T_{11}=T_{22}=1$ and $T_{33}=-1$. The state $\varrho_{3_{AB}}$ can be given as follows
	%	\begin{align*}
		%		\varrho_{4_{AB}}=&\frac{1}{2}(\ket{01}_{AB}\bra{01}+\ket{01}_{AB}\bra{10}+\ket{10}_{AB}\bra{01}+\ket{10}_{AB}\bra{10})
		%	\end{align*}
	%	Therefore, the state $\varrho_{4_{AB}}$ is an entangled state.
	%\end{example}
	
	\subsubsection{Detection and quantification of two-qudit entangled state}
	\noindent \textbf{Methods of detection of entanglement:} There are many tasks in the field of quantum information theory that requires the presence of entanglement. Therefore, for a given bipartite quantum state, it is important to know whether it is separable or entangled. Many entanglement detection criterion such as CHSH inequality \cite{clauser_1969}, PPT criterion \cite{horodecki_1996,peres_1996}, realignment criterion \cite{chen_2003,rudolph_2003}, range criterion \cite{horodecki_1997}, majorization criterion \cite{nielsen_2001},  witness operator criterion \cite{guhne_2009,horodecki_2009} have been proposed. In this section, we will discuss a few useful entanglement detection criterion in detail.
	\begin{enumerate}
		\item[(a)] \textbf{CHSH inequality \cite{horodecki_1995,clauser_1969}:} Let us recall the general two-qubit state $\rho_{AB}$ given in (\ref{two_qubit_gen}). The Bell operator associated with the CHSH inequality takes the general form \cite{horodecki_1995}
		\begin{align}
			B_{CHSH}=\vb*{\hat{a}}.\vb*{\sigma}\otimes (\vb*{\hat{b}}+\vb*{\hat{b'}}).\vb*{\sigma}+\vb*{\hat{a'}}.\vb*{\sigma}\otimes (\vb*{\hat{b}}-\vb*{\hat{b'}}).\vb*{\sigma}
			\label{bell_operator}
		\end{align}
		where $\vb*{\hat{a}},\vb*{\hat{a'}},\vb*{\hat{b}}$ and $\vb*{\hat{b'}}$ are unit vectors in $\mathbb{R}^3$, and $\vb*{\sigma}=(\sigma_x,\sigma_y,\sigma_z)$, $\sigma_x,\sigma_y$ and $\sigma_z$ denotes the usual Pauli matrices.\\ 
		The CHSH inequality given in (\ref{bell chsh}) can be re-stated as
		\begin{align}
			|\text{Tr}[B_{CHSH}\rho_{AB}]|\leq 2
			\label{bell_cond}
		\end{align}
		The alternative form of the inequality (\ref{bell_cond}) can be given by the following theorem:
		\begin{theorem}
			The density matrix $\rho_{AB}$ given in (\ref{two_qubit_gen}) with the Bloch vectors $\vb*{x},\vb*{y}\in \mathbb{R}^3$ and the correlation matrix $T=[T_{ij}]$, $T_{ij}\in \mathbb{R}$, represents an entangled state iff $M(\rho_{AB})>1$, where $M(\rho_{AB})$ is given by
			\begin{align}
				M(\rho_{AB}):=\lambda_1+\lambda_2
				%\max_{\vb*{\hat{c}},\vb*{\hat{c'}}}(\normsq{T\vb*{\hat{c}}}+\normsq{T\vb*{\hat{c'}}})
			\end{align}
			where $T^TT$ is a symmetric matrix of order $3$ having three eigenvalues, viz., $\lambda_1,\lambda_2,\lambda_3$ such that $\lambda_1\geq \lambda_2\geq \lambda_3$.
			\label{chsh_theorem}
		\end{theorem}
		\begin{example}
			Let us consider the two-qubit state $\rho_{AB}$ with the Bloch vectors $\vb*{x}=(0,0,0)$, $\vb*{y}=(0,0,0)$, $T_{ij}=0,~\forall i\neq j, ~i,j=1,2,3$ and $T_{11}=0,T_{22}=-1, T_{33}=-\frac{1}{2}$. The matrix $T^T T$ forms a symmetric matrix with eigenvalues $1,\frac{1}{4}$ and $0$. Then, we have
			\begin{align}
				M(\rho_{AB})=1+\frac{1}{4}=\frac{5}{4}>1
			\end{align}
			Thus, using the theorem \ref{chsh_theorem}, we can say that the state $\rho_{AB}$ is an entangled state.
			%\begin{align}
			%\rho_W=\frac{1}{4}\begin{pmatrix}
				%1-p & 0 & 0  & 0\\
				%0 & 1+p & -2p & 0\\
				%0 & -2p & 1+p & 0\\
				%0 & 0  & 0 & 1-p
				%\end{pmatrix},~ 0\leq p\leq1
				%\end{align}
				%where $$
			\end{example}
	\item[(b)] 	\textbf{Positive Partial Transpose (PPT) criterion \cite{peres_1996, horodecki_1996,horodecki_1997}:} If a bipartite state $\rho_{AB}\in \mathbb{H}_A\otimes \mathbb{H}_B$ is a PPT state, then it has a positive partial transpose. That is $\rho_{AB}^{T_B}\geq0$. In other words, PPT criterion states that if a bipartite state $\rho_{AB}$ is a PPT state then all the eigenvalues of $\rho_{AB}^{T_B}$ are non-negative. The contrapositive statement of the PPT criterion can be stated as if there exists at least one negative eigenvalue of the partial transposition of the given bipartite state, then the given state is an entangled state. The PPT criterion was first introduced by Peres in 1996 \cite{peres_1996}, and the criterion was proved by Horodecki et al. \cite{horodecki_1996}, thus it is also known as the Peres-Horodecki criterion. The PPT criterion is necessary and sufficient only for $2\otimes 2$ and $2\otimes 3$ dimensional systems but for higher dimensional systems, the criterion is only necessary. This means that for higher dimensional system, there may exist entangled states that satisfies the PPT criteria. The entangled states which have positive partial transpose are known as positive partial transpose entangled states (PPTES) or bound entangled states. The entangled states which are not PPTES are known as negative partial transpose entangled state (NPTES) or free entangled states.
			\begin{example}
				Consider the two-qubit state $\rho_{AB}^{(p)}$, known as the Werner state, given by
				\begin{align}
					\rho_{AB}^{(p)}=\begin{pmatrix}
						\frac{1-p}{4} & 0 &0&0\\
						0&\frac{1+p}{4}& -\frac{p}{2}&0\\
						0& -\frac{p}{2} & \frac{1+p}{4} &0\\
						0 &0 & 0 & \frac{1-p}{4}
					\end{pmatrix}, ~~ p\in[0,1]
				\end{align}
				The partial transposition of the state $\rho_{AB}^{(p)}$ is given by
				\begin{align}
					(\rho_{AB}^{(p)})^{T_B}=\begin{pmatrix}
						\frac{1-p}{4}& 0 & 0 & -\frac{p}{2}\\
						0 & \frac{1+p}{4} & 0 &0\\
						0 & 0 & \frac{1+p}{4} & 0\\
						-\frac{p}{2} & 0 & 0 & \frac{1-p}{4}
					\end{pmatrix}
				\end{align}	
				It can be observed that the eigenvalues of the matrix $(\rho_{AB}^{(p)})^{T_B}$ are given by \\
				$\{\frac{1-3p}{4},\frac{1+p}{4},\frac{1+p}{4},\frac{1+p}{4}\}$, where we find that the eigenvalue $\frac{1-3p}{4}$ is negative when $p\in(\frac{1}{3},1]$ and all others are positive. Thus, by the Peres-Horodecki criterion, the $2\otimes 2$ dimensional state $\rho_{AB}^{(p)}$ is NPTES when $p\in(\frac{1}{3},1]$. 
			\end{example}
			\begin{example}
				Consider the two-qutrit, i.e., $3\otimes 3$ dimensional mixed quantum state described by the density operator $\rho_{AB}^{(a)}$ given as
				\begin{small}
				\begin{align}
					\rho_{AB}^{(a)}=\frac{1}{5+2a^2}\left(\begin{array}{ccc|ccc|ccc}
						1 & 0 & 0 & 0 & 1 & 0 & 0 & 0 & 1 \\
						0 & 1 & 0 & -a & 0 & 0 & 0 & 0 & 0 \\
						0 & 0 & 1 & 0 & 0 & 0 & -a & 0 & 0 \\ \hline
						0 & -a & 0 & a^2 & 0 & 0 & 0 & 0 & 0 \\
						1 & 0 & 0 & 0 & 1 & 0 & 0 & 0 & 1 \\
						0 & 0 & 0 & 0 & 0 & 0 & 0 & 0 & 0 \\ \hline
						0 & 0 & -a & 0 & 0 & 0 & a^2 & 0 & 0 \\
						0 & 0 & 0 & 0 & 0 & 0 & 0 & 0 & 0 \\
						1 & 0 & 0 & 0 & 1 & 0 & 0 & 0 & 1
					\end{array}\right), ~ \frac{1}{\sqrt{2}}\leq a\leq 1
				\end{align}
				\end{small}
				The partial transpose of the density matrix $\rho_{AB}^{(a)}$ with respect to the subsystem $B$ gives
				\begin{small}
					\begin{align}
					(\rho_{AB}^{(a)})^{T_B}=\frac{1}{5+2a^2}\left(\begin{array}{ccc|ccc|ccc}
						1 & 0 & 0 & 0 & -a & 0 & 0 & 0 & -a \\
						0 & 1 & 0 & 1 & 0 & 0 & 0 & 0 & 0 \\
						0 & 0 & 1 & 0 & 0 & 0 & 1 & 0 & 0 \\ \hline
						0 & 1 & 0 & a^2 & 0 & 0 & 0 & 0 & 0 \\
						-a & 0 & 0 & 0 & 1 & 0 & 0 & 0 & 0 \\
						0 & 0 & 0 & 0 & 0 & 0 & 0 & 1 & 0 \\ \hline
						0 & 0 & 1 & 0 & 0 & 0 & a^2 & 0 & 0 \\
						0 & 0 & 0 & 0 & 0 & 1 & 0 & 0 & 0 \\
						-a & 0 & 0 & 0 & 0 & 0 & 0 & 0 & 1
					\end{array}\right)
				\end{align}
				\end{small}
				The non-zero repeating and non-repeating eigenvalues of $(\rho_{AB}^{(a)})^{T_B}$ are \\
				$\{\frac{1}{5+2a^2},\frac{1+a^2\pm \sqrt{5-2a^2+a^4}}{2(5+2a^2)}\}$ and $\{-\frac{1}{5+2a^2},\frac{1\pm \sqrt{a+a^2}}{5+2a^2}\}$ respectively. The non-zero repeating eigenvalues have multiplicity 2. It can be observed that when $a\in [\frac{1}{\sqrt{2}},1]$, we have three negative eigenvalues. Thus, the two-qutrit state $\rho_{AB}^{(a)}$ represents a class of NPTES.
			\end{example}
			\begin{example}
				Suppose we have a two-qutrit mixed state described by the density operator $\rho_{abc}$ defined as
				\begin{small}
				\begin{align}
					\rho_{abc}=
					\begin{pmatrix}
						a & 0 & 0 & 0 & b & 0 & 0 & 0 & b \\
						0 & c & 0 & 0 & 0 & 0 & 0 & 0 & 0 \\
						0 & 0 & a & 0 & 0 & 0 & 0 & 0 & 0 \\
						0 & 0 & 0 & a & 0 & 0 & 0 & 0 & 0 \\
						b & 0 & 0 & 0 & a & 0 & 0 & 0 & 0 \\
						0 & 0 & 0 & 0 & 0 & c & 0 & b & 0 \\
						0 & 0 & 0 & 0 & 0 & 0 & c & 0 & 0 \\
						0 & 0 & 0 & 0 & 0 & b & 0 & a & 0 \\
						b & 0 & 0 & 0 & 0 & 0 & 0 & 0 & a \\
					\end{pmatrix}
				\end{align}
				\end{small}
				where $a=\frac{1+\sqrt{5}}{3+9\sqrt{5}}$, $b=\frac{-2}{3+9\sqrt{5}}$ and $c=\frac{-1+\sqrt{5}}{3+9\sqrt{5}}$. The eigenvalues of $\rho_{abc}^{T_B}$ are given by $\frac{3+\sqrt{5}}{3(1+3\sqrt{5})}$ with multiplicity 1, and $\{\frac{2\sqrt{5}}{3(1+3\sqrt{5})},\frac{\pm1+\sqrt{5}}{3(1+3\sqrt{5})},0\}$ with multiplicity 2. It can be easily observed that all eigenvalues of $\rho_{abc}^{T_B}$ are positive, implying that $\rho_{abc}$ satisfies the PPT criterion. Furthermore, by the analysis in \cite{Bhattacharya_2021}, the state is entangled. Hence, it represents a PPTES.
			\end{example}
			\item[(c)]	\noindent \textbf{Other detection criteria:}\\
		An important entanglement detection criterion is the realignment criterion \cite{rudolph_2003,chen_2003}, which provides only a sufficient condition for the detection of entanglement. It can be considered as the stronger criterion in comparison to Peres-Horodecki criterion in the sense that Peres-Horodecki criterion only takes part in the detection of NPTES while the realignment criterion can detect both NPTES and PPTES. Another effective criterion for the detection of PPTES is the range criterion \cite{horodecki_1997, bandhyopadhyay_2005}, which states that if a given bipartite quantum state described by the density operator $\rho_{AB}$ is separable, then there exists a set of product states $\{\ket{a_i}_1\otimes\ket{a_i}_2\}$ and $\{\ket{a_i}_1\otimes \ket{a_i^{*}}_2\}$ that spans the range of $\rho_{AB}$ and $\rho_{AB}^{T_B}$ respectively, where $*$ denotes the complex conjugate. Any state $\rho_{AB}$ that violates the range criterion is an entangled state. The reduction criterion provides a necessary condition for separability in two-qubit systems \cite{horodecki_1999_1,cerf_1999}. It is based on the Peres-Horodecki criterion and it implies that every PPTES that satisfies the Peres-Horodecki criterion also satisfies the reduction crietrion. Thus, it is considered to be weaker than the Peres-Horodecki criterion. Another criterion is the Majorization criterion \cite{nielsen_2001,hiroshima_2003} which is similar to the reduction criterion, but requires exact eigenvalue spectra of the composite system and the reduced density matrices. The majorization criterion is considered to be stronger than the reduction criterion, but it is still weaker than the Peres-Horodecki criterion.\\
		The above discussed entanglement detection criteria are purely based on mathematical concept and may not be implementable in a real scenario. The maps involved in the above mentioned entanglement detection criteria are basically a positive but not a completely positive map. Thus, these may serve as an useful tool in the detection of an entangled state, but they are not realizable in an experiment.\\
		A useful approach for detection of entanglement in an experimental setup is by the entanglement witnesses (EWs) \cite{terhal_2001, horodecki_2009, guhne_2009, adhikari_2012}. EWs are observables and thus they are represented by an Hermitian operator. Therefore, an entanglement witness may be defined as an hermitian operator $W$ which satisfies the following conditions: 
		\begin{enumerate}
		\item[(i)] Tr$[W\rho_{sep}]\geq0$, $\forall$ separable states $\rho_{sep}$.
		\item[(ii)] Tr$[W\rho_{ent}]<0$, for at least one entangled state $\rho_{ent}$.
		\end{enumerate}
		Therefore, if $\text{Tr}[W\rho]<0$, we can say that the the state $\rho$ is an entangled state detected by the witness operator $W$.
	\end{enumerate}
		\textbf{Quantification of entanglement:}\\
		The methods of detection of entanglement discussed in the previous section, only helps in determining whether the given quantum state is entangled or not. These methods do not quantify the amount of entanglement in an entangled state. Therefore, a much useful tool in quantum information theory is of quantification of entanglement, which not only helps in the detection of entanglement but also quantifies how much entangled a given state is. Several measures of quantification have been proposed in the literature \cite{vedral_1997,wootters_1998,eisert_2010,vidal_2002,xie_2021}, but in this thesis we discuss a few of them.
		\begin{enumerate}
			\item[(i)] \textbf{Concurrence \cite{hill_1997, wootters_1998, wootters_2001}:} In a bipartite quantum system, entanglement can be quantified using an entanglement measure known as concurrence. For a two-qubit pure state $\ket{\psi^{(2\otimes 2)}}_{AB}$, it can be defined as 
			\begin{align}
				C(\ket{\psi^{(2\otimes 2)}}_{AB})=|_{AB}\braket{\psi}{\widetilde{\psi}}_{AB}|
				\label{concurrence_pure_intro}
			\end{align}
			where $\ket{\widetilde{\psi}}_{AB}=(\sigma_y^{(A)}\otimes \sigma_y^{(B)})\ket{\psi^*}_{AB}$, $\ket{\psi^*}_{AB}$ denotes the complex conjugate of the two-qubit pure state $\ket{\psi^{(2\otimes2)}}_{AB}$, $\sigma_y=i\ket{0}\bra{1}-i\ket{1}\bra{0}$ is the Pauli matrix, which is spin-flip operator act as $\sigma_y\ket{0}\rightarrow -i\ket{1}$ and $\sigma_y\ket{1}\rightarrow i\ket{0}$. 
			\begin{example}
				Let us consider a two-qubit pure state which is given by $\ket{\psi}_{AB}=\alpha\ket{00}_{AB}+\beta\ket{11}_{AB}$, where $\alpha,\beta\in \mathbb{C}$ satisfying $|\alpha|^2+|\beta|^2=1$. Then, we have
				\begin{align*}
					\ket{\widetilde{\psi}}_{AB}=&\sigma_y^{(A)}\otimes \sigma_y^{(B)} \ket{\psi^*}_{AB}\\
					=&\alpha^*(\sigma_y^{(A)}\ket{0}_A\otimes \sigma_y^{(B)}\ket{0}_B)+\beta^*(\sigma_y^{(A)}\ket{1}_A\otimes \sigma_y^{(B)}\ket{1}_B)\\
					=&\alpha^*((-i)\ket{1}_A\otimes (-i)\ket{1}_B)+\beta^* (i\ket{0}_A\otimes i\ket{0}_B)\\
					=&-\alpha^*(\ket{1}_A\otimes \ket{1}_B)-\beta^*(\ket{0}_A\otimes \ket{0}_B)\equiv -\alpha^* \ket{11}_{AB}-\beta^*\ket{00}_{AB}\\
					\implies \bra{\widetilde{\psi}}_{AB}=&-\alpha\bra{11}_{AB}-\beta\bra{00}_{AB} \vspace*{-3mm}
				\end{align*}  \vspace*{-3mm}
				The concurrence of the state $\ket{\psi}_{AB}$ can then be calculated as
				\begin{align*}
					C(\ket{\psi}_{AB})=&|_{AB}\braket{\widetilde{\psi}}{\psi}_{AB}|\\
					=&|(-\alpha\bra{11}_{AB}-\beta\bra{00}_{AB})(\alpha\ket{00}_{AB}+\beta\ket{11}_{AB})|\\
					=&|\alpha\beta+\beta\alpha|
				\end{align*}
				Based on the values of $\alpha$ and $\beta$, the concurrence of the state $\ket{\psi}_{AB}$ can be calculated. Specifically, if $\alpha=\beta=\frac{1}{\sqrt{2}}$, then the state $\ket{\psi}_{AB}$ reduces to the Bell state $\ket{\phi^+}_{AB}$, defined in (\ref{bell_states}) and its concurrence $C(\ket{\phi^+}_{AB})$ can be calculated as $1$. Since the maximum value of the concurrence, i.e., unity is achieved for the Bell state $\ket{\phi^+}_{AB}$, so it is called maximally entangled state. In this way, it can be shown that the other Bell states $\ket{\phi^-}_{AB},\ket{\psi^+}_{AB}$ and $\ket{\psi^-}_{AB}$ have concurrence as $1$, and thus are maximally entangled states. In case, the concurrence is lying between $0$ and $1$ for some pure state, then the corresponding state is called non-maximally entangled state.
			\end{example}
			In case of a two-qubit mixed state, described by the density operator $\rho_{AB}^{(2\otimes 2)}$, concurrence can be given by the formula
			\begin{align}
				C(\rho_{AB}^{(2\otimes 2)})=\max\{0,\sqrt{\lambda_1}-\sqrt{\lambda_2}-\sqrt{\lambda_3}-\sqrt{\lambda_4}\}
			\end{align}
			where $\lambda_1\geq \lambda_2\geq \lambda_3 \geq \lambda_4\geq0$ are the eigenvalues of $\rho_{AB}^{(2\otimes 2)}\widetilde{\rho_{AB}^{(2\otimes 2)}}$, where $\widetilde{\rho_{AB}^{(2\otimes 2)}}=(\sigma_y^{(A)}\otimes \sigma_y^{(B)}) \rho_{AB}^{(2\otimes 2)^*} (\sigma_y^{(A)} \otimes \sigma_y^{(B)})$ and $\rho_{AB}^{(2\otimes2)^*}$ denotes the complex conjugate of $\rho_{AB}^{(2\otimes2)}$. The value of concurrence $C(\rho_{AB}^{(2\otimes 2)})$ lies in the interval $[0,1]$ and according to the value of the concurrence, the state described by the density operator $\rho_{AB}^{(2\otimes 2)}$ can be classified as 
			\begin{align}
				\begin{array}{lll}
					\text{(i)}& \text{Separable}, &\text{when} C(\rho_{AB}^{(2\otimes 2)})=0\\
					\text{(ii)}&\text{Partial entangled states}, & \text{when}~C(\rho_{AB}^{(2\otimes 2)})\in(0,1)\\
					\text{(iii)}& \text{Maximally entangled states},& \text{when}~C(\rho_{AB}^{(2\otimes 2)})=1
				\end{array}
			\end{align}
			\begin{example}
				Consider the two-qubit mixed state given by \cite{bruss_2002}
				\begin{align}
					\rho_{AB}^{bm}=\begin{pmatrix}
						a & 0 & 0 & 0\\
						0 & b & c & 0\\
						0 & c^* & d & 0\\
						0 & 0 & 0 & e
					\end{pmatrix}
				\end{align}
				where $a,b,d,e\in \mathbb{R}$, $c\in\mathbb{C}$, satisfying $a+b+d+e=1$ and $bd\geq |c|^2$ and $*$ denotes the complex conjugate. The operator $\widetilde{\rho_{AB}^{bm}}=(\sigma_y^{(A)}\otimes \sigma_y^{(B)}) \rho_{AB}^{bm^*}(\sigma_y^{(A)} \otimes \sigma_y^{(B)})$ can be calculated as
				\vspace*{-5mm}
				\begin{align*}
					\widetilde{\rho_{AB}^{bm}}=&\left(\begin{pmatrix}
						0&-i\\
						i&0
					\end{pmatrix}\otimes \begin{pmatrix}
						0&-i\\
						i&0
					\end{pmatrix}\right)\begin{pmatrix}
						a & 0 & 0 & 0\\
						0 & b & c^* & 0\\
						0 & c & d & 0\\
						0 & 0 & 0 & e
					\end{pmatrix}\left(\begin{pmatrix}
						0&-i\\
						i&0
					\end{pmatrix}\otimes \begin{pmatrix}
						0&-i\\
						i&0
					\end{pmatrix}\right)\\
					=&\begin{pmatrix}
						e & 0 & 0 & 0\\
						0 & d & c &0\\
						0 & c^* & b & 0\\
						0 & 0 & 0 & a
					\end{pmatrix} \vspace*{-5mm}
				\end{align*}
				The eigenvalues of $\rho_{AB}^{bm}\widetilde{\rho_{AB}^{bm}}$ are given by $\{ae,ae,(\sqrt{bd}+ |c|)^2,(\sqrt{bd}- |c|)^2\}$. Therefore, the concurrence of the two-qubit mixed state $\rho_{AB}^{bm}$ can be calculated as
				\begin{align}
					C(\rho_{AB}^{bm})=&\max\{\sqrt{(\sqrt{bd}+ |c|)^2}-\sqrt{(\sqrt{bd}- |c|)^2}-2\sqrt{ae},0\}\notag\\
					=&\max\{\sqrt{bd}+|c|-\sqrt{bd}+|c|-2\sqrt{ae},0\}\notag\\
					=&2\max\{(|c|-\sqrt{ae}),0\}\notag\\
					=&\begin{cases}
						2(|c|-\sqrt{ae})	,&\text{when}~ |c|>\sqrt{ae}\\
						0 & \text{when}~|c|\leq\sqrt{ae}
					\end{cases}
				\end{align}
				When $|c|>\sqrt{ae}$, the state $\rho_{AB}^{bm}$ is entangled and when $|c|\leq\sqrt{ae}$, it is separable.
			\end{example}
			\noindent In $d_1\otimes d_2$ dimensional system, there is no closed formula for the concurrence of the mixed states. But for a two-qudit pure state $\ket{\psi^{(d_1\otimes d_2)}}_{AB}$, a generalized formula for concurrence was proposed by Rungta et al. \cite{rungta_2011}, which is defined as
			\begin{align}
				C(\ket{\psi^{(d_1\otimes d_2)}}_{AB})=&\sqrt{_{AB}\bra{\psi^{(d_1\otimes d_2)}}S_{d_1}\otimes S_{d_2}(\ket{\psi^{(d_1\otimes d_2)}}_{AB}\bra{\psi^{(d_1\otimes d_2)}})\ket{\psi^{(d_1\otimes d_2)}}_{AB}}\notag\\
				=&2v_{d_1}v_{d_2}(1-\text{Tr}[\rho_A^2])
			\end{align}
			where $S_{d_i}=v_{d_i}(I-\ket{\psi^{(d_1\otimes d_2)}}_{AB}\bra{\psi^{(d_1\otimes d_2)}}),~i=1,2$ is the universal inverter of the qudit $\ket{\psi}^{d_1\otimes d_2}_{AB}$, $v_{d_i}$ is a positive constant and $\rho_A=\text{Tr}_B[\ket{\psi^{(d_1\otimes d_2)}}_{AB}\bra{\psi^{(d_1\otimes d_2)}}]$. \\
			%Unlike concurrence, negativity of any arbitrary dimensional bipartite mixed system can be calculated using a simple formula
			\item[(ii)] \textbf{Negativity \cite{vidal_2002, lee_2003}:} Another popular measure of entanglement for $d_1\otimes d_2$ ($d_1\leq d_2$) dimensional quantum system is known as negativity. Negativity for a density matrix $\rho_{AB}^{(d_1\otimes d_2)}$ can be defined as \cite{lee_2003,horodecki_2009}
			\begin{align}
				N(\rho_{AB}^{(d_1\otimes d_2)})=&\frac{\norm{(\rho_{AB}^{(d_1\otimes d_2)})^{T_B}}_1-1}{d_1-1}\notag\\
				=&\frac{2}{d_1-1}\sum_{\lambda_i<0}|\lambda_i((\rho_{AB}^{(d_1\otimes d_2)})^{T_B})|
			\end{align}
			where $\norm{.}_1$ represents the trace norm, $T_B$ denotes the partial transpose with respect to subsystem $B$, $\lambda_i$ denotes $i^{th}$ eigenvalue of the partial transposed matrix $(\rho_{AB}^{(d_1\otimes d_2)})^{T_B}$. \\
			Since the negative eigenvalues of partially transposed matrix are responsible for the detection of entanglement, so the negativity of a quantum state take into account the negative eigenvalues only to calculate the amount of entanglement contained in it. Thus, negativity can only be used for quantifying entanglement of NPTES.
			\begin{theorem}
				Consider the bipartite state $\rho_{AB}\in\mathbf{H}_A\otimes\mathbf{H}_B$, where the Hilbert spaces $\mathbf{H}_A$ and $\mathbf{H}_B$ are of dimension $m$ and $n$, respectively. The partial transposition of $\rho_{AB}$ can have at most $(m-1)(n-1)$ number of negative eigenvalues \cite{rana_2013}. 
			\end{theorem}
			\begin{corollary}
				The partial transpose of a two-qubit state $\rho_{AB}\in \mathbf{H}_A\otimes \mathbf{H}_B$, where\\ dim($\mathbf{H}_A$)=dim($\mathbf{H}_B$)$=2$, can have at most one negative eigenvalue. All the eigenvalues lies in the interval $[-1/2,1]$ \cite{sanpera_1998}. 
			\end{corollary}
			\begin{example}Let us consider a $3\otimes 3$ dimensional quantum state described by the density operator $\rho_{AB}^{(\alpha)}$ given as \cite{horodecki_1999}
				\begin{align}
					\rho_{AB}^{(\alpha)}=&\frac{2}{7}\ket{\psi^+}_{AB}\bra{\psi^+}+\frac{\alpha}{7}\sigma^+_{AB}+\frac{5-\alpha}{7}\sigma^-_{AB},~ 2\leq \alpha\leq 5
					\label{alpha_state1}
				\end{align}
				where $\ket{\psi^+_{AB}},~\sigma^+_{AB}$ and $\sigma^-_{AB}$ are given by 
				\begin{align}
					\ket{\psi^+}_{AB}=&\frac{1}{\sqrt{3}} (\ket{00}_{AB}+\ket{11}_{AB}+\ket{22}_{AB})\\
					\sigma^+_{AB}=&\frac{1}{3}(\ket{01}_{AB}\bra{01}+\ket{12}_{AB}\bra{12}+\ket{20}_{AB}\bra{20})\\
					\sigma^-_{AB}=&\frac{1}{3}(\ket{10}_{AB}\bra{10}+\ket{21}_{AB}\bra{21}+\ket{02}_{AB}\bra{02})
				\end{align}
				The partial transposition of the state $\rho_{AB}^{(\alpha)}$ is given by
				\begin{align}
					(\rho_{AB}^{(\alpha)})^{T_B}=\frac{1}{21}\left(\begin{array}{ccc|ccc|ccc}
						2 & 0 & 0 & 0 & 0 & 0 & 0 & 0 & 0 \\
						0 & \alpha & 0 & 2 & 0 & 0 & 0 & 0 & 0 \\
						0 & 0 & 5-\alpha & 0 & 0 & 0 & 2 & 0 & 0 \\ \hline
						0 & 2 & 0 & 5-\alpha & 0 & 0 & 0 & 0 & 0 \\
						0 & 0 & 0 & 0 & 2 & 0 & 0 & 0 & 0 \\
						0 & 0 & 0 & 0 & 0 & \alpha & 0 & 2 & 0 \\ \hline
						0 & 0 & 2 & 0 & 0 & 0 & \alpha & 0 & 0 \\
						0 & 0 & 0 & 0 & 0 & 2 & 0 & 5-\alpha & 0 \\
						0 & 0 & 0 & 0 & 0 & 0 & 0 & 0 & 2
					\end{array}\right)
				\end{align}
				The eigenvalues of the state $(\rho_{AB}^{(\alpha)})^{T_B}$
				are given by $\{\frac{2}{21},\frac{1}{42}(5\pm\sqrt{41-20\alpha+4\alpha^2})\}$, each with multiplicity 3. The eigenvalue $\frac{1}{42}(5-\sqrt{41-20\alpha+4\alpha^2})$ is negative when $\alpha\in (4,5]$. Therefore, the negativity of the state $\rho_{AB}^{(\alpha)}$ can be calculated as
				\begin{align}
					N(\rho_{AB}^{(\alpha)})=\begin{cases}
						0 &\text{when}~ 2\leq \alpha\leq 4\\
						\frac{1}{14}(5-\sqrt{41-20\alpha+4\alpha^2}) & \text{when}~ 4<\alpha \leq 5
					\end{cases}
				\end{align}
				%\begin{align}
				%	\begin{split}
					%	N(\rho_{\alpha})=&\frac{2}{3-1}\times 3 \times \frac{1}{42}(5-\sqrt{41-20\alpha+4\alpha^2})\\
					%	=&\frac{1}{14}(5-\sqrt{41-20\alpha+4\alpha^2}), ~ 4< \alpha\leq 5
					%	\end{split}
				%\end{align}
			\end{example}
		\end{enumerate}
		
		\subsection{Multipartite Entanglement}
		\noindent A multipartite system can be described by the tensor product of $n$ Hilbert spaces $\mathbf{H}_1,\mathbf{H}_2,\dots,\mathbf{H}_n$. Mathematically, it can be represented by $\mathbf{H}_1\otimes\mathbf{H}_2\otimes\dots\otimes\mathbf{H}_n$. The Hilbert spaces $\mathbf{H}_i$ $(i=1,2,\dots,n)$, may be considered as $d$-dimensional space and every vector in each Hilbert spaces can be spanned by the computational basis $\{\ket{0},\ket{1},\dots, \ket{d-1}\}$.
		\subsubsection{A $n$-qudit pure state}
		\noindent  Any $n$-qudit pure state $\ket{\psi}_{AB\dots N}\in \mathbf{H}_1\otimes\mathbf{H}_2\otimes \dots \otimes \mathbf{H}_n$ can be expressed as
		\begin{align}
			\ket{\psi}_{AB\dots N}=\sum_{a=0}^{d-1}\sum_{b=0}^{d-1}\dots\sum_{n=0}^{d-1}\alpha_{ij\dots n}\ket{a}_{A}\otimes \ket{b}_B\otimes \dots \otimes \ket{n}_N 
		\end{align}
		where each $\alpha_{ij\dots n}\in \mathbb{C}$ and $\sum_{i,j,\dots, n=0}^{d-1}|\alpha_{ij\dots n}|^2=1$.\\
		Let us consider the simplest form of the multipartite system, which involves three parties and is known as a tripartite system. In a tripartite system, if each subsystem is spanned in the computational basis $\{\ket{0},\ket{1}\}$, then it is known as a three-qubit state. The canonical form of a three-qubit state can be expressed as \cite{kairon_2022}
		\begin{align}
			\ket{\psi^{(\theta)}}_{ABC}=\lambda_0\ket{000}_{ABC}+\lambda_1e^{i\theta}\ket{100}_{ABC}+\lambda_2\ket{101}_{ABC}+\lambda_3\ket{110}_{ABC}+\lambda_4\ket{111}_{ABC},~~ \sum_{i=0}^{4} \lambda_i^2=1
			\label{canonical_three qubit}
		\end{align}
		where each $\lambda_i\in\mathbb{R}$ and the phase factor $\theta$ satisfies $0\leq \theta \leq \pi$.\\
		The entanglement in three-qubit systems can be classified into six inequivalent stocastic local operation and classical communication (SLOCC) classes \cite{dur_2000}. Two states are considered SLOCC inequivalent if they cannot be obtained from each other under SLOCC operations. The six inequivalent classes under SLOCC can be defined as \cite{dur_2000, acin_2001, datta_2018}: 
		\begin{enumerate}
			\item[(i)] \textbf{Fully separable states:} A three-qubit pure state $\ket{\psi}_{ABC}$ defined on the Hilbert space $\mathbb{H}_A\otimes \mathbb{H}_B \otimes \mathbb{H}_C$ is said to be fully separable if it can be written as
			\begin{align}
				\ket{\psi}_{ABC}=\ket{\alpha}_A\otimes \ket{\beta}_B\otimes \ket{\gamma}_C
			\end{align}
			where $\ket{\alpha}_A,\ket{\beta}_B,\ket{\gamma}_C$ represents the two-qubit basis set in the subsystems $A,B,C$ respectively. \\
			\item[(ii)] \textbf{Biseparable states:} There may exist a three-qubit pure state in which an entanglement is present between any two of the subsystems (say, $B$ and $C$) while the third subsystem (say, $A$) has no correlation with them. Such states are known as biseparable states and can be represented as 
			\begin{align}
				\ket{\psi}_{A|BC}=\ket{\alpha}_A
				\otimes \ket{\delta}_{BC}
			\end{align}
			where $\ket{\delta}_{BC}$ represent an entangled state where the entanglement is present between the subsystems $B$ and $C$. 
			\begin{example}
				Consider a three-qubit pure state  $\ket{\psi}_{ABC}=\frac{\ket{000}_{ABC}+\ket{011}_{ABC}}{\sqrt{2}}$. The state can be re-expressed as $\ket{0}_A \otimes \frac{\ket{00}_{BC}+\ket{11}_{BC}}{\sqrt{2}}$. In this case, the whole pure system $ABC$ can be factored into two subsystems, namely, subsystem $A$ and subsystem $BC$. Here the subsystem $BC$ may be considered as a single system. 
			\end{example}
			\noindent In a similar manner, the other forms of biseparable states can be given as 
			\begin{align}
				\ket{\psi}_{B|AC}=&\ket{\alpha'}_B\otimes \ket{\delta'}_{AC}\\
				\ket{\psi}_{C|AB}=&\ket{\alpha''}_C\otimes \ket{\delta''}_{AB}
			\end{align}
			where $\ket{\delta'}_{AC}$ and $\ket{\delta''}_{AB}$ denotes the entangled state, where the entanglement exists between the subsystems $A$ and $C$, and subsystems $A$ and $B$, respectively.
			\item[(iii)] \textbf{Genuine entangled states:} If the entanglement exists between all the three subsystems, then the state is said to be a genuine entangled states. GHZ states and W states are two classes of genuinely entangled states \cite{dur_2000, acin_2000,chen_2006}. These two classes are inequivalent under SLOCC operation. \\
			Recalling (\ref{canonical_three qubit}), and putting $\theta=0$, the three-qubit state $\ket{\psi^{(\theta)}}_{ABC}$ reduces to
			\begin{small}
			\begin{align}
				\ket{\psi^{(0)}}_{ABC}=\lambda_0\ket{000}_{ABC}+\lambda_1\ket{100}_{ABC}+\lambda_2\ket{101}_{ABC}+\lambda_3\ket{110}_{ABC}+\lambda_4\ket{111}_{ABC}
				\label{canonical_three qubit1}
			\end{align}
			\end{small}
			On the basis of the values of the state parameters $\lambda_i$'s, the three-qubit state $\ket{\psi^{(0)}}_{ABC}$ can be classified into two classes, either GHZ or W class of states. \\
			If the state parameters $\lambda_0$ and $\lambda_4$ are non-zero in (\ref{canonical_three qubit1}), then the corresponding three-qubit state belongs to the GHZ class of states.\\
			Further, if either $\lambda_0=0$ or $\lambda_4=0$, then the three-qubit state $\ket{\psi^{(0)}}_{ABC}$ given in (\ref{canonical_three qubit1}) belongs to the W class of states. Therefore, W class of states may be represented in any one of the following two forms
			\begin{align}
				\ket{\psi^{(0)}_{W1}}_{ABC}=&\lambda_0\ket{000}_{ABC}+\lambda_1\ket{100}_{ABC}+\lambda_2\ket{101}_{ABC}+\lambda_3\ket{110}_{ABC}\\
				\ket{\psi^{(0)}_{W2}}_{ABC}=&\lambda_1\ket{100}_{ABC}+\lambda_2\ket{101}_{ABC}+\lambda_3\ket{110}_{ABC}+\lambda_4\ket{111}_{ABC}
			\end{align}
		\end{enumerate}
		\noindent \textbf{Quantification of three-qubit entanglement\\ Concurrence fill \cite{xie_2021}:} In this thesis, we apply the concept of concurrence fill to quantify the amount of entanglement in a pure three-qubit system, say $ABC$. The three sub-systems $A,B$ and $C$ can be considered as the points of a triangle, which is known as concurrence triangle, and it satisfies the triangle inequality given by \cite{zhu_2015}
		\begin{align}
			C_{i|jk}^2\leq C_{j|ik}^2+C_{k|ij}^2
		\end{align} 
		where the indices $i,j,k$ may represent any one of the subsystems $A,B,C$. Specifically, the entanglement is considered between one subsystem (say, $A$) and treating the remaining two subsystems as one system (say, $B$ and $C$), and to quantify the entanglement, the concurrence between the partitions $A-BC$ can be denoted by $C_{A|BC}$. Similarly, the notations $C_{B|AC}$ and $C_{C|AB}$ has been used to denote the concurrence between the partitions $B-AC$ and $C-AB$, respectively.\\
		Xie et al. \cite{xie_2021} defined a measure for genuine tripartite entanglement as the square root of the concurrence triangle. It can be calculated using Heron's formula, which is given by 
		\begin{align}
			F_{ABC}\equiv \bigg[\frac{16}{3} Q(Q-C_{A|BC}^2)(Q-C_{B|AC}^2)(Q-C_{C|AB}^2)\bigg]^{\frac{1}{4}}
			\label{concurrence_fill_intro}
		\end{align}
		where $Q,~C_{A|BC}^2,~ C_{B|AC}^2$ and $C_{C|AB}^2$ are given by
		\begin{align}
			\begin{split}
				Q=&\frac{1}{2}(C_{A|BC}^2+C_{B|AC}^2+C_{C|AB}^2)\\
				C_{i|jk}^2=&4~\text{det} (\rho_i)~, i,j,k=A,B,C;~ i\neq j\neq k
			\end{split}
			\label{cond_concurrence_fill}
		\end{align} 
		The pre-factor $\frac{16}{3}$ ensures the normalization of the concurrence fill, i.e., $F_{ABC}\in[0,1]$. The above formula given in (\ref{concurrence_fill_intro}) along with the conditions given in (\ref{cond_concurrence_fill}) are valid only for pure states.
		
		\begin{example}
			Consider the three-qubit pure state $\ket{\omega}_{ABC}$ given by
			\begin{align}
				\ket{\omega}_{ABC}=\frac{1}{\sqrt{2}}\ket{001}_{ABC}+\frac{1}{2}\ket{010}_{ABC}+\frac{1}{2}\ket{100}_{ABC}
			\end{align}
			The reduced system $A$ described by the density operator $\rho_A$ can be expressed as
			\begin{align}
				\rho_A=&\text{Tr}_{BC}[\ket{\omega}_{ABC}\bra{\omega}]=\frac{3}{2}\ket{0}_A\bra{0}+\frac{1}{4}\ket{1}_A\bra{1}
			\end{align}
			The determinant of the density matrix $\rho_A$ can be calculated as
			\begin{align}
				\text{det}(\rho_A)=&\frac{3}{16}
			\end{align}
			Therefore, the concurrence between the partition $A-BC$ is given by
			\begin{align}
				C_{A|BC}^2=\frac{3}{4}
			\end{align}
			Similarly, we obtain $C_{B|AC}^2=\frac{3}{4}$ and $C_{C|AB}^2=1$ for the partition $B-AC$ and $C-AB$ respectively. Therefore, the value of $Q$ can be calculated as
			\begin{align}
				Q=\frac{1}{2}\left(\frac{3}{4}+\frac{3}{4}+1\right)=\frac{5}{4}
			\end{align}
			Substituting the values of $C_{A|BC}^2,C_{B|AC}^2,C_{C|AB}^2$ and $Q$ in (\ref{concurrence_fill_intro}), we obtain the value of the concurrence fill as
			\begin{align}
				F_{ABC}=&\left(\frac{5}{12}\right)^{\frac{1}{4}}\approx 0.803428
			\end{align}
			\vspace*{-5mm}
		\end{example}
		\vspace*{-5mm}
		%(ii) \textbf{Realignment criteria:} If the state described by a density operator is separable
		%then $\norm{\rho^R}_1\leq 1$, where $\norm{.}_1$ denotes the trace norm \cite{chen_2003,rudolph_2005}. The matrix $\rho^R$ is called the realigned matrix and can be obtained as follows. Consider a bipartite state described by the density operator $\rho_{AB}\in \mathbb{H}_A^{d_1}\otimes \mathbb{H}_B^{d_2}$, given by
		%\begin{align}
		%\rho_{AB}=\sum_{ijkl} a_{ij,kl}\ket{ij}\bra{kl}
		%\end{align}
		%The realignment matrix $\rho^R_{AB}$ for $\rho_{AB}$ can be defined as 
		%\begin{align}
		%\rho_{AB}^R=\sum_{ijkl} a_{ik,jl} \ket{ik}\bra{jl}
		%\end{align}
		%Let $\rho_{AB}\in \mathbb{C}^2\otimes \mathbb{C}^2$ be a two-qubit state, given by
		%\begin{align}
		%\rho_{AB}=\left(\begin{array}{cc|cc}
			%a_{11} & a_{12} & a_{13} & a_{14}\\
			%a_{12}^* & a_{22} & a_{23} & a_{24}\\ \hline
			%a_{13}^* & a_{23}^* & a_{33} & a_{34}\\
			%a_{14}^* & a_{24}^* & a_{34}^* & a_{44}
			%\end{array}\right)
			%\end{align}
			%The matrix obtained after applying the realignment operation can be given by
			%\begin{align}
			%\rho_{AB}^R=\begin{pmatrix}
				%	a_{11} & a_{12} & a_{12}^* & a_{22}\\
				%	a_{13} & a_{14} & a_{23} & a_{24}\\
				%	a_{13}^* & a_{23}^* & a_{14}^* & a_{24}^*\\
				%	a_{33} & a_{34} & a_{34}^* & a_{44}
				%\end{pmatrix}
				%\end{align}
				\vspace*{-5mm}
				
				\section{Introduction to Cryptography} \label{crypto_intro}
				\noindent For over hundreds and thousands of years, humans have been using various methods to share secret and confidential information among their peers such that it remains hidden from unwanted people. This art of secure communication is known as \textit{cryptography} \cite{singh_2001}. The word cryptography is a combination of the Greek words: \textit{kryptos} (meaning secret) and \textit{graphein} (meaning writing). The original message is known as a plain text and the encoded message is known as a cipher text. The process of converting the plain text into a cipher text is known as encryption. A cipher is an algorithm that convert the plain text into the cipher text by adding a component, known as the key. The most common building block of encryption is the substitution cipher \cite{stallings_2006}. In a substitution cipher, the letters of plaintext are replaced by some other letters, numbers or symbols. The earliest and the simplest substitution cipher is the Caesar cipher which was introduced by Julius Caesar \cite{wobst_2001}. In a Caesar cipher, each letter of the English alphabet is substituted with the letter that is three places down the alphabet. Consider the mapping $M:\Phi\rightarrow \Phi$, where $\Phi$ is the set of all English alphabets. The transformation $M$ can then be defined as $A\rightarrow D$, $B\rightarrow E,\dots$, $Z\rightarrow C$. 
				\begin{example}
					Consider an example for the Caesar cipher as given below. 
					\begin{align}
						\begin{split}
							\text{Encryption:}~HELLO \xrightarrow{\text{Caesar cipher}} KHOOR\\
							\text{Decryption:}~KHOOR \xrightarrow{\text{Caesar cipher}} HELLO
						\end{split}
					\end{align}
				\end{example}
				\noindent The most important thing in the process of transmission of secret information from sender to the receiver is the \textit{key}. Since the cipher text is available in the public channel, anyone can decrypt it if the encryption key is known. Therefore the protection of the key is utmost important task in cryptography. \\
				We are now in a position to understand the encryption and decryption process. To start with, let us consider the XOR operation, which may be used to encrypt the plain text and decrypt the cipher text. The XOR operation on two bits $i$ and $j$ may be denoted as $i\oplus j$ and it may be defined as
				\begin{align}
					i \oplus j=(i+j)~ \text{mod} ~2
				\end{align}
				The truth table for XOR operation is given as
				\begin{table}[h]
					\centering
					\begin{tabular}{|c|c|c|}
						\hline
						Input ($i$)	& Input ($j$)& Output ($i\oplus j$) \\
						\hline
						0	& 0 & 0 \\
						\hline
						0	& 1 &  1\\
						\hline
						1	& 0 &  1\\
						\hline
						1	& 1 &  0\\
						\hline
					\end{tabular}
					\caption{Truth table for XOR operation.}
				\end{table}
				\vspace*{-5mm}
				\begin{example}
					Consider the plain text message represented in the binary form as $101101$, composed of six bits, that Alice wishes to share with Bob. Alice and Bob have a pre-shared key consisting of six bits, given as $010111$. The encrypted and the decrypted bits may be obtained by applying the XOR operation as given below.  
					\begin{table}[h]
						\centering
						\begin{tabular}{|c|c|}
							\hline
							\rule[-1ex]{0pt}{2.5ex} Alice's message & 101101 \\
							\hline
							\rule[-1ex]{0pt}{2.5ex} Alice's key & 010111  \\
							\hline
							\rule[-1ex]{0pt}{2.5ex} Encrypted message & 111010 \\
							\hline
							\rule[-1ex]{0pt}{2.5ex} Bob's key & 010111 \\
							\hline
							\rule[-1ex]{0pt}{2.5ex} Decrypted message & 101101 \\
							\hline
						\end{tabular}
						\caption{Encryption and decryption of a message using XOR operation.}
						\label{ex_xor}
					\end{table}  
				\end{example}
				%Therefore, 
				\noindent It can be observed from table \ref{ex_xor} that Alice and Bob uses the same key to encrypt and decrypt the message. Such a protocol where identical key is used for encryption and decryption is known as symmetric key cryptography. Until the mid 1970s, only the symmetric key techniques were frequently used. However, the key distributed between the sender and the receiver via some classical communication may be hacked by some unwanted entities who may be present in between the sender and the receiver. Therefore, a fundamental problem in case of symmetric key cryptography lies in the distribution of the secret key. Thus, the scerecy of the key cannot be guaranteed, resulting in the failure of the symmetric key distribution process. To overcome the problem of key distribution in symmetric key cryptography, Diffie and Hellman introduced the concept of asymmetric key cryptography, where different keys are used for encryption and decryption \cite{diffie_1976}. In asymmetric key cryptographic protocol, two different keys are used, namely the public key and the private key. The public key is used for the encryption of the plain text and it is generated over the public channel through discussions. It is kept in the public directory which may be accessible to all. Whereas, the private key is used for the decryption and is only accessible by the receiver.\\
				\textbf{Discrete logarithm problem (DLP) \cite{mccurley_1990}:} In a DLP, a finite cyclic group $\mathbb{Z}_p^*$ of order $p$, where $p$ is a prime number, with generator $\alpha$ is considered. DLP may be stated in the following way: Given an element $\beta\in \mathbf{Z}_p^*$ such that
				\begin{align}
					\alpha^x\equiv \beta~ (\text{mod~}p)
				\end{align} 
				The DLP consists of determining the integer $x$. While it is easy to compute the value of $\alpha^x$, finding the value of $x$ is computationally hard for large values of $\alpha,\beta$. \\
				\textbf{Diffie-Hellman key distribution protocol \cite{diffie_1976}:} It is one of the earliest asymmetric schemes which was based on DLP for the generation of the secret key between two parties, say Alice and Bob. The protocol can be described as follows:
				\begin{enumerate}
				\item[(a)] \textbf{Public parameter creation:}\\
				Alice and Bob agree on a large prime number $p$ and a non-zero integer $g$, which is a primitive root of the prime $p$ such that its order in $F^*_p$ is a large prime. The values of $p$ and $g$ are kept in public directory.
				\item[(b)] \textbf{Encryption process:}\\
				\textbf{Step 1:} Alice and Bob selects secret integers $a$ and $b$, respectively. \\
				\textbf{Step 2:} Alice computes $A\equiv g^a~ (\text{mod~}p)$ and Bob computes $B\equiv g^b~ (\text{mod~}p)$ using the secret integer $a$ and $b$ and the public parameters $p$ and $g$.\\
				\textbf{Step 3:} Using a classical channel, Alice and Bob exchanges the values of $A$ and $B$.
				\item[(c)] \textbf{Decryption process:} Alice and Bob make use of their secret integers $a$ and $b$ to compute the values $A'\equiv B^a~ (\text{mod~}p)$ and $B'\equiv A^b~ (\text{mod~}p)$ respectively.\\
				Both Alice and Bob arrive at the exact same value for the shared secret because $(g^b)^a~ (\text{mod} ~p)$ is same as $(g^a)^b~(\text{mod}~ p)$.\\
				From the point of an eavesdropper, she maybe aware of the parameters $p, g, A$ and $B$, but to know about the secret she should know either $a$ or $b$. This requires solving the DLP, i.e., finding $a$, given $g^a~ (\text{mod} ~p)$. For large numbers, this is computationally infeasible.
				\end{enumerate}
				\textbf{Elliptic Curve cryptography:} Another important cryptographic protocol based on DLP is Elliptic curve cryptography (ECC) \cite{washington_2008}. Here, the cyclic group is replaced by a finite field $\mathbf{E}_p(a,b)$, consisting of the points $(x,y)$ on the curves of the form
				\begin{align}
					y^2=x^3+ax+b~(\text{mod~p})
				\end{align}
				Let $E$ be an elliptic curve defined over a finite field. If $P\in G$ and $Q=kP$ is a multiple of $P$, where $k$ is a scalar, the Elliptic Curve Discrete Logarithm Problem (ECDLP) on $E$ is defined as follows. Find an integer $k$ such that $Q=kP$, where $P$ and $Q$ are points on the elliptic curve. The computational hardness of ECDLP lies in the difficulty of recovering the scalar $k$ from the knowledge of the points $P$ and $Q$. \\
				\textbf{Rivest, Shamir and Adleman (RSA) key distribution protocol:} In 1978, Rivest, Shamir and Adleman developed the most commonly used asymmetric key encryption-decryption algorithm, which is known as the RSA algorithm \cite{rivest_1978}. It is based on the concepts of number theory and it can be described as follows \cite{stallings_2006}:
				\begin{enumerate}
					\item[(a)] \textbf{Key generation process:}\\
					\textbf{Step 1:} Alice selects a large composite number $n$ (say, $n=187$) in such a way that $M<n$, where $M$ (say, $M=88$) denotes a number which can be considered as the plain text message. The composite number $n$ can be expressed as the product of two large prime numbers $p$ and $q$, such that $p\neq q$ (say, $p=17$ and $q=11$). \\
					\textbf{Step 2:} Alice calculates the Euler totient function \cite{niven_1972} $\phi(n)=(p-1)(q-1)$ ($\phi(187)=16\times 10$) and selects an integer $e$, such that $\text{gcd}(\phi(n),e)=1$ and $1<e<\phi(n)$  (say, $e=7$). \\
					\textbf{Step 3:}The public key ($P_U$) can be given by $\{e,n\}$ ($P_U=\{7,187\}$) and the private key ($P_R$) is given by $\{d\}$ (say, $P_R=\{23\}$) and it is chosen in such a way that $de\equiv 1~(\text{mod}~ \phi(n))$. The private key $d$ is only known to the receiver. 
					\item[(b)] \textbf{Encryption process:}\\
					The message $M$ is then converted to numerical representation using ASCII and encrypted using the public key $P_U$. The cipher text can be given by $C=M^e ~(\text{mod}~n)$ ($C=88^7~(\text{mod}~187)=11$).
					\item[(c)] \textbf{Decryption process:}\\
					To decrypt the cipher text $C$, the receiver uses the private key $P_R$ and retrieves the original plain text message $M=C^d~(\text{mod}~n)$ ($M=11^{23}~(\text{mod}~187)=88$).\\
					The components of the public key, i.e., $n$ and $e$ are publicly known and thus an eavesdropper can only extract the secret message $M$ if the private key parameter $d$ is known. An important thing to note here is that $\phi(n)$ can only be calculated if $p$ and $q$ are known. The security of RSA, therefore, relies on the assumption that factoring a sufficiently large composite integer $n$ is computationally infeasible for classical computers. Therefore, RSA has wide applications not only in secure communication, but also in online banking and E-commerce. 
				\end{enumerate}
				A major security threat to RSA was noticed in 1994, when Peter Shor, a professor from MIT, proposed an algorithm for factorization of integers \cite{shor_1994,shor_1997} that could run over a quantum computer, within polynomial time. Therefore, the security problem of classical key distribution schemes highlights the need for unconditionally secure schemes for communications. This motivates towards the development of quantum key distribution, which makes use of the laws of quantum mechanics to ensure the secure generation of the secret key. 
				%Diffie-Hellmann key exchange \cite{elgamal_1984,elgamal_1985}, Elliptic curve cryptography \cite{blake_1999, washington_2008} etc.

				\section{Quantum Cryptography}
				\noindent Quantum key distribution (QKD) is the most advanced and widely used application of quantum mechanics \cite{griffith_1995,hklo_1998,ashok_2012,ballentine_2014} and information theory \cite{cover_1999_book,arndt_2001}. It exploits the fundamental properties of quantum mechanics and allows two distant communicating parties to establish a secure secret key. The distribution of the key is the most difficult task in cryptography, as there might be an eavesdropper present in between the communicating parties who may try to steal the information being exchanged between them.\\
				Generally, in a QKD protocol, the sender (say, Alice) and the receiver (say, Bob) communicate through an insecure quantum channel to generate a shared secret key. The QKD process consists of two main phases \cite{fung_2006}: (i) the quantum transmission phase, during which the communicating parties, prepare, transmit and measure quantum states, and (ii) the post-processing phase, the sequence of qubits obtained in transmission phase are verified and secure keys are formed through sifting, error correction and privacy amplification. Thus, a QKD protocol uses both, a quantum communication channel and a classical channel as essential resources for the distribution of a secret key. Broadly, QKD protocols can be classified into two categories: (a) prepare-and-measure strategy and (b) entanglement-based schemes.\\
				(a) Bennett and Brassard were the first to introduce a prepare-and-measure QKD protocol for secure key distribution between two distant parties in 1984 \cite{bb84}. This protocol is popularly known as BB84 protocol. It is a cryptographic scheme which uses two different basis. Each basis contains two orthogonal quantum states, used to encode classical bits, which are then transmitted over an insecure quantum channel. Later, in 1998, Bruss proposed the generalization of BB84 protocol using three mutually unbiased bases instead of two, for the establishment of secret key between two communicating parties \cite{bruss_1998}. Each of the three bases contains two orthogonal quantum states. Thus, this protocol is also known as the six-states protocol. The importance of six-states protocol lies in the fact that an eavesdropper has to guess the correct basis from three possibilities rather than two, and thus it increases the uncertainty for an eavesdropper. In this scheme, Alice randomly prepares and transmits one of the six states to Bob, with equal probability, which occurs at Bob's site with the same disturbance. Using the optimal mutual information between Alice and Eve, it has been shown that the six-states protocol \cite{bruss_1998} is more secure against eavesdropping in comparison to BB84 scheme \cite{bb84}.\\
				(b) Entanglement-based QKD protocols exploit the shared entangled pairs of photons between the communicating parties. The benefit of using an entanglement-based QKD is that measurements performed on one particle of an entangled pair instantaneously determine the corresponding outcomes of the other, irrespective of the distance between them. This means that, if two communicating parties share an entangled state, any unwanted party cannot correlate with the communicating parties. This helps in the detection of an eavesdropper who might be present between the two communicating parties. The first protocol in this direction was proposed by Ekert in 1991 \cite{ekert_1991}. Several other entanglement based QKD protocols have been proposed since then \cite{bennett_1992a, tittel_1998,acin_2007,pirker_2017,liu_2022,biswas_2023}. \\
				Apart from the above discussed two QKD strategies, such as prepare-and-measure strategies and entanglement based strategies, one may find that secure communication is also possible without the explicit generation of a secret key. There exist protocols in which the transfer of secret information may take place without the requirement of generation of the secret key. The first protocol in this direction was proposed by Hillery et al., known as quantum secret sharing (QSS) \cite{hillery_1999, cleve_1999}, in which the secret is distributed between $n$ parties ($n\geq 3$) and be re-constructed only when a specific $k$ parties ($k<n$) collaborate. Closely related to this idea is quantum secure direct communication (QSDC), in which secure information can also be transmitted directly over a quantum channel without generating a secret key \cite{liu_2006, long_2007}. The basic difference between QSS and QSDC protocols is that, in a QSS protocol, the secret is distributed among multiple parties, making it mandatory for them to collaborate in order to obtain the secret, whereas in a QSDC protocol, a sender can transmit the secret directly to a receiver, without the need of a pre-shared secret key between them. A detailed discussion of QSDC protocols is presented in Chapter~3.
				
				\subsection{Fundamental principles for the security in quantum cryptography}
				\noindent The security in quantum cryptography is fundamentally based on the laws of quantum mechanics rather than computational assumptions discussed in section \ref{crypto_intro}. In particular, principles such as the no-cloning theorem \cite{wootters_1982} and the Heisenberg uncertainty principle \cite{heisenberg_1927} play a crucial role in ensuring the security of quantum cryptographic protocols by limiting the ability of an eavesdropper to copy or measure quantum states without introducing disturbances \cite{peres_2002}. These principles forms the theoretical foundation of security on quantum cryptographic protocols and may be explained in the following subsections.
				\subsubsection{No-Cloning Theorem \cite{dieks_1982, wootters_1982}} 
				\noindent The no-cloning theorem states that, it is impossible to clone (copy) an arbitrary quantum state perfectly. That is, one cannot duplicate a quantum particle's properties without disturbing its original state. The no-cloning theorem can be proved using linearity and unitarity property of quantum mechanics. Here we will discuss the proof of no-cloning theorem using linearity property: Let us consider that there exists a perfect amplifying device, which acts on an arbitrary quantum state $\ket{\psi}$ in the following way
				\begin{align}
					\ket{\psi}\ket{c}\ket{Q_i}\longrightarrow \ket{\psi} \ket{\psi} \ket{Q_f}
					\label{cloning nc}
				\end{align}
				where $\ket{Q_i}$ and $\ket{Q_f}$ are the initial and final states of the device respectively. The blank state is represented by $\ket{c}$ on which the input state is copied.\\
				Let us consider an arbitrary quantum state $\ket{\psi}$, which is to be copied
				\begin{align}
					\ket{\psi}=\alpha \ket{0}+\beta \ket{1},~|\alpha|^2+|\beta|^2=1
					\label{psi cloning}
				\end{align}
				When an arbitrary state $\ket{\psi}$ given in (\ref{psi cloning}) is fed into the cloning machine (\ref{cloning nc}), then we have
				\begin{align}
					(\alpha\ket{0}+\beta\ket{1})\ket{c}\ket{Q_i}\longrightarrow (\alpha^2 \ket{00}+\alpha \beta \ket{01}+\beta \alpha\ket{10}+\beta^2 \ket{11})\ket{Q_f}
					\label{cloning_1}
				\end{align}
				In particular, the cloning action given in (\ref{cloning nc}) on the basis states $\ket{0}$ and $\ket{1}$ can be described by
				\begin{align}
					\begin{split}
						\ket{0}\ket{c}\ket{Q_i}\longrightarrow \ket{0}\ket{0}\ket{Q_f}\\
						\ket{1}\ket{c}\ket{Q_i}\longrightarrow \ket{1}\ket{1}\ket{Q_f'}
					\end{split}
					\label{cloning_2}
				\end{align}
				where $\braket{Q_f}{Q_f'}=0$.\\
				Recalling the LHS of (\ref{cloning_1}) and using linearity of quantum mechanics, it reduces to
				\begin{align}
					\alpha\ket{0}\ket{c}\ket{Q_i}+\beta\ket{c}\ket{Q_i}
					\label{1.8.5}
				\end{align}
				Applying the transformation (\ref{cloning_2}) on the state given in (\ref{1.8.5}), the output state is given by 
				\begin{align}
					\alpha\ket{0}\ket{0}\ket{Q_f}+\beta\ket{1}\ket{1}\ket{Q_f'}
					\label{cloning_3}
				\end{align}
				It can be observed that (\ref{cloning_3}) and RHS of (\ref{cloning_1}) are not identical under the cloning transformation (\ref{cloning nc}), and thus we get a contradiction.\\
				Therefore, we conclude that there does not exist any quantum cloning machine which can copy an arbitrary quantum state perfectly. \qed\\
				Further, we find that a quantum state chosen from a given set can be perfectly cloned if and only if the distinct states of that set are mutually orthogonal\cite{fan_2014}. Several cloning machines have been proposed in the literature \cite{wootters_1982,buzek_1996,buzek_1998,chefles_1999,fan_2001}, such as symmetric state-dependent QCM \cite{wootters_1998}, symmetric universal quantum cloning machine (UQCM) \cite{buzek_1998}, the asymmetric quantum cloning machine \cite{niu_1998, cerf_2000, scarani_2004}, the probabilistic QCM \cite{duan_1998, pati_1999}, the phase-covariant quantum cloning machine \cite{bruss_2000}, and hybrid quantum cloning machine \cite{adhikari_2007}. \\
				In this section we will discuss the most common input state dependent and independent approximate quantum cloning machines, which will be used in the subsequent chapters. 
				
				\noindent \textbf{(a) Input state dependent approximate QCM: Wootters and Zurek QCM}\\ 
				\noindent In this section, we will discuss the state dependent QCM \cite{bruss_1998, chefles_1999}. A cloning machine in which the quality of the copies at the output is dependent upon the input state is known as a state dependent QCM. In 1982, Wootters and Zurek analyzed the copying process of the arbitrary input state $\ket{\phi}_a$ which is a linear combination of the basis states vectors $\ket{0}_a$ and $\ket{1}_a$ (where the subscript $a$ denotes the original system). The cloning transformation on the basis vectors $\ket{0}_a$ and $\ket{1}_a$ may be defined as
				\begin{align}
					\begin{split}
						\ket{0}_a \ket{0}_b \ket{Q}_x \longrightarrow \ket{0}_a\ket{0}_b \ket{Q_0}_x\\
						\ket{1}_a \ket{0}_b \ket{Q}_x \longrightarrow \ket{1}_a\ket{1}_b \ket{Q_1}_x
					\end{split}
					\label{wootters_zurek qcm}
				\end{align}
				where $\ket{Q}_x$ denotes the initial state of the QCM, $\ket{0}_b$ denotes the blank state and $\ket{Q_0}_x$ and $\ket{Q_1}_x$ denotes the final state of the QCM. \\
				The copying machine state vector satisfies the conditions
				\begin{align}
					_x\braket{Q_0}{Q_1}_x=0,~ _x\braket{Q_i}{Q_i}_x=1,~i=0,1
				\end{align}
				An arbitrary state $\ket{\psi}_a^{in}$, which is to be copied, is given by
				\begin{align}
					\ket{\psi}_a^{in}=\alpha \ket{0}_a+\beta \ket{1}_a, ~ \alpha^2+\beta^2=1
					\label{input_qcm}
				\end{align} 
				Without any loss of generality, we assume here that $\alpha,\beta\in \mathbb{R}$. \\
				The state $\ket{\psi}_a^{in}$ can be expressed in the form of the density matrix $\rho_a^{in}$ as
				\begin{align}
					\rho_a^{in}=\ket{\psi}_a^{in}\bra{\psi}=\alpha^2\ket{0}_a\bra{0}+\alpha \beta\ket{0}_a\bra{1}+ \beta\alpha \ket{1}_a\bra{0}+\beta^2 \ket{1}_a\bra{1}
				\end{align}
				After applying the cloning transformation (\ref{wootters_zurek qcm}) on the input state $\ket{\psi}_a^{in}$, the output of the cloning machine is given by
				\begin{align}
					\ket{\psi}_{abx}^{out}=\alpha \ket{0}_a\ket{0}_b\ket{Q_0}_x +\beta \ket{1}_a \ket{1}_b \ket{Q_1}_x
				\end{align}
				After tracing out the machine state vector, the reduced density operator of the two copies at the output is given by
				\begin{align}
					\rho_{ab}^{out}=\text{Tr}_x [\rho_{abx}^{out}]=\alpha^2 \ket{00}_{ab}\bra{00}+\beta^2 \ket{11}_{ab}\bra{11}
				\end{align} 
				where $\rho_{abx}^{out}=\ket{\psi}_{abx}^{out}\bra{\psi}$. \\
				The reduced density operators describing the original and the copy mode are given by
				\begin{align}
					\rho_a^{out}=\text{Tr}_b[\rho_{ab}^{out}]=\alpha^2 \ket{0}_a\bra{0}+\beta^2 \ket{1}_a\bra{1}\\
					\rho_b^{out}=\text{Tr}_a[\rho_{ab}^{out}]=\alpha^2 \ket{0}_b\bra{0}+\beta^2 \ket{1}_b\bra{1}
				\end{align}
				It can be observed that $\rho_a^{out}=\rho_b^{out}$. This indicates that the cloning transformation is symmetric. Now, our task is to find out how good a QCM is? To do this, we compare the input state $\rho_a^{in}$ with the state at the output described by the density matrix $\rho_a^{out} (\rho_b^{out})$. Therefore, we use the Hilbert-Schmidt distance between the density matrices $\rho_a^{in}$ and $\rho_a^{out}$, which is given as
				\begin{align}
					\begin{split}
						D_a=&\text{Tr}[(\rho_a^{in}-\rho_a^{out})^2]\\
						=&2\alpha^2\beta^2=2\alpha^2(1-\alpha^2)
					\end{split}
				\end{align}
				$D_a$ represents the distortion of the input state from the output state. Since the distortion depends upon the input state parameter $\alpha$, so to find the average distortion, we calculate it over all input states, i.e., over all $\alpha^2$ which is lying between 0 and 1. Therefore, the average distortion is given by
				\begin{align}
					\overline{D_a}=\int_{0}^{1} D_a ~d\alpha^2=\frac{1}{3}
				\end{align}

				\noindent \textbf{(b) Input state independent approximate QCM: Buzek Hillery QCM}\\
				\noindent In this section, we will discuss the state independent QCM \cite{buzek_1996, gisin_1997,bruss_1998,buzek_1998,fan_2001}. A cloning machine in which the quality of the copies at the output are independent of the input state is known as a state independent QCM. In 1996, Buzek and Hillery \cite{buzek_1996} proposed the first universal quantum cloning machine (UQCM), which can be described by the unitary transformation given as follows:
				\begin{align}
					\begin{split}
						\ket{0}_a\ket{0}_b\ket{Q}_x\longrightarrow \ket{0}_a\ket{0}_b\ket{Q_0}_x+[\ket{0}_a\ket{1}_b+\ket{1}_a\ket{0}_b]\ket{Y_0}_x\\
						\ket{1}_a\ket{0}_b\ket{Q}_x\longrightarrow \ket{1}_a\ket{1}_b\ket{Q_1}_x+[\ket{0}_a\ket{1}_b+\ket{1}_a\ket{0}_b]\ket{Y_1}_x
					\end{split}
					\label{buzek_hillery_qcm}
				\end{align}
				where $\ket{0}_b$ denotes the blank state, $\ket{Q}_x$ denotes the initial state of the QCM, $\ket{Q_i}_x,\ket{Y_i}_x,~i=0,1$, denotes the final states of the QCM. The unitarity of the transformation satisfies
				\begin{align}
					_x\braket{Q_i}{Q_i}_x+2_x\braket{Y_i}{Y_i}_x=1, ~i=0,1\\
					_x\braket{Y_i}{Y_j}_x=_x\braket{Q_i}{Q_j}_x=0,~ i\neq j, i,j=0,1
					\label{unitarity_bhqcm}
				\end{align}
				It is also assumed that
				\begin{align}
					_x\braket{Q_i}{Y_i}_x=0,~i=0,1
					\label{qiyi_bhqcm}
				\end{align}
				The QCM described in (\ref{buzek_hillery_qcm}) acts upon the input state (\ref{input_qcm}) and generates a two-qubit state at the output, which can be described by the density operator
				\begin{align}
					\rho_{ab}^{out}=&\alpha^2~_x\braket{Q_0}{Q_0}_x\ket{00}_{ab}\bra{00}+\sqrt{2}\alpha \beta~ _x\braket{Y_1}{Q_0}_x \ket{00}_{ab}\bra{\psi^+}+\sqrt{2}\alpha\beta~ _x\braket{Q_0}{Y_1}_x \ket{\psi^+}_{ab}\bra{00}\notag \\
					&+[2\alpha^2~_x\braket{Y_0}{Y_0}_x+2\beta^2 ~_x\braket{Y_1}{Y_1}_x]\ket{\psi^+}_{ab}\bra{\psi^+}+\sqrt{2}\alpha\beta~ _x\braket{Q_1}{Y_0}_x\ket{\psi^+}_{ab}\bra{11}\notag \\
					&+\sqrt{2}\alpha\beta ~_x\braket{Y_0}{Q_1}_x \ket{11}_{ab}\bra{\psi^+}+\beta^2~_x\braket{Q_1}{Q_1}_x\ket{11}_{ab}\bra{11}
				\end{align}
				where $\ket{\psi^+}_{ab}=\frac{1}{\sqrt{2}}(\ket{01}_{ab}+\ket{10}_{ab})$.\\ 
				The reduced density operator at the output which describes the original input mode can be described by the density operator $\rho_a^{out}$. Further, it can be calculated by taking partial trace over the copy mode "$b$" and can be expressed as
				\begin{align}
					\rho_a^{out}=\text{Tr}_b[\rho_{ab}^{out}]&=\ket{0}_a\bra{0}[\alpha^2(1-_x\braket{Y_0}{Y_0}_x)+\beta^2~_x\braket{Y_1}{Y_1}_x]+\ket{0}_a\bra{1}\alpha\beta [_x\braket{Q_1}{Y_0}_x+_x\braket{Y_1}{Q_0}_x]\notag\\
					&+\ket{1}_a\bra{0}\alpha\beta[_x\braket{Q_0}{Y_1}_x+_x\braket{Y_0}{Q_1}_x]+\ket{1}_a\bra{1}[\alpha^2~_x\braket{Y_0}{Y_0}_x+\beta^2(1-~_x\braket{Y_1}{Y_1}_x)]
				\end{align}
				Similarly, the copy mode described by the reduced density operator $\rho_b^{out}$ can be obtained by taking partial trace over the original mode "$a$". It can be observed that $\rho_a^{out}=\rho_b^{out}$, i.e., the two output modes of the cloning machine are equal to each other. Therefore, the QCM proposed by Buzek and Hillery is symmetric in nature. But the copy mode are not same as the original input state given in (\ref{input_qcm}). Thus, we may observe some distortion at the output in the cloning process. To quantify this distortion between the input and the output states, we use Hilbert-Schmidt distance, which can be given by
				\begin{align}
					D_a^{BH}=2\zeta^2 (1-4\alpha^2(1-\alpha^{2}))+2\alpha^2(1-\alpha^2)(\eta-1)^2
					\label{hsbz}
				\end{align} 
				where $_x\braket{Y_i}{Y_i}_x=\zeta$ and $_x\braket{Y_i}{Q_j}_x=~_x\braket{Q_i}{Y_j}_x=\frac{\eta}{2}$ for $i=0,1$ such that $0\leq \zeta\leq \frac{1}{2}$ and $0\leq \eta \leq 2\sqrt{\zeta(1-2\zeta)}\leq \frac{1}{\sqrt{2}}$.\\
				It can be observed that when $\zeta=\eta=0$, Buzek-Hillery QCM reduces to Wootters-Zurek QCM. Moreover, it was found that the Hilbert-Schmidt distance $D_a^{BH}$ given in (\ref{hsbz}) is input state independent (i.e. independent of $\alpha^{2}$) when the cloning machine parameter $\zeta$ and $\eta$ are related as $\eta=1-2\zeta$ and thus the distortion described by $D_a^{BH}$ reduces to
				\begin{align}
					D_a^{BH}= 2\zeta^2
					\label{rel1}
				\end{align}
				The value of $\zeta$ can also be calculated as $\zeta=\frac{1}{6}$ and therefore, the distortion would be equal to $\frac{1}{18}$ \cite{buzek_1996}. Later, Gisin et.al. \cite{gisin_1997} proved that the Buzek-Hillery UQCM is optimal in the sense of quality of the copies and its efficiency of generating the good quality copies at the output is $\frac{5}{6}$ i.e. 83.33 percent.  
				The following transformation describes the optimal Buzek-Hillery UQCM \cite{buzek_1996}
				\begin{equation}
					\begin{split}
						\ket{0}_a\ket{0}_b\ket{Q}_x\longrightarrow \sqrt{\frac{2}{3}}\ket{00}_{ab}\ket{0}_x + \sqrt{\frac{1}{3}}\ket{\psi^+}_{ab}\ket{1}_x\\
						\ket{1}_a\ket{0}_b\ket{Q}_x\longrightarrow \sqrt{\frac{2}{3}}\ket{11}_{ab}\ket{1}_x + \sqrt{\frac{1}{3}} \ket{\psi^+}_{ab}\ket{0}_x
					\end{split}
				\end{equation}

				\subsubsection{Heisenberg's Uncertainty principle \cite{heisenberg_1927}}
				\noindent The Heisenberg uncertainty principle, commonly known as uncertainty principle, imposes a fundamental restriction on the precise knowledge of certain pairs of canonically conjugate variables such as position $x$ and momentum $p_x$. This elementary limitation was first observed by a German physicist Werner Heisenberg in the year 1927. Formally, it can be expressed via a mathematical inequality, which is given by \cite{heisenberg_1927} \vspace*{-5mm}
				\begin{align}
					\Delta x.\Delta p_x \geq \frac{\hslash}{2}
				\end{align}
				where $\hslash=\frac{h}{2\pi}$, $h$ is the Planck's constant, $\Delta x$ and $\Delta p_x$ denoting the uncertainty in position and momentum respectively and may be defined as
				\begin{align}
					\Delta x=\sqrt{\left<x^2\right>-\left<x\right>^2},~~ \Delta p_x=\sqrt{\left<p_x^2\right>-\left<p_x\right>^2}
				\end{align}
				Since $\hslash\rightarrow 0$ is the classical limit so the above limitation cannot be observed in the classical particle and thus this effect can be observed only in the quantum mechanical system. Therefore, the Heisenberg uncertainty principle may be stated in the following way:\\
				"\emph{The more precisely the position of a quantum particle is determined, the less precisely its momentum can be known, and vice versa.}"\\
				The uncertainty principle also holds good for another pair of canonically conjugate variables like energy and time and in this case, uncertainty principle may be expressed as  \vspace*{-5mm}
				\begin{align}
					\Delta E.\Delta t \geq \frac{\hslash}{2}
				\end{align}
				This implies that the more accurately we know the energy of a quantum particle, the less accurately we know how long it processed that energy.\\
				One of the major significance of the uncertainty principle is that the measurement disturbs the particle state i.e. the state of the quantum particle changes due to the measurement performed on it.	 

			\subsection{Quantum Key Distribution (QKD)}
			\noindent In this section, we will focus on some basic QKD protocols and a few attacks on the QKD protocol by the eavesdropper. Before proceeding into the detailed discussion of a QKD protocol, we place the discussion on the idealistic and realistic situations in addressing the QKD protocol.
%			\subsubsection{Assumptions in a QKD protocol}
%			\vspace*{-3mm}
%			\noindent Generally, when a QKD protocol is discussed, one can make the following assumptions:\\
%			\textbf{Assumption-1:} The channel that the sender (Alice) and the receiver (Bob) use to exchange classical messages must be authentic, i.e., it is assumed that the channel considered in QKD is designed in such a way that it would be impossible for an adversary, sitting in between sender and receiver, to modify the message or insert the new ones.\\ 
%			%\textbf{Assumption-2:} The devices that Alice and Bob use locally to execute the steps of the protocol, such as for preparing and measuring quantum systems, do exactly what they are instructed to do.\\
%			\textbf{Assumption-2:} It is assumed that the eavesdropper, who may be found in the middle, is very powerful in the sense that the eavesdropper can have access to an unlimited resources to extract information from the interrupted messages. However, the power of the eavesdropper may be limited by the laws of quantum physics.
%			%Now, let us first understand the roll of the eavesdropper in a QKD protocol and discuss the possible attacks.
%			
			
			\subsubsection{Realistic vs idealistic situation}
			\vspace*{-3mm}
			\begin{enumerate}
			\item[1.] In an ideal situation, all things are considered to be perfect whereas in practice, all real components are imperfect, i.e, the qubits are neither prepared nor detected in the exact basis described by the theory \cite{gisin_2002}.
			\item[2.] Ideally, a photon producing source always emits a single-photon at a time whereas a real source always produces more than one photon with a finite probability \cite{gisin_2002}.
			\item[3.] It is often assumed that Alice and Bob have thoroughly tested their equipment and verified that it operates according to the specifications. But, in a real scenario, this assumption might not be true, since the eavesdropper might be the manufacturer of the equipment in use \cite{gisin_2002}.
			\item[4.] In an ideal situation, it may be assumed that the dark counts are negligible and may not be considered. But, in a real case, the efficiency of Bob's (receiver's) detector is limited and the dark counts are non-negligible. These dark counts provides information to Eve and therefore, Bob must not disregard such an event and assign some random value to it \cite{lutkenhaus_2000}.
			\end{enumerate}
\vspace*{-3mm}
		
			\subsubsection{A Few QKD Protocols}
		\vspace*{-3mm}
			\noindent In this section, we will discuss in detail the prepare and measure QKD protocols and the entanglement-based QKD protocols. \\
			\noindent \textbf{(a) Prepare and measure QKD protocols:} Quantum key distribution using the prepare and measure strategy can be considered as the earliest and the simplest QKD protocols. In a prepare and measure scheme, the sender (say, Alice) prepares quantum states from a predefined set of basis and transmits them to the receiver (say, Bob) using the quantum channel. Upon receiving the quantum states, Bob performs measurement on them in the chosen bases. The security of the prepare and measure QKD relies on the fundamental principles of quantum mechanics, such as the no-cloning theorem and Heisenberg's uncertainty principle. In general, the setup of the prepare and measure protocol between the sender and the receiver can be described by two channels: (i) a quantum channel, which is used for the transmission of prepared quantum states, and (ii) a classical channel, which is used for sifting, error correction and privacy amplification. The first QKD protocol based on prepare and measure strategy was introduced by Bennett and Brassard in 1984, known as the BB84 protocol \cite{bb84}. In their seminal work, two bases are considered, each having two orthogonal quantum states, for the purpose of secretly distributing a key between two distant parties. The core idea of the work was that any attempt by an eavesdropper to gain information introduces errors in the key distribution scheme. This concept was further explored solely by Bennett in 1992, demonstrating that the distribution of the secret key is possible by using only two non-orthogonal states \cite{bennett_1992a}. An important extension to the BB84 protocol was proposed by Bruss in 1998, which uses three mutually unbiased basis rather than two \cite{bruss_1998}. The increased number of input states ensures the security of the protocol against eavesdropping. Later, in 2004, a new variation of BB84 scheme, SARG04 was developed to become more robust against photon number splitting (PNS) attack \cite{lutkenhaus_1996,scarani_2004}. Decoy-state methods were also introduced to ensure the conditional security of the prepare and measure QKD protocols using weak coherent sources \cite{hwang_2003,wang_2005,lo_2005}. Gisin et al. provided an overview of QKD protocols and attacks, emphasizing on prepare and measure schemes \cite{gisin_2002}. Later, Scarani et al. delivered an extensive review of QKD security, including practical attacks, finite-key effects, and implementation issues relevant to prepare and measure protocols \cite{scarani_2009}.\\
			QKD that uses prepare and measure strategy have been extended from discrete to continuous variables. Further, relaxing the assumptions about the devices used in a QKD protocol, device independent prepare and measure schemes have been developed \cite{lo_2012,braunstein_2012,sikora_2016,berrevoets_2022}. Prepare and measure protocols can also be extended to the multi-party setup \cite{nilesh_2022,yuan_2025} and its security was also analyzed in \cite{cleve_1999,lo_2001,chen_2004}. Peev et al. \cite{peev_2009} and Sasaki et al. \cite{sasaki_2011} demonstrated the experimental multiuser QKD in a prepare and measure setup.
			%In general, the setup of the prepare and measure protocols between a sender (say, Alice) and a receiver (say, Bob) may be described by the two channels: (i) a quantum channel, where the two parties prepares, transmits and measures their quantum states. There might be an eavesdropper present in the quantum channel, and (ii) a classical channel, where the two parties communicate classically in order to obtain the secret key. The eavesdropper can only listen through the classical channel and cannot modify or interrupt in between Alice and Bob.
			\\
			Now, consider a few QKD protocols such as BB84 protocol and six state protocol, which has adopted the prepare and measure strategy to distribute a key between two spatially separated parties.\\ \ \\
			\textbf{1. Bennett and Brassard 84 (BB84) protocol \cite{bb84}:} \label{bb84_protocol} In this QKD protocol, let us consider the two remote parties, a sender (namely, Alice) and a receiver (namely, Bob). Further, the bases set used in the BB84 scheme are defined as
			\vspace*{-5mm}
			\begin{align}
				\begin{split}
					B_1&=\{\ket{0},\ket{1}\}\\
					B_2&=\{\ket{+},\ket{-}\}
				\end{split} \vspace*{-5mm}
			\end{align}
			where $\ket{\pm}=\frac{1}{\sqrt{2}}(\ket{0}\pm\ket{1})$.\\
			Let us consider the following encoding scheme, which may be used in the protocol, as \vspace*{-5mm}
			\begin{align*}
				\ket{0}\equiv 0, ~~~ \ket{+}\equiv 0\\
				\ket{1}\equiv 1, ~~~ \ket{-}\equiv 1 \vspace*{-5mm}
			\end{align*}
			Now, we are in a position to explain the BB84 protocol using the following steps:\\
			\textbf{Step 1 (Preparation of a quantum state by Alice):} The sender Alice chooses a bases, either $B_1$ or $B_2$ in a random manner and prepare a quantum state in it. She repeats this experiment multiple times, generating a sequence of qubits corresponding to the chosen bases, known as the \textit{raw key} for Alice. Let us suppose that Alice chooses the following sequence of bases and obtains the following sequence of qubits.
			\begin{table}[h]
				\centering
				\begin{tabular}{|c|c|c|c|c|c|c|c|c|c|}
					\hline
					Experiment number & 1 & 2 & 3 & 4 & 5 & 6 & 7 & 8 & 9 \\ \hline
					Alice's preparation bases sequence &$B_1$	& $B_2$ & $B_1$ & $B_1$ & $B_2$ & $B_2$ & $B_2$ & $B_1$ & $B_1$ \\ \hline
					Prepared state at Alice's site &$\ket{0}$	& $\ket{+}$ & $\ket{1}$ & $\ket{1}$ & $\ket{-}$ & $\ket{+}$ & $\ket{-}$ & $\ket{1}$ & $\ket{1}$\\ \hline
					Alice's raw key & 0 & 0 & 1 & 1 & 1 & 0 & 1 & 1 & 1 \\ \hline
				\end{tabular}
				\caption{Preparation of sequence of qubits at Alice's site and generation of her raw key for BB84 protocol.}
			\end{table}\vspace*{-2mm}\\
			\textbf{Step 2 (Transmission of the prepared state from Alice to Bob):} She transmits the prepared qubits to the receiver Bob via the insecure quantum channel.\\ 
			\textbf{Step 3 (Measurement performed by Bob):} Upon receiving each qubit, Bob performs single-qubit measurement either in the basis $B_1$ or in the bases $B_2$ in a random manner, irrespective of the bases chosen by Alice for preparing the quantum state. Therefore, after the single-qubit measurement, Bob obtains a sequence of quantum states. Since Bob does not know Alice's preparation basis, his measurement outcomes may or may not correspond to Alice's encoded bits. The resulting sequence of measurement outcomes forms Bob's \textit{raw key}.
			\begin{table}[h]
				\centering
				\begin{tabular}{|c|c|c|c|c|c|c|c|c|c|}
					\hline
					Experiment number & 1 & 2 & 3 & 4 & 5 & 6 & 7 & 8 & 9 \\ \hline
					Bob's measurement bases	& $B_1$ & $B_2$ & $B_2$ & $B_1$ & $B_2$ & $B_2$ & $B_1$ & $B_1$ & $B_1$ \\
					\hline
					Measurement outcome at Bob's site	&  $\ket{0}$& $\ket{-}$ & $\ket{-}$ & $\ket{1}$ & $\ket{-}$ & $\ket{+}$ & $\ket{0}$ & $\ket{0}$ & $\ket{1}$ \\
					\hline 
					Bob's raw key & 0 & 1 & 1 & 1 & 1 & 0 & 0 & 0 & 1 \\ \hline	
				\end{tabular}
				\caption{Generation of Bob's raw key for BB84 protocol.}
			\end{table}\vspace*{-2mm}\\
			It has been observed that due to random choice of bases in the measurement, or possible eavesdropping or due to the effect of noise, the raw keys for Alice and Bob differ, and thus cannot be used in the key distribution scheme.\\
			\textbf{Step 4 (Discussion of the bases between Alice and Bob through public channel):} 
			Alice and Bob discusses the state preparation and the state measurement basis through the classical channel. It is important to note here that they only discuss the bases and not the outcomes. The two parties discard all the bits where the preparation and measurement bases are different (represented by "$\times$"). This forms a \textit{sifted key} for Alice and Bob, respectively. 
			\begin{table}[h]
				\centering
				\begin{tabular}{|c|c|c|c|c|c|c|c|c|c|}
					\hline
					Experiment number & 1 & 2 & 3 & 4 & 5 & 6 & 7 & 8 & 9 \\ \hline
					Alice's preparation bases sequence	& $B_1$ & $B_2$ &$B_1$ & $B_1$ & $B_2$ & $B_2$ & $B_2$ & $B_1$ & $B_1$ \\
					\hline
					Prepared state at Alice's site	& $\ket{0}$ & $\ket{+}$ & $\ket{1}$ & $\ket{1}$ & $\ket{-}$ & $\ket{+}$ & $\ket{-}$ & $\ket{1}$ & $\ket{1}$  \\
					\hline
					Shifted key for Alice & 0 & 0 &$\times $ & 1 & 1 & 0 & $\times $ & 1 & 1 \\
					\hline
					Bob's measurement bases sequence	& $B_1$ & $B_2$ & $B_2$ & $B_1$ & $B_2$ & $B_2$ & $B_1$ &$B_1$ & $B_1$  \\
					\hline
					Measurement outcomes at Bob's site & $\ket{0}$ & $\ket{-}$ & $\ket{-}$ & $\ket{1}$ & $\ket{-}$ & $\ket{+}$ & $\ket{0}$ & $\ket{0}$ & $\ket{1}$ \\
					\hline
					Shifted key for Bob	& 0 & 1 & $\times$ & 1 & 1 & 0 & $\times$ & 0 & 1 \\ \hline
				\end{tabular}
				\caption{Generation of sifted key for Alice and Bob, respectively for BB84 protocol.}
			\end{table}
			\vspace*{-2mm}\\
			\textbf{Step 5 (Discussion of a few measurement outcome selected from the sifted key through public channel):} To ensure the security of the key and the presence of the eavesdropper, Bob chooses a subset of his sifted key and then inform Alice so that Alice can also choose the corresponding element from the sequence of prepared state. Without any loss of generality, let us suppose that the chosen subset be $\{\ket{-},\ket{+},\ket{0}\}$ (experiment number 5, 6 and 8). In case Alice's prepared state is same as Bob's measurement outcome, she tells him that it is correct, but in case they are different, Alice tells him that it is incorrect and therefore, the corresponding bits from the sifted key are then discarded. The remaining bits of the sifted key forms the \textit{assumed secret key} between Alice and Bob. \\
			\begin{table}[h]
				\centering
				\begin{tabular}{|c|c|c|c|c|c|c|c|}
					\hline
					Experiment number & 1 & 2  & 4 & 5 & 6  & 8 & 9 \\ \hline
					Alice's preparation bases sequence	&  $\ket{0}$ & $\ket{+}$ &  $\ket{1}$ & $\ket{-}$& $\ket{+}$&  $\ket{1}$&  $\ket{1}$ \\
					\hline
					Assumed secret key for Alice & 0 & 0 & 1  &  $\times$ &  $\times$& $\times$& 1 \\
					\hline
					Measurement outcomes at Bob's site & $\ket{0}$ & $\ket{-}$ & $\ket{1}$  &$\ket{-}$& $\ket{+}$& $\ket{0}$& $\ket{1}$ \\
					\hline
					Assumed secret key for Bob	& 0 & 1 & 1  &$\times$ &  $\times$& $\times$& 1 \\
					\hline
				\end{tabular}
				\caption{Generation of assumed secret key for Alice and Bob, respectively for BB84 protocol.}
			\end{table}
			\noindent The assumed secret key for Alice and Bob is given by $0011$ and $0111$, respectively. It can be observed that the assumed secrets for Alice and Bob are still not same. \\
			\textbf{Step 6 (Evaluation of quantum bit error rate):} The errors in the sifted key can be found by calculating the quantum bit error rate (QBER), which can be defined as
			\begin{align}
				\text{QBER}=\frac{N_{\text{wrong bits}}}{N_{\text{correct bits}}+N_{\text{wrong bits}}}
			\end{align}
			where $N_{\text{wrong bits}}$ and $N_{\text{correct bits}}$ are the number of bits occurred in the subset of the sifted key chosen by Bob. The standard QBER for the BB84 protocol is $11\%$. If the QBER is found to be greater than $11\%$, the secret is considered to be unsafe indicating either the presence of an eavesdropper or the communicating channel is very noisy and thus the protocol may be aborted \cite{shor_2000}. But in case, the QBER is less than $11\%$, Alice and Bob may use error correction and privacy amplification schemes to remove any further possible errors in the secret key \cite{calderbank_1996,bennett_1988}.\\ 
			To calculate the QBER for the example discussed above, we consider the subset of the sifted key chosen by Bob in step 5, i.e., experiment number 5, 6 and 8. Thus, from the data collected from the public channel, we have $N_\text{wrong bits}=1$ and $N_\text{correct bits}=2$. Therefore, we have
			\begin{align}
				\text{QBER}=\frac{1}{1+2}=\frac{1}{3}=33.34\%
			\end{align}
			Since, the calculated QBER is greater than $11\%$, the assumed secret key cannot be used in the key distribution protocol.\\
			\textbf{Step 7 (Generation of a secret quantum key):} In case, if the QBER is found out to be less than $11\%$, then after successful error correction and privacy amplification, Alice and Bob obtain a shared, identical \textit{secret key}, which can be used for communication purposes.\\
			\textbf{Related Works:} The above discussion explains the generation of a secret key between two distant parties using BB84 protocol. We observed that BB84 protocol is the most widely implemented protocol that uses prepare and measure strategy. Several modifications of the BB84 protocol have been explored \cite{maroy_2010,abdullah_2019,pereira_2023}. Bouchard et al. \cite{bouchard_2018} and Zahidy et al. \cite{zahidy_2024} experimentally realized high dimensional BB84 QKD. The simple proof of security of BB84 was presented by \cite{hklo_1999,shor_2000, lo_2001}. Later, the security of BB84 scheme was also verified experimentally \cite{mayers_2001}. A general framework of optimal eavesdropping on BB84 protocol was studied by Fuchs et al. \cite{fuchs_1997}. They derived an upper bound on mutual information based on specific type of interaction and the corresponding measurement. Their work did not consider the uniqueness of optimal interaction. In this regard, in 2017, the uniqueness of optimal interaction up to rotation has been established in \cite{acharyya_2017}.  Satellite based QKD has also been investigated \cite{sofy_2021}. \\ \ \\
			\textbf{2. Six-states protocol \cite{bruss_1998}:}\label{six_states qkd}\\
			\noindent There have been many variations and extensions of the BB84 protocol that may found in the literature. One such extension, known as the six-states protocol was introduced by D. Bruss in 1998 \cite{bruss_1998}. The six-states QKD scheme is similar to BB84 protocol except the idea of using three bases instead of two, as in the BB84 protocol. The third bases set $B_3=\{\ket{\overline{\overline{0}}},\ket{\overline{\overline{1}}}\}$ can be defined as
			\begin{align}
				\ket{\overline{\overline{0}}}=\frac{1}{\sqrt{2}}(\ket{0}+i\ket{1}),~~&~~\ket{\overline{\overline{1}}}=\frac{1}{\sqrt{2}}(\ket{0}-i\ket{1})
			\end{align}
			The six-states protocol considers the eavesdropper that may be present between the sender (Alice) and the receiver (Bob), and the protocol may be explained in the following way. The first two steps of the six-states protocol are similar to step 1 and 2 of the BB84 protocol discussed above, where Alice prepares and transmits one of the six states, say $\ket{\psi^{in}}$, from either of the three chosen basis $B_1,~B_2$ and $B_3$ at random to Bob. In the transmission process, there might be an eavesdropper (say, Eve) present in the quantum channel, who may intercept Alice's qubit in the mid way, before reaching to Bob. As a result of which, Bob may not receive the Alice's intended state. Eve's motivation could be to extract as much information as possible from it in order to know about the secret key. To do so, she may apply an unitary operator $U$ on the intercepted qubit and therefore, the unitary transformation can be considered as
			\begin{align}
				\begin{split}
					U\ket{0}_B\ket{X}_{E_1E_2}=\sqrt{F}\ket{0}_B\ket{\phi_0}_{E_1E_2}+\sqrt{D}\ket{1}_B\ket{\psi_0}_{E_1E_2}\\
					U\ket{1}_B\ket{X}_{E_1E_2}=\sqrt{F}\ket{1}_B\ket{\phi_1}_{E_1E_2}+\sqrt{D}\ket{0}_B\ket{\psi_1}_{E_1E_2}
				\end{split}
				\label{trans_intro}
			\end{align}
			where $F$ denotes the fidelity between the state $\ket{\psi^{in}}$ and the state described by the density operator $\rho_B$, that Bob receives after Eve's interaction, can be given as $F=\bra{\psi^{in}}\rho_B\ket{\psi^{in}}$, satisfying $\frac{1}{2}\leq F\leq 1$. $D=1-F$ denotes the disturbance introduced by the presence of the eavesdropper. $\ket{X}_{E_1E_2}$ denote Eve's initial two-qubit normalized ancilla state before interaction with the input qubit while $\ket{\phi_i}_{E_1E_2}$ and $\ket{\psi_i}_{E_1E_2}$ $(i=0,1)$ refers to the two-qubit normalized ancilla states after interaction, and have the following form
			\begin{align}
				\begin{split}
					\ket{\phi_0}_{E_1E_2}\equiv\ket{\phi_0}=\alpha_A\ket{00}+\beta_A\ket{10}+\gamma_A\ket{01}+\delta_A\ket{11}, ~~& \ket{\psi_0}_{E_1E_2}\equiv \ket{\psi_0}=\ket{00}\\
					\ket{\phi_1}_{E_1E_2}\equiv\ket{\phi_1}=\alpha_C\ket{00}+\beta_C\ket{10}+\gamma_C\ket{01}+\delta_C\ket{11}, ~~&
					\ket{\psi_1}_{E_1E_2}\equiv\ket{\psi_1}=\ket{11}
				\end{split}
			\end{align}
			where $|\alpha_A|^2+|\beta_A|^2+|\gamma_A|^2+|\delta_A|^2=1$ and $|\alpha_C|^2+|\beta_C|^2+|\gamma_C|^2+|\delta_C|^2=1$.\\
			%The state $\rho_B$ and $F$ can be calculated as:\\
			%For the input state $\ket{\psi^{in}}=\ket{0}$:
			%\begin{align}
			%	\begin{split}
				%		\rho_B=\text{Tr}(BE_1E_2)=&(\sqrt{F}\ket{0}(\beta_{A}\ket{10}+\gamma_{A}\ket{01})+\sqrt{D}\ket{1}\ket{00})(\sqrt{F}\bra{0}(\beta_{A}^*\bra{10}+\gamma_{A}^*\bra{01})+\sqrt{D}\bra{1}\bra{00})\\
				%		=&F|\beta_{A}|^2\ket{0}\bra{0}+F|\gamma_{A}|^2\ket{0}\bra{0}+D\ket{1}\bra{1}\\
				%		=&F\ket{0}\bra{0}+(D)\ket{1}\bra{1}\\
				%		\bra{0}\rho_B\ket{0}=&\bra{0}(F\ket{0}\bra{0}+D\ket{1}\bra{1})\ket{0}=F
				%	\end{split}
			%\end{align}
			%For the input state $\ket{\psi^{in}}= \ket{1}$:
			%\begin{align}
			%	\begin{split}
				%		\rho_B=\text{Tr}(BE_1E_2)=&(\sqrt{F}\ket{1}(\beta_{C}\ket{10}+\gamma_{C}\ket{01})+\sqrt{D}\ket{0}\ket{11})(\sqrt{F}\bra{1}(\beta_{C}^*\bra{10}+\gamma_{C}^*\bra{01})+\sqrt{D}\bra{0}\bra{11})\\
				%		=&F|\beta_{C}|^2\ket{1}\bra{1}+F|\gamma_{C}|^2\ket{1}\bra{1}+D\ket{0}\bra{0}\\
				%		=&F\ket{1}\bra{1}+(D)\ket{0}\bra{0}\\
				%		\bra{1}\rho_B\ket{1}=&\bra{1}(F\ket{1}\bra{1}+D\bra{0}\bra{0})\ket{1}=F
				%	\end{split}
			%\end{align}
			%  
			The following assumptions were imposed on the transformation (\ref{trans_intro}): (a) the transformation must be unitary, and (b) the transformation should keep the disturbance $D$ same for all input qubits that come from any basis under consideration.\\
			(a) Since the transformation $U$ is unitary, so we have
			\begin{align} \label{unitaryu}
				\bra{0}\bra{X}U^\dagger U\ket{X}\ket{1}=&F\braket{0}{1}\braket{\phi_0}{\phi_1}+\sqrt{FD}\braket{1}{1}\braket{\psi_0}{\phi_1}+\sqrt{FD}\braket{0}{0}\braket{\phi_0}{\psi_1}+D\braket{1}{0}\braket{\psi_0}{\psi_1}\notag\\
				%\implies 	0=&\sqrt{FD}(\braket{\phi_0}{\psi_1}+\braket{\psi_0}{\phi_1})\\ 
				\implies& \braket{\phi_0}{\psi_1}+\braket{\psi_0}{\phi_1}=0 
			\end{align}
			(b) To ensure that Eve's interception introduces same amount of disturbance in all  input states in the same way, irrespective of the basis chosen by Alice, we have to consider the following cases:\\
			(i) 
			%\begin{align}
			%	D=1-\bra{\psi^{in}}\rho_B\ket{\psi^{in}}, ~\forall \ket{\psi^{in}}
			%	\label{cond1_1}
			%\end{align}
			If Alice sends the input state in the form $\ket{\psi^{in}}=\frac{\ket{0}+\ket{1}}{\sqrt{2}}$, then to extract the information from it, Eve apply the unitary transformation given in (\ref{trans_intro}). At the end, the state received by Bob is given by the reduced density operator $\rho_B$ as
			\begin{align}
				\rho_B=&\text{Tr}_{E_1E_2}(\rho_{BE_1E_2})=\frac{1}{4}\bigg((1+\sqrt{FD}(\delta_A\delta_A^*))\ket{0}_B\bra{0}+F(\alpha_A\alpha_C^*+\beta_{A}\beta_{C}^*+\gamma_{A}\gamma_{C}^*+\delta_A\delta_C^*)\ket{0}_B\bra{1}+\notag\\
				&F(\alpha_A^*\alpha_C+\beta_{A}^*\beta_{C}+\gamma_{A}^*\gamma_{C}+\delta_A^*\delta_C)\ket{1}_B\bra{0}+(1+\sqrt{FD}(\alpha_C+\alpha_C^*))\ket{1}_B\bra{1}\bigg)
			\end{align}
			The fidelity between the state sent by Alice and the state received by Bob is given by
			\begin{align}
				F=\bigg(\frac{\bra{0}+\bra{1}}{\sqrt{2}}\bigg)\rho_B\bigg(\frac{\ket{0}+\ket{1}}{\sqrt{2}}\bigg)=&\frac{1}{4}\bigg(2+\sqrt{FD}(\alpha_A+\alpha_C+\delta_A+\delta_C)+F(\alpha_A^*\alpha_C+\beta_{A}^*\beta_{C}\notag\\
				&+\gamma_{A}^*\gamma_{C}+\delta_A^*\delta_C+\alpha_A\alpha_C^*+\beta_{A}\beta_{C}^*+\gamma_{A}\gamma_{C}^*+\delta_A\delta_C^*)\bigg)\notag\\	=&\frac{1}{2}+\frac{F}{2}\text{Re}\braket{\phi_1}{\phi_0}+\frac{1}{2}\sqrt{FD}(\alpha_A+\alpha_C+\delta_A+\delta_C)
				\label{cond1_3_intro}
			\end{align}
			which is the first condition on Eve's ancilla states.\\
			\noindent (ii) Let us suppose that Alice sends the state $\frac{\ket{0}+i\ket{1}}{\sqrt{2}}$ to Bob. Eve intercepts this state and applies the transformation (\ref{trans_intro}), which can be re-written as
			\begin{align}
				U\left(\frac{\ket{0}+i\ket{1}}{\sqrt{2}}\right)\ket{X}=\sqrt{F}\left(\frac{\ket{0}+i\ket{1}}{\sqrt{2}}\right)\ket{\phi_0}+\sqrt{D}\left(\frac{\ket{0}+i\ket{1}}{\sqrt{2}}\right)\ket{\psi_0}
				\label{cond3_1}
			\end{align}
			The left hand side of (\ref{cond3_1}) can be re-expressed by using the linearity property of quantum mechanics as
			\begin{align}
				U\left(\frac{\ket{0}+i\ket{1}}{\sqrt{2}}\right)\ket{X}&=\frac{1}{\sqrt{2}}\left(U\ket{0}\ket{X}+iU\ket{1}\ket{X}\right)
				\label{cond_3_1}
			\end{align}
			Using the unitary transformation defined in (\ref{trans_intro}), the right hand side of (\ref{cond_3_1}) may be expressed as
			\begin{align}
				\frac{1}{\sqrt{2}}\left(U\ket{0}\ket{X}+iU\ket{1}\ket{X}\right)	&=\frac{1}{\sqrt{2}}\left(\sqrt{F}\ket{0}\ket{\phi_0}+\sqrt{D}\ket{1}\ket{\psi_0}+i\sqrt{F}\ket{1}\ket{\phi_1}+i\sqrt{D}\ket{0}\ket{\psi_1}\right)
				\label{cond3_2}
			\end{align}
			Using (\ref{cond3_1}) and (\ref{cond3_2}), we get
			\begin{align}
				\sqrt{D}\ket{0}(i\ket{\psi_1}-\ket{\psi_0})+\ket{1}((1+i)\sqrt{D}\ket{\psi_0}+i\sqrt{F}\ket{\phi_1}-i\sqrt{F}\ket{\phi_0})=0
				\label{+i cond}
			\end{align}
			Further, when Alice sends the state $\frac{\ket{0}-i\ket{1}}{\sqrt{2}}$, and proceeding in the same way as above, we arrived at
			\begin{align}
				\sqrt{D}\ket{1}(i\ket{\psi_1}-\ket{\psi_0})+\ket{0}((1+i)\sqrt{D}\ket{\psi_1}+\sqrt{F}\ket{\phi_1}-\sqrt{F}\ket{\phi_0})=0
				\label{-i cond}
			\end{align}
			Using (\ref{+i cond}), (\ref{-i cond}) and the unitarity condition obtained in (\ref{unitaryu}), we will get first condition on Eve's ancilla states as \vspace*{-3mm}
			\begin{align}
				%	\begin{split}
					%		\bigg(\sqrt{D}\bra{0}(-i\bra{\psi_1}-\bra{\psi_0})+\bra{1}((1-i)\sqrt{D}\bra{\psi_0}-i\sqrt{F}\bra{\phi_1}+i\sqrt{F}\bra{\phi_0})\bigg)&\\
					%		\bigg(\sqrt{D}\ket{1}(i\ket{\psi_1}-\ket{\psi_0})+\ket{0}((1+i)\sqrt{D}\ket{\psi_1}+\sqrt{F}\ket{\phi_1}-\sqrt{F}\ket{\phi_0})\bigg)&=0\\
					%		-\sqrt{F}\bigg(\braket{\psi_0}{\phi_1}-\braket{\psi_0}{\phi_0}-\braket{\phi_1}{\psi_1}+\braket{\phi_0}{\psi_1}\bigg)&\\
					%		-i\sqrt{F}\bigg(\braket{\psi_1}{\phi_1}+\braket{\psi_1}{\phi_0}+\braket{\phi_1}{\psi_0}+\braket{\phi_0}{\psi_0}\bigg)&=0\\
					\braket{\phi_0}{\psi_0}+\braket{\phi_1}{\psi_1}&=0
					\label{constraint1}
				\end{align}
				(iii) Now, let us recall the basis set $B_2=\{\frac{\ket{0}+\ket{1}}{\sqrt{2}},\frac{\ket{0}-\ket{1}}{\sqrt{2}}\}$. When the elements of this set are sent by Alice, then upon the interaction with Eve's unitary transformation, we get the second condition on Eve's ancilla states as \vspace*{-3mm}
				\begin{align}
					\braket{\psi_0}{\psi_1}&=0
					\label{bd}
				\end{align}
				In the six-states protocol, Alice tries to establish a secret key with Bob. The eavesdropper present in between Alice and Bob, applies an unitary transformation on the intercepted state before reaching to Bob. Therefore, it becomes important to know that how much information can be extracted by Eve from the intercepted state when Alice sends the state to Bob. To find this, we need to calculate the mutual information between Alice and Eve, denoted by $I^{AE}$, which depends upon the ancilla state parameters $\alpha_i,~\beta_i,~\gamma_i$ and $\delta_i$, $i=A,C$. Optimizing $I^{AE}$ over the ancilla state parameters, using the method of Lagrange's multipliers, we obtain $\alpha_i=\delta_i=0, i=A,C$. \\
				Substituting the values of $\alpha_i=\delta_i=0, i=A,C$ in the equation (\ref{cond1_3_intro}), we get the third condition on Eve's ancilla states as
				\begin{align}
					%	D=&1-\left(\frac{1}{2}+\frac{F}{2}\text{Re}\braket{\phi_1}{\phi_0}\right) \notag \\
					\text{Re}\braket{\phi_1}{\phi_0}&=\frac{1-2D}{F}= \frac{1-2D}{1-D}
					\label{real_ac1}
				\end{align}
				The maximal mutual information between Alice and Eve can be given by \cite{bruss_1998}
				\begin{align}
					\begin{split}
						I^{AE}_{bruss}=&1+(1-D)\left[f(D)\log_2 f(D)+(1-f(D))\log_2(1-f(D))\right]\\
						f(D)=&\frac{1}{2}\bigg(1+\frac{1}{1-D}\sqrt{D(2-3D)}\bigg)
					\end{split}
				\end{align}
				It is also important to know that how much information is obtained by Bob, when Eve applies an unitary transformation on the state sent by Alice. Thus, we also need to calculate the mutual information between Alice and Bob, denoted by $I^{AB}$ and is given by \cite{bruss_1998} \vspace*{-4mm}
				\begin{align}
					I^{AB}_{bruss}=&1+D\log_2 D+(1-D)\log_2(1-D)
				\end{align}
				The secret key is said to be generated between Alice and Bob if the mutual information between Alice and Bob ($I^{AB}$) is strictly greater than the mutual information between Alice and Eve ($I^{AE}$). This condition was first proposed by Csiszar and Korner in 1997 \cite{csiszar_1997}. Mathematically, the secret key is generated if the following inequality holds: \vspace*{-3mm}
				\begin{align}
					I^{AB}-I^{AE}>0
				\end{align}
				%The difference of mutual information can be given by 
				%\begin{align}
				%	I^{AB}_{bruss}-I^{AE}_{bruss}=D\log_2 D+(1-D)\left[\log_2(1-D)-f(D)\log_2 f(D)-(1-f(D))\log_2(1-f(D))\right]
				%	\label{iab-iae_bruss}
				%\end{align}
				%Thus, the key in this case is generated between the two parties if (\ref{iab-iae_bruss}) is strictly greater than zero. 
				\vspace*{-6mm}
				\begin{figure}[h]
					\centering
					\includegraphics[width=0.7\linewidth]{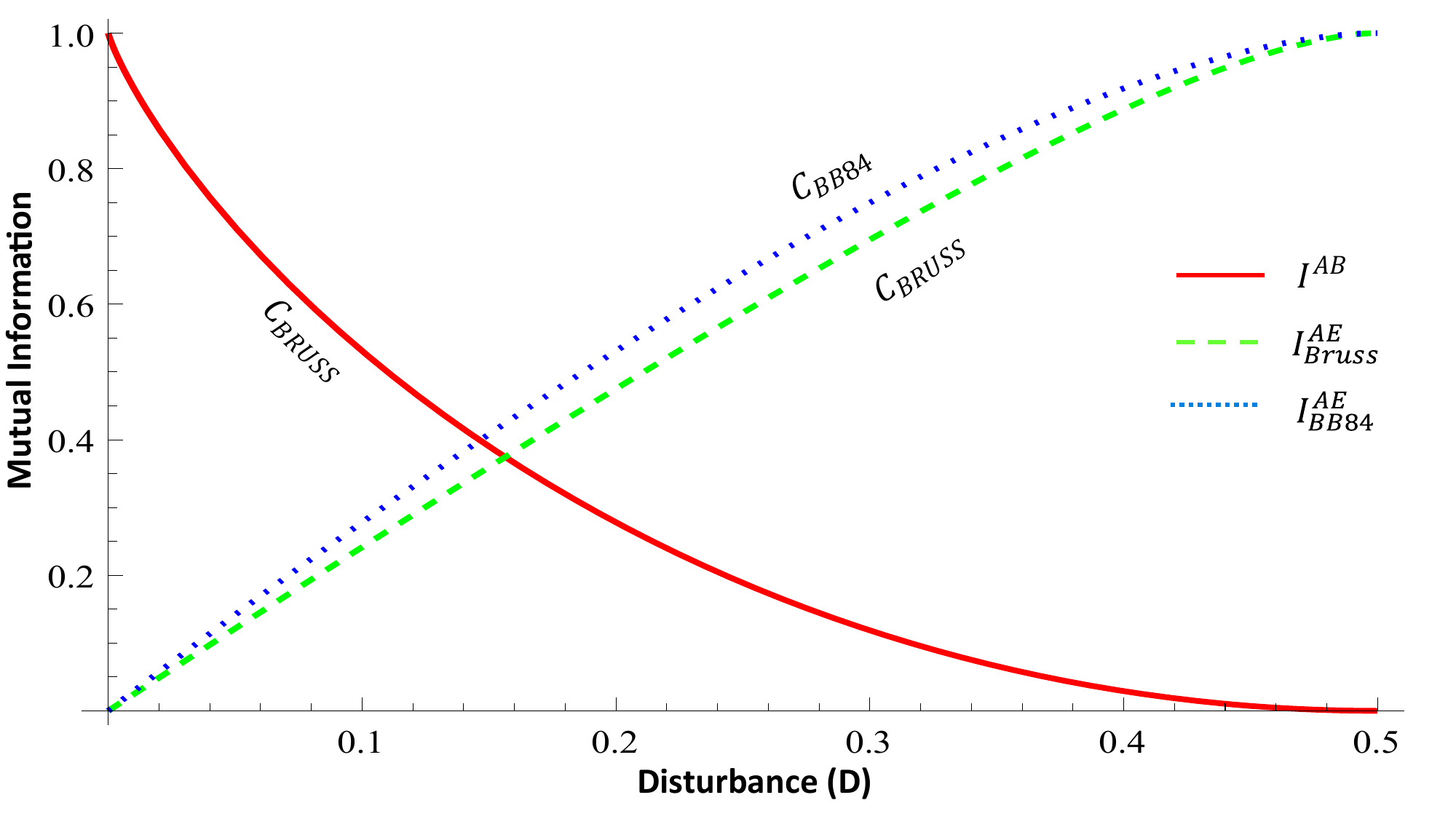}
					\caption{The graph depicts the mutual information between Alice and Bob $I^{AB}$ and Alice and Eve $I^{AE}_{Bruss}$ with respect to the disturbance $D$ introduced by the presence of the eavesdropper, in case of six-states protocol \cite{bruss_1998}. The mutual information between Alice and Eve for the BB84 protocol $I^{AE}_{BB84}$ is represented by the dotted curve. The mutual information between Alice and Bob for BB84 protocol is same as the mutual information between Alice and Bob for six-states protocol, represented by red curve. }
					\label{fig:six states graph}
				\end{figure}
				\vspace*{-2mm}\\
				The following insights can be drawn from the Figure \ref{fig:six states graph}:
				\begin{enumerate}
				\item[(i)] When the amount of disturbance $D$ increases from 0 to 0.5, the mutual information between Alice and Bob $I^{AB}$ approaches to 0.
				\item[(ii)] As a result of Eve's interference, the disturbance $D$ in the system increases and since the mutual information is directly proportional to the disturbance $D$, and so, the mutual information between Alice and Eve also increases.
				\item[(iii)] For a given value of the disturbance $D\in[0,0.5)$, it be seen that the mutual information between Alice and Eve, in case of the six-states protocol, is less than as compared to the BB84 scheme. This indicates that the six-states protocol is more efficient against eavesdropping than the BB84 protocol.
				\end{enumerate}
				\textbf{Related Works:} Improved version of the six-states protocol was proposed in \cite{shaari_2012}. Murta et al. studied the key rates in six-states protocol when asymmetric noise is considered \cite{murta_2020}. Liu et al. \cite{liu_2019} and Gandelman et al. \cite{gandelman_2025} performed an experiment to realize the six-states protocol. The security of the six-states protocol was studied by \cite{inamori_2000,lo_2001,kato_2016}. Lasota et al. \cite{lasota_2023} studied the discrete and continuous variable entanglement based six states QKD protocol.\\ \ \\
				\textbf{3. Bennett 92 (B92) protocol \cite{bennett_1992a}:}\\
				\noindent In 1992, Charles Bennett proposed a QKD protocol that requires only two states to generate a secret key between the communicating parties. The protocol is as follows.\\
				\textbf{Step 1 (State preparation and transmission phase):} Alice prepares any one of the non-orthogonal state chosen from the set $\{\ket{0},\ket{+}\}$. She repeats the state preparation stage multiple times and then transmits the sequence of the prepared states to Bob through the quantum channel. The encoding scheme may be given as $\ket{0},\ket{1}\rightarrow0$ and $\ket{+},\ket{-}\rightarrow 1$. We note here that each time Alice informs Bob that she transmitted a state.  \\
				\textbf{Step 2 (State measurement phase):} When Bob receives the states, he performs measurement upon them either in the basis $B_1=\{\ket{0},\ket{1}\}$ or in the basis $B_2=\{\ket{+},\ket{-}\}$ in a random manner. The measurement outcomes along with their probabilities are as given below.
				\begin{table}[h]
					\centering
					\begin{tabular}{|c|cc|cc|}
						\hline
						\multirow{2}{*}{State prepared by Alice}  & \multicolumn{2}{c|}{$B_1$ basis chosen by Bob}              & \multicolumn{2}{c|}{$B_2$ basis chosen by Bob}         \\ \cline{2-5} 
						& \multicolumn{1}{c|}{Outcome} & Probability & \multicolumn{1}{c|}{Outcome} & Probability \\ \hline
						\multirow{2}{*}{$\ket{0}$}& \multicolumn{1}{c|}{$\ket{0}$}        &   $1$   & \multicolumn{1}{c|}{$\ket{+}$}   &   $0.5$   \\ \cline{2-5}
						& \multicolumn{1}{c|}{$\ket{1}$}        &  $0$    & \multicolumn{1}{c|}{$\ket{-}$}   &   $0.5$   \\ \hline
						\multirow{2}{*}{$\ket{+}$} & \multicolumn{1}{c|}{$\ket{0}$}        &  $0.5$    & \multicolumn{1}{c|}{$\ket{+}$}   &  $1$    \\ \cline{2-5} 
						& \multicolumn{1}{c|}{$\ket{1}$}        &   $0.5$   & \multicolumn{1}{c|}{$\ket{-}$}   &   $0$   \\ \hline
					\end{tabular}
					\caption{The table represents Bob's outcomes and its probabilities depending upon the state prepared by Alice and measurement basis chosen by Bob for B92 protocol.}
				\end{table}\vspace*{-2mm}\\
				\noindent \textbf{Step 3 (Discussion through public channel):} Bob informs Alice that the data is to be discarded when he is not sure about Alice's state preparation or when fails to detect the state. The remaining data forms the sifted key.\\
				\textbf{Step 4 (Formation of the secret key):} Alice then chooses a subset of the sifted key and announces the prepared state for the chosen subset to Bob through the classical channel. This chosen subset is used for calculating QBER and then discarded. If the QBER lies below a certain threshold; error correction and privacy amplification schemes may be applied on the remaining data, which forms the secret key between Alice and Bob.\\
				\textbf{Related Works:} Lucamarini et al. \cite{lucamarirni_2009} proposed an extension to the B92 protocol by introducing two additional non-informative states in the key distribution scheme. Many high-dimensional versions of the B92 protocol have been proposed \cite{wang_2020,iqbal_2021}. In 2023, analysis of the satellite based high dimensional extended B92 protocol has been discussed in \cite{dutta_2023}. Tamaki et al. \cite{tamaki_2003} and Quan et al. \cite{quan_2002} discusses the security analysis of B92 protocol. The B92 protocol have been realized experimentally in an experiment performed by Warke et al. \cite{warke_2020}, Mendonca et al. \cite{mendonca_2008} and Gandelman et al. \cite{gandelman_2025}. The B92 protocol has also been extended from discrete variables to continuous variables \cite{srikara_2019, meena_2025}. \\ 
				\textbf{4. Scarnai-Acin-Ribordy-Gisin 04 (SARG04) protocol \cite{scarani_2004}:}\\
				Out of the many proposed variations of BB84 protocol, the most secure against PNS attacks is the SARG04 protocol. The basic difference between the two lies in the classical sifting process. \\
				%In one-way SARG04 protocol, there are four quantum states
				%\begin{align}
				%\begin{split}
				%	\ket{\phi_0}=\beta\ket{0}+\alpha\ket{1}\\
				%	\ket{\phi_m}=R^{-m}\ket{\phi_0}, ~m=0,1,2,3
				%\end{split}
				%\end{align}
				%where $\alpha\equiv \sin (\pi/8)$, $\beta\equiv \cos (\pi/8)$, and $R\equiv \cos(\pi/4)I+\sin (\pi/4)(\ket{1}\bra{0}-\ket{0}\bra{1})$. The four states $\ket{\phi_i},~ i=0,1,2,3$ are divided into four sets, described by $\{R^k\ket{\phi_0},R^k\ket{\phi_1}\},~k\in[0,3]$. The first element of this set can be encoded as 0, and the second element can be encoded as 1.\\
				\textbf{Step 1 (State preparation and transmission stage):} Alice prepares any one of the four states randomly chosen from the set $\{\ket{0},\ket{1},\ket{+},\ket{-}\}$. She repeats the state preparation stage multiple times and then transmits the sequence of the prepared states to Bob through the quantum channel. Alice informs Bob whenever she transmits a state. The states $\ket{0}$ and $\ket{1}$ are encoded as the classical bit 0 and the states $\ket{+}$ and $\ket{-}$ are encoded as 1. \\
				\textbf{Step 2 (State measurement stage):} Upon receiving the states, Bob performs the measurement either in the basis $B_1=\{\ket{0},\ket{1}\}$ or in the basis $B_2=\{\ket{+},\ket{-}\}$ in a random manner. Let us suppose that Alice prepared the state $\ket{0}$, and if Bob performs measurement in $B_1$ bases, then he obtains the state $\ket{0}$ with probability 1, but if he performs the measurement in $B_2$ bases, he may obtain $\ket{+}$ or $\ket{-}$ with probability 0.5. In case his detector fails to click, Bob informs Alice about this and the corresponding data is discarded. \\
				\textbf{Step 3 (Discussion through classical channel):} Alice publicly announces any of the four sets described by $A_1=\{\ket{0},\ket{+}\}$, $A_2=\{\ket{0},\ket{-}\}$, $A_3=\{\ket{1},\ket{+}\}$ and $A_4=\{\ket{1},\ket{-}\}$, from which the state may be prepared. Based upon Alice's information, Bob discard all the data in those cases in which he is unable to predict Alice's prepared state from the measurement performed. For instance, if Alice prepares the state $\ket{0}$, she may announce the set $A_1$ or $A_2$. Let us assume that she announces the set $A_1$. Further, if we assume that on Bob's site, the detector clicks on $\ket{+}$, then Bob may be confused about the state prepared by Alice. Therefore, Bob tells Alice to discard this data. Instead, if Bob's detector click on $\ket{-}$, he tells Alice to keep the data because it could have only resulted from the measurement of the state $\ket{0}$. This forms the sifted key between Alice and Bob.\\
				\textbf{Step 4 (Formation of the secret key):} Alice randomly chooses a subset of the sifted key and discusses with Bob the outcomes of his measurement through the public channel. The data corresponding to the chosen subset is used for calculating QBER and then the data can be discarded. The remaining sequence forms the assumed secret key between Alice and Bob. In case, QBER$\lesssim10.95\%$ \cite{branciard_2005}, Alice and Bob may use error correction and privacy amplification schemes to remove the errors and hence, obtain the final secret key.\\
				Now we are in a position to discuss the SARG04 protocol with the help of an example. 
				\begin{example}
					Let us consider that Alice performs the state preparation experiment nine times. The subsequent steps of SARG04 are given in the following table.
					\begin{table}[h]
						\centering
						\begin{tabular}{|l|c|c|c|c|c|c|c|c|c|}
							\hline
							\rule[-1ex]{0pt}{2.5ex}Experiment number & 1 & 2 & 3 & 4 & 5 & 6& 7 & 8& 9\\
							\hline
							\rule[-1ex]{0pt}{2.5ex}Alice's prepared state & $\ket{0}$ & $\ket{+}$ & $\ket{0}$ & $\ket{1}$ & $\ket{+}$ & $\ket{0}$ & $\ket{-}$ & $\ket{-}$ &$\ket{1}$\\
							\hline
							\rule[-1ex]{0pt}{2.5ex}Alice's encoded bits & 0 & 1 & 0 & 0 & 1 & 0 & 1 & 1 & 0 \\
							\hline
							\rule[-1ex]{0pt}{2.5ex}Bob's measurement bases & $B_1$ & $B_1$ & $B_2$ & $B_1$ & $B_2$ & $B_2$ & $B_1$ & $B_1$ & $B_2$\\
							\hline
							\rule[-1ex]{0pt}{2.5ex}Bob's measurement outcome & $\ket{0}$ & $\ket{0}$ & $\ket{+}$ & $\ket{1}$ & $\ket{+}$ & $\ket{-}$ & $\ket{0}$ & $\ket{0}$ & $\ket{-}$ \\
							\hline
							\rule[-1ex]{0pt}{2.5ex}Announced bases & $A_1$ & $A_3$ & $A_2$ & $A_4$ & $A_3$ & $A_1$ & $A_2$ & $A_4$ & $A_3$\\
							\hline
							\rule[-1ex]{0pt}{2.5ex}Bob decides to keep the state  & $\times$ & Keep & Keep & $\times$ & $\times$ & Keep & $\times$ & Keep &Keep\\
							\hline
							\rule[-1ex]{0pt}{2.5ex}Sifted key between Alice and Bob &  & 1 & 0 &  &  & 0 &  & 1 & 0\\
							\hline
							\rule[-1ex]{0pt}{2.5ex}Chosen subset of the Sifted key&  &  &  &  &  & 0 &  &  & 0\\
							\hline
							\rule[-1ex]{0pt}{2.5ex}Communication via public channel &  &  &  &  &  & Keep &  & & Keep\\
							\hline
							\rule[-1ex]{0pt}{2.5ex}Final secret key & $\times$ & 1 & 0 & $\times$ & $\times$ & $\times$ & $\times$ & 1 & $\times$ \\
							\hline
						\end{tabular}
						\caption{The table represents the SARG04 protocol for the generation of the secret key $101$ without the inclusion of any eavesdropper or noise.}
						\label{table_sarg04}
					\end{table} 
				\end{example}
				\noindent \textbf{Related works:} The SARG04 protocol have been extended to the six-states SARG04 protocol \cite{branciard_2005,yin_2016}. Liu et al. \cite{liu_2018} and Nian et al. \cite{nian_2024} proposed the decoy based QKD using SARG04 protocol. Device independent SARG04 have been studied by Mizutani et al. \cite{mizutani_2014}. The security of the SARG04 protocol have been analyzed in \cite{yin_2016}. The SARG04 protocol have been realized experimentally in an experiment performed by Ali et al. \cite{ali_2010b,ali_2012}. It has been found that SARG04 protocol has a QBER of 9.68\% for single photon pulses \cite{tamaki_2006}. The QBER for the six-states SARG04 protocol was found to be 11.2\% \cite{yin_2016}.\\ \ \\
				%\textbf{Step 1:} Alice prepares and transmits one of the four states $\{\ket{0},\ket{1},\ket{+},\ket{-}\}$. Upon receiving the state, Bob performs measurement upon it either in the $B_1$ bases or in the $B_2$ at random and stores the result. \\
				%\textbf{Step 2:} In the next step, unlike BB84 protocol, Alice does not announces the state preparation bases in the public channel. Instead, she announces one of the sets $\{a_1,a_2,a_3,a_4\}$ containing the pair of non-orthogonal states given by $a_1=(\ket{0},\ket{+}), ~a_2=(\ket{0},\ket{-}),~a_3=(\ket{1},\ket{+})$ and $a_4=(\ket{1},\ket{-})$. The chosen set is such that it contains the state that Alice has prepared.\\
				%For example, let us suppose that Alice prepared the state $\ket{0}$ corresponding to the bit $0$. In this case she may announce either $a_1$ or $a_2$. Let she announces $a_1$.\\
				%\textbf{Step 3:} Let us suppose that Bob measured the received state in $B_1$ bases. Then it is certain that he will receive the output as $\ket{0}$ only, which also belongs to the announced set $a_1$. But in case when Bob measures the state in $B_2$ bases, and obtains the output as $\ket{+}$, then he cannot decide whether Alice sent $\ket{0}$ or $\ket{+}$. In such a case where there is a chance of confusion, Bob discards it. If Bob obtains the measurement outcome as $\ket{-}\notin a_1$, then he knows for sure that Alice sent $\ket{0}$. \\
				%The PNS attack by the eavesdropper will not provide her with correct information of the transmitted state because the two states of the set $a_i, i=1,2,3,4$ are non-orthogonal.\\
				\textbf{(b) Entanglement based QKD protocols:} The idea of establishing a secure key using quantum entanglement was first developed by Ekert in 1991 \cite{ekert_1991}. Ekert's QKD protocol was based on Bell inequality violations to verify the security against eavesdropping. The protocol uses a source which produces pairs of entangled particles and then the pairs are being distributed between the communicating parties. Bennett et al. \cite{bennett_1992b} demonstrated in 1992, through their entanglement-based QKD protocol (BBM92), that Bell's inequality violations are not a strict requirement for ensuring the security of entanglement-based QKD. Tittel et al. \cite{tittel_1998} demonstrated entanglement-based QKD over distances more than 10 kms using the polarization-entangled photons. In 2002, Thew et al. \cite{thew_2003} experimentally demonstrated the entanglement-based QKD, which lead to significant advancements in this field. \\
				In early 2000s, practical challenges in QKD protocols based on quantum entanglement were addressed through advancements in the field. As a result, in 2007, Acin et al. \cite{acin_2007} proposed the first device-independent (DI) QKD protocol that uses Bell test violation, and showed that it increases the security of the protocol. Later many DI-QKD schemes were introduced that advances the field of quantum cryptography \cite{bera_2023,zhang_2024}. In the recent years, the security of such QKD protocols against various attacks, such as individual attacks \cite{waks_2024}, side-channel attacks \cite{lo_2012}, noisy environments \cite{pirker_2017}, and general attacks \cite{pirker_2019} have been analyzed. Entanglement based QKD protocols have also been explored through entanglement swapping \cite{dur_1999} and single-photon quantum secure direct communication schemes \cite{hu_2016,zhang_2017}. Entanglement-based QKD can also be extended to multi-party communication scenarios. For instance, Liu et al. \cite{liu_2022} proposed an entanglement-based QKD scheme supporting up to 40 users, demonstrating the scalability of such protocols for quantum networks. One of the most important advantages of entanglement-based QKD is its unbreakable security in satellite-based quantum communications for secure key distribution. Therefore, these protocols are much preferred over the prepare-and-measure protocols in long-distance communications, such as satellite-based quantum communications \cite{yin_2020}. Biswas et al., in their recent work, proposed the use of non-maximally entangled states in long-distance communications \cite{mishra_2022,biswas_2023}. Recent studies have focused on improving security against eavesdropping, optimizing quantum network architectures, and implementing QKD in realistic conditions using entangled photon pairs \cite{sharma_2021,sun_2022,brazaola_2024}. In 2024, DRDO, in collaboration with IIT Delhi implemented an entanglement-based QKD over 50 km fiber link in a laboratory setting, and 8 km fiber links in field tests \cite{drdo_2024}.\\
				Now we are in a position to discuss some entanglement based QKD protocols which are given below:\\ \ \\
				\textbf{1. Ekert 91 (E91) protocol \cite{ekert_1991}:}\\
				The E91 protocol uses a source which produces entangled states that may be shared between the two distant communicating parties, Alice and Bob.\\
				\textbf{Step 1 (Entangled pair generation):} Let us suppose that Alice and Bob share a two-qubit maximally entangled state, say the Bell state $\ket{\psi^-}_{AB}$, which is given by
				\begin{align}
					\ket{\psi^-}_{AB}=\frac{1}{\sqrt{2}}(\ket{0}_A\ket{1}_B-\ket{1}_A\ket{0}_B)
					\label{singlet}
				\end{align}
				where the particle $A$ belongs to Alice and the particle $B$ belongs to Bob. Alice and Bob may share many pairs of the singlet state, which is of the form (\ref{singlet}).\\
				\textbf{Step 2 (Random measurements):} Alice and Bob perform measurements on the particles that they possess one by one by independently and randomly choosing one of the elements from the basis $\{\sigma_z, \frac{\sigma_x+\sigma_z}{\sqrt{2}},\sigma_x\}$ and $\{\frac{\sigma_x+\sigma_z}{\sqrt{2}},\sigma_x,\frac{\sigma_x-\sigma_z}{\sqrt{2}}\}$, respectively. Alice and Bob prepare their setup for the measurement along the following direction of the vectors given below.\vspace*{-5mm}
				\begin{align*}
				\text{Alice:} & ~~\overrightarrow{a_1}, \overrightarrow{a_2}, \overrightarrow{a_3}\\
				\text{Bob:} &~~ \overrightarrow{b_1},\overrightarrow{b_2}, \overrightarrow{b_3}
				\end{align*}
				where $\overrightarrow{a_1},\overrightarrow{a_2}$ and $\overrightarrow{a_3}$ denotes unit vectors making angles $\alpha_1=0$, $\alpha_2=\frac{\pi}{4}$ and $\alpha_3=\frac{\pi}{2}$ with the horizontal axis; $\overrightarrow{b_1},\overrightarrow{b_2}$ and $\overrightarrow{b_3}$ denotes unit vectors making angles $\beta_1=\frac{\pi}{4}$, $\beta_2=\frac{\pi}{2}$ and $\beta_3=\frac{3\pi}{4}$ with the horizontal axis.\\
				\textbf{Step 3 (Discussion through public channel):} Over a public channel, Alice and Bob discusses the bases used for measurement. If Alice and Bob chooses compatible basis, their measurement outcomes will be anti-correlated such as in case of $(\overrightarrow{a_2},\overrightarrow{b_1})$ and $(\overrightarrow{a_3},\overrightarrow{b_2})$. These outcomes can be used for the generation of the secret key. But, in case, Alice and Bob choose incompatible basis, the corresponding measurement outcomes are discarded and can be used for the detection of any possible eavesdropping by using the Bell's CHSH inequality.\\
				\textbf{Step 4 (Security verification):} Alice and Bob may use the following observables to check the validity of the CHSH inequality: \vspace*{-3mm}
				\begin{align}
			Q=\sigma_z\otimes I_2,~R=\sigma_x\otimes I_2,~ S=-I_2\otimes \frac{\sigma_z-\sigma_x}{\sqrt{2}},~T=I_2\otimes\frac{\sigma_z-\sigma_x}{\sqrt{2}} 
			\end{align} 
			Let us now evaluate the expectation values $E(QS), E(RS), E(RT)$ and $E(QT)$. In an ideal case, when there is no eavesdropper present, the expectation values can be calculated as \vspace*{-3mm}
			\begin{align}
				E(QS)=\bra{\psi^-}QS\ket{\psi^-}=\frac{1}{\sqrt{2}}
				\label{ex1.8.51}
			\end{align}
			and similarly,\vspace*{-3mm}
			\begin{align} 
				E(RS)=E(RT)=-E(QT)=\frac{1}{\sqrt{2}}
				\label{ex1.8.52}
			\end{align}
			Using the expectation values given in (\ref{ex1.8.51}) and (\ref{ex1.8.52}), we found that the value of the expression $|E(QS)+E(RS)+E(RT)-E(QT)|$ is $2\sqrt{2}$, which clearly violates the CHSH inequality given below:
			\begin{align}
			|E(QS)+E(RS)+E(RT)-E(QT)|\leq 2
			\label{chsh_e91}
			\end{align}
			This indicates that the shared state remain entangled and therefore, one may conclude that, there may not be any eavesdropper in between the sender and receiver. Therefore, in this case the protocol may proceed further. \\
			But, in case, there is an eavesdropper present at the time when the source distributes the state to Alice and Bob, then the shared state between Alice and Bob may be of the form $\ket{0}_A\ket{1}_B$, then
			\begin{align}
			E(QS)=-E(QT)=\frac{1}{\sqrt{2}},~ E(RS)=E(RT)=0
			\label{ex1.8.54}
			\end{align}
			Using the expectation values given in (\ref{ex1.8.54}), we find that the value of the expression $|E(QS)+E(RS)+E(RT)+E(QT)|$ is $\sqrt{2}<2$. Since, the Bell's inequality is satisfied in this case, so it indicates that the eavesdropper may be present in between the sender and the receiver. Thus, the sender (Alice) and the receiver (Bob) may abort the protocol.\\
%which is given as
%				\begin{align}
%					S=E(A_1,B_1)+E(A_1,B_2)+E(A_2,B_1)-E(A_2,B_2)
%				\end{align}   
%				where $E(A,B)$ is the correlation between Alice's and Bob's results. By localism realism, $|S|\leq 2$ indicates the presence of the eavesdropper in the QKD process and $|S|>2$ indicates that the entanglement between the two parties is intact and there is eavesdropper present.\\
%				For matched direction, the measurements are anti-correlated, i.e.,
%				\begin{align}
%					E(A_2,B_1)=E(A_3,B_2)=-1
%				\end{align}
%				the outcomes forms a sifted key, upon flipping the his bits.  \\
				\textbf{Step 5 (Classical post processing phase):} If the protocol proceeds further, then Alice and Bob perform classical post-processing, i.e., error correction and privacy amplification to reduce Eve's information gain, if any, to negligible levels. This results in the final shared key. \\
				\textbf{Related works:} The generalization of the E91 protocol was proposed by Durt et al. \cite{durt_2004} in 2004. Fujiwara et al. \cite{fujiwara_2014} proposed a modification to E91 protocol using hybrid entanglement photon sources. Imamori et al. \cite{inamori_2001} analyzed the E91 protocol against incoherent attacks. Ling et al. \cite{ling_2008} experimentally performed the E91 protocol. Recently, in 2025, Zulfa and Anwar \cite{zulfa_2025} performed the E91 protocol for future secure communications using computer simulations. Thakur et al. \cite{thakur_2026} analyzed the security of a hybrid BB84-E91 protocol. \\ \ \\		
			\textbf{2. Bennett, Brassard and Mermin (BBM92) \cite{bennett_1992a}:}\\
				In 1992, Bennett, Brassard and Mermin proposed the BBM92 protocol \cite{bennett_1992a}, which is considered to be the entanglement-based version of the prepare and measure BB84 protocol. The protocol may be described step by step between two communicating parties, Alice and Bob as follows:\\
				\textbf{Step 1 (Generation of the entangled state):} Let us suppose that Alice generates a sequence of two-qubit entangled states from the Bell basis $\{\ket{\phi^+},\ket{\phi^-},\ket{\psi^+},\ket{\psi^-}\}$. Let us suppose that she prepares the state $\ket{\phi^+}$, which can be expressed in the form as
				\begin{align}
					\ket{\phi^+}_{AB}=\frac{1}{\sqrt{2}}(\ket{0}_A\ket{0}_B+\ket{1}_A\ket{1}_B)
					%=\frac{1}{\sqrt{2}}(\ket{+}_A\ket{+}_B+\ket{-}_A\ket{-}_B)
				\end{align}
				Alice keeps the first qubit with herself and transmits the second qubit to Bob. \\
				\textbf{Step 2 (Random measurements):} Alice and Bob performs a single-qubit measurement independently on the qubit in their possession either in the $B_1=\{\ket{0},\ket{1}\}$ basis or in the $B_2=\{\ket{+},\ket{-}\}$ basis in a random manner. \\
				If Alice and Bob choose the basis $B_1$ for performing measurement, then they obtain the identical outcomes $\ket{0}$ or $\ket{1}$. Similarly, if they choose $B_2$ basis, then they obtain the identical outcomes $\ket{+}$ or $\ket{-}$. In case, the measurement basis chosen by Alice and Bob are $B_1$ and $B_2$ respectively, then Alice may obtain $\ket{0}$ and Bob may obtain $\ket{+}$ and $\ket{-}$, each with probability 0.5.\\
				\textbf{Step 3 (Discussion through public channel):}  Alice and Bob exchange the measurement bases that they used for performing single-qubit measurement in the public channel, and keep the measurement outcomes as secret. From the announced bases, those results are kept where the measurement basis coincide. Alice and Bob discards the cases where different basis are used. This forms a sifted key for Alice and Bob.\\
				\textbf{Step 4 (Generation of the key):} To ensure the security of the key, BBM92 protocol follows the approach of BB84 protocol, instead of using the Bell's inequality. Alice and Bob compare the outcomes of a randomly chosen subset of the sifted key. By convention, $\ket{0}$ and $\ket{+}$ are encoded as bit "0", and  $\ket{1}$ or $\ket{-}$ is encoded as bit "1". The generation of the secret key is discussed in the Table \ref{table_bbm92}. \vspace*{-3mm}
				\begin{table}[h]
					{\resizebox{\columnwidth}{!}{%
							\begin{tabular}{|c|c|c|c|c|c|c|c|c|}
								\hline
								Alice's Basis & $B_1$ & $B_1$ & $B_1$ & $B_1$ & $B_2$ & $B_2$ & $B_2$ & $B_2$ \\ \hline
								Outcome & $\ket{0}$ & $\ket{1}$ & $\ket{0}$ & $\ket{1}$ & $\ket{+}$ & $\ket{-}$ & $\ket{+}$ &  $\ket{-}$\\ \hline
								Bob's basis & $B_1$ & $B_1$ & $B_2$ & $B_2$ & $B_1$ & $B_1$ & $B_2$ & $B_2$ \\ \hline
								Outcome & $\ket{0}$ & $\ket{1}$ & $\ket{-}$ & $\ket{+}$ & $\ket{0}$ & $\ket{0}$ & $\ket{+}$ & $\ket{-}$ \\ \hline
								Key &~~ 0 ~~& ~~1~~ & Discarded & Discarded & Discarded & Discarded & ~~0~~ & ~~1~~ \\ \hline
							\end{tabular}%
					}}
					\caption{Generation of the secret key using the BBM92 protocol.}
					\label{table_bbm92}
				\end{table}
				
				\noindent The basic difference between the E91 protocol and the BBM92 protocol lies in the security checking method and the number of basis used. BBM92 protocol uses the approach of the BB84 protocol to check for eavesdropping, instead of testing the Bell's inequality. Further, BBM92 protocol uses only two bases, rather than three as in E91 protocol, which makes it simpler to implement. \\
				\textbf{Related Works:} The QBER for the BBM92 protocol was found to be $\approx 5\%$ \cite{chatterjee_2023}. The security of BBM92 protocol was explored by Waks et al. \cite{waks_2002} in 2002 and they found that it has a potential for communications upto a distance of 170 km, in the presence of realistic experimental imperfections. The double-blinding attack on BBM92 protocol was explored by Adenier et al. \cite{adenier_2012} in 2011. Branciard et al. \cite{branciard_2012} and Tomamichel et al. \cite{tomamichel_2013} studied the entropy-based security proofs of BBM92-like QKD protocols.\\ \ \\
				\textbf{3. Gordon and Rigolin protocol \cite{gordan_2010}:}\\
				In this section, we will discuss a QKD protocol proposed by Gordon and Rigolin (GR), which is based on quantum teleportation \cite{benett_1995, verstraete_2003,alber_2003}. The idea of quantum teleportation involves two distant parties who wish to perform communication between themselves through a quantum communication channel. A \textit{quantum communication channel} is a communication line that carries qubits from one remote location to another.\\ 
				\textbf{Step 1 (Preparation of entangled state):} The first requirement for the GR QKD protocol is that the two parties, say Alice and Bob, must share an entangled pair. Let us suppose that Bob prepares one of the two states defined below with equal probability. \vspace*{-5mm}
				\begin{align}
					\ket{\phi^+_{n_1}}=N_1(\ket{00}+n_1 \ket{11})\\
					\ket{\phi^+_{n_2}}=N_2(\ket{00}+n_2\ket{11})
				\end{align}
				where $n_1,n_2\in \mathbb{R}$ such that $n_1\neq n_2$ and the normalization constant $N_j=\frac{1}{\sqrt{1+{n_j}^2}}, 0<n_j<1, ~j=1,2$.\\
				To discuss the GR protocol, let us suppose that Bob prepares the state $\ket{\phi^+_{n_1}}_{AB}$.\\
				Now we can make two assumptions on GR QKD protocol: (i) Alice and Bob have already agreed upon the values of $n_1$ and $n_2$, before the start of the protocol. (ii) Bob sends the first qubit of the two-qubit entangled state to Alice and keeps the second qubit with him. \\
				\textbf{Step 2 (Preparation of the secret state):} Alice prepare one of the states chosen from the set $\{\ket{+}_A,\ket{-}_A\}$ and attaches it to the qubit received from Bob. \\
				Let us suppose that Alice prepares the state $\ket{+}_A$. Therefore, the resultant three-qubit state can be given as \vspace*{-5mm}
				\begin{align}
					\ket{\phi}_{AAB}=&\ket{+}_A\otimes \ket{\phi^+_{n_1}}_{AB}\notag\\
					=&\frac{N_1}{\sqrt{2}}(\ket{00}_{AA}\otimes \ket{0}_B+n_1\ket{01}_{AA}\otimes \ket{1}_B+\ket{10}_{AA}\otimes \ket{0}_B+n_1\ket{11}\otimes \ket{1}_B)\notag\\
					=& \frac{N_1M}{\sqrt{2}}\bigg[\ket{\phi^+_m}_{AA}(\ket{0}_B+n_1m\ket{1}_B)+\ket{\phi^-_m}_{AA}(m\ket{0}_B-n_1\ket{1}_B)+\notag\\
					&~~~~~~~~~~~~~~~~~~~~\ket{\psi^+_m}_{AA}(n_1\ket{1}_B+m\ket{0}_B)+\ket{\psi^-_m}_{AA}(n_1m\ket{1}_B-\ket{0}_B)\bigg]
				\end{align}
				\vspace*{-3mm}
				where \vspace*{-3mm}
				\begin{align}
					\begin{split}
						\ket{\phi^+_m}_{AA}=M(\ket{00}_{AA}+m\ket{11}_{AA})~~ &~~ \ket{\phi^-_m}_{AA}=M(m\ket{00}_{AA}-\ket{11}_{AA})\\
						\ket{\psi^+_m}_{AA}=M(\ket{01}_{AA}+m\ket{10}_{AA}) ~~&~~ \ket{\psi^-_m}_{AA}=M(m\ket{01}_{AA}-\ket{10}_{AA})
					\end{split}
					\label{gen_bell states}
				\end{align}
				where $M=\frac{1}{\sqrt{1+m^2}}$.\\
				\textbf{Step 3 (Measurements by Alice):} Alice chooses either $m=n_1$ or $m=n_2$ randomly and then performs a two-qubit measurement in the basis $\{\ket{\phi^+_m}_{AA},\ket{\phi^-_m}_{AA},\ket{\psi^+_m}_{AA},\ket{\psi^-_m}_{AA}\}$ on the qubits she possesses. Alice then informs Bob about her measurement outcome by sending two classical bits, but does not reveal~ \textquotedblleft$m$\textquotedblright~ at this stage. \\
				\textbf{Step 4 (Retrieval of the secret):} After receiving the two classical bits $00,01,10$ or $11$ from Alice; Bob applies the unitary transformation $I,\sigma_z,\sigma_x$ or $\sigma_z\sigma_x$ accordingly. After applying the unitary transformation, Bob obtains the intended state. \\
				The process can be summarized in the table given below. \vspace*{-3mm}
				\begin{table}[h!]
					\centering
					{\fontsize{4}{5}\selectfont
						\resizebox{\columnwidth}{!}{%
							\begin{tabular}{|c|c|c|c|}
								\hline
								%	\rule[-1ex]{0pt}{2.5ex}
								\begin{tabular}[c]{@{}c@{}}Alice's two qubit \\ measurement\end{tabular} &\begin{tabular}[c]{@{}c@{}}State received by \\ Bob\end{tabular} & \begin{tabular}[c]{@{}c@{}}Unitary operation \\ applied by Bob\end{tabular} & \begin{tabular}[c]{@{}c@{}}Final state received \\by Bob\end{tabular} \\
								\hline
								%	\rule[-1ex]{0pt}{2.5ex}
								$\ket{\phi^+_m}_{AA}$ & $\ket{0}_B+n_1m \ket{1}_B$ & $I_2$ &  $\ket{0}_B+n_1m\ket{1}_B$\\
								\hline
								%\rule[-1ex]{0pt}{2.5ex}
								$\ket{\phi^-_m}_{AA}$ & $m\ket{0}_B-n\ket{1}_B$  & $\sigma_z$ &  $m\ket{0}_B+n_1\ket{1}_B$\\
								\hline
								%\rule[-1ex]{0pt}{2.5ex}
								$\ket{\psi^+_m}_{AA}$  & $n_1\ket{1}_B+m\ket{0}_B$ & $\sigma_x$ &  $n_1\ket{0}_B+m\ket{1}_B$\\
								\hline
								\rule[-1ex]{0pt}{2.5ex}$\ket{\psi^-_m}_{AA}$  & $n_1m\ket{1}_B-\ket{0}_B$ & $\sigma_z\sigma_x$ &  $n_1m\ket{0}_B+\ket{1}_B$\\
								\hline
							\end{tabular}
					}}
					\caption{The first column represents Alice's two qubit measurement outcome and the second column represents the state received by Bob, after measurement performed by Alice. The last two columns represent step 4 of GR QKD protocol. }
				\end{table}
				
	\noindent \textbf{Step 5 (Discussion through public channel):} Through the public channel, Bob informs Alice about the state parameter \textquotedblleft$n_j$\textquotedblright, $j=1,2$. On the same note, Alice informs Bob about the value of~ \textquotedblleft$m$\textquotedblright. Alice and Bob then decide to keep the qubits when the values of Bob's state~ \textquotedblleft$n_j$\textquotedblright~ and the value of Alice's measurement parameter~ \textquotedblleft$m$\textquotedblright~ matches, i.e., $m=n_j$, else they discard the qubits if $m\neq n_j$. This forms the raw key between Alice and Bob.\\ 
				\textbf{Step 6 (Formation of sifted key):} In this step, Alice and Bob keep only those qubits where the measurement outcome is either $\ket{\phi^-_m}_{AA}$ or $\ket{\psi^+_m}_{AA}$. These outcomes correspond to successful teleportation when the matching condition $m=n_j, j=1,2$ is satisfied. For example, when Alice prepares the state $\ket{+}_A$ and Bob has prepared the state corresponding to $n_1$, the final state received by Bob for the outcome $\ket{\phi^-_m}_{AA}$ is proportional to $m\ket{0}_B+n_1\ket{1}_B$. For $m=n_1$, this reduces to $m(\ket{0}_B+\ket{1}_B)$, Alice's original state after normalization. The outcome of $\ket{\psi^+_m}_{AA}$ likewise permits successful recovery of Alice's input state. This forms a sifted key.\\
				\textbf{Step 7 (Final secret key):} Alice and Bob randomly select half of the cases from the shifted key to detect possible eavesdropping and estimate the error rate. If the calculated error rate exceeds the acceptable threshold, they abort the protocol. Otherwise, the remaining half of the sifted key forms the final secret key.\\
				According to the GR QKD protocol, secure key distribution is possible even with partially entangled states. This relaxes the condition for need of maximally entangled states to generate the secret key. 
				\subsubsection{A few attacks by the eavesdropper on the QKD protocol}
				\noindent In an ideal scenario, it is assumed that the keys distributed between Alice and Bob following some QKD protocol must be identical. But, in a real situation, there are many external factors which might affect the key, and therefore the key may not be identical. Thus, to ensure that the keys are identical, Alice and Bob refine their keys using error correction  \cite{calderbank_1996, steane_1996,dixon_2014, pastushenko_2023} and privacy amplification \cite{bennett_1988, horvath_2011, renes_2013, tang_2019}. Error correction are usually performed over a public channel, and privacy amplification prevents Eve from deducing any information about the final secret key that she may have received during error correction.\\
				Now, we can think of a real situation, where an eavesdropper attacks the message transmitted between Alice and Bob with the motivation to know about the secret key \cite{lutkenhaus_1996,biham_1997_78,biham_1997_79}. To do so, the eavesdropper may adopt the following attacks/strategies on the key distribution protocol to obtain the information about the key:
				\begin{enumerate}
				\item[1.] \textbf{\textit{Individual attack \cite{gisin_1997,gisin_2002}}}: In an individual attack, Eve uses an ancilla to interact with each transmitted signal and performs individual measurements on each output ancillary systems. It is also known as an incoherent attack. Gisin and Huttner investigated realistic individual attacks considering imperfect devices and discussed their impact on practical QKD implementations \cite{gisin_1997}. In 1998, Bruss showed that the six-states protocol is safer against the individual attacks than the BB84 scheme \cite{bruss_1998}. Later, in 1999, Lutkenhaus provided a quantitative security analysis of BB84 against individual attacks \cite{lutkenhaus_2000}.
				%The asymptotic key rate can be given in terms of mutual information between the parties involved using the Csiszar and Korner's theorem \cite{csiszar_1997}
				%etween Alice and Bob is not secure. 
				\item[2.] \textbf{\textit{Coherent attack \cite{mayers_2001,gisin_2002}}}: In a coherent attack, Eve applies joint unitary operation on the intercepted qubits taken together. Eve performs measurement on the output of the joint unitary transformation after sender and receiver have communicated classically. The most general class of coherent attacks is the joint attack. In 1996, Mayers provided the first unconditional security proof of BB84, explicitly allowing Eve to perform arbitrary coherent attacks on all transmitted qubits \cite{mayers_2001}. Later, security proofs against coherent attacks to an entanglement based system \cite{shor_2000}, imperfect devices and noisy quantum channels \cite{gottesman_2004} were also studied.
				\item[3.] \textbf{\textit{Collective attacks \cite{biham_1997_78,pirandola_2020}}}: It is a subclass of coherent attacks. Unlike individual attacks, Eve prepares each ancilla qubit independently, but in this case, she delays her measurement till the completion of the classical communication between the communicating parties. Collective attacks are therefore more powerful than individual attacks but are less general than fully coherent joint attacks \cite{gisin_2002}. In fact, Biham and Mor \cite{biham_1997_78} concluded that the security against collective attacks implies the security against the joint attacks. Renner et al. \cite{renner_2005} showed that security against collective attacks implies security against coherent attacks in the asymptotic limit. Kraus et al. \cite{kraus_2005} proved the security of BB84 and the six-states protocol against collective attacks under realistic assumptions. Scarani et al. \cite{scarani_2009} also discussed the collective attacks in finite-key QKD.
				\item[4.] \textbf{\textit{Photon Number Splitting (PNS) Attack \cite{scarani_2004,brassard_2000}}}: PNS is a powerful attack and it is performed on a realistic photon source. When Alice sends weak laser pulses to Bob, Eve can split off one photon from a multi-photon pulse and let the remainder continue to Bob. After Alice publicly reveals the bases she used, Eve measures the photon she kept and gains information about the encoded bit values and thus about the secret key. Because Eve's intervention introduces no errors in Bob's detections, the attack remains undetected so long as Bob does not monitor the photon-number statistics of the signals he receives. Brassard et al.  \cite{brassard_2000} first identified the PNS attack and showed that it can completely break the security of BB84 protocol in lossy channels without introducing error. Lutkenhaus \cite{lutkenhaus_2000} derived secure key rate bounds under PNS attacks. Several decoy-state schemes were proposed and effectiveness was studied against the PNS attacks \cite{hwang_2003, wang_2005, lo_2005}.
				\end{enumerate}
				\vspace*{-3mm}
				\subsection{Quantum secure direct communication}
				\noindent The idea of QKD extends to several domains of quantum communication. One such domain is direct quantum communication which allows secure transmission of information directly over a quantum channel, among two distant parties without establishing a shared secret key first for its encryption \cite{beige_2002, deng_2003, deng_2004}. Unlike QKD, a QSDC protocol does not require cryptographic keys and encryption-decryption algorithms. Thus, it does not possess a cipher text, ensuring that the possibility of leakage of information is not possible.\\
				Another class of quantum communication is quantum secret sharing (QSS) \cite{hillery_1999,zhang_2005,Liu_2023,cai_2024}. In a QSS protocol, the secret is divided into multiple quantum or classical shares and distributed among multiple parties, in such a way that the original secret can be reconstructed only when a predefined subset of participants cooperate. Individually, no participant can obtain meaningful information about the secret. Thus, while QKD and QSDC are primarily communication oriented protocols, QSS is mainly associated with secure storage and reconstruction of information.\\
				Broadly, direct secure quantum communications protocols are divided into two categories, namely deterministic secure quantum communication (DSQC) and quantum secure direct communication (QSDC). In a DSQC protocol, the receiver can retrieve the secret message sent by the sender only when he receives some amount of classical information about it such as particle order or measurement bases. In contrast, in a QSDC protocol, the receiver can recover the secret message directly from the quantum transmission itself, without the need for any classical communication related to message decoding. Hence, the fundamental difference between DSQC and QSDC lies in the role of classical communication during secret extraction \cite{long_2007}.\\
				Several DSQC protocols have been proposed in the literature. The earliest DSQC schemes was proposed by Beige et al. \cite{beige_2002}. Li et al. \cite{li_2006} and Xiu et al. \cite{xiu_2009} proposed DSQC protocols based on entangled states. DSQC scheme using Bell states and particle order rearrangement was given by \cite{yuan_2014}. Jiang et al. \cite{jiang_2017} developed a DSQC protocol using multi-particle entangled states, focusing on improving transmission efficiency and resistance to collective attacks. DSQC schemes exploiting entanglement swapping \cite{man_2005,man_2006} and GHZ states \cite{joy_2017} have also been reported.\\
				In this thesis, we focus on QSDC protocols, which have attracted significant attention in recent years due to the following reasons:
				\begin{enumerate}
				\item[(i)] A QSDC protocol is assumed to be secure against both classical and quantum attacks, even in the presence of an attacker/eavesdropper with advanced quantum computational capabilities.
				\item[(ii)] Security of the information being transferred without a key through quantum channel is ensured by the laws of quantum mechanics in a QSDC protocol \cite{ahn_2024} and,
				\item[(iii)] Entangled state serves as a quantum channel in a QSDC protocol ensures the security against noise or presence of an eavesdropper \cite{qi_2021}.
				\end{enumerate}
				Exploiting the properties of entanglement, the first QSDC protocol was put forward by Long and Liu, in 2000 \cite{long_2000}. In 2002, a Bell-state based QSDC protocol, popularly known as ping-pong protocol was proposed by Bostrom and Felbinger \cite{bostrom_2002}. A two-step QSDC protocol using blocks of EPR pairs, and a protocol based on single photon prepared in one of the four states are proposed in \cite{deng_2003 ,deng_2004}. Cai et al. \cite{cai_2004} studied a QSDC protocol using a single qubit mixed state. Other QSDC protocols such as the decoy-state QSDC \cite{park_2023,ying_2024}, device independent QSDC \cite{roy_2024}, multi-party controlled QSDC \cite{basak_2023,zhang_2024}, bidirectional QSDC \cite{ye_2013,feng_2025}, and semi-QSDC protocols \cite{rong_2020} have been discussed in the recent years. Based on similar concepts, some other protocols such as semi-quantum private comparison protocol \cite{chongqiang_2021,gong_2024}, where the two parties compare the equality of their private information with the help of a semi-honest third party, and semi-QKD protocols \cite{zhou_2024}, which enables two parties to establish a secret key with the help of a third party, were also proposed. Although most of the work on controlled QSDC schemes has been done using the GHZ states \cite{khorasani_2020, jin_2006, hassanpour_2015}, there have been only a few with W-states \cite{chen_2008}. Recently, in 2024, Pan et al. \cite{pan_2024} studied various QSDC protocols, listed their challenges and future scope. \\
				%	In 2002, a Bell-state based QSDC protocol, popularly known as ping-pong protocol was proposed by Bostrom and Felbinger \cite{bostrom_2002}. Deng et al. \cite{deng_2003} in 2003, proposed a two-step QSDC protocol using blocks of EPR pairs. Laahnter in 2004, a QSDC protocol based on single photon four states \cite{deng_2004} was proposed. Cai et al. \cite{cai_2004} put forward a QSDC protocol only using single qubit in a mixed state. In 2007, Li et al. \cite{li_2007} proposed a new QSDC scheme with quantum encryption based on pure entangled states.\\

				\begin{center}
					****************
				\end{center}

				%\begin{definition}
				%	\textbf{Negative partial transpose}\\
				%	A positive semi-definite operator is said to have a negative partial transpose (NPT) if its partial transposed matrix has atleast one negative eigenvalue.
				%\end{definition}

		\chapter{Modified Six State Cryptographic Protocol with Entangled Ancilla States}\label{ch2}
\vspace{-1.5cm}
\noindent\hrulefill

\noindent\emph{Secure communication between two distant parties is a very difficult task in a realistic situation, because of the presence of noise or intervention of an eavesdropper. If there is an eavesdropper present in the middle who tries to extract the information about the message then it has been shown using mutual information between the	sender and the eavesdropper that the six-states QKD protocol \cite{bruss_1998} is safer against eavesdropping than the BB84 scheme \cite{bb84}. In the six-states protocol, Eve applies an unitary transformation which does not have all entangled ancilla states. Therefore, in this chapter\;\footnote{ This chapter is based on a published research paper "Modified Six State Cryptographic Protocol with Entangled Ancilla States, \emph{The European Physical Journal D} {\bf 78}, 145 (2024)".}, we consider and modify the six-state QKD protocol in which Eve can construct the unitary transformation that make all ancilla states entangled at the output. Using the above proposed modification, we study the effect of entangled ancilla states on the mutual information between Alice and Eve. To achieve this task, we calculate the mutual information between Alice and Bob \& Alice and Eve, which make possible to identify the region where the secret key is generated even in the presence of Eve. We find that, in general, the mutual information of Alice and Eve depends not only on the disturbance $D$ but also on the concurrence of the entangled ancilla states. We have shown that the entanglement of the ancilla states helps in generating the secret key in the region where Bruss's six state QKD protocol failed to do so \cite{bruss_1998}. We have further shown that it is possible to derive the disturbance-free mutual information of Alice and Eve, if Eve manipulates her entangled ancilla state in a particular manner. Thus, in this way, we can show that a secret key can be generated between Alice and Bob even if the disturbance is large enough. }

\section{Introduction}\label{section:2.1}
\noindent Bennett and Brassard \cite{bb84} were first ones to introduce the revolutionary idea of QKD using four quantum states for key distribution. In 1998, D. Bruss introduced the extended form of the BB84 protocol where the author proposed the use of three basis, i.e., six states for a key distribution protocol between two communicating parties \cite{bruss_1998}. The three basis set are defined as
\begin{align}
\begin{split}
B_1&=\{\ket{0},\ket{1}\}\\
B_2&=\{\frac{\ket{0}+\ket{1}}{\sqrt{2}},\frac{\ket{0}-\ket{1}}{\sqrt{2}}\}\\
B_3&=\{\frac{\ket{0}+i\ket{1}}{\sqrt{2}},\frac{\ket{0}-i\ket{1}}{\sqrt{2}}\}
\end{split}
\end{align}
Using the optimal mutual information between Alice and Eve, it was shown that the generalized scheme \cite{bruss_1998} is more secure against eavesdropping in comparison to BB84 scheme \cite{bb84}. In 2008, an optimal six-state eavesdropping QKD scheme \cite{shadman_2009} was proposed wherein Alice deliberately adds equal noise to the signal states before transmitting it to Bob, and they found that the six-state protocol with mixed states is more robust than the six-state protocol with pure states. In 2016, Kato and Tamaki found the bit error rate threshold for secure key generation for the six-state protocol using photon number resolving (PNR) detectors as 12.611\% \cite{kato_2016}. For incoherent and coherent eavesdropping strategies, it has been found that for disturbance of 1/6, the optimal incoherent eavesdropping strategy is equivalent to the universal quantum-cloning machine \cite{bechmann_1999, bourennane_2001}. \\
Moreover, we can also find that the security increases not only by increasing the number of non-orthogonal bases but also by increasing the level of the system.  This can be easily verified from the study, where Bechmann and Gisin \cite{bechmann_1999} suggested the use of three-level systems rather than two-level systems for establishing a secure quantum key. Later, in 2002, Bruss and Macchiavello \cite{bruss_2002} introduced the optimal eavesdropping scheme with three-dimensional systems, and showed that it would be more secure against symmetric attacks than two-dimensional systems. One can also note that, as the number of bases increases, the security also increases, but the efficiency of key formation decreases \cite{bruss_2002}. Further, in 1999, Gisin and Wolf \cite{gisin_1999} studied a protocol in which as long as Alice and Bob share some entanglement, they can use either quantum or classical key-agreement protocols to extract a secret key.\\
Despite of all these studies related to QKD protocols, we observe that there is a gap in which we can think of a situation, where Eve can execute her unitary operation in such a way that she may  extract the information as much as possible successfully from the intercepted qubit by allowing the small disturbance and thus omitting her presence in the protocol. Hence, this gap motivate us to study about Eve, a person in the middle, who believed to be stronger in the sense that she can use quantum resource efficiently.\\ 
%Bechmann and Peres \cite{bechmann_2000} suggested the use of three-level systems rather than two-level systems for establishing a secure quantum key. In 1999, Gisin and Wolf \cite{gisin_1999} studied a protocol in which as long as Alice and Bob share some entanglement, the protocol is safer against general incoherent eavesdropping. Later, in 2002, Bruss and Macchiavello \cite{bruss_2002} introduced the optimal eavesdropping scheme with three-dimensional systems, and showed that it would be more secure in comparison to two-dimensional systems. It was also pointed out that, as the number of bases increases, the security also increases, but the efficiency of key formation decreases \cite{bruss_2002}. \\
%The benefit of using six states instead of four states is that as the inputs increases, it becomes difficult for Eve to extract information from it. Eve may apply an unitary transformation to extract information from the intercepted state in such a way that she may extract the information as much as possible successfully by allowing small disturbance and thus hiding her presence in the protocol. Hence, 
In this chapter, we would like to study the attack by Eve, who is assumed to be stronger in the sense that she can use quantum resources efficiently. We observed that, in the Bruss's six-state protocol \cite{bruss_1998}, all the ancilla states of the unitary transformation applied by Eve to extract the information from the intercepted state are not entangled. Thus, the question may arise that if all the ancilla states are entangled, then what effect would it have on the mutual information between Alice and Eve. Here, we will consider a situation where Eve may construct the unitary transformation in such a way that the ancilla states remain entangled. If Eve is able to construct such a unitary transformation stated above, then we have shown that the mutual information between Alice and Eve not only depends upon the disturbance but also depends upon the concurrence of the entangled ancilla states. Further, we also studied the relationship between the generation of the secret key and the entanglement of ancilla states.

\section{Structure of the two-qubit ancilla states in the introduced unitary transformation}
\noindent The eavesdropper uses an unitary transformation to intercept Alice's state before reaching to Bob with the following motivations: (i) Eve would like to extract as much information as possible from the
qubit sent by Alice so that she would know about the secret key shared between Alice and Bob. (ii) While extracting the information from the intercepting qubit, she also has to keep in mind that the disturbance will be the same irrespective of the basis $\{B_1,B_2,B_3\}$ chosen by Alice to prepare the qubits. To achieve her motivations, she constructs an unitary transformation $U$, which acts on the intercepted qubit in the following way:
\begin{align}
	\begin{split}
		U\ket{0}_B\ket{X}_{E_1E_2}=\sqrt{F}\ket{0}_B\ket{\phi_0}_{E_1E_2}+\sqrt{D}\ket{1}_B\ket{\psi_0}_{E_1E_2}\\
		U\ket{1}_B\ket{X}_{E_1E_2}=\sqrt{F}\ket{1}_B\ket{\phi_1}_{E_1E_2}+\sqrt{D}\ket{0}_B\ket{\psi_1}_{E_1E_2}
	\end{split}
	\label{trans_ch2}
\end{align}
where $\ket{X}_{E_1E_2}$ denote the initial normalized ancilla state before interaction with the input qubit while $\ket{\phi_i}_{E_1E_2}$ and $\ket{\psi_i}_{E_1E_2}$ $(i=0,1)$ refers to  normalized ancilla states after interaction. $D$ denote the disturbance at the output when the ancillary state of Eve interacted with the input qubit. The fidelity between the input and output qubit is described by $F$ and it is related with $D$ as given below \vspace*{-5mm}
\begin{equation}
	F+D=1
	\label{fisdist}
\end{equation}
The constraints that can be satisfied by the ancilla states at the output might come from two assumptions: (a) the unitarity of the transformation and (b) the transformation should keep the disturbance $D$ same for all input qubits that come from any basis under consideration.
\begin{enumerate}
	\item[(a)] Unitarity of the transformation gives \vspace*{-5mm}
	\begin{align}
		_{E_1E_2}\braket{\phi_0}{\psi_1}_{E_1E_2}+_{E_1E_2}\braket{\psi_0}{\phi_1}_{E_1E_2}&=0
		\label{unitaryU}
	\end{align} 
	\item[(b)] If the transformation is treating all the input states in the same way i.e. keeping the disturbance same for all input qubits generated by sender from any basis, then the following conditions hold \vspace*{-5mm}
	\begin{align}
		_{E_1E_2}\braket{\psi_0}{\psi_1}_{E_1E_2}&=0 \label{bdm}\\
		\text{Re}[_{E_1E_2}\braket{\phi_1}{\phi_0}_{E_1E_2}]&=\frac{1-2D}{1-D}\label{reacm}\\
		_{E_1E_2}\braket{\phi_0}{\psi_0}_{E_1E_2}+\overline{_{E_1E_2}\braket{\phi_1}{\psi_1}_{E_1E_2}}&=0 \label{constraintm}
	\end{align}
\end{enumerate}
Let us now define the structure of the two-qubit ancilla states that are generated at Eve's site when the unitary transformation (\ref{trans_ch2}) interacts with Alice's state. We choose the ancilla states such that the restrictions (\ref{bdm}), (\ref{reacm}) and (\ref{constraintm}) are satisfied simultaneously. 
\subsection{Specific form of $\ket{\psi_0}_{E_1E_2}$ and $\ket{\psi_1}_{E_1E_2}$}
\noindent Let us first consider the states $\ket{\psi_0}_{E_1E_2}$ and $\ket{\psi_1}_{E_1E_2}$ such that (\ref{bdm}) holds. To fulfill this, let us choose
\begin{align}
	\ket{\psi_0}_{E_1E_2}&=\frac{\ket{00}_{E_1E_2}-\tau_1\ket{11}_{E_1E_2}}{\sqrt{1+\tau_1^2}}
	\label{ket B}\\
	\ket{\psi_1}_{E_1E_2}&=\frac{\tau_1\ket{00}_{E_1E_2}+\ket{11}_{E_1E_2}}{\sqrt{1+\tau_1^2}}
	\label{ket D}
\end{align}
where the state parameter $\tau_1$ satisfies $0\leq \tau_1 \leq 1$.\\
It can be observed that $\ket{\psi_0}_{E_1E_2}$ and $\ket{\psi_1}_{E_1E_2}$ represents the maximally entangled states for $\tau_1=1$. For $\tau_1=0$, the states $\ket{\psi_0}_{E_1E_2}$ and $\ket{\psi_1}_{E_1E_2}$ reduces to product states, $\ket{00}_{E_1E_2}$ and $\ket{11}_{E_1E_2}$, respectively, and thus the unitary transformation (\ref{trans_ch2}) reduces to the transformation originally introduced by Bruss \cite{bruss_1998}. Therefore, to achieve our aim, we will consider the case when $0 < \tau_1 \leq 1$. \\
Since the ancilla states are entangled, so it is important to know whether the amount of entanglement contained in the ancilla states play any role in the key distribution scheme or not. Thus, to quantify the amount of entanglement, we make use of concurrence defined in (\ref{concurrence_pure_intro}). Therefore, the concurrence of the state $\ket{\psi_0}_{E_1E_2}$ can then be calculated as
\begin{align}
	C_{\psi_0}=& |_{E_1E_2}\braket{\psi_0}{\widetilde{\psi_0}}_{E_1E_2}|=\frac{2\tau_1}{1+\tau_1^2}
	\label{conc_ketpsi0}
\end{align}
%where 
%\begin{align}
%	\begin{split}
%		\ket{\widetilde{\psi_0}}_{E_1E_2}=&(\sigma_y^{(E_1)}\otimes \sigma_y^{(E_2)})\ket{\psi_0}_{E_1E_2}=\frac{-\tau_1\ket{00}_{E_1E_2}-\ket{11}_{E_1E_2}}{\sqrt{1+\tau_1^2}}
%	\end{split}
%\end{align}
%where $\sigma_y$ represents the Pauli matrix. 
Similarly, the concurrence of the state $\ket{\psi_1}_{E_1E_2}$ may be obtained as
\begin{align}
	C_{\psi_1}=\frac{2\tau_1}{1+\tau_1^2}
	\label{conc_ketpsi1}
\end{align}
Now, let us express $\tau_1^2$ in terms of $C_{\psi_0}$ as
\begin{align}
	\tau_1^2=& \frac{2-C_{\psi_0}^2\pm 2\sqrt{1-C_{\psi_0}^2}}{C_{\psi_0}^2}
\end{align}
Let us now choose 
\begin{align}
	\tau_1^2= \frac{2-C_{\psi_0}^2 + 2\sqrt{1-C_{\psi_0}^2}}{C_{\psi_0}^2}
\end{align}
Since $0<\tau_1\leq 1$, so we have
\begin{align}
	0<\frac{2-C_{\psi_0}^2+ 2\sqrt{1-C_{\psi_0}^2}}{C_{\psi_0}^2}\leq1
\end{align}
Here, it can be observed that the inequality at the LHS is always true, but simplifying the RHS inequality, we obtain
\begin{align}
	\sqrt{1-C_{\psi_0}^2}\left(\sqrt{1-C_{\psi_0}^2}+1\right)\leq 0
\end{align}
Since $0\leq C_{\psi_0}<1$, we arrive at a contradiction. Thus, we shall consider the expression of $\tau_1^2$ as  \vspace*{-4mm}
\begin{align}
	\tau_1^2= \frac{2-C_{\psi_0}^2- 2\sqrt{1-C_{\psi_0}^2}}{C_{\psi_0}^2}
	\label{tau1sq_val}
\end{align}
Therefore, the prescribed transformation (\ref{trans_ch2}) with (\ref{tau1sq_val}) may shed a new light on the six-states key distribution protocol between the sender and the receiver as we will see in the later section that formation of a secret key is possible despite the modified transformation (\ref{trans_ch2}) improving the efficiency of Eve with respect to stealing of information.
\subsection{Specific form of $\ket{\phi_0}_{E_1E_2}$ and $\ket{\phi_1}_{E_1E_2}$}
\noindent Now, we can move on to another two-qubit pure ancilla states given by $\ket{\phi_0}_{E_1E_2}$ and $\ket{\phi_1}_{E_1E_2}$. These states can be initially expressed in the general form using the computational basis $\{\ket{00}_{E_1E_2},\ket{01}_{E_1E_2},\ket{10}_{E_1E_2},\ket{11}_{E_1E_2}\}$ as follows.
\begin{align}
	\ket{\phi_0}_{E_1E_2}&=\alpha_{\phi_0} \ket{00}_{E_1E_2}+\beta_{\phi_0} \ket{01}_{E_1E_2}+\gamma_{\phi_0} \ket{10}_{E_1E_2}+\delta_{\phi_0} \ket{11}_{E_1E_2}\label{ketAorg}\\
	\ket{\phi_1}_{E_1E_2}&=\alpha_{\phi_1} \ket{00}_{E_1E_2}+\beta_{\phi_1} \ket{01}_{E_1E_2}+\gamma_{\phi_1} \ket{10}_{E_1E_2}+\delta_{\phi_1} \ket{11}_{E_1E_2}\label{ketCorg}
\end{align}
where $|\alpha_{\phi_i}|^2+|\beta_{\phi_i}|^2+|\gamma_{\phi_i}|^2+|\delta_{\phi_i}|^2=1,~i=0,1$. Let us now determine the parameters $\alpha_{\phi_i}, \beta_{\phi_i}, \gamma_{\phi_i}$ and $\delta_{\phi_i}$ $(i=0,1)$, such that the constraints (\ref{unitaryU}), (\ref{bdm}), (\ref{reacm}) and (\ref{constraintm}) are satisfied simultaneously. \\
When the first condition (\ref{constraintm}) is applied on the states $\ket{\phi_0}_{E_1E_2}$ and $\ket{\phi_1}_{E_1E_2}$ given in (\ref{ketAorg}) and (\ref{ketCorg}), we have \vspace*{-3mm}
\begin{align}
	\tau_1(\alpha_{\phi_1}-\delta_{\phi_0}^*)+\delta_{\phi_1}+\alpha_{\phi_0}^*=&0
	%\end{split}
	\label{eq4_ch2}
\end{align}
Similarly, using the unitarity condition (\ref{unitaryU}) on the states given in (\ref{ketAorg}) and (\ref{ketCorg}), we get \vspace*{-3mm}
\begin{align}
	%\begin{split}
	%(\alpha_{\phi_0}^* \bra{00}+\beta_{\phi_0}^* \bra{01}+\gamma_{\phi_0}^* \bra{10}+\delta_{\phi_0}^* \bra{11})\left(\frac{\tau_1\ket{00}+\ket{11}}{\sqrt{1+\tau_1^2}}\right)+&\\
	%\left(\frac{\bra{00}-\tau_1\bra{11}}{\sqrt{1+\tau_1^2}}\right)(\alpha_{\phi_1}\ket{00}+\beta_{\phi_1}\ket{01}+\gamma_{\phi_1} \ket{10}+\delta_{\phi_1} \ket{11})=&0\\
	%\implies \frac{\tau_1\alpha_{\phi_0}^*+\delta_{\phi_0}^*+\alpha_{\phi_1}-\tau_1\delta_{\phi_1}}{\sqrt{1+\tau_1^2}}=&0\\
	%\implies 
	\tau_1(\alpha_{\phi_0}^*-\delta_{\phi_1})+\delta_{\phi_0}^*+\alpha_{\phi_1}=&0
	% \end{split}
\label{eq5_ch2}
\end{align}
To make the equations (\ref{eq4_ch2}) and (\ref{eq5_ch2}) independent of $\tau_1$, we set
\begin{align}
\begin{split}
	\alpha_{\phi_1}-\delta^*_{\phi_0}=0\\
	\alpha^*_{\phi_0}-\delta_{\phi_1}=0
\end{split}
\label{a2cond_1}
\end{align}
Using (\ref{a2cond_1}), equation (\ref{eq4_ch2}) and (\ref{eq5_ch2}) reduces to
\begin{align}
\begin{split}
	\delta_{\phi_1}+\alpha^*_{\phi_0}=0\\
	\delta^*_{\phi_0}+\alpha_{\phi_1}=0
\end{split}
\label{a2cond5}
\end{align}
Solving the set of equations given in (\ref{a2cond_1}) and (\ref{a2cond5}), we obtain
\begin{align}
\alpha_{\phi_0}=\delta_{\phi_0}=\alpha_{\phi_1}=\delta_{\phi_1}=0
\label{a2cond_sol}
\end{align} 
Using (\ref{a2cond_sol}), the states $\ket{\phi_0}_{E_1E_2}$ and $\ket{\phi_1}_{E_1E_2}$ given in (\ref{ketAorg}) and (\ref{ketCorg}) reduces to
\begin{align}
\ket{\chi_0}_{E_1E_2}&= \beta_{\phi_0} \ket{01}_{E_1E_2}+\gamma_{\phi_0}\ket{10}_{E_1E_2}, ~ |\beta_{\phi_0}|^2+|\gamma_{\phi_0}|^2=1 \label{ketchi0_org}\\
\ket{\chi_1}_{E_1E_2}&= \beta_{\phi_1} \ket{01}_{E_1E_2}+\gamma_{\phi_1}\ket{10}_{E_1E_2}, ~ |\beta_{\phi_1}|^2+|\gamma_{\phi_1}|^2=1 \label{ketchi1_org}
\end{align}	
Let the parameters $\beta_{\phi_0},\gamma_{\phi_0},\beta_{\phi_1}$ and $\gamma_{\phi_1}$ be written in the following form: 
\begin{align}
\beta_{\phi_0}=b_1+i b_2, &~~ \gamma_{\phi_0}=g_1+i g_2\\
\beta_{\phi_1}=b_3+i b_4, &~~ \gamma_{\phi_1}=g_3+i g_4,~~b_j,g_j\in \mathbb{R}, j=1,2,3,4
\end{align}
It may be easily seen that the ancilla states $\ket{\chi_0}_{E_1E_2}$ and $\ket{\chi_1}_{E_1E_2}$ are entangled unless the parameters $|\beta_{\phi_0}|$ or $|\gamma_{\phi_0}|$ and  $|\beta_{\phi_1}|$ or $|\gamma_{\phi_1}|$ vanishes. If they are entangled, then the amount of entanglement can be calculated by concurrence, and it is given by 
\begin{align}
\begin{split}
	C_{\chi_0}
	%|(\beta_{\phi_0^*}\bra{10}+\gamma_{\phi_0}^*\bra{01})(\beta_{\phi_0} \ket{01}+\gamma_{\phi_0}\ket{10})|\\
	&=|\beta_{\phi_0^*}\gamma_{\phi_0}+\gamma_{\phi_0}^*\beta_{\phi_0}|=2|\text{Re}(\beta_{\phi_0}\gamma^*_{\phi_0})|=2\sqrt{(b_1^2+b_2^2)(g_1^2+g_2^2)}
\end{split}
\label{cchi0_1}
\end{align}
Further, squaring both sides of (\ref{cchi0_1}) and simplifying using (\ref{ketchi0_org}) and (\ref{ketchi1_org}), we get 
\begin{align}
\begin{split}
	C_{\chi_0}^2&=4(b_1^2+b_2^2)(g_1^2+g_2^2)=4\modsq{\beta_{\phi_0}}\modsq{\gamma_{\phi_0}}\\
	&=4|\beta_{\phi_0}|^2(1-|\beta_{\phi_0}|^2)
	%&=4(b_1^2-b_1^2|\beta_{\phi_0}|^2-b_1^2g_2^2-b_2^2-g_1^2|\beta_{\phi_0}|^2-b_2^2g_1^2+2b_1b_2g_1g_2)\\
\end{split}
\label{cchi_01}
\end{align}
Solving (\ref{cchi_01}), $|\beta_{\phi_0}|^2$ can be expressed in terms of $C_{\chi_0}^2$ as
\begin{align}
|\beta_{\phi_0}|^2&=\frac{1\pm\sqrt{1-C_{\chi_0}^2}}{2}, ~~0\leq C_{\chi_0}\leq 1
\label{conc_chi0}
\end{align}
We will see that the value of the parameter $|\beta_{\phi_0}|^2$ plays a crucial role in the mutual information between Alice and Eve that would be needed to describe Eve's information gain. Therefore, we find out different ranges of $|\beta_{\phi_0}|^2$, which are discussed below:
\begin{enumerate}
\item[(i)] Let us first choose the value of $\modsq{\beta_{\phi_0}}$ as
\begin{equation}
|\beta_{\phi_0}|^2 =\frac{1-\sqrt{1-C_{\chi_0}^{2}}}{2} 
\label{value1}
\end{equation}
In this case, we find that (\ref{value1}) holds only when $|\beta_{\phi_0}|^2\in [0,\frac{1}{2}]$. We may also observe that $|\beta_{\phi_0}|^2$ is an increasing function of $C_{\chi_0}$.
\item[(ii)] If we choose
\begin{equation}
|\beta_{\phi_0}|^2 =\frac{1+\sqrt{1-C_{\chi_0}^{2}}}{2}
\label{value2}
\end{equation}
then $|\beta_{\phi_0}|^2 \in [\frac{1}{2},1]$. Here, we find that $|\beta_{\phi_0}|^2$ is a decreasing function of $C_{\chi_0}$.
\end{enumerate}
Similarly, we obtain the concurrence of Eve's ancilla state $\ket{\chi_1}_{E_1E_2}$, denoted by $C_{\chi_1}$ in terms of $|\beta_{\phi_1}|^2$ as
\begin{align}
C_{\chi_1}^2=4(\modsq{\beta_{\phi_1}}(1-\modsq{\beta_{\phi_1}}))
\end{align}
Therefore, $|\beta_{\phi_1}|^2$ can be expressed in terms of concurrence $C_{\chi_1}$ as
\begin{align}
|\beta_{\phi_1}|^2&=\frac{1\pm\sqrt{1-C_{\chi_1}^2}}{2}, ~~0\leq C_{\chi_1}\leq 1
\label{conc_chi1}
\end{align}
Following the similar discussion as above, we can have
\begin{equation}
	\begin{split}
		(i)~~ \text{If}~~ |\beta_{\phi_1}|^2 &=\frac{1- \sqrt{1-C^{2}_{\chi_{1}}}}{2}~~ \text{then}~~ |\beta_{\phi_1}|^2 \in \bigg[0,\frac{1}{2}\bigg]\\
		(ii)~~\text{If}~~|\beta_{\phi_1}|^2 &=\frac{1+\sqrt{1-C^{2}_{\chi_{1}}}}{2} ~~ \text{then} ~~|\beta_{\phi_1}|^2 \in \bigg[\frac{1}{2},1\bigg]
		\label{conc123}
	\end{split}
\end{equation}
\section{Mutual information}
\noindent The states prepared by Alice are transmitted to Bob using the quantum channel. The eavesdropper intercepts the states before reaching to Bob with the motivation to extract as much information as possible to know about the secret key. Thus, it becomes important to know how much information Eve obtained from the intercepted state using the transformation which contains entangled ancilla states. At the same time, it is also important to know the amount of information Bob receives as a result of Eve's intervention in the key distribution scheme in the sense that if $I(A:B)>I(A:E)$, then secret key may be constructed. Therefore, we now calculate the mutual information between the two parties, Alice and Eve \& Alice and Bob.\\
The quantum mutual information between the subsystems descried by the density operators $\rho_A$ and $\rho_B$ is defined as
\begin{align}
	I(A:B)=S(\rho_A)+S(\rho_B)-S(\rho_{AB})
\end{align}
where the reduced density matrices $\rho_A$ and $\rho_B$ belong to the Hilbert spaces $\mathbb{H}_A$ and $\mathbb{H}_B$ respectively, and $S(\rho_i)=-\text{Tr}(\rho_i\log_2\rho_i)$, where $i=A,B$ or $AB$.
\subsection{Mutual information of Alice and Eve}
\noindent Alice may prepare a maximally entangled two-qubit state using one of the three basis available at her disposal. If she chooses the computational basis $B_1$, then she may prepare the state of the form 
\begin{align}
	\ket{\psi^{(B_1)}}_{AA^{'}}=\frac{1}{\sqrt{2}}(\ket{00}_{AA^{'}}+\ket{11}_{AA^{'}})
	\label{maxent_b1}
\end{align}	
She may also use the basis $B_{2}$= $\{ \frac{\ket{0}+\ket{1}}{\sqrt{2}},\frac{\ket{0}-\ket{1}}{\sqrt{2}}\}$ or $B_{3}$= $\{ \frac{\ket{0}+i\ket{1}}{\sqrt{2}},\frac{\ket{0}-i\ket{1}}{\sqrt{2}}\}$ for the two-qubit state preparation. Using the bases $B_2$ and $B_3$, the two-qubit maximally entangled state can be expressed as 
\begin{align}
	\ket{\psi^{(B_2)}}_{AA^{'}}=&\frac{1}{\sqrt{2}}\bigg[(\ket{0}_A+\ket{1}_A)(\ket{0}_{A'}+\ket{1}_{A'})+(\ket{0}_{A}-\ket{1}_{A})(\ket{0}_{A'}-\ket{1}_{A'})\bigg]
	\label{maxent_b2}\\
	\ket{\psi^{(B_3)}}_{AA^{'}}=&\frac{1}{\sqrt{2}}\bigg[(\ket{0}_A+i\ket{1}_A)(\ket{0}_{A'}+i\ket{1}_{A'})+(\ket{0}_{A}-i\ket{1}_{A})(\ket{0}_{A'}-i\ket{1}_{A'})\bigg]
	\label{maxent_b3}
\end{align}	
Considering the state given in (\ref{maxent_b1}), Alice keeps the first qubit $A$ for herself and transmits the second qubit $A^{'}$ to Bob. Eve intercepts the qubit being transferred to Bob, and the qubit undergoes the transformation (\ref{trans_ch2}). Since, Eve has no information about the basis that Alice has used to prepare her qubits, so she designs her transformation in such a way that it acts on the intercepted qubit in the same way irrespective of the basis used by Alice for the preparation of the two-qubit state. Once the intercepted qubit interacts with Eve's ancilla state, the composite four-qubit state obtained by Eve is given as \vspace*{-2mm}
\begin{align}
	\ket{\chi}_{AEE_1E_2}=\frac{1}{\sqrt{2}}&\bigg(\sqrt{F}\ket{00}_{AE}\ket{\phi_0}_{E_1E_2}+\sqrt{D}\ket{01}_{AE}\ket{\psi_0}_{E_1E_2}+\notag\\
	&	\sqrt{F}\ket{11}_{AE}\ket{\phi_1}_{E_1E_2} +\sqrt{D}\ket{10}_{AE}\ket{\psi_1}_{E_1E_2}\bigg)
\end{align}
where the first qubit $A$ is in Alice's possession, the second qubit $E$ is intercepted by Eve and the qubits $E_1$ and $E_2$ belongs to Eve's ancilla states.\\
When the two qubits $E_{1}$ and $E_{2}$ are traced out, the two-qubit state between Alice and Eve can be described by the reduced density operator $\rho_{AE}$, which is given by  \vspace*{-2mm}
\begin{align}
\rho_{AE} &=  \frac{1}{2}[\left(F|\beta_{\phi_0}|^2+\eta\right)\ket{00}_{AE}\bra{00} +\sqrt{F\eta}\left(\beta_{\phi_0}+\gamma^*_{\phi_1}\right)\ket{00}_{AE}\bra{11}\notag\\
+& \left(F|\gamma_{\phi_0}|^2+\eta\tau_1^2\right)\ket{01}_{AE}\bra{01} + \sqrt{F\eta}\tau_1^2\left(\gamma_{\phi_0}-\beta^*_{\phi_1}\right)\ket{01}_{AE}\bra{10}\notag\\
+& \sqrt{F\eta}\tau_1^2\left(-\beta_{\phi_1}+\gamma^*_{\phi_0}\right)\ket{10}_{AE}\bra{01}+ \left(F|\beta_{\phi_1}|^2+\eta\tau_1^2\right)\ket{10}_{AE}\bra{10}\notag\\
+& \sqrt{F\eta}\left(\gamma_{\phi_1}+\beta^*_{\phi_0}\right)\ket{11}_{AE}\bra{00} + \left(F|\gamma_{\phi_1}|^2+\eta\right)\ket{11}_{AE}\bra{11}]
\label{shared_aefin}
\end{align}\vspace*{-1mm}
where $\eta=\frac{D}{1+\tau_1^2}$.\\
%Alice's single-qubit state can be calculated by tracing out Eve's bit from the two-qubit state (\ref{shared_aefin}) and is given as
%\begin{align}
%\begin{split}
%\rho_A=\text{Tr}_E(\rho_{AE})=&\frac{1}{2}\bigg[F(|\beta_{\phi_0}|^2\ket{0}_A\bra{0}+|\gamma_{\phi_0}|^2\ket{0}_A\bra{0})+\frac{D}{1+\tau_1^2}(\ket{0}_A\bra{0}+\tau_1^2\ket{0}_A\bra{0})+\\
%&F(|\beta_{\phi_1}|^2\ket{1}\bra{1}+|\gamma_{\phi_1}|^2\ket{1}\bra{1})+\frac{D}{1+\tau_1^2}(\tau_1^2\ket{1}\bra{1}+\ket{1}\bra{1})\bigg]\\
%=&\frac{1}{2}(\ket{0}_A\bra{0}+\ket{1}_A\bra{1})=\frac{1}{2}I_2
%\label{rhoa_i_ch2}
%\end{split}
%\end{align}
%where $I_2$ denotes the identity operator of order 2. Proceeding in a similar manner, the single-qubit state obtained by Eve can be calculated by tracing out Alice's bit from (\ref{shared_aefin}) and is given by
%\begin{align}
%\rho_E=\text{Tr}_A(\rho_{AE})=\frac{1}{2}I_2
%\label{rhoe_i_ch2}
%\end{align}
%From (\ref{rhoa_i_ch2}) and (\ref{rhoe_i_ch2}) we observe that neither Alice nor Eve gets any information from the shared two-qubit state $\rho_{AE}$ without any additional information. \\
Therefore, the mutual information between Alice and Eve is given by
\begin{align}	
I^{AE}(|\beta_{\phi_0}|^2,|\beta_{\phi_1}|^2,\tau_1,D)=&F(|\beta_{\phi_0}|^2+|\beta_{\phi_1}|^2)+D+\epsilon\big[F|\beta_{\phi_0}|^2+\eta, F|\beta_{\phi_1}|^2+\eta \tau_1^2\big]\notag\\
&-\left(F(|\beta_{\phi_0}|^2+|\beta_{\phi_1}|^2)+D\right) \log_2 \left(F(|\beta_{\phi_0}|^2+|\beta_{\phi_1}|^2)+D\right)
\label{iae}
\end{align}
where the parameters $|\beta_{\phi_0}|^2$, $|\beta_{\phi_1}|^2$ are defined in (\ref{value1}), (\ref{value2}), (\ref{conc123}), and the function $\epsilon[a,b]$ may be defined as \vspace*{-3mm}
\begin{equation}
	\epsilon[a,b]=a \log a+ b \log b -(a+b) \log (a+b)
	\label{tau_def}
\end{equation}
Depending upon the values of $|\beta_{\phi_0}|^2$ and $|\beta_{\phi_1}|^2$, the mutual information between Alice and Eve given in (\ref{iae}) may be re-expressed in terms of the concurrences $C_{\chi_0}$ and $C_{\chi_1}$ as:\\
(i) When $|\beta_{\phi_0}|^2\in \left[0,\frac{1}{2}\right], |\beta_{\phi_1}|^2 \in \left[0,\frac{1}{2}\right]$:
 \begin{align}
I^{AE}_1(C_{\chi_0},C_{\chi_1},\tau_1,D)&=F\left(\frac{1-\sqrt{1-C_{\chi_0}^2}}{2} +\frac{1-\sqrt{1-C_{\chi_1}^2}}{2}\right)+D+\notag\\
&\epsilon\bigg[F\left(\frac{1-\sqrt{1-C_{\chi_0}^2}}{2}\right) +\eta, F\left(\frac{1-\sqrt{1-C_{\chi_1}^2}}{2}\right)+\eta\tau_1^2\bigg]
\label{iae_1}
\end{align}
(ii) When $|\beta_{\phi_0}|^2\in \left[0,\frac{1}{2}\right], |\beta_{\phi_1}|^2 \in \left[\frac{1}{2},1\right]$:
\begin{align}
I^{AE}_2(C_{\chi_0},C_{\chi_1},\tau_1,D)=&F\left(\frac{1-\sqrt{1-C_{\chi_0}^2}}{2} +\frac{1+\sqrt{1-C_{\chi_1}^2}}{2}\right)+D+\notag\\
&\epsilon\bigg[F\left(\frac{1-\sqrt{1-C_{\chi_0}^2}}{2}\right) +\eta, F\left(\frac{1+\sqrt{1-C_{\chi_1}^2}}{2}\right)+\eta\tau_1^2\bigg]
\label{iae_2}
\end{align}
(iii) When $|\beta_{\phi_0}|^2\in \left[\frac{1}{2},1\right], |\beta_{\phi_1}|^2 \in \left[0,\frac{1}{2}\right]$:
\begin{align}
I^{AE}_3(C_{\chi_0},C_{\chi_1},\tau_1,D)=&F\left(\frac{1+\sqrt{1-C_{\chi_0}^2}}{2}+\frac{1-\sqrt{1-C_{\chi_1}^2}}{2}\right)+D+\notag\\
&\epsilon\bigg[F\left(\frac{1+\sqrt{1-C_{\chi_0}^2}}{2}\right) +\eta, F\left(\frac{1-\sqrt{1-C_{\chi_1}^2}}{2}\right)+\eta\tau_1^2\bigg]
\label{iae_3}
\end{align}
(iv) When $|\beta_{\phi_0}|^2\in \left[\frac{1}{2},1\right], |\beta_{\phi_1}|^2 \in \left[\frac{1}{2},1\right]$:
\begin{align}
I^{AE}_4(C_{\chi_0},C_{\chi_1},\tau_1,D)=&F\left(\frac{1+\sqrt{1-C_{\chi_0}^2}}{2} +\frac{1+\sqrt{1+C_{\chi_1}^2}}{2}\right)+D+\notag\\
&\epsilon\bigg[F\left(\frac{1+\sqrt{1-C_{\chi_0}^2}}{2}\right) +\eta, F\left(\frac{1+\sqrt{1-C_{\chi_1}^2}}{2}\right)+\eta\tau_1^2\bigg]
\label{iae_4}
\end{align}
Therefore, in all the above cases, we find that the mutual information $I^{AE}$ given in (\ref{iae_1})-(\ref{iae_4}) are dependent upon the concurrence of the ancilla states used by Eve in the unitary transformation (\ref{trans_ch2}).

\subsection{Mutual information of Alice and Bob}
\noindent The information extracted by Eve from the intercepted qubit upon applying the unitary transformation is such that equal amount of disturbance is introduced in the system, regardless the bases in which Alice has prepared the qubit. Once Eve has applied the unitary transformation, she sends the intercepted qubit to Bob so that her presence remains hidden in the QKD process. Therefore, the shared state between Alice and Bob can be given by
\begin{align}
\rho_{AB}&=	\begin{pmatrix}
\frac{1-D}{2} & 0 &0  & \frac{1-2D}{2}  \\
	0	& \frac{D}{2} &  0&  0\\
	0	& 0 & \frac{D}{2} &0  \\
	\frac{1-2D}{2}	&0  &0  & \frac{1-D}{2}
\end{pmatrix}
\label{rhoAB_ch2}
\end{align}
%The single-qubit state obtained by Alice and Bob can be calculated by tracing out Bob's and Alice's bit respectively from the two-qubit shared state $\rho_{AB}$, and is given as
%\begin{align}
%\rho_A=\rho_B=\frac{1}{2}I_2
%\end{align}
Thus, the mutual information between Alice and Bob can be given by
\begin{equation}
I^{AB}(D)= 1+D \log_2 D +(1-D) \log_2 (1-D)
\label{iab}
\end{equation}
It can be observed here that the mutual information $I^{AB}$ is only dependent upon the disturbance introduced by the Eavesdropper.

\section{Secret Key generation in the modified six-states QKD protocol}
\noindent In this section, we will analyze the key generation in the six-states QKD protocol when an eavesdropper is present with entangled ancilla states. It is known that the two parties can share a secret key if the mutual information between $A$ and $B$ is strictly greater than the mutual information between $A$ and $E$ \cite{csiszar_1997}. For a proper analysis, the scenario is divided into two parts: Firstly, we will discuss the case of secret key generation when the mutual information between Alice and Eve is dependent on the disturbance $D$, i.e., when $|\beta_{\phi_0}|^2\in [0,\frac{1}{2}]$, and secondly, we probe when mutual information of Alice and Eve is independent of $D$, i.e., when $|\beta_{\phi_0}|^2\in [\frac{1}{2},1]$, .
\subsection{Disturbance and concurrence dependent mutual information}
\begin{figure}[h!]
	\centering
	\includegraphics[width=0.8\linewidth]{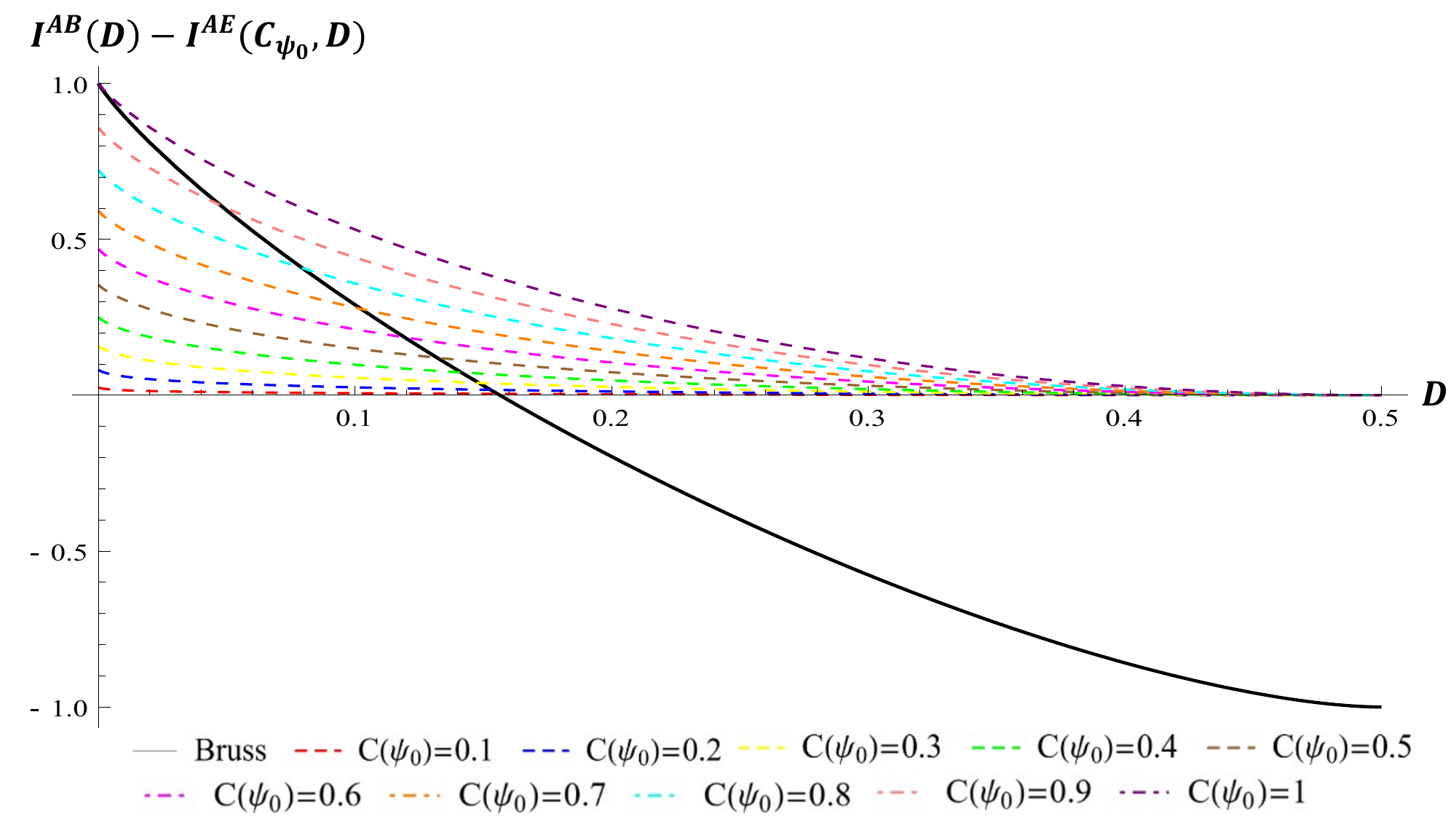}
	\caption{Secret key generation for the six-state modified QKD protocol with each ancilla state as entangled states compared to the six-state protocol introduced in \cite{bruss_1998}. The $D$-axis represents the amount of disturbance $D\in (0,0.5)$ generated in the system as a result of Eve's interference and the $I^{AB}(D)-I^{AE}(C_{\psi_0},D)$ axis represents the possibility for generation of the secret key between Alice and Bob in Eve's presence. The black curve represents that the secret key is generated when $D\in [0,0.1565)$ and the secret key is not generated when $D\in[0.1565,0.5)$, in Bruss's six-state QKD protocol, while in the modified six-states QKD protocol, the secret key is generated for $D\in(0,0.5)$.}
	\label{fig:dependent-d-graph}
\end{figure}

\noindent In this section, we will study the generation of the secret key between Alice and Bob, when the mutual information between Alice and Eve is dependent upon the disturbance $D$ and the concurrence of the ancilla states $C_{\psi_0}$ and $C_{\phi_0}$. Eve's extracted information given in (\ref{iae}) can be maximized from the intercepted qubit if the parameters $|\beta_{\phi_0}|^2$ and $|\beta_{\phi_1}|^2$ satisfy the following relation:
\begin{align}
|\beta_{\phi_0}|^2+|\beta_{\phi_1}|^2=1
\label{cons1}
\end{align}
Therefore, using the relationship $F+D=1$ and (\ref{cons1}), the mutual information\\ $I^{AE}(|\beta_{\phi_0}|^2,|\beta_{\phi_1}|^2,\tau_1,D)$ given in (\ref{iae}) reduces to
\begin{align}
I^{AE}(|\beta_{\phi_0}|^2,\tau_1,D)&= 1+\left[(1-D)|\beta_{\phi_0}|^2+\eta\right]\log_2 \left[(1-D)|\beta_{\phi_0}|^2+\eta\right] + \notag\\
&\left[(1-D)(1-|\beta_{\phi_0}|^2)+\eta\tau_1^2\right]\log_2 \left[(1-D)(1-|\beta_{\phi_0}|^2)+\eta\tau_1^2\right]
\label{iaered}
\end{align}
Now, we are in a position to analyze the generation of the secret key for the case when $|\beta_{\phi_0}|^2\in [0,\frac{1}{2}]$, the condition for the secret key generation can be discussed as follows: 
% \begin{equation}
	% |\beta_{\phi_0}|^2 =\frac{1-\sqrt{1-C_{\chi_0}^{2}}}{2}
	% \label{cond1}
	% \end{equation}
Substituting the value of $|\beta_{\phi_0}|^2$ given in (\ref{value1}) and $\tau_1^2$ given in (\ref{tau1sq_val}), the mutual information $I^{AE}(|\beta_{\phi_0}|^2,\tau_{1}^{2},D)$ can be re-expressed as
\begin{small}
\begin{align}
I^{AE}(C_{\psi_0}&,C_{\chi_0},D)=1+ \frac{1}{2} \left((1-\sqrt{1-C_{\chi_0}^{2}}) +\frac{D\left(C_{\psi_0}^2-(1-\sqrt{1-C_{\chi_0}^{2}})(1-\sqrt{1-C_{\psi_0}^{2}})\right)}{1-\sqrt{1-C_{\psi_0}^{2}}}\right)\notag\\
&\log_2 \left[\frac{1}{2} \left((1-\sqrt{1-C_{\chi_0}^{2}}) +\frac{D\left(C_{\psi_0}^2-(1-\sqrt{1-C_{\chi_0}^{2}})(1-\sqrt{1-C_{\psi_0}^{2}})\right)}{1-\sqrt{1-C_{\psi_0}^{2}}}\right) \right]+\notag\\
&\frac{1}{2}\left((1+\sqrt{1-C_{\chi_0}^{2}}) +\frac{D\left(2-C_{\psi_0}^2-2\sqrt{1-C_{\psi_0}^2}-\left(1+\sqrt{1-C_{\chi_0}^{2}}\right)\left(1-\sqrt{1-C_{\psi_0}^{2}}\right)\right)}{1-\sqrt{1-C_{\psi_0}^{2}}} \right)\notag\\
&\log_2 \left[\frac{1}{2}\left((1+\sqrt{1-C_{\chi_0}^{2}}) +\frac{D\left(2-C_{\psi_0}^2-2\sqrt{1-C_{\psi_0}^2}-\left(1+\sqrt{1-C_{\chi_0}^{2}}\right)\left(1-\sqrt{1-C_{\psi_0}^{2}}\right)\right)}{1-\sqrt{1-C_{\psi_0}^{2}}} \right)\right] 
		\label{Iaed}
	\end{align}
	\end{small}
It may be observed that when the parameters $C_{\chi_0}$ and $C_{\psi_0}$ are varying between zero and unity, and the disturbance $D$ takes a value between zero and a value which is very close to $0.5$, we obtain
\begin{equation}
	I^{AB}(D)-I^{AE}(C_{\psi_0},C_{\chi_0},D)>0,~~
	\label{iab-iaegr01}
\end{equation}
Thus, the inequality (\ref{iab-iaegr01}) suggests that the secret key between Alice and Bob can be generated when $C_{\chi_0}\in(0,1]$, $C_{\psi_0}\in(0,1]$ and $D\in[0,0.5)$. But, we find that there exists a critical range of $D$ and $C_{\psi_0}$, such as when  $D\in (0.4999999,0.5]$ and $C_{\psi_0}\in (0,0.009]$, for which the generation of the secret key might fail for all $C_{\chi_0}\in(0,1]$. \\
In particular, we may choose the values of the concurrences $C_{\chi_0}$ and $C_{\psi_0}$ in such a way that $C_{\chi_0}=C_{\psi_0}$, and under this assumption, $I^{AE}(C_{\psi_0},C_{\chi_0},D)$ given in (\ref{Iaed}) can be re-expressed as
\begin{align}
I^{AE}(C_{\psi_0},D)=&1+\frac{1}{2}\left(1-(1-2D)\sqrt{1-C_{\psi_0}^2}\right) \log_2 \left [ \frac{1}{2}\left(1-(1-2D)\sqrt{1-C_{\psi_0}^2}\right))\right ]+\notag \\
&\frac{1}{2}\left(1+(1-2D)\sqrt{1-C_{\psi_0}^2}\right) \log_2 \left [ \frac{1}{2}\left(1+(1-2D)\sqrt{1-C_{\psi_0}^2}\right)\right ]  \label{iae1_i}
\end{align}
The graph of $I^{AB}(D)-I^{AE}(C_{\psi_0},D)$ versus $D$, with $C_{\psi_0}\in[0.1,0.9]$ and $D\in(0,0.5)$ can be plotted, and is shown in the Figure \ref{fig:dependent-d-graph}. In this figure, we compare the conditions for secret key generation in the original six-states protocol and the modified six-states protocol. \vspace*{-3mm}

\noindent The following insights can be drawn from the graph (Figure \ref{fig:dependent-d-graph}) obtained above:
\begin{enumerate}
\item[(i)] As the concurrence $C_{\psi_0}$ increases from 0 to 1, the value of $I^{AB}(D)-I^{AE}(C_{\psi_0},D)$ increases as the disturbance $D$ increases from 0 to 0.5.
\item[(ii)] We find that after a certain value of disturbance $D$, the key is not generated for the model proposed by Bruss \cite{bruss_1998}. However, one can easily observe that, in the modified six-states protocol, almost all the curves lie in the upper half of the $D$-axis, implying that the secret key can be generated as $I^{AB}(D)-I^{AE}(C_{\psi_0},D)>0$ for all values of $C_{\psi_0}\in (0.009, 1]$ and for the values of $D$ lying in $(0,0.4999999)$. But, the secret key generation fails when $0.4999999\leq D<0.5$ and $C_{\psi_0}\in (0, 0.009]$. 
\end{enumerate}
\subsection{Disturbance independent and concurrence dependent mutual information}
%\noindent %Using (\ref{tau1sq_val}) and (\ref{value2}), we find that the expression given in (\ref{iaered}) reduces to 
%\begin{align}
%I^{AE}(D)=&1+\frac{1+\sqrt{1-C_{\psi_0}^2}}{2}\log_2 \frac{1+\sqrt{1-C_{\psi_0}^2}}{2} +\frac{1-\sqrt{1-C_{\psi_0}^2}}{2} \log_2 \frac{1-\sqrt{1-C_{\psi_0}^2}}{2} \label{iae2_i}
%\end{align}
\noindent In this section, we will discuss the case where we have shown that the disturbance $D$ has no effect on the mutual information between Alice and Eve. That is, mutual information remains the same for whatever disturbance induced by Eve on the intercepted qubit while extracting information from it. In this scenario, mutual information depends only on the entanglement of the ancilla states.\\
Recalling the value of $\eta$ given in (\ref{shared_aefin}), we can re-express $I^{AE}(|\beta_{\phi_0}|^2,\tau_{1}^{2},D)$ in the following way
%\begin{align}
%\begin{split}
%I^{AE}(|\beta_{\phi_0}|^2,|\beta_{\phi_1}|^2,\tau_{1}^{2},D)=&1+\left[(1-D)|\beta_{\phi_0}|^2+\eta\right]\log_2 \left[(1-D)|\beta_{\phi_0}|^2+\eta\right]+\\
%&\left[(1-D)|\beta_{\phi_1}|^2+\eta\tau_1^2\right]\log_2 \left[(1-D)|\beta_{\phi_1}|^2+\eta\tau_1^2\right]
%\label{Iae_final}
%\end{split}
%\end{align}
%Simplifying the expression obtained in (\ref{Iae_final}), we get
\begin{align}
\begin{split}
I^{AE}(|\beta_{\phi_0}|^2,\tau_{1}^{2},D)=&1+\left[|\beta_{\phi_0}|^2+D\left(\frac{1}{1+\tau_1^2}-|\beta_{\phi_0}|^2\right)\right]\log_2 \left[|\beta_{\phi_0}|^2+D\left(\frac{1}{1+\tau_1^2}-|\beta_{\phi_0}|^2\right)\right]+\\
&\left[1-|\beta_{\phi_0}|^2-D\left(\frac{1}{1+\tau_1^2}-|\beta_{\phi_0}|^2\right)\right]\log_2 \left[1-|\beta_{\phi_0}|^2-D\left(\frac{1}{1+\tau_1^2}-|\beta_{\phi_0}|^2\right)\right]
\label{Iae_final_1}
\end{split}
\end{align}
Let us choose the parameter $|\beta_{\phi_0}|^2$ in such a way that $I^{AE}(|\beta_{\phi_0}|^2,\tau_{1}^{2},D)$ given in (\ref{Iae_final_1}) will be independent of the disturbance $D$. Therefore, the value of the parameters $|\beta_{\phi_0}|^2$ and $|\beta_{\phi_1}|^2$ may be chosen as
\begin{equation}
	|\beta_{\phi_0}|^2=\frac{1}{1+\tau_1^2},~~ |\beta_{\phi_1}|^2=1-|\beta_{\phi_0}|^2=\frac{\tau_1^2}{1+\tau_1^2}
	\label{cons2}
\end{equation}
Using (\ref{cons2}), the mutual information between Alice and Eve will become independent of $D$, and it may be given as
\begin{align}
	\begin{split}
		I^{AE}(|\beta_{\phi_0}|^2)=& 1+|\beta_{\phi_0}|^2 \log_2 |\beta_{\phi_0}|^2  +(1-|\beta_{\phi_0}|^2) \log_2 (1-|\beta_{\phi_0}|^2)
		\label{iae_indep1}
	\end{split}
\end{align}
Now, our task is to see the effect of entangled ancilla states on the mutual information. Therefore, we express $I^{AE}(|\beta_{\phi_0}|^2)$ in terms of the concurrences $C_{\psi_0}$ and $C_{\chi_0}$. Since $|\beta_{\phi_0}|^2$ and $|\beta_{\phi_1}|^2$ can take two values in terms of concurrences, we need to analyze the relations given in (\ref{cons2}).\\
Recalling (\ref{conc_chi0}) and assume that, if possible, let $|\beta_{\phi_0}|^2 =\frac{1-\sqrt{1-C_{\chi_0}^{2}}}{2}$. Then using (\ref{tau1sq_val}) and (\ref{cons2}), we get  
\begin{align}
	& \left(1-\sqrt{1-C_{\chi_0}^{2}}\right)\left(1-\sqrt{1-C_{\psi_0}^2}\right)=C_{\psi_0}^2\notag \\
	\implies& \left(\sqrt{1-C_{\psi_0}^2}-1\right)\left(\sqrt{1-C_{\psi_0}^2}+\sqrt{1-C_{\chi_0}^{2}}\right)=0
	\label{equ1}
\end{align}
Since $C_{\psi_0}\in (0,1)$ and $C_{\chi_0}\in[0,1)$, equation (\ref{equ1}) does not hold and we arrive at a contradiction. Therefore, $|\beta_{\phi_0}|^2 \neq \frac{1-\sqrt{1-C_{\chi_0}^{2}}}{2}$. Hence, $|\beta_{\phi_0}|^2$ does not belong to $[0,0.5)$. Moreover,it can be shown that if $|\beta_{\phi_0}|^2 =\frac{1+\sqrt{1-C_{\chi_0}^{2}}}{2}$ then the following equality holds
\begin{equation}
	C_{\psi_0}=C_{\chi_0}
	\label{finalequ}
\end{equation}
If $C_{\chi_0}=1$, then equation (\ref{iae_indep1}) gives $I^{AE}(\frac{1}{2})=0$. So, $C_{\chi_0}\neq 1$. This implies that if Eve chooses the ancilla state $\ket{\chi_0}_{E_1E_2}$ as the maximally entangled state, then she may not gain any information from the intercepted state. Thus, in an alternate way, we may say that the equation (\ref{finalequ}) holds when $|\beta_{\phi_0}|^2\in (0.5,1]$.\\
In a similar way, it can also be proven that if $|\beta_{\phi_1}|^2\in [0,0.5)$ then the following equality holds
\begin{equation}
	C_{\psi_0}=C_{\chi_1}
	\label{finalequ1}
\end{equation}
Moreover, one can easily verify that $|\beta_{\phi_1}|^2\notin(0.5,1]$. Therefore, for $|\beta_{\phi_0}|^2\in (0.5,1]$ and $|\beta_{\phi_1}|^2\in [0,0.5)$, we have 
\begin{equation}
	C_{\psi_0}=C_{\chi_0}=C_{\chi_1}
	\label{final_conc_ch2}
\end{equation}
Hence, putting (\ref{final_conc_ch2}) in (\ref{iae_indep1}), we can re-express $I^{AE}(|\beta_{\phi_0}|^2)$ in terms of the concurrence $C_{\psi_0}$ as
\begin{align}
\begin{split}
I^{AE}(C_{\psi_0})=& 1+ \frac{1+\sqrt{1-C_{\psi_0}^2}}{2}\log_2 \frac{1+\sqrt{1-C_{\psi_0}^2}}{2}+\frac{1-\sqrt{1-C_{\psi_0}^2}}{2} \log_2 \frac{1-\sqrt{1-C_{\psi_0}^2}}{2}
\label{iae_indep}
\end{split}
\end{align}
It maybe observed that (\ref{iae_indep}) is independent of the disturbance $D$, i.e., $D$ does not affect the mutual information between Alice and Eve. That is, the same mutual information is obtained irrespective of the amount of disturbance induced by Eve in the process of extracting information from the intercepted qubit. Thus, we can say that in this case, the mutual information between Alice and Eve only depends upon the entanglement of the ancilla states.
\begin{figure}[h]
	\centering
	\includegraphics[width=0.8\linewidth]{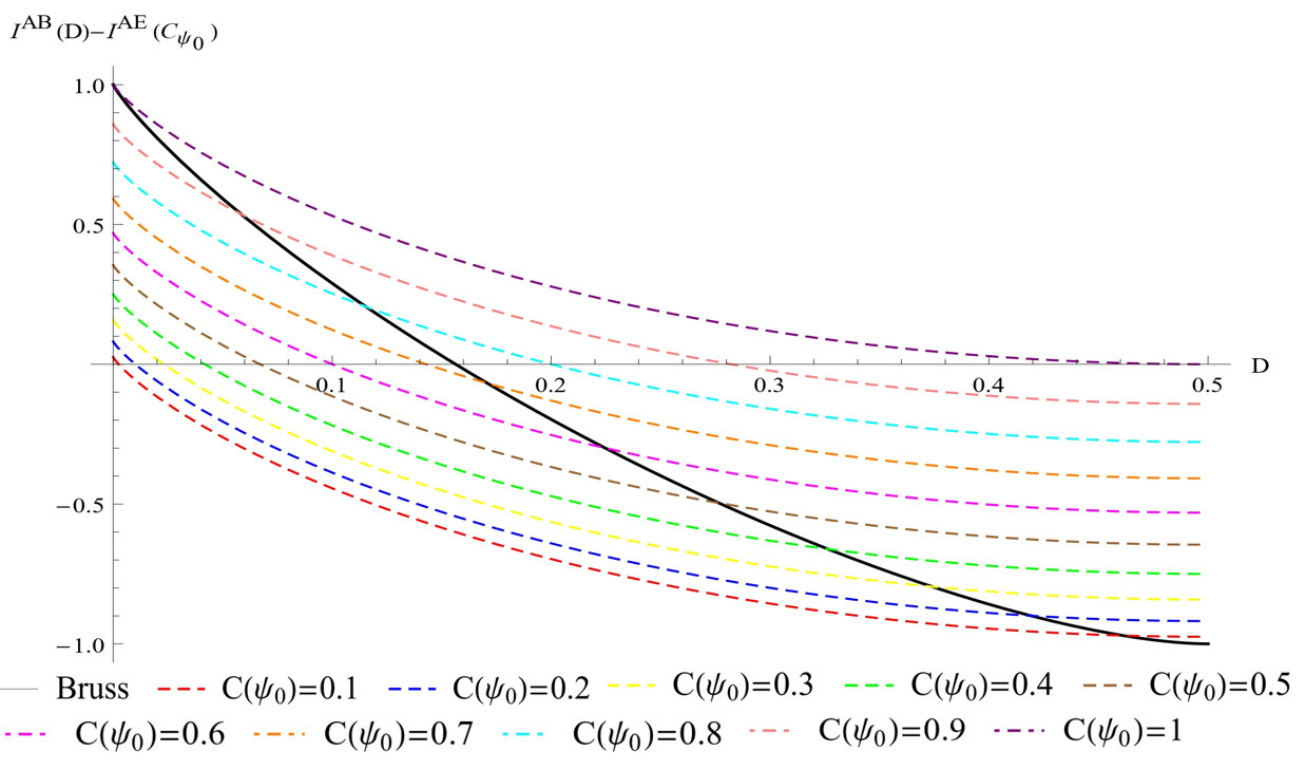}
	\caption{The figure represents that in the modified six-state QKD protocol, the secret key is generated when the curves are lying above $D-$ axis in ($D$,$I^{AB}(D)-I^{AE}(C_{\psi_0})$)-plane and the secret key is not generated when the curves lying below the $D-$ axis. The different curves in the graph are drawn for different values of the concurrence of the ancilla states. The black curve represents that the secret key is generated when $D\in [0,0.1565)$ and the secret key is not generated when $D\in[0.1565,0.5)$, in Bruss's six-state QKD protocol.}
	\label{fig:independent-d-graph}
\end{figure}

\noindent The following insights may be drawn from the graph (Figure \ref{fig:independent-d-graph}) obtained above:
\begin{enumerate}
	\item[(i)] When the concurrence $C_{\psi_0}$ increases from 0 to 1, the value of $I^{AB}(D)-I^{AE}(C_{\psi_0})$ also increases for increasing value of the disturbance $D$ from 0 to 0.5.
	\item[(ii)] Unlike the model proposed by Bruss \cite{bruss_1998}, the secret key may not be generated after a certain value of disturbance $D$, depending upon $C_{\psi_0}\in (0,1]$. However, one may find that the secret key may only be generated in the full range of $D$ when the ancilla state $\ket{\psi_{0}}$ is maximally entangled state. 
\end{enumerate}

\section{Conclusion}
\noindent To summarize, we have studied a six-state QKD protocol by modifying the unitary transformation prescribed in Bruss's work \cite{bruss_1998}. With the motivation to extract information from the intercepted state that is being transferred from Alice to Bob, Eve designs the unitary transformation which generates entangled ancilla states at the output, that may give extra power to her. We use concurrence to quantify the amount of entanglement present in the ancilla states and show that the mutual information of Alice and Eve, denoted by $I^{AE}(C_{\chi_0},C_{\chi_1},\tau_1,D)$, is not only dependent upon the disturbance produced while extracting the information, but also on the concurrence of the ancilla state. Moreover, we have identified the region satisfying the conditions for a secure key distribution such that the inequality $I^{AB}(D)>I^{AE}(C_{\chi_0},C_{\chi_1},\tau_1,D)$ holds i.e., we have pointed out that secure key generation is possible even when an eavesdropper might be present in the protocol. For the analysis of the study, the modified protocol is divided into two parts. First of all, we focus on the case when the mutual information between Alice and Eve is dependent on both, disturbance $D$ and concurrence $C_{\chi_0}$ and $C_{\psi_0}$ of the entangled ancilla states. We observe that when the amount of concurrence increases, the value of $I^{AB}(D)-I^{AE}(C_{\psi_0},C_{\chi_0},D)$ will be positive and increases as the disturbance increases. Further, we observed that when Eve uses the transformation prescribed by Bruss \cite{bruss_1998}, the key generation is not possible after a certain value of disturbance $D$, such as when $D>0.1565$. But, on the contrary, we have shown the secret key is generated when $D\in(0,0.4999999)$, otherwise the secret key is not generated. In the second case, we find that there exists a relationship between the concurrences of the ancilla states for which the mutual information of Alice and Eve does not dependent on $D$. In this case,  $I^{AB}(D)-I^{AE}(C_{\psi_0})$ increases for increasing values of concurrence and the disturbance $D$. It may also be observed that in this case, the key generation protocol fails when Bruss's six-state QKD protocol is applied for $D>0.1565$ whereas the key distribution takes place successfully when the modified six-state QKD protocol is used even for $D>0.1565$, but the concurrence of the entangled ancilla states should lie between $(0.74,1)$. Furthermore, we observed that when the ancilla state $\ket{\psi_{0}}$ is a maximally entangled state, the key is generated in the whole domain of $D$.

\begin{center}
	****************
\end{center}

		\chapter{Condition for secret key generation in BB84 like quantum key distribution protocols}\label{ch3}
\vspace{-1.5cm}
\noindent\hrulefill

\noindent\emph{Woodhead proposed a lower bound on the secret key rate for a Bennett-Brassard (BB84) like quantum key distribution protocol under collective attacks \cite{woodhead_2013}. However, this bound does not guarantee the successful generation of the secret key in all cases, and thus sometimes the protocol have to be aborted. In this chapter\;\footnote{This chapter is based on a published research paper "Condition for the generation of the secret key in a BB84 like quantum key distribution protocol, \textit{The European Physical Journal D} \textbf{80}, 104 (2026)".}, we present a modification of Woodhead's lower bound to ensure that a secret key can always be generated in a BB84 like quantum key distribution protocol. Using the modified lower bound, we examine the role of two state-dependent quantum cloning machines, namely (i) the Wootters-Zurek QCM and (ii) a modified version of the Buzek-Hillery QCM. A modified Buzek-Hillery QCM is obtained by fixing the machine parameters of the standard Buzek-Hillery QCM. We find that it could be used by an eavesdropper to gain information from the intercepted quantum state. The results show that even in the presence of cloning-based attacks by the eavesdropper, secure key distillation is possible. Furthermore, we also investigate how the efficiency of the QCMs affects the successful generation of the secret key.}\\
\noindent\hrulefill
\newpage

	\section{Introduction}
\noindent One of the most challenging problems in the modern world is to communicate securely, over an insecure channel. Quantum cryptography plays a vital role in providing security in the areas related to quantum technologies \cite{gisin_2002}. Quantum key distribution (QKD) is one of the most advanced applications of quantum cryptography. In a QKD protocol, a secure key is established between two or more trusted communicating parties following the laws of quantum mechanics. This key is then used for secure communication over a quantum channel. Therefore, the security of the key being distributed is the utmost priority for the communicating parties. For the generation of secret key, various QKD protocols have been proposed since early 1980s \cite{bb84,jain_2024}. But the distribution of the secret key is a challenging task as there might be some external noise or an eavesdropper present in the quantum channel, which may tamper with the key. There are two broad classes of QKD protocols namely, prepare-and-measure QKD protocols and, entanglement-based QKD protocols \cite{ekert_1991}. \\
Here, we will focus on the prepare-and-measure QKD scheme. In this scheme, the sender, say Alice, prepare the quantum states in one of the previously decided bases in a random way and then transmit to the receiver, say Bob. Upon receiving the states, Bob performs quantum measurements on them randomly, i.e., he may choose any one of the basis for measurement in a random manner. The state preparation basis and state measurement basis are then discussed in the public channel to assure the correctness of the key. This forms a \textit{raw key}. Alice and Bob then chooses randomly any subset of the raw key, discuss their prepared states and calculate the error occurred in the selected subset. If the error is too high, they abort the protocol, else they continue. The remaining qubits form a \textit{sifted key}, which can be improved by applying error correction schemes \cite{dixon_2014,pastushenko_2023} and privacy amplification schemes \cite{horvath_2011,tang_2019}. In an ideal case, the following assumptions are taken into account: (i) Bob's string is identical to Alice's string, (ii) perfect detector efficiency \cite{pirandola_2020}, and (iii) the key rate is free from the dark counts. But, in realistic situations, this might not be the case. An eavesdropper, say Eve, might be present in between, who is in general assumed to posses every possible power that is compatible within the laws of quantum mechanics. The most general form of attacks considered in QKD are joint attacks \cite{gisin_2002}. An important class of joint attacks is the collective attack \cite{biham_2002}. In the collective attack \cite{renner_2005}, Eve may intercept Alice's state before it reaches Bob and apply an unitary transformation on it in order to know about the secret key. As the above procedure repeats several times between Alice and Bob, every time Eve separately applies the same operation to each state that she intercepted after the completion of classical communication between Alice and Bob.\\
The interference of Eve generate some errors in the key distribution scheme. This raises the problem of determining the number of key bits that can be securely extracted from a QKD protocol, or in other words, how much error can be tolerated by the QKD scheme such that Alice and Bob are still able to distill a key. In this regard, in 2004, Gottesman et al, proposed the achievable key rate for the BB84 protocol \cite{bb84}, which is given by \cite{gottesman_2004}
\begin{align}
	r=1-H_2(\delta)-H_2(\delta_p)
\end{align}
where $H_2(\delta)$ and $H_2(\delta_p)$ denotes the Shannon entropy of a random variable $\delta$ and $\delta_p$ respectively. The variables $\delta$ and $\delta_p$ represent the fraction of the sifted key bits being sacrificed to perform error correction, and the fraction of the sifted key bits being sacrificed to perform privacy amplification. Later, in 2005, Devetak and Winter proposed a lower bound on the asymptotic key rate that is secure against an adversary under collective attacks \cite{devetak_2005}. Kraus et al \cite{kraus_2005} proposed lower and upper bounds on the secret key using one way classical communication QKD protocols. Till date, there have been many theories in the literature for the upper bound of key rate using various kinds of QKD protocols \cite{koashi_2009, curty_2009,maroy_2010, kaur_2022}, but a few works based on finding the lower bound of secret key rates have been published \cite{kraus_2005, zhang_2017}. We, therefore, derive the possible lower bound of secret key rates for BB84 like protocol. We call BB84 like protocol is successful, if the key rate is positive. We also find the upper bound on the error rate such that the two communicating parties are able to distill a secret key, even in the presence of Eve, where she uses a quantum cloning transformation to extract information from the intercepted state from the sender, Alice. \\
The motivation for achieving the aim is as follows: Firstly, we observe that the lower bound for a key rate introduced by \cite{woodhead_2013} is based on Eve's fidelity and the errors introduced in the system for a BB84-like protocol. However, this lower bound does not assure the success of the protocol. Thus, our aim is to find the estimate of the lower bound possible on the secret key rate such that the protocol is completed successfully, i.e., the secret key is formed in every round of the experiment. Secondly, our aim is to analyze whether Eve's cloning transformation has some effect on the key rate, or the introduced errors. To achieve this, we find the maximum possible upper bound of the introduced errors such that the communicating parties are able to distill a secret key. Thirdly, we aim to find if there exists an upper bound on the efficiency of the QCM that may effect the generation of the secret key.

\section{BB84 like Protocol}
\noindent Consider the following setting of BB84 like protocol, which is similar to the BB84 protocol: Two communicating parties, namely, Alice and Bob are connected via an untrusted quantum channel and they wish to establish a secure secret key for further communication. To start with, let us suppose that Alice possesses an unbiased source that produces the two-qubit state of the following form
\begin{align}
	\begin{split}	\ket{\Phi}_{AA}&=\ket{0}_{A}\otimes\ket{S}_A+\ket{1}_A\otimes \ket{S'}_A
		\label{alice_two_qubit_state}
	\end{split}
\end{align}
where $\ket{S}_A\equiv \ket{\phi}_A~\text{or}~ \ket{\psi}_A$ and $\ket{S'}_A\equiv \ket{\phi'}_A~\text{or}~ \ket{\psi'}_A$.
These four quantum states, either from the \textquotedblleft$Z$ basis\textquotedblright~or  \textquotedblleft$X$ basis\textquotedblright~ (these bases may not be identical to the actual $Z$ and $X$ basis known in quantum mechanics) at random, with equal probability \cite{maroy_2010}. Let us further consider that the two orthogonal states in \textquotedblleft$Z$ basis\textquotedblright~are $\{\ket{\phi}_A,\ket{\phi'}_A\}$, which is of the form
\begin{equation}
	\begin{split}
		\ket{\phi}_A=\alpha \ket{0}_A+\beta \ket{1}_A\\
		\ket{\phi'}_A=\alpha \ket{1}_A-\beta\ket{0}_A
	\end{split}
	\label{z_basis_states}
\end{equation}
where the real numbers $\alpha$ and $\beta$ satisfy the normalization condition $\alpha^2 +\beta^2=1$. The orthogonal states of the \textquotedblleft$X$ basis\textquotedblright~can be given by $\{\ket{\psi}_A,\ket{\psi'}_A\}$. The density operators corresponding to these states can be given by $\rho_A=\ket{\phi}_A\bra{\phi}$, $\rho'_A=\ket{\phi'}_A\bra{\phi'}$, $\sigma_A=\ket{\psi}_A\bra{\psi}$ and $\sigma'_A=\ket{\psi'}_A\bra{\psi'}$.
Alice performs measurement in the computational basis $\{\ket{0}_A,\ket{1}_A\}$ and according to the measurement outcome, she may get one of the four states $\{\ket{\phi}_A,\ket{\phi'}_A,\ket{\psi}_A,\ket{\psi'}_A\}$. Alice then  sends the resulting single qubit state (obtained from the measurement) to Bob. Bob chooses either \textquotedblleft$Z$ basis\textquotedblright~or \textquotedblleft$X$ basis\textquotedblright~at random and performs measurement on the received state, and keeps the sequence obtained in terms of bits 0 and 1 respectively. Thereafter, Alice and Bob discuss their state preparation basis and state measurement basis, respectively, through the public channel. This forms a raw key between Alice and Bob. We note here that in the variant of BB84 protocol, which is called as the BB84 like protocol, the sender Alice and the receiver Bob use only the \textquotedblleft$Z$ basis\textquotedblright~results for the secret key generation.  Then they select a subset of this raw key to calculate the \textquotedblleft$Z$ basis\textquotedblright~bit error rate denoted by $\delta_z$. They use the remaining data to extract the key.

\subsection{Generation of Alice's two-qubit state in the laboratory }
\noindent In this section, we will show the procedure of the experimental generation of the two-qubit state possessed by Alice. Let us start with a pseudopure state (PPS), given by $\ket{00}$, which is experimentally generated by the process adopted by \cite{shruti_2015}. The two-qubit state possessed by Alice can be constructed by applying a sequence of various quantum gates upon the PPS state. The two-qubit state possessed by Alice is given by
\begin{align}
	\begin{split}	\ket{\Phi}_{AA}&=\ket{0}_{A}\otimes\ket{\phi}_A+\ket{1}_A\otimes \ket{\phi'}_A\\
		&=\frac{\alpha}{\sqrt{2}}(\ket{00}_{AA}+\ket{11}_{AA})+\frac{\beta}{\sqrt{2}}(\ket{01}_{AA}-\ket{10}_{AA})
		\label{alice_two_qubit_state_nmr}
	\end{split}
\end{align}
where $\ket{0}_A$ and $\ket{1}_A$ are the states of the classical registers possessed by Alice and $\ket{\phi}_A=\alpha\ket{0}_A+\beta\ket{1}_A$ and $\ket{\phi'}_A=\alpha \ket{1}_A-\beta \ket{0}_A$ denotes the $Z$ basis states emitted by Alice, intended for Bob.\\
The quantum circuits for the state construction consists of single-qubit rotation gate, controlled-NOT gates, controlled rotation (CROT) gate, followed by a single-qubit Hadamard gate. The unitary transformations applied are such that the normalization of the output state is preserved.\\
Recall the single-qubit Hadamard gate given in (\ref{hadamard_gate})  and the two-qubit CNOT gate given in (\ref{cnot_gate}). Here, we may denote them as $H_1$ and $CNOT_{12}$ which means Hadamard gate is applied on the first qubit, denoted by $"1"$, and the CNOT gate is applied on the two qubit state considering the first qubit denoted by $"1"$, as the control qubit and the second qubit, denoted by $"2"$, as the target qubit.
%is defined as
%\begin{align}
%	H=\frac{1}{\sqrt{2}}\begin{bmatrix}
%		1&1\\
%		1&-1
%	\end{bmatrix}
%\end{align}
%For the computational basis $\{\ket{00}_{12}, \ket{01}_{12}, \ket{10}_{12}, \ket{11}_{12}\}$, the ideal CNOT gate flips the target qubit (second qubit), when the control qubit (first qubit) is $\ket{1}$. The two-qubit CNOT gate is given by
%\begin{align}
%	\text{CNOT}_{12}=
%	\begin{bmatrix}
%		1 &0 &0& 0\\
%		0& 1& 0 &0\\
%		0& 0& 0&1\\
%		0 &0 & 1 &0
%	\end{bmatrix}
%\end{align}
A two-qubit controlled rotation gate (CROT-gate) may be expressed in the form as
\begin{align}
	\text{CROT}^\theta_{12}=\begin{bmatrix}
		1 &0 &0& 0\\
		0& 1& 0 &0\\
		0& 0& \cos \frac{\theta}{2} &-\sin \frac{\theta}{2}\\
		0 &0 & \sin \frac{\theta}{2} &\cos \frac{\theta}{2}
	\end{bmatrix}
\end{align}
where $\theta$ represents the arbitrary angle of rotation.\\
The experimental construction of the two-qubit state possessed by Alice may be given by
		\begin{align}
			\ket{00}\xrightarrow{\scriptsize{\makebox[1cm]{U$_1^{2\theta_1}$}}}& \cos \theta_1 \ket{00}+\sin \theta_1 \ket{10}\notag\\
			\xrightarrow{\scriptsize{\makebox[1cm]{CNOT$_{12}$}}}& \cos \theta_1 \ket{00}+\sin \theta_1 \ket{11}\notag\\
			\xrightarrow{\scriptsize{\makebox[1cm]{CROT$_{12}^{2\theta_2}$}}}& \cos \theta_1 \ket{00}+\sin \theta_1 \cos \theta_2 \ket{11}+ \sin \theta_1 \sin \theta_2 \ket{10}\notag\\
			\xrightarrow{\scriptsize{\makebox[1cm]{H$_1$}}}& \frac{1}{\sqrt{2}} \bigg[(\cos \theta_1+\sin  \theta_1\sin \theta_2)\ket{00} +(\sin\theta_1\cos \theta_2)\ket{01}\notag \\
			&+ (\cos\theta_1 -\sin\theta_1 \sin \theta_2) \ket{10}+(-\sin\theta_1\cos\theta_2) \ket{11} \bigg]\notag\\
			\xrightarrow{\scriptsize{\makebox[1cm]{CNOT$_{12}$}}}& \frac{1}{\sqrt{2}} \bigg[(\cos \theta_1+\sin  \theta_1\sin \theta_2)\ket{00} +(\sin\theta_1\cos \theta_2)\ket{01}\notag\\
			&+(-\sin\theta_1\cos\theta_2) \ket{10}+(\cos\theta_1 -\sin\theta_1 \sin \theta_2) \ket{11}\bigg]
		\label{nmr_output}
	\end{align}
The single-qubit unitary transformation $U_{1}^{2\theta_1}$ is a transformation that rotates the first qubit by arbitrary angle $\theta_1\in (0,\pi/2)$. 
\begin{figure}[h]
	\centering
	\includegraphics[width=0.7\linewidth]{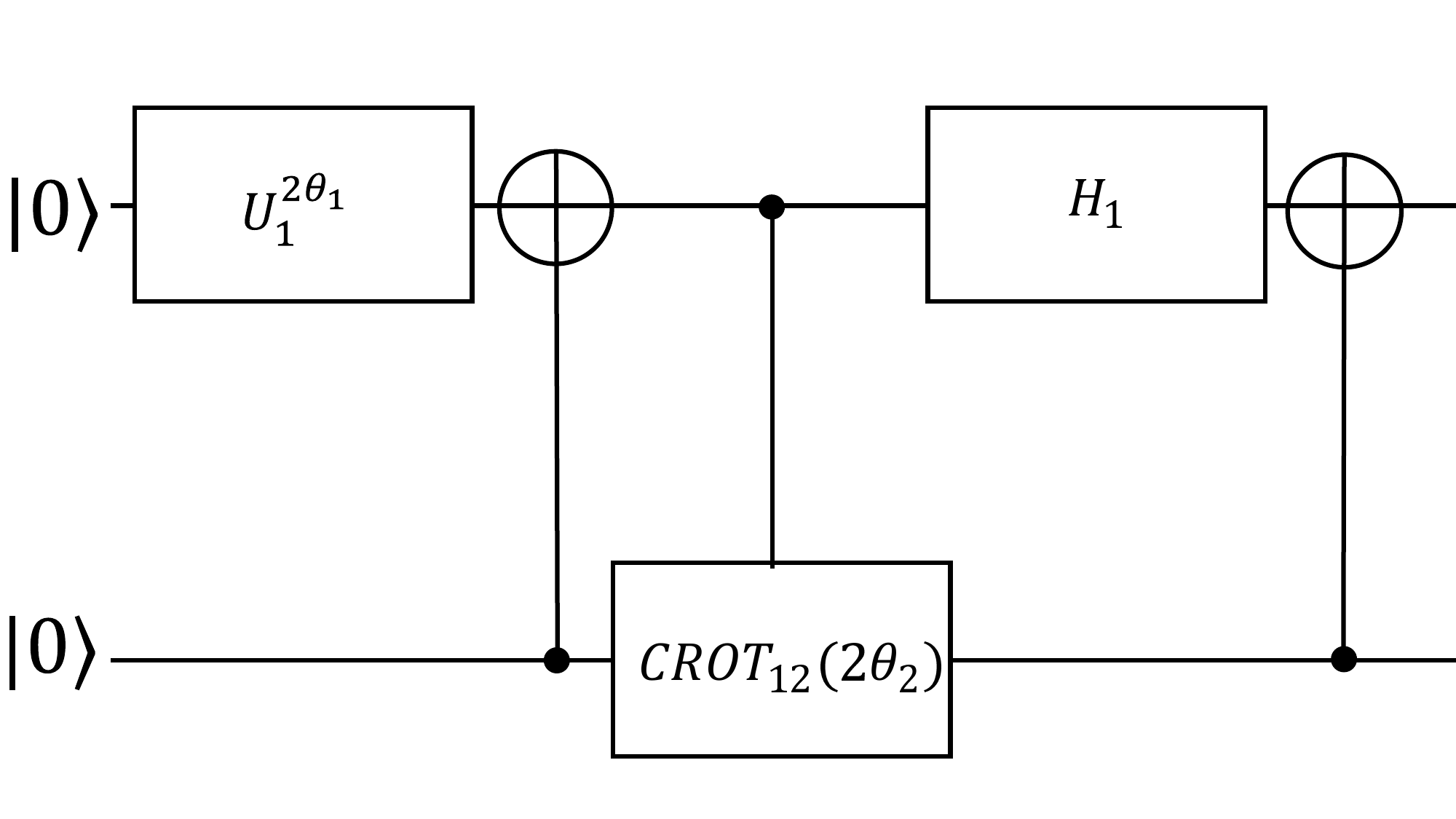}
	\caption{Quantum circuit \cite{shruti_2015} showing the sequence of implementation of single-qubit unitary transformation, two-qubit controlled NOT gate, two-qubit controlled rotation gate and single-qubit Hadamard gate required for the construction of two-qubit state possessed by Alice, given by (\ref{alice_two_qubit_state_nmr_final}).}
	\label{fig_1}
\end{figure}

\noindent $\text{CROT}_{12}^{2\theta_2}$ implements a controlled rotation by an arbitrary angle $\theta_2\in [0,\pi/2)$, with the first qubit as control qubit and second qubit as the target qubit. The final state obtained is dependent upon $\theta_1$ and $\theta_2$.\\	
Now, we choose the values of $\theta_1$ and $\theta_2$ in such a way that the coefficients of the like terms of the state given in (\ref{alice_two_qubit_state_nmr}) matches with the coefficients of the output state obtained in (\ref{nmr_output}). Therefore, we have
\begin{align}
	\cos \theta_1+\sin \theta_1\sin \theta_2&=\cos \theta_1-\sin  \theta_1\sin \theta_2=\alpha\\
	\sin\theta_1 \cos \theta_2&=\beta
\end{align}
If we choose $\theta_2=0$, then the equation (\ref{nmr_output}) reduces to
\begin{align}
	\frac{1}{\sqrt{2}}\bigg[\cos \theta_1 (\ket{00}+\ket{11})+\sin \theta_1 (\ket{01}-\ket{10})\bigg]
	\label{alice_two_qubit_state_nmr_final}
\end{align}
From (\ref{alice_two_qubit_state_nmr_final}), we obtain the required values of state parameters as 
\begin{align}
	\begin{split}
		\alpha=\cos \theta_1\\
		\beta=\sin \theta_1
	\end{split}
\end{align}
which satisfies the normalization condition $\alpha^2+\beta^2=1$, for $\theta_1\in (0,\pi/2)$.

\subsection{Role of eavesdropper}
\noindent If we assume that a potential eavesdropper, say Eve is present in between the communicating parties, say, Alice and Bob, then her role is to secretly intercept Alice's state that is being transferred to Bob. Eve's intention is to extract as much information as possible on the key exchanged between Alice and Bob. To execute her plan of stealing the information, she make use of a quantum cloning machine (QCM) to copy the intercepted state. After successfully applying $1\longrightarrow 2$ quantum cloning transformation $U$, she keeps one copy with herself and sends the other copy to Bob, in order to remain hidden in the key distribution process. \\
%Eve possesses all the powers, which are permitted by the laws of quantum mechanics \cite{gisin_1997}.
Let us consider that Eve's cloning transformation $U$ acts on the intercepted state in the following way:	
\begin{align}
	U(\ket{S}_{in}&\bra{S}\otimes \ket{0}_b \bra{0} \otimes \ket{Q}_x \bra{Q})U^\dagger,~~~S\equiv \phi~~\text{or}~~\phi'
\end{align}
where $\ket{Q}_x$ denotes the QCM state vector, and the subscript $"in"$ and $"b"$ denote the input state and the copy mode, respectively. Eve obtains the copied state by applying a partial trace operation over the machine state vector $\ket{Q}_x$ and the input state $\ket{S}_{in}$ and keeps one of the copied state described by the density operator $\rho_E$ or $\rho_E'$ with herself.\\
%The states obtained by Eve can be calculated by taking partial trace over Bob's bits, and are given by $\rho_E=\text{Tr}_B[U\ket{\phi}\bra{\phi}]$ and $\rho_E'=\text{Tr}_B[U\ket{\phi'}\bra{\phi'}]$.\\
Since the sender Alice and the receiver Bob have no idea about the existence of an eavesdropper in between, so after receiving the state, Bob may proceed with the protocol if the key rate $r>0$, or they abort it and start over again if the key rate $r<0$ \cite{wang_2023, sohr_2024}. The key rate $r$ depends upon the \textquotedblleft $Z$ basis\textquotedblright~error rate $\delta_z$ and it may increase due to the noise present in the communication channel or the interference of the eavesdropper who is present in between the communicating parties. Thus, it would be interesting to study the effect of Eve's cloning transformation on $\delta_z$, which may lead to the failure of the protocol and thus may reveal Eve's presence in the key distribution process. Hence, our task is to explore the possible bound of the key rate where the key distribution protocol is successful, even when an eavesdropper is present in the protocol.

\section{Lower bound for a positive key rate}
\noindent In this section, we would like to explore the possible lower bound of the secret key rate when the key distribution protocol is successful, even in the presence of the eavesdropper. Shor and Preskill gave the lower bound on the key rate $r$, which is given by \cite{shor_2000}
\begin{eqnarray}
	r\geq 1-h(\delta_x)-h(\delta_z)
	\label{r bound shor}
\end{eqnarray}
where $\delta_x$ and $\delta_z$ are the $X$ and $Z$ basis error rates, respectively. Woodhead modified the lower bound (\ref{r bound shor}) on $r$ using the cloning bound, for a variant of BB84 scheme, which is given by \cite{woodhead_2013}
\begin{align}
	r\geq 1-h(u)-h(\delta_z)
	\label{r bound woodhead}
\end{align}
where $u=\frac{1}{2}(1+F(\rho_E,\rho_E'))$ and $h(x)=-x \log_2 (x)-(1-x) \log_2 (1-x)$, is the binary (Shannon) entropy function \cite{cover_1999_book}.  The fidelity $F(\rho_E,\rho_E')$ measures the overlapping between the output states $\rho_E$ and $\rho_E'$ obtained after applying the cloning transformation on the two input states $\ket{\phi}$ and $\ket{\phi'}$, respectively at Eve's site. The fidelity $F(\rho_E,\rho_E')$ can be calculated as $F(\rho_E,\rho_E')=||\sqrt{\rho_E}\sqrt{\rho_E'}||_1$, where $||\cdot||_1$ denotes the trace norm.\\
%Woodhead estimated the lower bound of the secret key rate $r$, and our task is to determine the upper and lower bound of this estimate. The lower bound (\ref{r bound woodhead}) is based on Eve's choice of the cloning machine and the error rate $\delta_z$.
% As discussed in the previous section, Eve uses a quantum cloning transformation, and it may affect the key distribution process by affecting the key rate $r$. Therefore, using the Devetak-Winter bound \cite{devetak_2005}, a lower bound on $r$ can be established in terms of fidelity $F(\rho_E,\rho_E')$, which is a measure to calculate distance between two states, and the error rate $\delta_z$. The fidelity $F(\rho_E,\rho_E')$ depends only upon the parts of Z basis the eavesdropper can access.
It is interesting to note that the right hand side of (\ref{r bound woodhead}) might be positive or negative, based on the values of $h(u)$ and $h(\delta_z)$. A key distribution protocol is considered to be successful if the key rate is positive, i.e., $1-h(u)-h(\delta_z)>0$.	Therefore, for a successful QKD protocol, we aim to find the lower bound for $1-h(u)-h(\delta_z)$ such that the key rate $r$ is always positive.\\
For the sake of simplicity, let us assume that $1-h(u)-h(\delta_z)\equiv R$. We find the lower bound of $R$ denoted by $R_{lb}$ such that $r$ is always positive, i.e., $0<R_{lb}<R<r$. Now, expressing $R$ in terms of fidelity $F(\rho_E,\rho_E')$ and $\delta_z$, we get
	\begin{align}
				R=&\frac{1}{\log 2} \bigg[\log 2+\left(\frac{1+F(\rho_E,\rho_E')}{2}\right)\log \left(\frac{1+F(\rho_E,\rho_E')}{2}\right)+\notag\\
				&\left(\frac{1-F(\rho_E,\rho_E')}{2}\right) \log \left( \frac{1-F(\rho_E,\rho_E')}{2}\right)+\delta_z \log \delta_z +(1-\delta_z) \log (1-\delta_z)\bigg]
				%1+\left(\frac{1+F(\rho_E,\rho_E')}{2}\right)\log_2 \left(\frac{1+F(\rho_E,\rho_E')}{2}\right)+ \left(\frac{1-F(\rho_E,\rho_E')}{2}\right) \log_2 \left( \frac{1-F(\rho_E,\rho_E')}{2}\right)+\delta_z \log_2 \delta_z +(1-\delta_z) \log_2 (1-\delta_z)\\
		\label{R_log2}
	\end{align}
%\subsection{Lower bound on $R$}
In order to find the lower bound on $R$ such that $0<R_{lb}<R$, we rewrite (\ref{R_log2}) as 
\begin{align}
	R=\frac{1}{\log 2} [a +\delta_z \log \delta_z +(1-\delta_z) \log (1-\delta_z)]
	\label{r_lb_step1}
	%\end{widetext}
\end{align}
where $a=\log 2 + \left(\frac{1+F(\rho_E,\rho_E')}{2}\right)\log \left(\frac{1+F(\rho_E,\rho_E')}{2}\right)+ \left(\frac{1-F(\rho_E,\rho_E')}{2}\right) \log \left( \frac{1-F(\rho_E,\rho_E')}{2}\right)$.\\
Let us consider the inequality 
\begin{align}
	\dfrac{x}{1+x}\leq \log (1+x), ~x>-1  
	\label{ineq_x/1+x}
\end{align}
We will use the inequality (\ref{ineq_x/1+x}) when $-1<x<0$ and by replacing $x$ with $-\delta_z$, the inequality (\ref{ineq_x/1+x}) reduces to
\begin{align}
	-\delta_z\leq (1-\delta_z) \log (1-\delta_z), ~ 0<\delta_z<1
	\label{ineq_dz_logdz_lb}
\end{align}
Using the inequality (\ref{ineq_dz_logdz_lb}) in the expression (\ref{r_lb_step1}), we get
\begin{align}
	\begin{split}
		R&\geq \frac{1}{\log 2} \left[a +\delta_z \log \delta_z -\delta_z \right] \equiv R_{lb}
		\label{lb_rlb_a dz}
	\end{split}	
\end{align}		
Further, applying the inequality $\log \delta_z > \dfrac{\delta_z^2-1}{2.5\delta_z}$ for $\delta_z\in (0,0.305)$, the expression of $R_{lb}$ given in (\ref{lb_rlb_a dz}) further reduces to 
\begin{align}
	R_{lb}&> \frac{1}{\log 2} \left[a +\frac{\delta_z^2-1}{2.5} -\delta_z \right]
	\label{lb_Rlb}
\end{align}		
For $R_{lb}>0$, we have to find the values of fidelity $F(\rho_E,\rho_E')$ and $\delta_z$ for which the right hand side of (\ref{lb_Rlb}) is positive, i.e., $a +\dfrac{\delta_z^2-1}{2.5} -\delta_z>0$ holds. Simplifying this condition, we get a quadratic equation in $\delta_z$, which is given by
\begin{align}
	\delta_z^2-2.5 \delta_z +2.5a -1>0
	\label{ineq_lb_dz a}
\end{align}
Solving the inequality (\ref{ineq_lb_dz a}), we get 
\begin{align}
	0<\delta_z<\frac{2.5- \sqrt{10.25-10a}}{2}
	\label{delta_z_bound_R_lb}
\end{align}
and
\begin{align}
	\frac{2.5+ \sqrt{10.25-10a}}{2}<\delta_z
	\label{eliminate_2}
\end{align}
Since, in general, $\delta_z\in (0,1)$, we eliminate (\ref{eliminate_2}). Therefore, the inequality (\ref{delta_z_bound_R_lb}) holds for $F(\rho_E,\rho_E')\in (0.8281,0.9922)$.\\
Substitute $a$ in terms of $F(\rho_E,\rho_E')$ in the inequality (\ref{delta_z_bound_R_lb}) and solving, we find that for a given $F(\rho_E,\rho_E')$, $\delta_z\in (0,\delta_{z_1})$, where $\delta_{z_1}\in (0, 0.305)$. Therefore, the inequality $0<R_{lb}<R$ holds when $\delta_z\in (0,\delta_{z_1})$, where $\delta_{z_1}\in (0, 0.305)$. Thus, in the given range of $F(\rho_E,\rho_E')$ and $\delta_z$, we find that the key rate $r$ is always positive and hence it results into the success of the key distribution protocol. 

\section{Analysis of various symmetric QCMs}
\noindent In this section, we would like to study the effect of Eve's cloning transformation on the secret key rate $r$. The success and failure of the protocol depend on its estimate $R$ given in (\ref{R_log2}), which can be positive or negative, respectively. The estimated value of $R$ depends on the type of cloning transformation used by the eavesdropper. Eve clone the input states $\ket{\phi}$ and $\ket{\phi'}$ and obtains the output states $\rho_E$ and $\rho_E'$, respectively using various symmetric QCMs. The overlapping between these output states described by $F(\rho_E,\rho_E')$ depends on the input state parameters $\alpha$ and the cloning machine parameters. We, therefore, study various types of symmetric QCMs used by the eavesdropper and derive the relationship between $F(\rho_E,\rho_E')$, the input state parameters, and the cloning machine parameters. For the given values of the input state parameters and the cloning machine parameters, we find the values of $F(\rho_E,\rho_E')$ and analyze the value of $R$ for the corresponding range of $\delta_z$ given in (\ref{delta_z_bound_R_lb}). If $R_{lb}>0$, then the secret key can be established successfully between two distant partners Alice and Bob. 
%    Based on the concept of symmetric QCMs, there are input-state-dependent and input-state-independent QCMs. \\
% We first consider the general case of input state-dependent Wootters-Zurek QCM. We shall compare this cloning transformation with the proposed input state independent QCM. \\
% Further, we would like to study about the role of efficiency of the applied QCM for a successful key distribution protocol.

\subsection{Wootters-Zurek QCM}
\begin{figure}[h]
	\centering
	\includegraphics[width=0.8\linewidth]{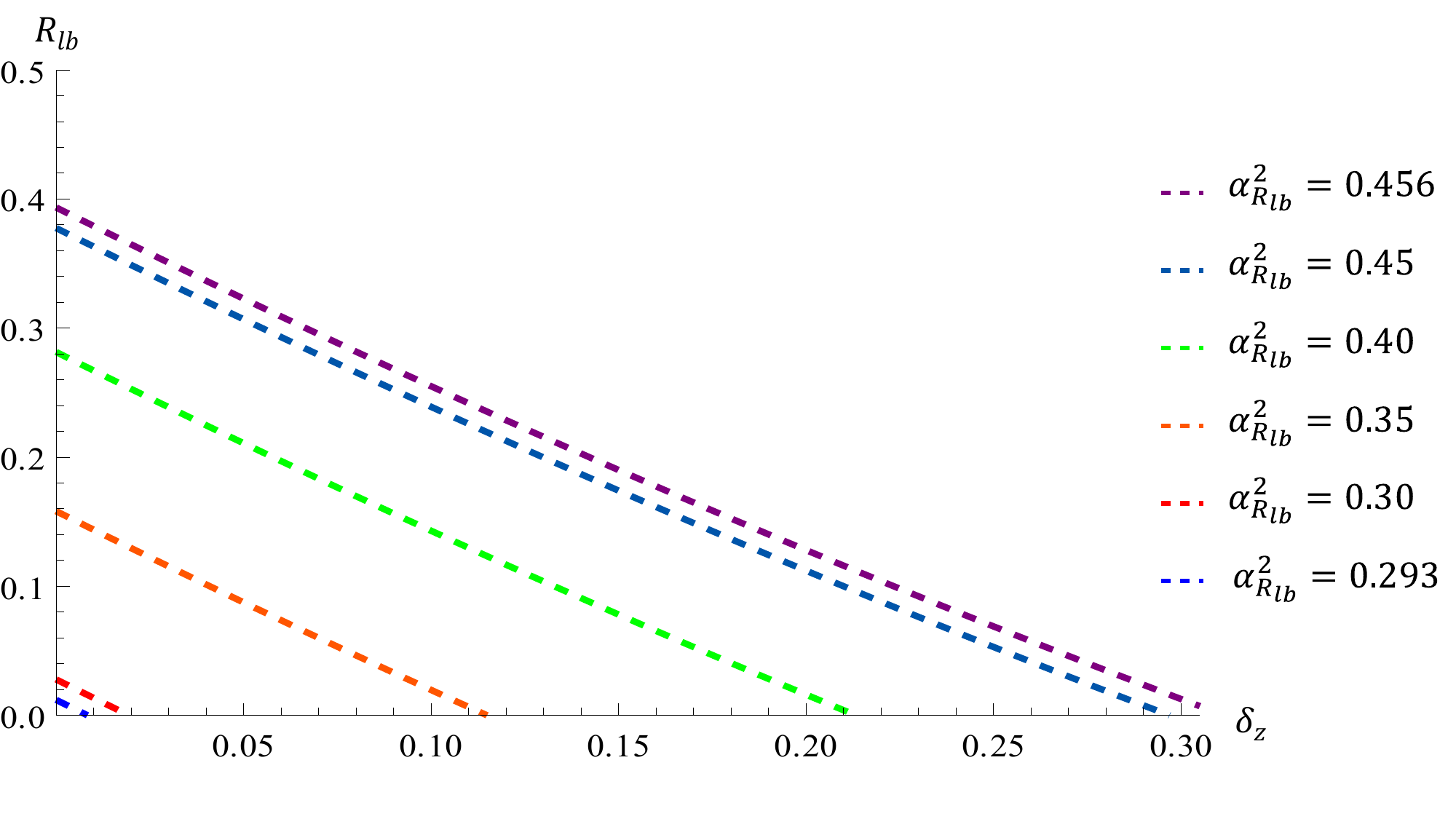}
	\caption{The lower bound of $R$, i.e., $R_{lb}$ is plotted against the error rate $\delta_z$. This figure shows when a QKD protocol is successful when the eavesdropper uses WZ QCM to extract information from the intercepted state. The $x-$ axis represents the range of $\delta_z$, which depends only on Alice's secret state parameter $\alpha^2\in(0.293,0.456)$, for a given value of $F_{WZ}(\rho_E,\rho_E')$. The $y-$ axis represents the value of lower bound $R_{lb}$ such that $0<R_{lb}<R$.}
	\label{fig_2}
\end{figure}

\noindent In 1982, Wootters and Zurek \cite{wootters_1982} analyzed the copying process of an arbitrary input state $\ket{\phi}_a$ which is a linear combination of basis states vectors $\ket{0}_a$ and $\ket{1}_a$, the subscript $a$ denotes the original system. The cloning transformation is defined on the basis vectors $\ket{0}_a$ and $\ket{1}_a$, and is given by
\begin{align}
	\begin{split}
		\ket{0}_a\ket{0}_b\ket{Q}_x \longrightarrow \ket{0}_a\ket{0}_b\ket{Q_0}_x\\
		\ket{1}_a\ket{0}_b\ket{Q}_x \longrightarrow \ket{1}_a\ket{1}_b\ket{Q_1}_x
		\label{wz_qcm}
	\end{split}
\end{align}
where $\ket{Q}_x$ denotes the QCM state vector and, the subscript $b$ denotes the copy mode of the input state. The copying state vectors satisfies the conditions 
\begin{align}
	\braket{Q_0}{Q_1}=0, \braket{Q_i}{Q_i}=1, i=0,1
\end{align} 
It is to be noted that the WZ copying machine is input state-dependent, i.e., the quality of the copies at the output of the quantum cloner depends on the input state.\\
Let us assume that Eve uses WZ QCM as described by (\ref{wz_qcm}) to copy the intercepted state that Alice wishes to send to Bob. Therefore, the cloning transformation can be read as
\begin{align}
	\begin{split}
		\ket{0}_A\ket{0}_E\ket{Q}_{M} \longrightarrow \ket{0}_B\ket{0}_E\ket{Q_0}_{M}\\
		\ket{1}_A\ket{0}_E\ket{Q}_{M} \longrightarrow \ket{1}_B\ket{1}_E\ket{Q_1}_{M}
		\label{wz_qcm_eve}
	\end{split}
\end{align}
where the subscript $A$ refers to Alice's qubit that Eve intercepts, the subscript $B$ refers to the qubit that Eve sends to Bob after copying the intercepted state in order to remain hidden in the key distribution process, Eve's copy state is expressed in the basis state $\ket{i}_E, i=0,1$, and $\ket{Q_i}_{M}$ refers to Eve's cloning machine state vectors at the output.\\
Let us assume that Alice sends the state $\ket{\phi}_A=\alpha \ket{0}_A+\beta \ket{1}_A$ to Bob. Eve intercepts the state in the midway and applies WZ QCM given by (\ref{wz_qcm_eve}) and obtains the state at the output as $\rho_{{BEM}}$. After applying the cloning operation, the two-qubit copy state described by the reduced density operator $\rho_{BE}$ is given by 
\begin{align}
	\rho_{BE}=\text{Tr}_{M}[\rho_{BEM}]=\alpha^2 \ket{00}_{BE}\bra{00}+\beta^2\ket{11}_{BE}\bra{11}
\end{align}	
The single-qubit state $\rho_E$, which is in possession of Eve is given by
\begin{align}
	\rho_E=\text{Tr}_{B}[\rho_{BE}]=\alpha^2 \ket{0}_E\bra{0}+\beta^2 \ket{1}_E\bra{1}
	%		\begin{bmatrix}
		%			\alpha^2 &  0 \\
		%			0 & \beta^2
		%		\end{bmatrix}
	\label{wz_rhoe}
\end{align}
Further, if Alice sends the qubit $\ket{\phi'}_A=\alpha \ket{1}_A-\beta \ket{0}_A$, then Eve performs the same cloning operation on the intercepted qubit, which results in the reduced two-qubit state given by 
\begin{align}
	\rho_{BE'}=\text{Tr}_{M}[\rho_{BE'M}]=\beta^2 \ket{00}_{BE'}\bra{00}+\alpha^2\ket{11}_{BE'}\bra{11}
\end{align}
Eve keeps the single-qubit state with herself and it is described by the density operator $\rho_{E}'$, which is given by
\begin{align}
	\rho_{E'}=\beta^2\ket{0}_{E'}\bra{0}+\alpha^2\ket{1}_{E'}\bra{1}
	%		\begin{bmatrix}
		%			\beta^2 &  0 \\
		%			0 & \alpha^2 
		%		\end{bmatrix}
	\label{wz_rhoe'}
\end{align}
The overlapping between two density matrices $\rho_E$ and $\rho_E'$ can be given by the formula \cite{muller_2023}
\begin{align}
	F(\rho_E,\rho_E')=\bigg(\sum_{i} \sqrt{\lambda_i(\rho_E,\rho_E')}\bigg)^2
	\label{fid_muller}
\end{align}
where $\lambda_i$ is the $i^{th}$ eigenvalue of the product of density matrices $\rho_E$ and $\rho_E'$. \\
The product of the two density matrices $\rho_E$ and $\rho_E'$ given in (\ref{wz_rhoe}) and (\ref{wz_rhoe'}) can be calculated as
\begin{align}
	\rho_E \rho_E'= \begin{bmatrix}
		\alpha^2 \beta^2 &  0 \\
		0 & \alpha^2 \beta^2
	\end{bmatrix}
\end{align} 
The eigenvalues of $\rho_E \rho_E'$ are given by $\alpha^2 \beta^2, \alpha^2 \beta^2$. Therefore, substituting these values in (\ref{fid_muller}), the fidelity between Eve's output states $\rho_E$ and $\rho_E'$ when she uses W-Z QCM is given by
%\begin{align}
%	F_{WZ}(\rho_E,\rho_E')&=\left(\sqrt{\alpha^2 \beta^2}+\sqrt{\alpha^2 \beta^2}\right)^2\notag \\
%	&=\left(2 \sqrt{\alpha^2 \beta^2}\right)^2\notag \\
%	&=4\alpha^2 \beta^2
%	\label{wz_fid_a1}
%\end{align}
%Therefore, the fidelity between Eve's output states $\rho_E$ and $\rho_E'$ when she uses WZ QCM is given by
\begin{align}
	F_{WZ}(\rho_E,\rho_E')=4\alpha^2 (1-\alpha^2)
	\label{wz_fid}
\end{align}
It can be observed that $F_{WZ}(\rho_E,\rho_E')$ only depends upon Alice's secret state parameter $\alpha^2$. It is interesting to note that $F_{WZ}(\rho_E,\rho_E')$ displays a symmetric behavior when $\alpha^2$ is lying in the interval $(0,0.5)$ and $(0.5,1)$. Therefore, we will only consider the values of $\alpha^2 \in (0,0.5)$. Further, we can find the values of $\alpha^2$, for which the lower bound $R_{lb}>0$ is satisfied i.e., the key distribution protocol is successfully completed with $R>0$. To achieve this, we have analyzed the values of $\alpha^2$ and found that when $\alpha^2\in (0.293,0.456)$, the fidelity  $F_{WZ}(\rho_E,\rho_E')\in (0.8281,0.9922)$. With the help of the range of $F_{WZ}(\rho_E,\rho_E')$, we find the corresponding range of $\delta_z$ for which $R_{lb}>0$. This is depicted in Figure \ref{fig_2}.	\vspace*{-3mm}

\noindent It can be observed from Figure \ref{fig_2} that as Alice increases the value of her secret state parameter $\alpha^2\in (0.293,0.456)$, the overlapping between Eve's output states $F(\rho_E,\rho_E')$ also increases when Eve uses WZ QCM. For an increasing $F(\rho_E,\rho_E')$, the range of $\delta_z$ also increases significantly. This is valid because increasing fidelity implies better cloning, and therefore increase in error rate. The estimate of the lower bound of the key rate $r$, given by $R_{lb}$ varies accordingly.\\
Since, the protocol is successful in generating the secret key for $R_{lb}>0$, so Alice is restricted to choosing the state parameter $\alpha^2$ in the interval $(0.293,0.456)$. Otherwise, there might arise a case when Alice chooses $\alpha^2\in (0,0.293)\cup (0.456,0.5)$ then $R_{lb}$ might be negative, and thus resulting in the failure of the key distribution protocol. Therefore, the question arises that whether there exist some other cloning machine that may be used by the eavesdropper for which Alice can choose the secret parameter $\alpha^2$ in the interval $(0,1)$ with $R_{lb}>0$ and even then Eve manages to remain hidden in the key distribution protocol?

%	Since, Eve's fidelity $F_{WZ}(\rho_E,\rho_E')$ depends only upon $\alpha^2$, so Alice might be able to choose $\alpha^2$ such that $F(\rho_E,\rho_E')\rightarrow 0$. Naturally, the question arises whether we can have any value of $\alpha^2$ for which $F(\rho_E,\rho_E')\rightarrow 0$. This problem can not be addressed by WZ cloning machine, so we have to look for some other cloning machine which can provide an answer to this problem.

\subsection{Modified Buzek-Hillery symmetric QCM}
\noindent In this subsection, we modified the QCM prescribed by Buzek and Hillery \cite{buzek_1996} in such a way that it maybe used by Eve to clone Alice's intercepted qubit for which $R_{lb}>0$ and still she remains hidden in the key distribution protocol.\\
In 1996, Buzek and Hillery introduced the input state independent QCM, which has the property that the quality of the output state was independent of the input state. \\
The BH quantum cloning transformation is given by
%\begin{widetext}
\begin{equation}
	\begin{split}
		\ket{0}_A\ket{0}_E\ket{Q}_x \longrightarrow& \ket{0}_B\ket{0}_E\ket{Q_0}_x+[\ket{0}_B\ket{1}_E+\ket{1}_B\ket{0}_E]\ket{Y_0}_x\\
		\ket{1}_A\ket{0}_E\ket{Q}_x \longrightarrow& \ket{1}_B\ket{1}_E\ket{Q_1}_x+[\ket{0}_B\ket{1}_E+\ket{1}_B\ket{0}_E]\ket{Y_1}_x
	\end{split}	
	\label{bh_qcm}
\end{equation}
%\end{widetext}
The unitarity of the transformation gives
\begin{align}
	\braket{Q_i}{Q_i}+2\braket{Y_i}{Y_i}=1, i=0,1\\
	\braket{Y_i}{Y_j}=\braket{Q_i}{Q_j}=0, i\neq j, i,j=0,1\\
	%\braket{Y_0}{Y_1}=\braket{Y_1}{Y_0}=0
	\braket{Q_i}{Y_i}=\braket{Y_i}{Q_i}=0, i=0,1
	%\braket{Q_1}{Y_1}=\braket{Q_0}{Y_0}=\braket{Y_0}{Q_0}=\braket{Y_1}{Q_1}=0\\
	%\braket{Q_0}{Q_1}=0
\end{align}
In addition to the above conditions, the following also holds
\begin{align}
	\braket{Y_0}{Y_0}=\braket{Y_1}{Y_1}=\xi, 0\leq \xi \leq 1/2\\
	\braket{Y_i}{Q_j}=\braket{Q_i}{Y_j}=\eta/2, i\neq j, i,j=0,1
\end{align}
where $0\leq \eta \leq 1\sqrt{2}$. Here $\xi$ and $\eta$ denotes the cloning transformation parameters. It can be noted that if we choose $\xi=0$, then it implies $\eta=0$ also, and BH cloning transformation reduces to WZ QCM. So, here we modify the BH QCM by choosing $\eta=0$ and $\xi\neq 0$. In this case, BH QCM will become a state dependent QCM.\\
Let us assume that Eve uses the modified QCM for cloning the intercepted state. Suppose that Alice sends the state $\ket{\phi}_A=\alpha \ket{0}_A+\beta \ket{1}_A$ to Bob, which is intercepted by Eve in the mid way. If she applies the modified BH quantum cloning transformation described in (\ref{bh_qcm}) on the intercepted state then the combined state becomes $\rho_{BEM}$. The resultant single-qubit state $\rho_E$ with Eve, after tracing out the copy qubit and the cloning machine state vector, is given by
\begin{align}
	\rho_E= [\alpha^2 +\xi (\beta^2-\alpha^2)] \ket{0}_E\bra{0}+ [\beta^2+\xi (\alpha^2-\beta^2)] \ket{1}_E\bra{1}
	%		\begin{bmatrix}
		%			\alpha^2 +\xi (\beta^2-\alpha^2)&  0 \\
		%			0 & \beta^2+\xi (\alpha^2-\beta^2) 
		%		\end{bmatrix}
	\label{our_rhoe}
\end{align}
Similarly, if Alice sends $\ket{\phi'}_A=\alpha \ket{1}_A-\beta \ket{0}_A$ to Bob, then Eve may intercept it and applies the modified BH quantum cloning transformation (\ref{bh_qcm}) on it. In this case, the single-qubit state with Eve is given by
\begin{align}
	\rho_{E'}=[\beta^2+\xi (\alpha^2-\beta^2)] \ket{0}_{E'}\bra{0}+[\alpha^2 +\xi (\beta^2-\alpha^2)]\ket{1}_{E'}\bra{1}
	%		\begin{bmatrix}
		%			\beta^2+\xi (\alpha^2-\beta^2) &  0 \\
		%			0 & \alpha^2 +\xi (\beta^2-\alpha^2)
		%		\end{bmatrix}
	\label{our_rhoe'}
\end{align}
The eigenvalues of the product of the density matrices $\rho_E$ and  $\rho_E'$ can be given by $(\alpha^2 +\xi (\beta^2-\alpha^2))(\beta^2+\xi (\alpha^2-\beta^2))$ with multiplicity 2. Therefore, the fidelity $F_{{BH}}(\rho_E,\rho_E')$ is given by
\begin{align}
	\begin{split}
		F_{{BH}}(\rho_E,\rho_E')&=
		%\bigg(\sqrt{(\alpha^2 +\xi (\beta^2-\alpha^2))(\beta^2+\xi (\alpha^2-\beta^2))}\\
		%&+\sqrt{(\alpha^2 +\xi (\beta^2-\alpha^2))(\beta^2+\xi (\alpha^2-\beta^2))}\bigg)^2\\
		4(\alpha^2 +\xi (\beta^2-\alpha^2))(\beta^2+\xi (\alpha^2-\beta^2))
	\end{split}
	\label{fbh1}
\end{align}
Now using the normalization condition $\beta^2=1-\alpha^2$ in (\ref{fbh1}), the fidelity $F_{BH}(\rho_E,\rho_E')$ is given by
\begin{align}
	\begin{split}
		F_{{BH}}(\rho_E,\rho_E')=&4[\alpha^2 (1-\alpha^2)(1-2\xi)^2+\xi(1-\xi)]
		\label{fid_our_qcm1}
	\end{split}
\end{align}
It can be clearly seen that $F_{{BH}}(\rho_E,\rho_E')$ not only depends upon Alice's secret state parameter $\alpha^2$, but also on the cloning machine parameter $\xi$. \\
%Here, even if Alice cleverly chooses a value of $\alpha^2\in(0,1)$, $F_{BH}(\rho_E,\rho_E')$ will vary depending on $\xi\in (0,0.5]$. \\
The expression of $F_{BH}(\rho_E,\rho_E')$ obtained in (\ref{fid_our_qcm1}) lies in the interval $(0,1]$, for $\alpha^2\in (0,1)$ and $\xi \in (0,0.5]$. In this case also, we find that $F_{BH}(\rho_E,\rho_E')$ is a symmetric function with respect to the parameter $\alpha^2$. Alice choose the value of $\alpha^2$ to prepare her secret state without having any idea about the cloning machine state parameter $\xi$, used by Eve in the construction of modified BH QCM to extract information from the intercepted qubit. We have shown that for a given value of $\xi\in(0,0.455)$, there exists certain values of $\alpha^2 \in(0,0.455)$ for which Eve manages to remain hidden in the key distribution process, and the key is distributed successfully between the sender Alice and receiver Bob. 
\begin{table}[H]
	\centering
	\small
	\setlength{\tabcolsep}{4pt}   % horizontal spacing
	\renewcommand{\arraystretch}{1.1} % vertical spacing
		\begin{tabular}{c|c|c|c|c|c}
			\cline{2-5}
			& \textbf{$\xi$} & \textbf{$\alpha^2$} & \textbf{$F_{BH}(\rho_E,\rho_E')$} & \textbf{$\delta_z$} &  \\ \cline{2-5}
			& \multirow{5}{*}{0.1} & 0.241 & 0.8283 & (0,0.0003) &  \\ \cline{3-5}
			&  & 0.30 & 0.8976 & (0,0.0947) &  \\ \cline{3-5}
			&  & 0.35 & 0.9424 & (0,0.1748) &  \\ \cline{3-5}
			&  & 0.40 & 0.9744 & (0,0.2495) &  \\ \cline{3-5}
			&  & 0.445 & 0.9936 & (0,0.3049) &  \\ \cline{2-5}  
			& \multirow{7}{*}{0.2} & 0.155 & 0.8286 & (0,0.0006) &  \\ \cline{3-5} 
			&  & 0.20 & 0.8704 & (0,0.0543) &  \\ \cline{3-5}
			&  & 0.25 & 0.9100 & (0,0.1149) &  \\ \cline{3-5}
			&  & 0.30 & 0.9424 & (0,0.1748) &  \\ \cline{3-5}
			&  & 0.35 & 0.9676 & (0,0.2318) &  \\ \cline{3-5}
			&  & 0.40 & 0.9856 & (0,0.2823) &  \\ \cline{3-5}
			&  & 0.426 & 0.9921 & (0,0.3044) &  \\ \cline{2-5}
			& \multirow{9}{*}{0.3} & 0.001 & 0.8406 & (0,0.0153) &  \\ \cline{3-5}
			&  & 0.05 & 0.8704 & (0,0.0544) &  \\ \cline{3-5}
			&  & 0.10 & 0.8976 & (0,0.0947) &  \\ \cline{3-5}
			&  & 0.15 & 0.9216 & (0,0.1350) &  \\ \cline{3-5}
			&  & 0.20 & 0.9424 & (0,0.1748) &  \\ \cline{3-5}
			&  & 0.25 & 0.9600 & (0,0.2133) &  \\ \cline{3-5}
			&  & 0.30 & 0.9744 & (0,0.2495) &  \\ \cline{3-5}
			&  & 0.35 & 0.9856 & (0,0.2823) &  \\ \cline{3-5}
			&  & 0.39 & 0.9923 & (0,0.3049) &  \\ \cline{2-5}
			& \multirow{7}{*}{0.4} & 0.001 & 0.9602 & (0,0.2137) &  \\ \cline{3-5}
			&  & 0.05 & 0.9676 & (0,0.2318) &  \\ \cline{3-5}
			&  & 0.10 & 0.9744 & (0,0.2496) &  \\ \cline{3-5}
			&  & 0.15 & 0.9804 & (0,0.2665) &  \\ \cline{3-5}
			&  & 0.20 & 0.9856 & (0,0.2823) &  \\ \cline{3-5}
			&  & 0.25 & 0.9900 & (0,0.2969) &  \\ \cline{3-5}
			&  & 0.28 & 0.9923 & (0,0.3049) &  \\ \cline{2-5}
			& \multirow{2}{*}{0.455} & 0.001 & 0.9919 & (0,0.3038) &  \\ \cline{3-5}
			&  & 0.011 & 0.9923 & (0,0.3049) &  \\ \cline{2-5}
		\end{tabular}%
	%}
	\caption{For a given value of $\xi\in (0,0.455)$, there exists values of Alice's secret state parameter $\alpha^2$ such that the lower bound  $R_{lb}>0$, when Eve uses the BH QCM.}
	\label{table_mbh_qcm}
\end{table}
\noindent The results in the given Table \ref{table_mbh_qcm} can be validated by considering the fact that as the fidelity for Eve increases, the interval of the error rate also increases due to Eve's intervention. We have shown that, it is possible to form the secret key between the sender and the receiver, despite the increasing interval of the error rate.
%\\ increases and thus, error rate also in Alice and Bob's key distribution increases, but they still be able to distill a key.\\
%Since the input mode is not equal to the output mode, we are now eager to find the distance between the input mode and the output mode of a QCM. Now we are in a position to ask the following questions: (i) How efficient can a QCM be in cloning an arbitrary input state and, (ii) Does there exists a relationship between the efficiency of the QCM and the fidelity $F(\rho_E,\rho_E')$? 

\section{Efficiency of the QCM}
\noindent In this section, we analyze the efficiency of the QCM while discussing BB84 like QKD protocol. To do this, let us start in the following way: Alice prepares her secret states $\ket{\phi}_A$ or $\ket{\phi'}_A$ and then sends it to Bob. Eve intercepts Alice's state in the midway, before reaching to Bob. She then applies a quantum cloning transformation to extract the information from the intercepted state. After applying the quantum cloning transformation on the intercepted state $\ket{\phi}_A$ or $\ket{\phi'}_A$, the possible output is represented by the density operator $\rho_E$ or $\rho_E'$, respectively. \\
We are now in a position to study the efficiency of the QCM and it can be achieved by calculating the Hilbert-Schmidt (HS) distance between the input (ideal) state, described by the density operator $\rho_{id}$ or $\rho_{id}'$ and the output state of the cloning machine, described by the density operator $\rho_E$ or $\rho_E'$. We have shown that the HS distance between $\rho_{id}$ ($\rho_{id}'$) and $\rho_E$ ($\rho_E'$) is upper bounded by the trace distance between $\rho_E$ and $\rho_E'$, by using the relationship between trace distance and the fidelity. Finally, we have analyzed the inequality between the HS distance and the trace distance to find the effect of the efficiency of the QCM on the successful key generation, i.e., $R_{lb}>0$. \\
The distance between the density matrices $\rho^{in}$ and $\rho^{out}$ can be calculated by trace distance $D(\rho^{in},\rho^{out})$, defined as 
\begin{align}
	D(\rho^{in},\rho^{out})=\frac{1}{2} \text{Tr}|\rho^{in}-\rho^{out}|=\frac{1}{2}||\rho^{in}-\rho^{out}||_1
\end{align}
where $||M||_1=\text{Tr}\sqrt{M^\dagger M}$ denotes the trace norm for an arbitrary operator $M$. In higher dimensional systems, trace distance might require diagonalization of density matrices, and computing the diagonalized matrix can be exponentially difficult, making trace distance a less preferred choice \cite{dononov_2000}. To overcome this difficulty, an alternative measure is the Hilbert-Schmidt (HS) distance \cite{witte_1999, ozawa_2000, jain_2025}, which can be defined as
\begin{align}
	D_{HS}(\rho,\sigma)=\text{Tr}[(\rho-\sigma)^2]=||\rho-\sigma||_2^2
\end{align}
where $\rho$ and $\sigma$ are two arbitrary quantum states. $||M||_2=\sqrt{\text{Tr}(M^\dagger M)}$ denotes the Frobenius norm which is easier to calculate both numerically and analytically. Furthermore, employing HS distance can be cost efficient as it can be efficiently computed on a quantum computer, thereby reducing the cost of the experiment \cite{cincio_2018}. It provides a direct interpretation as an information distance between quantum states \cite{li_2003}. Therefore, the efficiency of a QCM can be analyzed using the HS distance.

\subsection{Relation between the efficiency of the QCM and the secret key rate for a successful QKD protocol}
\noindent To establish the relation between the efficiency of the QCM and the generation of the secret key, we start with the relationship between trace distance $D(\rho_E,\rho_E')$ and fidelity $F(\rho_E,\rho_E')$, which is given by \cite{nielsen_2000_book}
\begin{align}
	D(\rho_E,\rho_E')^2\leq 1-F(\rho_E,\rho_E')^2
	\label{complementary_cond}
\end{align}
In 2019, Coles et. al. proposed a strong bound between the trace distance $D(\rho,\sigma)$ and the HS distance $D_{HS}(\rho,\sigma)$ between the two density matrices $\rho$ and $\sigma$ as \cite{coles_2019}
\begin{align}
	\frac{1}{2} D_{HS}(\rho,\sigma)\leq D(\rho,\sigma)^2
	\label{dhs_d_rel}
\end{align} 
Taking $\rho \equiv \rho_E$ and $\sigma \equiv \rho_E'$, the inequality (\ref{dhs_d_rel}) reduces to
\begin{align}
	D_{HS}(\rho_E,\rho_E')\leq 2 D(\rho_E,\rho_E')^2
	\label{dhs_d_rel_qcm}
\end{align} 
Using the triangular inequality of the distance measure, we get 
%Since $D_{HS}$ is a distance measure, it satisfies the triangular inequality between $\rho_{id}$, $\rho_E$ and $\rho_E'$, given by
\begin{align}
	&D_{HS}(\rho_E,\rho_E')\leq D_{HS}(\rho_E,\rho_{id})+D_{HS}(\rho_E',\rho_{id})\notag \\
	\implies &D_{HS}(\rho_E,\rho_E')-D_{HS}(\rho_E,\rho_{id})\leq D_{HS}(\rho_E',\rho_{id})
\end{align}
Since, $D_{HS}(\rho_E',\rho_{id})\geq 0$, so we impose the condition 
\begin{align}
	D_{HS}(\rho_E,\rho_{id})\leq  D_{HS}(\rho_E,\rho_E')
	\label{ineq_dhs}
\end{align}
Using (\ref{dhs_d_rel_qcm}) and (\ref{ineq_dhs}), we have
\begin{align}
	D_{HS}(\rho_E,\rho_{id})\leq 2 D(\rho_E,\rho_E')^2
	\label{dhs_d_rel_fin}
\end{align} 
Similarly, we get
\begin{align}
	D_{HS}(\rho_E',\rho_{id}')\leq 2 D(\rho_E,\rho_E')^2
	\label{dhs_d1_rel_fin}
\end{align} 
Equations (\ref{dhs_d_rel_fin}) and (\ref{dhs_d1_rel_fin}) are the required relationships between the HS distance between $\rho_E$ ($\rho_E'$) and $\rho_{id}$ ($\rho_{id}'$) and the trace distance between $\rho_E$ and $\rho_E'$.\\
We find from equation (\ref{delta_z_bound_R_lb}), that if $F(\rho_E,\rho_E')\in (0.8281,0.9922)$, then $0<R_{lb}<R$, i.e., the secret key can be formed between Alice and Bob. Then for a given value of $F(\rho_E,\rho_E')\in (0.8281,0.9922)$, we have $\delta_z\in(0,\delta_{z_1})$, where $\delta_{z_1}\in (0,0.305)$. Thus, for a given value of $F(\rho_E,\rho_E')\in (0.8281,0.9922)$, a range of $D(\rho_E,\rho_E')\in (0,0.56058)$ can be obtained by using the inequality given in (\ref{complementary_cond}). Hence, for a given value of $D(\rho_E,\rho_E')$, an upper bound of $D_{HS}(\rho_E,\rho_{id})$ and $D_{HS}(\rho_E',\rho_{id}')$ can be obtained. This implies that, for a given fidelity $F(\rho_E,\rho_E')$, we can estimate an upper bound on the efficiency of the QCM. This further suggest us that there is an upper bound of the efficiency of the QCM, beyond which QKD protocol may be aborted.  

%Thus, we have shown that there exist QCMs that may be used by the eavesdropper to extract information, which is required by the communicating parties to generate the secret key, without revealing her presence in the QKD protocol.

%	can use a QCM depending upon the upper bound of the efficiency of QCM required for $R_{lb}>0$.
%	Using this, let us assume that $2D(\rho_E,\rho_E')^2=D_1(\rho_E,\rho_E')$, where $D_1(\rho_E,\rho_E')\in (0,0.6285)$. Now, for a given $D_1(\rho_E,\rho_E')$, relation (\ref{dhs_d_rel_fin}) reduces to the
%	\begin{align}
	%		D_{HS}(\rho_E,\rho_{id})\leq D_2(\rho_E,\rho_E')
	%	\end{align}
%	where, $D_2(\rho_E,\rho_E')\in (0,0.6285)$.\\
%	
%	Similar results can be obtained for $D_{HS}(\rho_{id'},\rho_E')$.

\subsection{Analysis of the efficiency of WZ QCM and modified BH QCM and its effect on successful key generation}
\noindent In the previous section, we have established the relationship between the HS distance and the trace distance, which is given by the inequality (\ref{dhs_d_rel_fin}-\ref{dhs_d1_rel_fin}). In this section, we are interested in analyzing the efficiency of two particular QCMs, namely, WZ QCM and modified BH QCM with respect to the successful BB84 like QKD protocol.
%the fidelity $F(\rho_E,\rho_E')$ and  via the trace distance between $\rho_E$ and $\rho_E'$. We are interested in finding out the effect of the fidelity and the efficiency of the cloning machine that maybe used by the Eavesdropper to extract information from the intercepted state in a successful QKD scheme. 
\subsubsection{Efficiency of WZ QCM in successful QKD protocol}
\noindent The efficiency of WZ QCM for $R_{lb}>0$ can be analyzed by the Table \ref{table_wz_qcm} given below.
\begin{table}[H]
	\centering
	\small
	\setlength{\tabcolsep}{4pt}   % horizontal spacing
	\renewcommand{\arraystretch}{1.1} % vertical spacing
		\begin{tabular}{|c|c|c|c|}
			\hline
			\textbf{$\alpha^2$} & \textbf{$F_{WZ}(\rho_E,\rho_E')$} & \textbf{$D(\rho_E,\rho_E')^2$} & \textbf{$D_{HS}^{WZ}(\rho_E,\rho_{id})$} \\ \hline
			0.293 & 0.8286 & [0,0.3134) & [0,0.6268) \\ \hline
			0.30 & 0.84 & [0,0.2944) & [0,0.5888) \\ \hline
			0.35 & 0.91 & [0,0.1719) & [0,0.3438) \\ \hline
			0.40 & 0.96 & [0,0.0784) & [0,0.1568) \\ \hline
			0.45 & 0.99 & [0,0.0199) & [0,0.0398) \\ \hline
			0.456 & 0.9922 & [0,0.0154) & [0,0.0311) \\ \hline
		\end{tabular}%
	%}
	\caption{Analysis of the efficiency of the WZ QCM in Alice's secret state parameter $\alpha^2$ and the HS distance between the input and the output mode of the cloning machine, denoted by $D_{HS}(\rho_{id},\rho_E)$.}
	\label{table_wz_qcm}
\end{table}
\noindent It can be clearly observed from Table \ref{table_wz_qcm} that as the fidelity $F(\rho_E,\rho_E')$ increases from 0.8286 to 0.9922, the upper bound of HS distance between $\rho_{id}~(\rho_{id}')$ and $\rho_E~(\rho_E')$ decreases rapidly. This implies that if the eavesdropper uses the WZ QCM to clone the input state $\ket{\phi}_A$ or $\ket{\phi'}_A$, then we find that the WZ QCM acts efficiently for a larger value of Alice's state parameter $\alpha^2$. In this case, Eve manages to remain hidden in the QKD process despite generating the secret key,.

\subsubsection{Efficiency of modified BH QCM in successful QKD protocol}
% \usepackage{multirow}
% \usepackage{graphicx}
%\begin{table}[H]
%	\resizebox{\columnwidth}{!}{%
	\begin{table}[H]
		\centering
		\small
		\setlength{\tabcolsep}{4pt}   % horizontal spacing
		\renewcommand{\arraystretch}{1.1} % vertical spacing
		\begin{tabular}{|c|c|c|c|c|}
			\hline
			\textbf{$\xi$} & \textbf{$\alpha^2$} & \textbf{$F_{{BH}}(\rho_E,\rho_E')$} & \textbf{$D(\rho_E,\rho_E')^2$} & \textbf{$D_{HS}^{{BH}}(\rho_{id},\rho_E)$}\\ \hline
			\multirow{5}{*}{0.1} & 0.241 & 0.8283 & [0,0.3139) & [0,0.6279) \\ \cline{2-5} 
			& 0.30 & 0.8976 & [0,0.1943) & [0,0.3886) \\ \cline{2-5} 
			& 0.35 & 0.9424 & [0,0.1118) & [0,0.2237) \\ \cline{2-5} 
			& 0.40 & 0.9744 & [0,0.0504) & [0,0.1009) \\ \cline{2-5} 
			& 0.445 & 0.9936 & [0,0.0154) & [0,0.0308) \\ \hline
			\multirow{7}{*}{0.2} & 0.155 & 0.8286 & [0,0.3134) & [0,0.6268) \\ \cline{2-5} 
			& 0.20 & 0.8704 & [0,0.2424) & [0,0.4848) \\ \cline{2-5} 
			& 0.25 & 0.9100 & [0,0.1719) & [0,0.3438) \\ \cline{2-5} 
			& 0.30 & 0.9424 & [0,0.1118) & [0,0.2237) \\ \cline{2-5} 
			& 0.35 & 0.9676 & [0,0.0637) & [0,0.1275) \\ \cline{2-5} 
			& 0.40 & 0.9856 & [0,0.0285) & [0,0.0571) \\ \cline{2-5} 
			& 0.426 & 0.9921 & [0,0.0157) & [0,0.0314) \\ \hline
			\multirow{9}{*}{0.3} & 0.001 & 0.8406 & [0,0.2933) & [0,0.5866) \\ \cline{2-5} 
			& 0.05 & 0.8704 & [0,0.2424) & [0,0.4848) \\ \cline{2-5} 
			& 0.10 & 0.8976 & [0,0.1943) & [0,0.3886) \\ \cline{2-5} 
			& 0.15 & 0.9216 & [0,0.1506) & [0,0.3013) \\ \cline{2-5} 
			& 0.20 & 0.9424 & [0,0.1118) & [0,0.2237) \\ \cline{2-5} 
			& 0.25 & 0.9600 & [0,0.0784) & [0,0.1568) \\ \cline{2-5} 
			& 0.30 & 0.9744 & [0,0.0505) & [0,0.1011) \\ \cline{2-5} 
			& 0.35 & 0.9856 & [0,0.0286) & [0,0.0572) \\ \cline{2-5} 
			& 0.39 & 0.9923 & [0,0.0154) & [0,0.0308) \\ \hline
			\multirow{7}{*}{0.4} & 0.001 & 0.9602 & [0,0.0781) & [0,0.1562) \\ \cline{2-5} 
			& 0.05 & 0.9676 & [0,0.0637) & [0,0.1275) \\ \cline{2-5} 
			& 0.10 & 0.9744 & [0,0.0505) & [0,0.1011) \\ \cline{2-5} 
			& 0.15 & 0.9804 & [0,0.0388) & [0,0.0776) \\ \cline{2-5} 
			& 0.20 & 0.9856 & [0,0.0286) & [0,0.0572) \\ \cline{2-5} 
			& 0.25 & 0.9900 & [0,0.0199) & [0,0.0398) \\ \cline{2-5} 
			& 0.28 & 0.9923 & [0,0.0154) & [0,0.0308) \\ \hline
			\multirow{2}{*}{0.455} & 0.001 & 0.9919 & [0,0.0161) & [0,0.0321) \\ \cline{2-5} 
			& 0.011 & 0.9923 & [0,0.0154) & [0,0.0308) \\ \hline
		\end{tabular}%
%	}
	\caption{Analysis of efficiency of the modified BH QCM based on Eve's cloning machine's parameter $\xi$, Alice's secret state parameter $\alpha^2$ and, the HS distance between the input state $\rho_{id}$ and the output state $\rho_E$ of the cloning machine.}
	\label{table_{BH}_qcm}
\end{table}
\noindent When Eve uses the modified BH QCM to extract information from the intercepted qubit, it can be noted that the fidelity $F(\rho_E,\rho_E')$ of the modified BH QCM not only depends on Alice's state parameter $\alpha^2$ but also on the cloning machine parameter $\xi$. Therefore, from Table \ref{table_{BH}_qcm} we can see that for a given value of $\alpha^2$, the upper bound of HS distance decreases, i.e., the efficiency of the cloning machine increases as $\xi$ increases. This means that for a given value of $\alpha^2$ and a larger value of $\xi$, Eve can copy the intercepted state in a better way. Therefore, though Eve can extract information using the QCM but its effect cannot be seen in the generation of secret key. Thus, Alice and Bob are able to generate the secret key as $R_{lb}>0$, despite Eve's intervention in the QKD protocol.
\section{Conclusion}
\noindent To summarize, we have analyzed the lower bound of key rate proposed by Woodhead \cite{woodhead_2013} for a variant of BB84 protocol. This lower bound does not assure the success of the protocol, i.e., successful key distribution between the communicating parties. This means that if the key rate is found to be negative, the protocol is aborted. To overcome this problem, we modified the lower bound given by Woodhead in such a way that the success of the protocol is assured. For a successful key distribution scheme, we find that for a given fidelity, $F(\rho_E,\rho_E')\in (0.8281,0.9922)$, there exists error rate $\delta_z\in (0,\delta_{z_1})$, such that $\delta_{z_1}\in (0,0.305)$. The modified lower bound depends only upon the overlapping between the density operators $\rho_E$ and $\rho_E'$, that is obtained by Eve after applying the cloning transformation on the intercepted state $\ket{\phi}_A$ and $\ket{\phi'}_A$ respectively, and it guaranteed a successful QKD scheme. In particular, we have studied two types of state dependent QCMs, namely, WZ QCM and modified BH QCM that may be used by the eavesdropper to extract the information from the intercepted state. The modified BH QCM can be constructed by setting the cloning machine parameters $\eta$ and $\xi$ as $\eta=0$ and $\xi\neq 0$. In both of these cases, we have shown that it is possible for Alice and Bob to distill a secret key despite the presence of the eavesdropper.	Moreover, we use the inequality between $F(\rho_E,\rho_E')$ and $D(\rho_E,\rho_E')$ to determine the range of $D(\rho_E,\rho_E')$, for a given value of $F(\rho_E,\rho_E')$. Since the Hilbert Schmidt distances $D_{HS}(\rho_{id},\rho_E)$ and $D_{HS}(\rho_{id}',\rho_E')$ represent the quality of the output of the cloning machine so we have estimated $D_{HS}(\rho_{id},\rho_E)$ and $D_{HS}(\rho_{id}',\rho_E')$ in terms of $D(\rho_E,\rho_E')$ and thereby discussed the effect of efficiency of the QCM on the generation of the secret key that is required for a successful key distribution protocol.
%For a larger value of Alice's state parameter $\alpha^2$, WZ QCM acts efficiently. In case of modified BH QCM, for a given value of $\alpha^2$, if the cloning machine parameter $\xi$ increases, the efficiency of the cloning machine increases. In both the cases, the eavesdropper can extract the information from the intercepted state, without revealing her presence in the QKD protocol. Thus, we have shown that there exist QCMs that the eavesdropper may use, and still generation of the secret key can be assured between the communicating parties with $R_{lb}>0$.\\
The use of asymmetric quantum cloning transformations in the proposed methodology is still unexplored, and we leave it as an open question how our results extend in this case.	
%Further, we analyze the symmetric WZ QCM. We find that the fidelity $F_{WZ}(\rho_E,\rho_E')$ is only dependent upon Alice's secret state parameter $\alpha^2$. As Alice increases the value of the secret state parameter $\alpha^2$, the fidelity $F(\rho_E,\rho_E')$ increases, correspondingly the range of error rate $\delta_z$ increases when Eve uses the WZ QCM. we observed that, Alice is restricted to choosing $\alpha^2\in (0.293,0.456)$ so that the secure key formation is ensured between Alice and Bob, even if the eavesdropper is present in the protocol. Next, we modify the BH QCM in such a way that eve's fidelity depends not only on Alice's secret state parameter $\alpha^2$, but also on the cloning machine parameter $\xi$. We find that for a given value of $\xi\in (0,0.455)$, there exist certain values of $\alpha^2\in (0,0.5)$ for which Eve manages to remain hidden in the key distribution process, and the key is distributed between the communicating parties successfully. We have shown that is possible for Alice and Bob to distill a secure key, in spite of the increasing interval of $\delta_z$.\\

\begin{center}
	****************
\end{center}

		\chapter{Controlled Quantum Secure Direct Communication Using a Quantum Cloning Machine}\label{ch4}
\vspace{-1.5cm}
\noindent\hrulefill

\noindent \emph{In a controlled quantum secure direct communication (controlled QSDC) protocol between three parties, the sender sends the encoded secured message to one of the two receivers, which can be decoded only when the other receiver agrees to cooperate. A lot of studies have been done on it using the three-qubit GHZ class of states, and only a few works have been done using the W class. In this chapter \;\footnote{This chapter is based on a published research paper "Quantum cloning transformation unlocks the potential of W class of states in a controlled quantum secure direct communication protocol, \emph{Physica Scripta} {\bf 100}, 035113 (2025)".}, we will introduce a controlled QSDC protocol exploiting a three-qubit W class of state shared between three parties, designated as sender, controller and receiver. In the proposed protocol, the shared state parameters and the secret are linked in such a way that it is very difficult to separate them. We will show that the shared state parameters and the secret can be separated if the receiver uses a QCM and thus can retrieve the secret. We find that the proposed protocol is probabilistic in nature, and therefore, we establish the relation between the success probability of the protocol and the efficiency of the QCM. Further, we have shown that the efficiency of the QCM can be enhanced when the shared state parameters are used as the parameters of the QCM. Moreover, we derived the linkage between the probability of success of the protocol and the amount of entanglement in the shared W class of state and found that even a less entangled W class of state can also play a vital role in the proposed scheme.}

\section{Introduction}
\noindent In a QSDC protocol, a sender distributes the secret message among all the participants, and each participant plays an equal and important role in the successful completion of the protocol. This ensures that if there is a dishonest member in the group, he may not be able to extract the secret without the cooperation of other participants. Here, we may emphasis on the fact that the QSDC protocol is different from the secret sharing protocol. In a QSDC protocol, the secret message can be transmitted directly to the receiver over the quantum channel without any requirement of a key, whereas, in a secret sharing scheme, the secret is divided into multiple pieces, known as shares, which are distributed among different participants, in such a way that the cooperation of these participants is required in order to obtain the secret. Thus, a secret sharing scheme requires storage and reconstruction of information, instead of direct communication \cite{hillery_1999}.\\
In this chapter, we will be focusing upon a new QSDC protocol, in particular, a controlled QSDC protocol, in which the secret is transmitted to the receiver in a controller's presence. In order to obtain the secret, it is important for the receiver and the controller to agree to cooperate with each other. This makes use of some of the most powerful tools of quantum mechanics \cite{ballentine_2014}, such as quantum entanglement \cite{horodecki_2009} and quantum teleportation \cite{benett_1995}. 
In addition to this, quantum cloning \cite{adhikari_thesis} plays a vital role in quantum cryptography, as perfect copies of an arbitrary state cannot be made and therefore, one cannot distribute a quantum secret to two or more parties simultaneously \cite{wootters_1982}. Therefore, in a controlled QSDC scheme, the no-cloning theorem serves as a fundamental constraint.\\
In this chapter, we propose a controlled QSDC scheme involving three parties, a sender, a controller, and a receiver. For such a scheme, at least a three-qubit state shared among the communicating parties is required. The three-qubit states are classified as two types namely, the GHZ class of states and the W class of states. Our work focuses on the W-class of states and explore their pairwise entanglement property within a controlled QSDC protocol. W states are considered more robust than GHZ class of states \cite{chen_2008} in the sense that W states preserve the entanglement, even when single-particle measurements are performed. This feature makes them suitable candidates for quantum communications tasks \cite{jian_2007}. The main motivations behind this study are as follows:
\begin{enumerate}
	\item[(i)] Because of the robustness characteristics of W class of states in terms of particle loss \cite{vijayan_2020}, we consider W class of states to study its effect in controlled QSDC protocol.
	\item[(ii)]  Unlike conventional cryptographic protocols that rely on key generation and distribution, the proposed scheme does not require the establishment of a prior key. The security of information is assured by the entanglement structure of the shared state and the control mechanism \cite{ying_2024}.
\end{enumerate}
Therefore, our aim is to investigate the influence of the degree of entanglement present in W-class of states on success probability of the proposed controlled QSDC scheme. This analysis provides insights into the relationship between entanglement strength and reliable communication.

\section{Proposed Symmetric Quantum Cloning Machine} \label{analysis_qsdc_qcm}
\noindent In this section, we propose a transformation for symmetric QCM, based on Buzek-Hillery QCM discussed in chapter \ref{ch1}. The proposed cloning transformation will be used in the QSDC protocol at the later stage. Let us recall the Buzek-Hillery cloning transformation (\ref{buzek_hillery_qcm}) and considering the two parameters $p,q\in\mathbb{C}$, we replace the ancilla states $\ket{Y_0}_x$ and $\ket{Y_1}_x$ by $p\ket{Q_0}_x$ and $q\ket{Q_1}_x$, respectively. Therefore, after this modification in Buzek-Hillery cloning transformation, the transformation (\ref{buzek_hillery_qcm}) reduces to 
\begin{equation}
	\begin{split}
		\ket{0}_a\ket{0}_b\ket{Q}_x\longrightarrow (\ket{0}_a\ket{0}_b+p[\ket{0}_a\ket{1}_b+\ket{1}_a\ket{0}_b])\ket{Q_0}_x\\
		\ket{1}_a\ket{0}_b\ket{Q}_x\longrightarrow (\ket{1}_a\ket{1}_b+q[\ket{0}_a\ket{1}_b+\ket{1}_a\ket{0}_b])\ket{Q_1}_x
	\end{split}
	\label{qcm_gen}
\end{equation}
where $\ket{.}_a$ denotes the original mode, $\ket{.}_b$ denotes the blank state mode and $\ket{.}_x$ denotes the copying machine state vector.\\ 
The unitarity condition of the transformation (\ref{qcm_gen}) yields
\begin{equation}
	\begin{split}
		_x\braket{Q_0}{Q_0}_x&=\frac{1}{1+2\modsq{p}}\\
		_x\braket{Q_1}{Q_1}_x&=\frac{1}{1+2\modsq{q}}\\
		_x\braket{Q_0}{Q_1}_x&=0
		\label{unitarity_qcm_gen}
	\end{split}
\end{equation}
%To begin with, we will consider a general single-qubit state, denoted by $\ket{\chi}^{in}$, which serves as the input state which is to be cloned. Now, $\ket{\chi}^{in}$ represents the input state and is given as 
%\begin{eqnarray}
%\ket{\chi}^{in}=x\ket{0}+y\ket{1},~~\modsq{x}+\modsq{y}=1
%\end{eqnarray}
%To perform the cloning of the input state, we introduce the following quantum cloning transformation:
%\begin{equation}
%\begin{split}
%	U\ket{0}_{a}\ket{0}_{b}\ket{Q}_{c}=\big(\ket{00}_{ab}+p(\ket{01}_{ab}+\ket{10}_{ab})\big)\ket{Q_0}_{c}\\
%	U\ket{1}_{a}\ket{0}_{b}\ket{Q}_{c}=\big(\ket{11}_{ab}+q(\ket{01}_{ab}+\ket{10}_{ab})\big)\ket{Q_1}_{c}
%	\label{qcm_gen}
%\end{split}
%\end{equation}
%where $p,q\in \mathbb{C}$. Here $\ket{0}_{a}$ represents the input qubit, $\ket{0}_{b}$ denotes the blank qubit, and $\ket{Q}_{c}$ represents initial state of the cloning machine. The transformed states $\ket{Q_0}_{c}$ and $\ket{Q_1}_c$ are corresponding to the respective input basis states. $U$ denotes an unitary operator. $\ket{Q_0}_{c}$ and $\ket{Q_1}_{c}$ represents the cloning machine state vector at the output respectively.\\
%Consider the following assumption 
Let us now consider an arbitrary quantum state, which is to be copied, is given by
\begin{align}
	\ket{\chi}_a^{in}=x\ket{0}_a+y\ket{1}_a
\end{align}
The pure state $\ket{\chi}^{in}_a$ can be expressed in terms of the density operator as
\begin{eqnarray}
	\rho^{in}_a=\modsq{x}\ket{0}_a\bra{0}+xy^*\ket{0}_a\bra{1}+yx^*\ket{1}_a\bra{0}+\modsq{y}\ket{1}_a\bra{1}
\end{eqnarray}
When the cloning transformation (\ref{qcm_gen}) acts on $\ket{\chi}^{in}_a$, we get
\begin{eqnarray}
	\begin{split}
		(x\ket{0}_a+y\ket{1}_a)\ket{0}_b\ket{Q}_x	=&x\ket{00}_{ab}\ket{Q_0}_x+xp(\ket{01}_{ab}+\ket{10}_{ab})\ket{Q_0}_x+\\
		&y\ket{11}_{ab}\ket{Q_1}_x+yq(\ket{01}_{ab}+\ket{10}_{ab})\ket{Q_1}_x
	\end{split}
	\label{trans_gen}
\end{eqnarray}
The reduced density operator $\rho_{ab}^{out}$ at the output, which is obtained after tracing out the machine state vectors, is given as
\begin{eqnarray}
	\begin{split}
		\rho_{ab}^{out}=&\modsq{x}\big[\ket{00}_{ab}\bra{00}_x+\sqrt{2}p^*\ket{00}_ab\bra{\psi^+}+\sqrt{2}p\ket{\psi^+}_{ab}\bra{00}+2\modsq{p}\ket{\psi^+}_{ab}\bra{\psi^+} \big]\braket{Q_0}{Q_0}_x+\\
		&\modsq{y}\big[\ket{11}_{ab}\bra{11}_x+\sqrt{2}q^*\ket{11}_ab\bra{\psi^+}+\sqrt{2}q\ket{\psi^+}_{ab}\bra{11}+2\modsq{q}\ket{\psi^+}_{ab}\bra{\psi^+} \big]\braket{Q_0}{Q_0}_x
	\end{split}
	\label{trace_q_gen}
\end{eqnarray}
where $\ket{\psi^+}=\frac{\ket{01}+\ket{10}}{\sqrt{2}}$.\\
The reduced density operator $\rho_a^{out}$ corresponding to the original mode $a$ is given as
\begin{eqnarray}
	\begin{split}
		\rho_{a}^{out}=\text{Tr}_b(\rho_{ab}^{out})=& 
		%\modsq{x}\ket{0}\bra{0}\braket{Q_0}{Q_0}+2\modsq{x}\modsq{p}(\ket{0}\bra{0}+\ket{1}\bra{1})\braket{Q_0}{Q_0}+\\
		%&\modsq{y}\ket{1}\bra{1}\braket{Q_1}{Q_1}+2\modsq{y}\modsq{q}(\ket{0}\bra{0}+\ket{1}\bra{1})\braket{Q_1}{Q_1}\\
		\modsq{x}\big[(1+\modsq{p})\ket{0}_a\bra{0}+p^*\ket{0}_a\bra{1}+p\ket{1}_a\bra{0}+\modsq{p}\ket{1}_a\bra{1}\big]_x\braket{Q_0}{Q_0}_x+\\
		&\modsq{y}\big[(1+\modsq{q})\ket{0}_a\bra{0}+q^*\ket{1}_a\bra{0}+q\ket{0}_a\bra{1}+\modsq{q}\ket{0}_a\bra{0}\big]_x\braket{Q_1}{Q_1}_x
	\end{split}
	\label{trace_c2_gen}
\end{eqnarray}
In a similar manner, the reduced density operator $\rho_b^{out}$ describing the  copy mode $b$ is given by
\begin{eqnarray}
	\begin{split}
		\rho_{b}^{out}=\text{Tr}_a(\rho_{ab}^{out})=&
		% \modsq{x}\ket{0}\bra{0}\braket{Q_0}{Q_0}+2\modsq{x}\modsq{p}(\ket{1}\bra{1}+\ket{0}\bra{0})\braket{Q_0}{Q_0}+\\
		%&\modsq{y}\ket{1}\bra{1}\braket{Q_1}{Q_1}+2\modsq{y}\modsq{q}(\ket{1}\bra{1}+\ket{0}\bra{0})\braket{Q_1}{Q_1}\\
		\modsq{x}\big[(1+\modsq{p})\ket{0}_b\bra{0}+p^*\ket{0}_b\bra{1}+p\ket{1}_b\bra{0}+\modsq{p}\ket{1}_b\bra{1}\big]_x\braket{Q_0}{Q_0}_x+\\
		&\modsq{y}\big[(1+\modsq{q})\ket{0}_b\bra{0}+q^*\ket{1}_b\bra{0}+q\ket{0}_b\bra{1}+\modsq{q}\ket{0}_b\bra{0}\big]_x\braket{Q_1}{Q_1}_x
	\end{split}
	\label{trace_c1_gen}
\end{eqnarray}
Since $\rho_{a}^{out}=\rho_{b}^{out}$, so we can say that the proposed QCM is symmetric in nature. Now our task is to see how good is the proposed QCM with respect to the quality of the copy. To do so, we would like to find how much the output mode differ from the input mode. Thus, we analyze the efficiency of the prescribed QCM, using the Hilbert-Schmidt (HS) distance \cite{witte_1999}. If $D_a^{(n)}(D_b^{(n)})$ denote the HS distance between the input state described by the density operator $\rho^{in}_a$ and the output states described by the density operator $\rho^{out}_a(\rho^{out}_b)$, then it is given by
\begin{equation}
\begin{scriptsize}
D_a^{(n)}=D_b^{(n)}=2\bigg[\modsq{x}-\modsq{x}\frac{1+\modsq{p}}{1+2\modsq{p}}-\frac{\modsq{y}\modsq{q}}{1+2\modsq{q}}\bigg]^2+2\bigg[xy^*-\frac{\modsq{x}p^*}{1+2\modsq{p}}-\frac{\modsq{y}q}{1+2\modsq{q}}\bigg]^2
\end{scriptsize}
\label{d_a_gen}
\end{equation}
From (\ref{d_a_gen}), we find that for any value of $\modsq{p}$ and $\modsq{q}$, the HS distance $D_a^{(n)}$ becomes a function of the input state parameters $x$ and $y$. Thus, the proposed cloning transformation may be considered as state-dependent QCM. For state-dependent cloning transformation, it would be better to consider the average HS distance to determine the efficiency of the cloning transformation \cite{kumar_2020}. Therefore, the average HS distance between the input and output states described by the density operators $\rho_a^{in}$ and $\rho_a^{out}$, respectively, is represented by $\overline{D_a^{(n)}}$ and is given by
\begin{align}
	\begin{split}
		\overline{D_a^{(n)}}=&\int_{0}^{1} D_a^{(n)} \text{d}\modsq{x}\\
		=&\frac{2}{3}\bigg(\frac{\modsq{p}+|p|^4}{(1+2\modsq{p})^2}+\frac{\modsq{q}+|q|^4}{(1+2\modsq{q})^2}+\frac{\text{Re}(pq)-\modsq{p}\modsq{q}}{(1+2\modsq{p})(1+2\modsq{q})}\bigg)-\\
		&\frac{\pi}{4}\bigg(\frac{\text{Re}(p)}{(1+2\modsq{p})}+\frac{\text{Re}(q)}{(1+2\modsq{q})}\bigg)+\frac{1}{3}
	\end{split}
	\label{avhsdis}
\end{align}
%To find the efficiency of the proposed cloning transformation (\ref{qcm_gen}), we need to calculate the average HS distance. To do this, let us substitute (\ref{d_a_gen}) in (\ref{d_a_bar_gen}), we get
%\begin{align}
%\begin{split}
%	\overline{D_a^{(n)}}=&\int_{0}^{1}2|x|^4\left(\frac{2|q|^4}{(1+2\modsq{q})^2}+\frac{2|p|^4}{(1+2\modsq{p})^2}-1\right)+2\modsq{x}\left(1-\frac{4|q|^4}{(1+2\modsq{q})^2}\right)+\frac{4|q|^4}{(1+2\modsq{q})^2} \text{d}\modsq{x}\\
%	%=&\left[4\modsq{x}\left(\frac{2|q|^4}{(1+\modsq{q})^2}+\frac{2|p|^4}{(1+\modsq{p})^2}-1\right)+2\left(1-\frac{4|q|^4}{(1+\modsq{q})^2}\right)\right]_0^1\\
%	=&\frac{4}{3}\bigg[\frac{|q|^4}{(1+2\modsq{q})^2}+\frac{|p|^4}{(1+2\modsq{p})^2}\bigg]+\frac{1}{3}
%\end{split}
%\label{avhsdis}
%\end{align}
In the following section, we will discuss how the proposed quantum cloning transformation can play an important role in retrieving the secret in the controlled QSDC protocol.
%We are now in a position to analyze the efficiency of the introduced quantum cloning transformation. We observe that the first term of (\ref{avhsdis}) is always non-negative and thus we arrive at the inequality $\overline{D_a^{(n)}}\geq \frac{1}{3}$. The minimum value of $\overline{D_a^{(n)}}$ is achieved only when $\modsq{p}=\modsq{q}=0$ and in such a case, the proposed cloning transformation reduces to the Wootters-Zurek quantum cloning transformation \cite{wootters_1982}. Therefore, we may say that the prescribed quantum cloning transformation may not be an efficient quantum cloning transformation. Although, the constructed quantum cloning transformation is not efficient, but in the following section, we will discuss how it can play an important role in retrieving the secret in the controlled QSDC protocol.  }

\section{Proposed controlled QSDC protocol}
\noindent In this section, we present a controlled QSDC protocol based on W-class of state shared among three distant parties, namely Alice (A), Bob (B), and Charlie (C). 
While the W-class of states are known to be of limited use in quantum teleportation protocols \cite{agarwal_2006, joo_2003}, we demonstrate that it can still serve as a good candidate for QSDC protocols. Furthermore, in the proposed controlled QSDC protocol, we make use of the constructed symmetric QCM to retrieve the sender's message. The protocol can be systematically outlined in the subsection below.

\subsection{Construction of the composite system involving the single qubit in which the secret is encoded and the shared three-qubit state}
\noindent Let us assume that Alice acts as the sender, Charlie as the intended receiver, and Bob acts as the mediator. The objective of the protocol is to send the secret message from Alice to Charlie, with the assistance of Bob.\\
To initiate the protocol, the secret information is encoded into a single-qubit state prepared by Alice, which may be given as
\begin{eqnarray}
	\ket{\phi}_{A'}=a\ket{0}_{A'}+b\ket{1}_{A'},~~\modsq{a}+\modsq{b}=1
	\label{alice_secret_new}
\end{eqnarray}
The prepared state is meant for Charlie, who will be able to extract information from it only when Bob agrees to help him. It is important to note here that Bob will be able to help Charlie in retrieving the secret only when Alice shares some partial information about the secret with him.\\
To start the transmission of the encoded message, let us assume that Alice prepares a three-qubit W-class of states which is denoted by $\ket{W}_{ABC}$ and can be expressed in the form
\begin{align}
	\ket{W}_{ABC}= \alpha \ket{001}_{ABC} +\beta \ket{010}_{ABC}+ \gamma \ket{100}_{ABC},~~\modsq{\alpha}+\modsq{\beta}+\modsq{\gamma}=1
	\label{wclass}
\end{align}
The first qubit is in Alice's possession, while the second and third qubit are distributed to Bob and Charlie, respectively. Here we assume that the noise does not come into effect while distributing the qubits. Moreover, we also assume that the state parameters $\alpha,\beta$ and $\gamma$ are only known to Alice and Charlie. We will understand the utility of this assumption in the later section.\\
Since Alice wishes to communicate the secret $\ket{\phi}_{A'}$ to Charlie via Bob using the shared W class of state $\ket{W}_{ABC}$, so she constructs a composite system by attaching the secret state $\ket{\phi}_{A'}$ to the shared state $\ket{W}_{ABC}$. Therefore, a four-qubit composite system $\ket{\psi}_{A'ABC}$, which can be expressed as
\begin{align}
\ket{\psi}_{A'ABC}=&\ket{\phi}_{A '}\otimes \ket{W}_{ABC} \notag\\
=&a\alpha \ket{0001}_{A'ABC}+a\beta \ket{0010}_{A'ABC} +a\gamma \ket{0100}_{A'ABC}+b\alpha \ket{1001}_{A'ABC}+\notag\\
&b\beta \ket{1010}_{A'ABC}+b\gamma \ket{1100}_{A'ABC}
	\label{composite_new}	
\end{align}
%where $\ket{\phi^{\pm}}=\frac{1}{\sqrt{2}}(\ket{00}\pm \ket{11})$ and $\ket{\psi^{\pm}}=\frac{1}{\sqrt{2}}(\ket{01}-\ket{10})$ denotes the two-qubit Bell states.
In the four-qubit composite system $\ket{\psi}_{A'ABC}$, Alice possesses the first two qubits, denoted by $A$ and $A'$ and Bob and Charlie have the third and fourth qubits, respectively. 

\subsection{Bell state measurement performed by Alice}
\noindent In the second step of the proposed controlled QSDC protocol, we express the first two qubits of $\ket{\psi}_{A'ABC}$ given in (\ref{composite_new}) in the Bell basis as
\begin{align}
	\begin{split}
		\ket{\psi}_{A'ABC}=\frac{1}{\sqrt{2}}\bigg(&\ket{\phi^+}_{A'A}[\ket{0}_B (a\alpha\ket{1}_C+ b\gamma\ket{0}_C)+a\beta \ket{1}_B \ket{0}_C]+\\
		&\ket{\phi^-}_{A'A}[\ket{0}_B (a\alpha\ket{1}_C- b\gamma\ket{0}_C)+a\beta \ket{1}_B \ket{0}_C]
		+\\
		&\ket{\psi^+}_{A'A}[\ket{0}_B (a\gamma\ket{0}_C+b\alpha\ket{1}_C)+b\beta\ket{1}_B \ket{0}_C]+\\
		&\ket{\psi^-}_{A'A}[\ket{0}_B (a\gamma\ket{0}_C- b\alpha\ket{1}_C)-b\beta \ket{1}_B \ket{0}_C]\bigg)
	\end{split}
	\label{composite_new1}
\end{align}
Then Alice performs a two-qubit Bell state measurement on the qubits possessed by her. As a consequence of Alice's Bell state measurement, the four-qubit state reduces to a two-qubit entangled state shared between Bob and Charlie. It may be noted here that, at this stage, neither Bob nor Charlie, can alone retrieve Alice's secret. Thus, it becomes important for them to cooperate with each other. Once Bob and Charlie agree to collaborate, Alice shares her two-qubit measurement outcome  with Bob by using two classical bits. The state shared by Bob and Charlie after Alice's measurement and the classical correspondence between Alice and Bob is summarized in Table \ref{table_alice measurement result_new}.
\begin{table*}[ht]
	\centering
	\resizebox{\textwidth}{!}{%
		\renewcommand{\arraystretch}{1.5}
		\begin{tabular}{|c|c|c|}
			\hline
			\begin{tabular}[c]{@{}c@{}}Alice's Bell state \\ measurement outcome\end{tabular} & \begin{tabular}[c]{@{}c@{}}Two-qubit entangled state \\ between Bob and Charlie\end{tabular} & \begin{tabular}[c]{@{}c@{}}Alice communicates with \\ Bob by sending two C-bits\end{tabular} \\ \hline
			$\ket{\phi^+}_{A'A}$ & $a\alpha\ket{01}_{BC}+a\beta\ket{10}_{BC}+b\gamma\ket{00}_{BC}$ & $0_A0_A$ \\
			\hline
			$\ket{\phi^-}_{A'A}$ & $a\alpha\ket{01}_{BC}+a\beta\ket{10}_{BC}-b\gamma\ket{00}_{BC}$ & $1_A1_A$ \\
			\hline
			$\ket{\psi^+}_{A'A}$ & $a\gamma\ket{00}_{BC}+b\alpha\ket{01}_{BC}+b\beta\ket{10}_{BC}$ & $0_A1_A$ \\
			\hline
			$\ket{\psi^-}_{A'A}$ & $a\gamma\ket{00}_{BC}-b\alpha\ket{01}_{BC}-b\beta\ket{10}_{BC}$ & $1_A0_A$
			\\
			\hline
		\end{tabular}%
	}
	\caption{Alice performs a two-qubit Bell state measurement on the composite system (\ref{composite_new1}). The measurement outcome is described in column 1. As a result of the measurement, Bob and Charlie share a two-qubit state given in column 2. Alice also sends two classical bits (C-bits) to Bob, describing her measurement outcome.} 
	\label{table_alice measurement result_new}
\end{table*}
\subsection{Single qubit measurement performed by Bob}\label{single qubit_bob_qsdc}
\noindent Based on Alice's two-qubit Bell state measurement, the resulting state shared between Bob and Charlie can be accordingly written as follows
\begin{eqnarray}
	\ket{\psi_{1}}_{BC}= \ket{0}_B (a\alpha\ket{1}_C+ b\gamma\ket{0}_C)+a\beta \ket{1}_B \ket{0}_C \label{bc_shared_phip_new}\\
	\ket{\psi_{2}}_{BC}= \ket{0}_B (a\alpha\ket{1}_C- b\gamma\ket{0}_C)+a\beta \ket{1}_B \ket{0}_C\label{bc_shared_phim_new}\\
	\ket{\psi_{3}}_{BC}= \ket{0}_B (a\gamma\ket{0}_C+b\alpha\ket{1}_C)+b\beta\ket{1}_B \ket{0}_C\label{bc_shared_psip_new}\\
	\ket{\psi_{4}}_{BC}= \ket{0}_B (a\gamma\ket{0}_C- b\alpha\ket{1}_C)-b\beta \ket{1}_B \ket{0}_C\label{bc_shared_psim_new}
\end{eqnarray}
Since Alice communicates her Bell state measurement result to Bob, he now proceeds to perform a single-qubit measurement on any one of the shared states (\ref{bc_shared_phip_new})-(\ref{bc_shared_psim_new}). As a result of the single-qubit measurement performed by Bob, two possible scenarios may arise:\\
\textbf{Case-I:} If Bob's measurement gives the outcome $\ket{1}_B$, then the protocol is considered to be unsuccessful and thus is aborted, and restarted again.\\
\textbf{Case-II:} If Bob's measurement gives the outcome $\ket{0}_B$, then the protocol may succeed and proceeds as described below. Corresponding to Alice's Bell state measurement outcome, Bob perform single qubit measurement on his qubit and as a result the state collapses at Charlie's site. Bob then informs Charlie about his single qubit measurement outcome by sending two classical bits, chosen from the set $\{00,01,10,11\}$. At this stage also, one may find that Charlie is unable to retrieve the secret sent by Alice unless $\alpha=\beta=\gamma=\frac{1}{\sqrt{3}}$. The outcomes of Bob's single qubit measurement and the corresponding collapsed states at Charlie's end are summarized in Table \ref{table_bob and charlie shared_new}. 
\begin{table*}[h]
	\centering
	{\fontsize{4}{5}\selectfont
		\resizebox{\columnwidth}{!}{%
			\begin{tabular}{|c|c|c|}
				\hline
				\begin{tabular}[c]{@{}c@{}}Two-qubit shared state\\ between Bob and Charlie\end{tabular} 
				& \begin{tabular}[c]{@{}c@{}}Bob's single-qubit\\ measurement outcome\end{tabular} 
				& \begin{tabular}[c]{@{}c@{}}Single-qubit state\\ collapsed at Charlie's end\end{tabular} \\
				\hline 
				\multirow{2}{*}{$\ket{0}_B (a\alpha\ket{1}_C + b\gamma\ket{0}_C) + a\beta \ket{1}_B \ket{0}_C$} 
				& $\ket{0}_B$ & $a\alpha\ket{1}_C + b\gamma\ket{0}_C$ \\ \cline{2-3}
				& $\ket{1}_B$ & $\ket{0}_C$ \\ 
				\hline
				\multirow{2}{*}{$\ket{0}_B (a\alpha\ket{1}_C - b\gamma\ket{0}_C) + a\beta \ket{1}_B \ket{0}_C$} 
				& $\ket{0}_B$ & $a\alpha\ket{1}_C - b\gamma\ket{0}_C$ \\ \cline{2-3}
				& $\ket{1}_B$ & $\ket{0}_C$ \\
				\hline 
				\multirow{2}{*}{$\ket{0}_B (a\gamma\ket{0}_C + b\alpha\ket{1}_C) + b\beta \ket{1}_B \ket{0}_C$} 
				& $\ket{0}_B$ & $a\gamma\ket{0}_C + b\alpha\ket{1}_C$ \\ \cline{2-3}
				& $\ket{1}_B$ & $\ket{0}_C$ \\
				\hline
				\multirow{2}{*}{$\ket{0}_B (a\gamma\ket{0}_C - b\alpha\ket{1}_C) - b\beta \ket{1}_B \ket{0}_C$} 
				& $\ket{0}_B$ & $a\gamma\ket{0}_C - b\alpha\ket{1}_C$ \\ \cline{2-3}
				& $\ket{1}_B$ & $\ket{0}_C$\\
				\hline 
	\end{tabular}}}
	\caption{Bob performs single-qubit measurement in computational basis, which acts on the shared two-qubit state obtained as a result of Alice's measurement. The outcomes of Bob's measurement and the state collapsed at Charlie's end are given in columns 2 and 3, respectively.}
	\label{table_bob and charlie shared_new}
\end{table*} 

\subsection{Charlie retrieves the secret using a QCM and performing Bell state measurement}
\noindent In the previous step, if the state parameters $\alpha$ and $\gamma$ are related in a way such that $\alpha \neq \gamma$, then we find that Charlie can still retrieve the secret by using a QCM. To show this, Charlie makes use of a QCM for the extraction of the secret from the single-qubit state that he possesses. Since the shared state parameters $\alpha$ and $\gamma$ are known to Charlie, so he uses them to design the quantum cloning transformation (\ref{qcm_gen}) in the following way \vspace*{-3mm}
\begin{equation} 
	\begin{split}		
		\ket{0}_a\ket{0}_b\ket{M}_x\longrightarrow \big(\ket{00}_{ab}+\alpha(\ket{01}_{ab}+\ket{10}_{ab})\big)\ket{M_0}_x\\		
		\ket{1}_a\ket{0}_b\ket{M}_x\longrightarrow \big(\ket{11}_{ab}+\gamma(\ket{01}_{ab}+\ket{10}_{ab})\big)\ket{M_1}_x
	\end{split}
	\label{qcm_new}
\end{equation} 
The unitarity of the transformation (\ref{qcm_new}) gives \vspace*{-3mm}
\begin{align}
	\begin{split}
		_x\braket{M_0}{M_0}_x&=\frac{1}{1+2\modsq{\alpha}} \\
		_x\braket{M_1}{M_1}_x&=\frac{1}{1+2\modsq{\gamma}} \\
		_x\braket{M_0}{M_1}_x&=0
		\label{unitarity_qcm_new}
	\end{split}
\end{align}
To move ahead of the protocol, let us suppose that Bob gets the measurement outcome $\ket{0}_B$, when he performs a single qubit measurement on the state $\ket{\psi_{1}}_{BC}$ given in (\ref{bc_shared_phip_new}). As a result, Charlie receives the state $a\alpha\ket{1}_C+b\gamma\ket{0}_C$ and then applies the QCM defined in (\ref{qcm_new}) on the received state. He then obtains the following transformed state
%\begin{widetext}
\begin{align}
		(a\alpha\ket{1}_C+b\gamma\ket{0}_C)\ket{0}_b\ket{M}_x \longrightarrow &\frac{1}{\sqrt{2}}\ket{\phi^+}_{Cb}(a\alpha \ket{M_1}_x+b\gamma\ket{M_0}_x)+\frac{1}{\sqrt{2}}\ket{\phi^-}_{Cb}(b\gamma\ket{M_0}_x-a\alpha\ket{M_1}_x)\notag\\
		&+\sqrt{2}\alpha\gamma\ket{\psi^+}_{Cb}(a\ket{M_1}_x+b\ket{M_0}_x)
\end{align}
%	\end{widetext}
Charlie then perform measurement in the Bell basis and perform single qubit unitary transformation i.e. Pauli operation to retrieve the secret, which was sent by Alice. The decoding scheme used by Charlie is given in the Table \ref{decoding_charlie}.
\begin{table}[H]
\centering
\begin{tabular}{|c|c|} 
	\hline
	\begin{tabular}[c]{@{}c@{}}Classical bits sent \\by Bob\end{tabular} & \begin{tabular}[c]{@{}c@{}}Applied single qubit\\unitary operation\end{tabular}  \\ 
	\hline
	00    &  $\sigma_x$ \\ 
	\hline
	11 &  $\sigma_z \sigma_x$    \\ 
	\hline
	01 & $I$     \\ 
	\hline
	10 & $\sigma_z$    \\
	\hline
\end{tabular}
\caption{Decoding scheme used by Charlie based on two classical bits he received from Bob.}
\label{decoding_charlie}
\end{table}\vspace*{-3mm}
\noindent In a similar fashion, after Bob's measurement, if Charlie received the state either in the form of $a\alpha\ket{1}_C- b\gamma\ket{0}_C$ or $a\gamma\ket{0}_C+ b\alpha\ket{1}_C$ or $a\gamma\ket{0}_C- b\alpha\ket{1}_C$, then the unitary operation that has to be applied on the cloned state to retrieve the secret message is given in the Table \ref{table_charlie qcm_new}. % Please add the following required packages to your document preamble:
\begin{table*}[ht]
		\renewcommand{\arraystretch}{2}
	\resizebox{\textwidth}{!}{%
	\begin{tabular}{|c|c|c|c|}
		\hline
		\begin{tabular}[c]{@{}c@{}}State obtained by Charlie after \\ Bob's single-qubit measurement\end{tabular} & \begin{tabular}[c]{@{}c@{}} State obtained by Charlie\\ after applying QCM\end{tabular} & \begin{tabular}[c]{@{}c@{}}The state obtained if the Bell state \\ measurement outcome is $\ket{\psi^+}$\end{tabular} & \begin{tabular}[c]{@{}c@{}}Unitary operation applied on the \\ state obtained depending upon the\\  two classical bits send by Bob\end{tabular} \\ \hline
		$a\alpha\ket{1}_C+b\gamma\ket{0}_C$ & \begin{tabular}[c]{@{}c@{}} ~~$\frac{1}{\sqrt{2}}\ket{\phi^+}(a\alpha \ket{M_1}+b\gamma\ket{M_0})+$~~\\ $\frac{1}{\sqrt{2}}\ket{\phi^-}(b\gamma\ket{M_0}-a\alpha\ket{M_1})+$\\ $\sqrt{2}\ket{\psi^+}\alpha\gamma (a\ket{M_1}+b\ket{M_0})$ \end{tabular} & $a\ket{M_1}+b\ket{M_0}$ & $\sigma_x$ \\ \hline
		$a\alpha\ket{1}_C- b\gamma\ket{0}_C$ & \begin{tabular}[c]{@{}c@{}}$\frac{1}{\sqrt{2}}\ket{\phi^+}(a\alpha \ket{M_1}-b\gamma\ket{M_0})-$\\ $\frac{1}{\sqrt{2}}\ket{\phi^-}(b\gamma\ket{M_0}+a\alpha\ket{M_1})+$\\ $\sqrt{2}\ket{\psi^+}\alpha\gamma (a\ket{M_1}-b\ket{M_0})$ \end{tabular} & $a\ket{M_1}-b\ket{M_0}$ & $\sigma_z\sigma_x$ \\ \hline
	$a\gamma\ket{0}_C+b\alpha\ket{1}_C$	& \begin{tabular}[c]{@{}c@{}}$\frac{1}{\sqrt{2}}\ket{\phi^+}(a\gamma \ket{M_0}+b\alpha\ket{M_1})+$\\$\frac{1}{\sqrt{2}}\ket{\phi^-}(a\gamma\ket{M_0}-b\alpha\ket{M_1})+$\\ $\sqrt{2}\ket{\psi^+}\alpha\gamma (a\ket{M_0}+b\ket{M_1})$\end{tabular} & $a\ket{M_0}+b\ket{M_1}$  & $I$ \\ \hline
	$a\gamma\ket{0}_C-b\alpha\ket{1}_C$	& \begin{tabular}[c]{@{}c@{}}$\frac{1}{\sqrt{2}}\ket{\phi^+}(a\gamma \ket{M_0}-b\alpha\ket{M_1})+$\\ $\frac{1}{\sqrt{2}}\ket{\phi^-}(a\gamma\ket{M_0}+b\alpha\ket{M_1})+$\\ $\sqrt{2}\ket{\psi^+}\alpha\gamma (a\ket{M_0}-b\ket{M_1})$\end{tabular} & $a\ket{M_0}-b\ket{M_1}$ & $\sigma_z$ \\ \hline
	\end{tabular}%
}
\caption{Charlie applies a QCM defined in (\ref{qcm_new}) on the single-qubit state he possesses. He then performs a two-qubit Bell state measurement on the state obtained in column 2, and if his measurement outcome is $\ket{\psi^+}$, he applies a unitary transformation according to the classical bits received from Bob.}
\label{table_charlie qcm_new}
\end{table*}

\noindent Equation (\ref{qcm_gen}) and (\ref{qcm_new}) are basically representing the same equations with $p=\alpha$ and $q=\gamma$, and thus the analysis on the efficiency of Charlie's QCM is similar to the efficiency of the QCM described in section \ref{analysis_qsdc_qcm}. Moreover, we can identify the two machine state vectors $\ket{M_0}_x$ and $\ket{M_1}_x$ at the output of the cloning transformation as $\ket{M_0}_x\equiv \ket{0}_x$ and $\ket{M_1}_x \equiv \ket{1}_x$ as $_x\braket{M_0}{M_1}_x=0$, which follows from (\ref{unitarity_qcm_new}).

\section{Analysis of the proposed controlled QSDC protocol with respect to its success probability}
\noindent In section \ref{single qubit_bob_qsdc}, we find some cases where we have to abort the controlled QSDC protocol in the midway. Thus, there is a possibility of failure of the proposed controlled QSDC protocol. Hence, we would like to analyze the probability of success of the proposed controlled QSDC protocol and also would like to investigate how the quality of the copying machine is related to the probability of success of the protocol.

\subsection{Probability of success of the controlled QSDC scheme}
\noindent In the proposed controlled QSDC protocol, we have studied that Bob and Charlie after agreeing to cooperate with each other, Charlie can decode Alice's secret using his constructed QCM. However, there are cases when either Bob or Charlie have to abort the protocol. Thus, it is enough to consider only the cases when the extraction of the secret is successful at Charlie's end and hence, we consider only those cases here, where the controlled QSDC scheme is successful. Therefore, the probability of success of the protocol is given by
\vspace*{-3mm}
\begin{eqnarray}
	\begin{split}
		P_s=&\sum_{\alpha_A} \bigg(P[\text{Two-qubit measurement outcome} ~\alpha_A]\times\\
		& P[\text{single-qubit measurement outcome} ~\ket{0}_B] \times \\ 
		&P[\text{two-qubit measurement outcome} ~\ket{\psi^+}_C]\bigg)
	\end{split}
	\label{ps_formula_ch3}
\end{eqnarray}
where $\alpha_A\in \{\ket{\phi^+}_A\bra{\phi^+},\ket{\phi^-}_A\bra{\phi^-},\ket{\psi^+}_A\bra{\psi^+},\ket{\psi^-}_A\bra{\psi^-}\}$. The probability of success for each $\alpha_A$ can be calculated as
\begin{align}
	P_s(\ket{\phi^+})=&\frac{\modsq{a\alpha}+\modsq{a\beta}+\modsq{b\gamma}}{2}\times \frac{\modsq{a\alpha}+\modsq{b\gamma}}{\modsq{a\alpha}+\modsq{a\beta}+\modsq{b\gamma}}\times \frac{2(\modsq{\alpha}\modsq{\gamma})}{\modsq{a\alpha}+\modsq{b\gamma}}=\modsq{\alpha}\modsq{\gamma}\label{ps_phi+}\\
	P_s(\ket{\phi^-})=&\frac{\modsq{a\alpha}+\modsq{a\beta}+\modsq{b\gamma}}{2}\times \frac{\modsq{a\alpha}+\modsq{b\gamma}}{\modsq{a\alpha}+\modsq{a\beta}+\modsq{b\gamma}}\times \frac{2(\modsq{\alpha}\modsq{\gamma})}{\modsq{a\alpha}+\modsq{b\gamma}}=\modsq{\alpha}\modsq{\gamma}\label{ps_phi-}\\
	P_s(\ket{\psi^+})=&\frac{\modsq{a\gamma}+\modsq{b\alpha}+\modsq{b\beta}}{2}\times \frac{\modsq{a\gamma}+\modsq{b\alpha}}{\modsq{a\gamma}+\modsq{b\alpha}+\modsq{b\beta}}\times \frac{2(\modsq{\alpha}\modsq{\gamma})}{\modsq{a\gamma}+\modsq{b\alpha}}=\modsq{\alpha}\modsq{\gamma}\label{ps_psi+}\\
	P_s(\ket{\psi^-})=&\frac{\modsq{a\gamma}+\modsq{b\alpha}+\modsq{b\beta}}{2}\times \frac{\modsq{a\gamma}+\modsq{b\alpha}}{\modsq{a\gamma}+\modsq{b\alpha}+\modsq{b\beta}}\times \frac{2(\modsq{\alpha}\modsq{\gamma})}{\modsq{a\gamma}+\modsq{b\alpha}}=\modsq{\alpha}\modsq{\gamma}\label{ps_psi-}
\end{align}
Using (\ref{ps_phi+})-(\ref{ps_psi-}) in (\ref{ps_formula_ch3}), we get\vspace*{-3mm}
\begin{align}
	P_s=4\modsq{\alpha}\modsq{\gamma}
	\label{probsucc_new}
	\end{align}
	
	\subsection{Linkage between the probability of success of the QSDC protocol and the quality of the QCM prescribed by Charlie}
\begin{figure}
	\centering
	\includegraphics[width=0.9\linewidth]{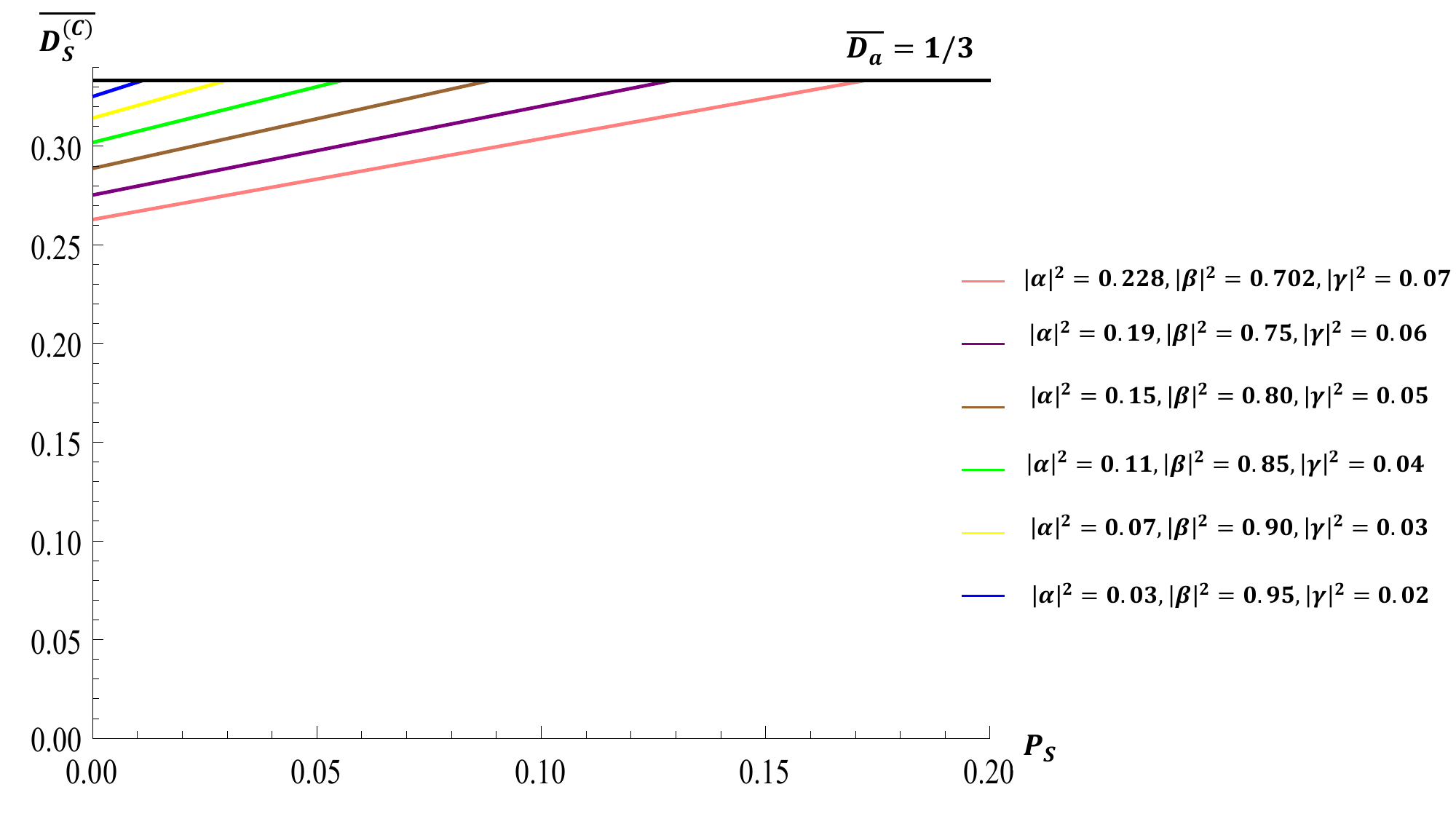}
	\caption{The graph between $\overline{D_s^{(C)}}$ and $P_s$  given by (\ref{dabar_new}) is plotted for different values of $\modsq{\alpha},\modsq{\beta}$ and $\modsq{\gamma}$ lying in the ranges given in (\ref{mod_beta_range_new}) and (\ref{mod_alpha_gamma_range_new}). The straight line represents the value of $\overline{D_a}$ corresponding to the W-Z QCM.}
	\label{figure_ds bar_ps graph}
\end{figure}

	\noindent In this section, we will investigate, if anyway, the quality of the copy emerging out of the quantum copying machine effects the probability of success of the proposed controlled QSDC scheme. In other words, we can ask the following question: Does there exist any relationship between the probability of success of the protocol denoted by $P_{s}$ and the average HS distance between the input state and the output state of the QCM constructed by Charlie, which is denoted by $\overline{D_a^{(C)}}$?\\
	Recalling (\ref{avhsdis}) with $\modsq{p}=\modsq{\alpha}$ and $\modsq{q}=\modsq{\gamma}$, $\overline{D_a^{(n)}}$ can be re-expressed as
\begin{eqnarray}
\begin{split}
\overline{D_a^{(C)}}=&
\frac{2}{3}\bigg(\frac{\modsq{\alpha}+|\alpha|^4}{(1+2\modsq{\alpha})^2}+\frac{\modsq{\gamma}+|\gamma|^4}{(1+2\modsq{\gamma})^2}+\frac{\text{Re}(\alpha\gamma)-\modsq{\alpha}\modsq{\gamma}}{(1+2\modsq{\alpha})(1+2\modsq{\gamma})}\bigg)-\\
&\frac{\pi}{4}\bigg(\frac{\text{Re}(\alpha)}{(1+2\modsq{\alpha})}+\frac{\text{Re}(\gamma)}{(1+2\modsq{\gamma})}\bigg)+\frac{1}{3}
\end{split}
\label{avhsdis1_new}
\end{eqnarray}
Using (\ref{probsucc_new}) and (\ref{avhsdis1_new}), we can re-express the average HS distance $\overline{D_a^{(C)}}$ in terms of the probability of success $P_{s}$ and we will denote it by $\overline{D_s^{(C)}}$ given as
\begin{eqnarray}
\begin{split}
\overline{D_s^{(C)}}= &\frac{2}{3}\bigg(\frac{2-3\modsq{\beta}+|\beta|
^4+\frac{7}{2}P_s-2P_s\modsq{\beta}}{(1+2\modsq{\alpha})^2(1+2\modsq{\gamma})^2}+\frac{\text{Re}(\alpha\gamma)-\frac{P_s}{4}}{(1+2\modsq{\alpha})(1+2\modsq{\gamma})}\bigg)-\\
&\frac{\pi}{4}\bigg(\frac{\text{Re}(\alpha)}{(1+2\modsq{\alpha})}+\frac{\text{Re}(\gamma)}{(1+2\modsq{\gamma})}\bigg)+\frac{1}{3}
\end{split}
\label{dabar_new}
\end{eqnarray}
%In section \ref{analysis_qsdc_qcm}, we have noted that $\overline{D_a^{(n)}}\geq \frac{1}{3}$ for any cloning machine parameter $\modsq{p}$ and $\modsq{q}$. But since 
In the proposed controlled QSDC protocol, $\modsq{p}$ and $\modsq{q}$ have been replaced by the three-qubit sharing state parameter $\modsq{\alpha}$ and $\modsq{\gamma}$, so it would be interesting to find out the possible ranges of $\modsq{\alpha},\modsq{\beta},\modsq{\gamma}$ and $P_s$ for which we can make $\overline{D_s^{(C)}}\leq \frac{1}{3}$. To do this job, we need to check whether there exists any range of $\modsq{\beta}$ and $P_{s}$ for which the following inequality is satisfied
% quantity $(1-\modsq{\beta}+\frac{P_s}{2})^2+\frac{P_s^2}{4}-\frac{P_s}{2}$ satisfies the inequality
\begin{eqnarray}
		\begin{split}
\frac{2}{3}\bigg(\frac{2-3\modsq{\beta}+|\beta|
	^4+\frac{7}{2}P_s-2P_s\modsq{\beta}}{(1+2\modsq{\alpha})^2(1+2\modsq{\gamma})^2}+\frac{\text{Re}(\alpha\gamma)-\frac{P_s}{4}}{(1+2\modsq{\alpha})(1+2\modsq{\gamma})}\bigg)-\\
	\frac{\pi}{4}\bigg(\frac{\text{Re}(\alpha)}{(1+2\modsq{\alpha})}+\frac{\text{Re}(\gamma)}{(1+2\modsq{\gamma})}\bigg)	\leq 0
		%\left(1-\modsq{\beta}+\frac{P_s}{2}\right)^2+\frac{P_s^2}{4}-\frac{P_s}{2}\leq& 0
%	\implies	\frac{P_s^2}{2}+P_s\left(\frac{1}{2}-\modsq{\beta}\right)+(1-\modsq{\beta})^2\leq& 0
	\label{ineq_new1}
\end{split}
\end{eqnarray}
Now, using the relationship between $-|x|\leq\text{Re}(x)\leq|x|$, the inequality (\ref{ineq_new1}) further reduces to
\begin{eqnarray}
\begin{split}
\frac{2-3\modsq{\beta}+|\beta|^4+\frac{7}{2}P_s-2P_s\modsq{\beta}}{3-\modsq{\beta}+P_s}+\frac{\sqrt{P_s}}{2}-\frac{P_s}{4}\leq
\frac{3\pi}{8}\left(\sqrt{1-\modsq{\beta}+\sqrt{P_s}}\right)(1+\sqrt{P_s})	
\end{split}
\label{ineq_new}
\end{eqnarray}
Since the right hand side of the inequality (\ref{ineq_new}) is always positive, so we arrive at the inequality
\begin{eqnarray}
\frac{2-3\modsq{\beta}+|\beta|^4+\frac{7}{2}P_s-2P_s\modsq{\beta}}{3-\modsq{\beta}+P_s}+\frac{\sqrt{P_s}}{2}-\frac{P_s}{4}\leq 0
\end{eqnarray}
Solving the above inequality, we can find the range of $\modsq{\beta}$ as
\begin{eqnarray}
\frac{1}{8}\left(12-\sqrt{P_s}+7P_s-\sqrt{16+48\sqrt{P_s}-4P_s+4P_s^{3/2}+65P_s}\right)\leq \modsq{\beta}\leq 1
\label{mod_beta_range_new}
\end{eqnarray}
The above range of $\modsq{\beta}$ is valid for $P_s\in [0,1]$, and thus, we have $0.705273\leq \modsq{\beta}\leq 1$.
%a quadratic function of the success probability $P_s$, so by solving the above inequality, we can find the range of $P_s$ as\vspace*{-3mm}
%\begin{small}
%\begin{eqnarray}
%	\begin{split}
%		-\left(\frac{1}{2}-\modsq{\beta}\right)- \frac{1}{2}\sqrt{12\modsq{\beta}-4|\beta|^4-7}& \leq P_s \leq-\left(\frac{1}{2}-\modsq{\beta}\right)+ \frac{1}{2}\sqrt{12\modsq{\beta}-4|\beta|^4-7}
%	\end{split}
%	\label{rangeps_new}
%\end{eqnarray}
%\end{small}
%	The above inequality (\ref{rangeps_new}) is valid only when  \vspace*{-3mm}
%	\begin{equation}
%	\frac{3-\sqrt{2}}{2}\leq \modsq{\beta} \leq 1
	%\approx 0.793 \leq \modsq{\beta} \leq 1
%\label{mod_beta_range_new}
%\end{equation}
%When we vary $\modsq{\beta}$ in the obtained interval, we find that the probability of success $P_s$ also varies within the interval $[0,1]$.\\
We are now in a position to find the ranges for $\modsq{\alpha}$ and $\modsq{\gamma}$ with the help of normalization condition $\modsq{\alpha}+\modsq{\gamma}+\modsq{\beta}=1$ and using the lower bound of $\modsq{\beta}$. Therefore, we get\vspace*{-5mm}
\begin{eqnarray}
0\leq \modsq{\alpha}+\modsq{\gamma}\leq 0.294721
\label{mod_alpha_gamma_range_new}
\end{eqnarray}
Thus, if (\ref{mod_beta_range_new}) and (\ref{mod_alpha_gamma_range_new}) are satisfied simultaneously, the average HS distance between the original and the copy would be less than $\frac{1}{3}$ and hence making it more efficient than Wootters-Zurek QCM. The relationship between $\overline{D_s^{(C)}}$ and $P_s$ is shown in Figure \ref{figure_ds bar_ps graph}.

\section{Studying the relationship between the amount of entanglement in the shared three-qubit state and the probability of success of the controlled QSDC scheme}
\noindent In this section, we would like to establish the connection between the amount of entanglement contained in the shared three-qubit W class of state and the probability of success of the proposed controlled QSDC scheme. In the proposed controlled QSDC scheme, we are using the W class of state to share the secret, and since tangle is unable to quantify the amount of entanglement in the W class of state, so we have to look for another measure that may quantify the amount of entanglement in a pure three-qubit W class of state. Thus, we will use concurrence fill as a measure of entanglement in a pure three-qubit W class of state. 
\subsection{Concurrence fill}
\begin{figure}[h!]
\centering
\includegraphics[width=0.9\linewidth]{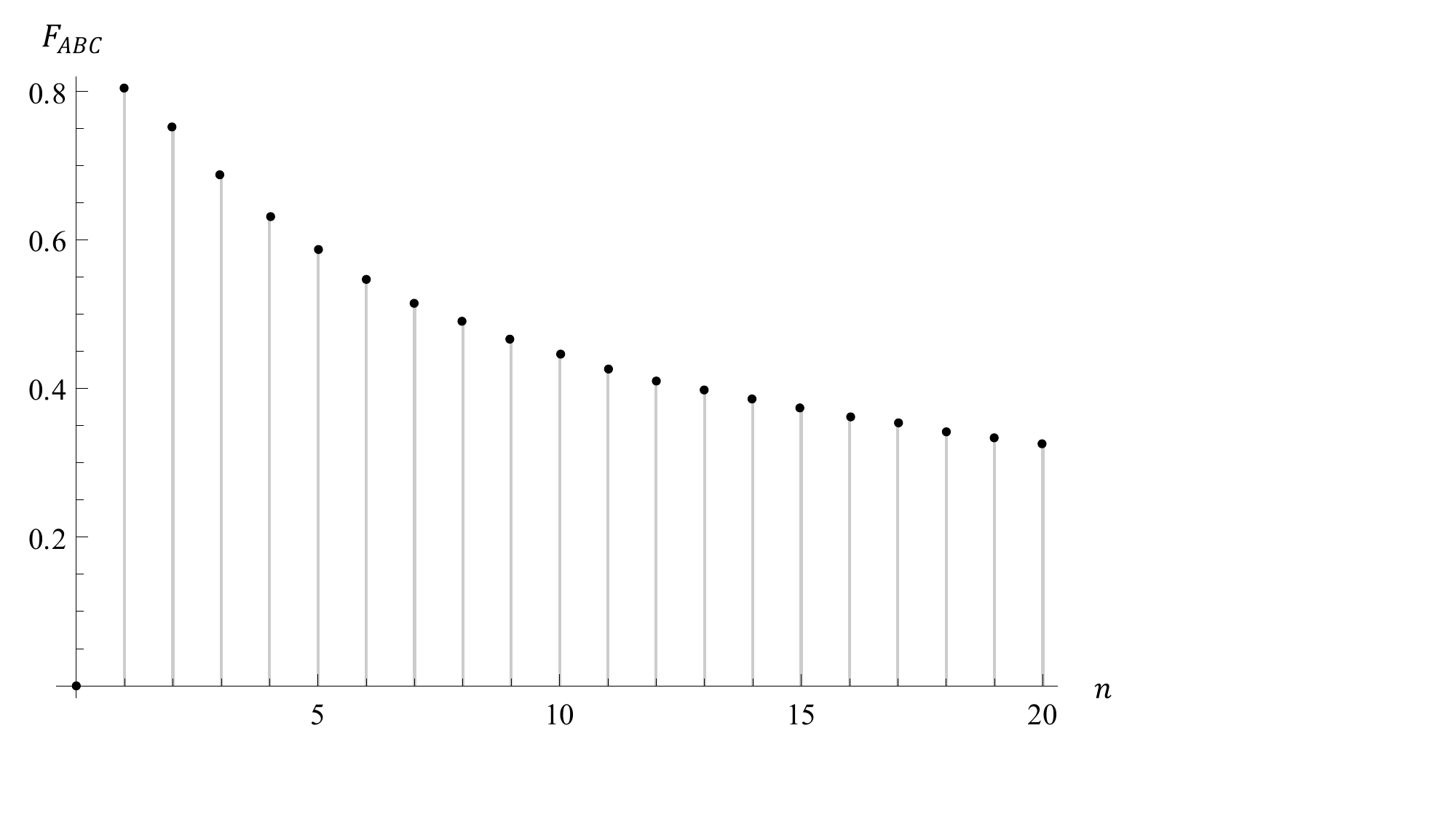}
\caption{Graph between $F_{ABC}$ and $n$ is drawn for the state $\ket{W_n}$ defined in (\ref{277 wn}). As the value of $n$ increases, the value of $F_{ABC}$ decreases.}
\label{fig:enter-label}
\end{figure}

\noindent Here, we will use an entanglement measure that may quantify the amount of entanglement in GHZ as well as the W class of state. To achieve this task, we use the \textit{concurrence fill} defined in (\ref{concurrence_fill_intro}).
%\noindent In this work, we employ the concurrence fill as an entanglement measure, which is capable of quantifying the amount of genuine entanglement in three-qubit states, including both the GHZ and W class of states. To achieve this task, we first define the concurrence fill \cite{xie_2021}
%\begin{eqnarray}
%F_{ABC}=\left[\frac{16}{3}Q(Q-C^2_{A(BC)})(Q-C^2_{B(AC)})(Q-C^2_{C(AB)}) \right] ^{1/4}
%\label{concfill}
%\end{eqnarray}
%where the quantities $Q, C_{A(BC)},C_{B(AC)}$ and $C_{C(AB)}$ are given by
%\begin{align}
%Q=&\frac{1}{2}(C^2_{A(BC)}+C^2_{B(AC)}+C^2_{C(AB)})\label{q_entanglement_measure}\\
%C_{i(jk)}=&4 ~\text{det}(\rho_i), ~i,j,k=A,B,C;i\neq j\neq k    
%\end{align}
%where $0\leq F_{ABC}\leq 1$. Now, we will quantify the amount of entanglement present in a W class of state given in (\ref{wclass}) using concurrence fill.\\
For a W class of state given in (\ref{wclass}), the single qubit reduced state described by the density operators $\rho_A$, $\rho_B$, $\rho_C$ are given by
\begin{align}
	\begin{split}
		\rho_A=&\text{Tr}_{BC}[\ket{W}_{ABC}\bra{W}]
		%=&\text{Tr}_{BC}[(\alpha\ket{001}_{ABC}+\beta\ket{010}_{ABC}+\gamma\ket{100}_{ABC})(\alpha^*\bra{001}_{ABC}+\beta^*\bra{010}_{ABC}+\gamma^*\bra{100}_{ABC})]\\
		=\modsq{\alpha}\ket{0}\bra{0}+\modsq{\beta}\ket{0}\bra{0}+\modsq{\gamma}\ket{1}\bra{1}\\
		\rho_B=&\text{Tr}_{AC}[\ket{W}_{ABC}\bra{W}]=\modsq{\alpha}\ket{0}\bra{0}+\modsq{\beta}\ket{1}\bra{1}+\modsq{\gamma}\ket{0}\bra{0}\\
		\rho_C=&\text{Tr}_{AB}[\ket{W}_{ABC}\bra{W}]=\modsq{\alpha}\ket{1}\bra{1}+\modsq{\beta}\ket{0}\bra{0}+\modsq{\gamma}\ket{0}\bra{0}
			\end{split}
	\label{det_rhoa_ch3}
\end{align}
The quantities such as $\text{det}(\rho_A), \text{det}(\rho_B)$ and $\text{det}(\rho_C)$ can be calculated as
\begin{align}
	\begin{split}
			\text{det}(\rho_A)=&\modsq{\gamma}(\modsq{\alpha}+\modsq{\beta})\\
		\text{det}(\rho_B)=&\modsq{\beta}(\modsq{\alpha}+\modsq{\gamma})\\
		\text{det}(\rho_C)=&\modsq{\alpha}(\modsq{\beta}+\modsq{\gamma})
	\end{split}
	\label{det_rhob_ch3}
\end{align}
Now, using (\ref{det_rhob_ch3}) and the normalization condition $\modsq{\alpha}+\modsq{\beta}+\modsq{\gamma}=1$ for the W-class of state $\ket{W}_{ABC}$, we obtain
\begin{eqnarray}
	C^2_{A(BC)}=&4\modsq{\gamma}-4|\gamma|^4\label{cabc2}\\
	C^2_{B(AC)}=&4\modsq{\beta}-4|\beta|^4\label{cbac2}\\
	C^2_{C(AB)}=&4\modsq{\alpha}-4|\alpha|^4\label{ccab2}
\end{eqnarray}
Using \eqref{cabc2}-\eqref{ccab2}, we get
\begin{eqnarray}
		Q=&2(1-|\alpha|^4-|\beta|^4-|\gamma|^4)
		\label{q_entanglement_measure}
\end{eqnarray}
The concurrence fill $F_{ABC}$ for the shared W class of state $\ket{W}_{ABC}$ can be calculated as  
\begin{equation}
	\begin{split}
		F_{ABC}=\frac{4}{\sqrt[4]{3}}\bigg(&(1-|\alpha|^4-|\beta|^4-|\gamma|^4)(1-|\beta|^4-|\alpha|^4+|\gamma|^4-2\modsq{\gamma})\times\\
		&(1-|\alpha|^4-|\gamma|^4+|\beta|^4-2\modsq{\beta})(1-|\gamma|^4-|\beta|^4+|\alpha|^4-2\modsq{\alpha}) \bigg)^{1/4}
	\end{split}
	\label{concfill}
	\end{equation}
Now we will calculate concurrence fill, denoted by $F_{ABC}$ for a few particular three-qubit states that belong to the W class of state.\\
	(i) When $\modsq{\alpha}=\modsq{\beta}=\modsq{\gamma}=\frac{1}{3}$, the value of $F_{ABC}$ is given by 
	\begin{eqnarray}
F_{ABC}= 0.88889
\label{fabc_general_state}
\end{eqnarray}
(ii) For another W class of state, which is defined as \cite{agarwal_2006}
\begin{eqnarray}
\ket{W_n}=\frac{1}{\sqrt{2+2n}}(\ket{100}+\sqrt{n}e^{i\gamma}\ket{010}+\sqrt{n+1}e^{i\delta}\ket{001}), ~n=1,2,3,\ldots
\label{277 wn}
\end{eqnarray}
where $\gamma$ and $\delta$ are denoting phases. The concurrence fill $F_{ABC}$ for the above-defined W class of state is given as
\begin{eqnarray}
F_{ABC}=2\left(\frac{n^2 (n^2+3n+1)}{3(1+n)^6}\right)^{1/4}
\end{eqnarray}
It can be seen from Figure \ref{fig:enter-label} that as the parameter $n$ increases, the entanglement in the state $\ket{W_n}$ decreases. 

\subsection{Relationship between concurrence fill and the probability of success of the controlled QSDC scheme}
\begin{figure}[h]
	\centering
	\includegraphics[width=1\linewidth]{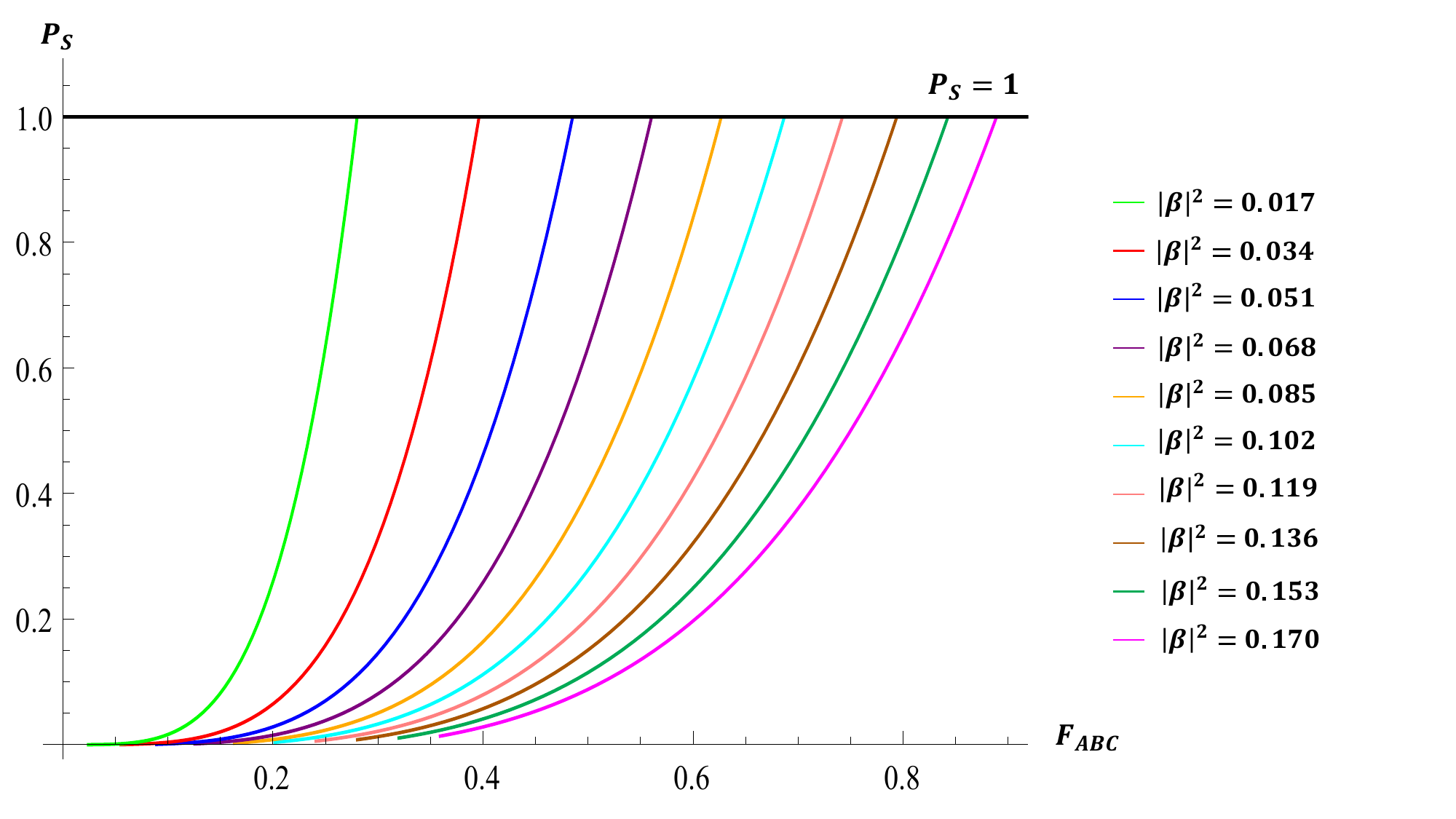}
	\caption{The $P_s-F_{ABC}$ graph is given with respect to the value of $\modsq{\beta}$ lying in the interval $(0,0.17)$ and $F_{ABC}$ ranging according to the inequality (\ref{f_inequality_for_ps}). It should be noted here that $F_{ABC}$ can take value $\leq0.88889$.}
	\label{ps_f_figure}
\end{figure}

\noindent In this section, we show how the probability of success of the proposed controlled QSDC scheme varies with the amount of entanglement contained in the three-qubit W class of state shared between the three parties, Alice, Bob, and Charlie.\\
To start with, let us first recall $P_{s}$, the probability of success of the controlled QSDC scheme, which is given in (\ref{probsucc_new}). Now, we are in a position to express the values of $C^2_{A(BC)}$, $C^2_{B(AC)}$ and $C^2_{C(AB)}$ in terms of $P_{s}$ and shared state parameters $\modsq{\alpha}, \modsq{\beta}$ and $\modsq{\gamma}$, which are given by
\begin{align}
	C^2_{A(BC)}=&4\modsq{\gamma}(\modsq{\alpha}+\modsq{\beta})=P_s\left(\frac{\modsq{\alpha}+\modsq{\beta}}{\modsq{\alpha}}\right)=P_s\left(\frac{1-\modsq{\gamma}}{\modsq{\alpha}}\right) \label{c2abc}\\
	C^2_{B(AC)}=&4\modsq{\beta}(\modsq{\alpha}+\modsq{\gamma})=4\modsq{\beta}(1-|\beta|^2) \label{c2bac}\\
	C^2_{C(AB)}=&4\modsq{\alpha}(\modsq{\beta}+\modsq{\gamma})=P_s\left(\frac{\modsq{\beta}+\modsq{\gamma}}{\modsq{\gamma}}\right)= P_s\left(\frac{1-\modsq{\alpha}}{\modsq{\gamma}}\right) \label{c2cab}
\end{align}
Using \eqref{c2abc}-\eqref{c2cab}, the expression for $Q$ given in (\ref{q_entanglement_measure}) reduces to
\begin{align}
		Q=&\frac{1}{2}\left[2P_s+P_s\modsq{\beta}\left(\frac{1}{\modsq{\gamma}}+\frac{1}{\modsq{\alpha}}\right)+4\modsq{\beta}-4|\beta|^4\right]\notag\\
		%	=&\frac{1}{2}\left[2P_s+P_s\modsq{\beta}\left(\frac{1-\modsq{\beta}}{\modsq{\alpha}\modsq{\gamma}}\right)+4\modsq{\beta}-4|\beta|^4\right]\\
		=&P_s+4\modsq{\beta}(1-\modsq{\beta})=P_s+C_{B(AC)}^2
\end{align}
Therefore, the concurrence fill $F_{ABC}$ given in (\ref{concurrence_fill_intro}) can then be re-expressed in terms of $P_s$ and $\modsq{\beta}$ as  
\begin{align}
	F_{ABC}=&\left(\frac{16}{3}(P_s+C_{B(AC)}^2)(P_s+C_{B(AC)}^2-C_{A(BC)}^2)(P_s)(P_s+C_{B(AC)}^2-C^2_{C(AB)})\right)^{\frac{1}{4}}\notag\\
	%=&\left(\frac{16}{3}(P_s)(P_s+C_{B(AC)}^2)(4\modsq{\beta}\modsq{\alpha})(4\modsq{\beta}\modsq{\gamma})\right)^{\frac{1}{4}}\notag\\
	%=&\left(\frac{16}{3}P_s(P_s+C_{B(AC)}^2)4\modsq{\beta}(4\modsq{\alpha}\modsq{\gamma})\right)^{\frac{1}{4}}\notag\\
	=&\left(\frac{64}{3}P_s^2|\beta|^4(P_s+4\modsq{\beta}-4|\beta|^4)\right)^{1/4}
	\label{fabc1}
\end{align}
Now we are in a position to find the effect of entanglement quantified by the concurrence fill $F_{ABC}$ on the success probability $P_s$. To do this, we re-write (\ref{fabc1}) as a cubic equation in $P_s$, which is given by
\begin{eqnarray}
	P_s^{3}+4\modsq{\beta}(1-|\beta|^2)P_s^{2}-\frac{3F_{ABC}^{4}}{64|\beta|^4}=0
	\label{psplusfacb}
\end{eqnarray}
Using (\ref{c2bac}), we can re-express (\ref{psplusfacb}) as
\begin{eqnarray}
	P_s^3+P_s^2C_{B(AC)}^2-\frac{3F_{ABC}^4}{64 |\beta|^4}=0
	\label{ps_val_in_f_a1}
\end{eqnarray}
\vspace*{-2mm}
Since (\ref{ps_val_in_f_a1}) is a cubic equation, we now make use of the Cardon's method to find the roots of $P_s$. To do this, let us consider the general cubic equation of the form
\begin{eqnarray}
	a_0 x^3+3a_1x^2+3a_2x+a_3=0, ~a_i~ (i=0,1,2,3)\in \mathbb{R}
	\label{a0cubic_a1}
\end{eqnarray}
Now we compare (\ref{a0cubic_a1}) and (\ref{ps_val_in_f_a1}). Thus, we find
\begin{equation}
	\begin{split}
		a_0=1, ~~~~~ a_1&=\frac{C_{B(AC)}^2}{3}\\
		a_2=0, ~~~~~ a_3&=-\frac{3F_{ABC}^4}{64|\beta|^4}
		\label{a_i_val_a1}
	\end{split}
\end{equation}
To eliminate the quadratic term, we introduce the change of variable by substituting $x=z-\frac{a_1}{a_0}$. The cubic equation (\ref{a0cubic_a1}) can be re-expressed in the form
\begin{eqnarray}
	z^3+3Hz+G=0
	\label{zcube_eq_a1}
\end{eqnarray}
where $H=a_0a_2-a_1^2$ and $G=a_0^2a_3-3a_0a_1a_2+2a_1^3$. Substituting the values of $a_0,a_1,a_2$ and $a_3$ for $H$ and $G$, we obtain, 
\begin{equation}
	\begin{split}
		H=-\frac{C_{B(AC)}^4}{9}, ~~~
		G=\frac{2}{27}C_{B(AC)}^6-\frac{3F_{ABC}^4}{64|\beta|^4}
		\label{h_g_val_a1}
	\end{split}
\end{equation}
Let us assume $P_s=u+v$. Cubing both sides, we get
\begin{eqnarray}
	P_s^3-3uvP_s-(u^3+v^3)=0
	\label{ps_u_v_a1}
\end{eqnarray}
Upon comparing (\ref{zcube_eq_a1}) with (\ref{ps_u_v_a1}), we have $u^3v^3=-H^3$ and $u^3+v^3=-G$. Considering $u^3$ and $v^3$ as the roots of the quadratic equation, which is given by
\begin{eqnarray}
	t^2-(u^3+v^3)t+u^3v^3=0
	\label{eq_t_a1}
\end{eqnarray}
The discriminant $D$ of the quadratic equation (\ref{eq_t_a1}) is given by 
\begin{align}
	D=&(u^3+v^3)^2-4(u^3v^3)=(-G)^2-4(-H^3)\notag\\
	=&\dfrac{9}{4096}\dfrac{F_{ABC}^8}{|\beta|^8}-\dfrac{12}{1728}\dfrac{F_{ABC}^4}{|\beta|^4}C_{B(AC)}^6
	\label{det_a1}
\end{align}
The roots of the quadratic equation (\ref{eq_t_a1}) are real numbers which lie in the interval $[0,1]$, the discriminant $D$ must satisfy $D\geq 0$. This condition leads to
\begin{align}
	\dfrac{9}{4096}\dfrac{F_{ABC}^8}{|\beta|^8}-&\dfrac{12}{1728}\dfrac{F_{ABC}^4}{|\beta|^4}C_{B(AC)}^6\geq0\notag\\
	%\dfrac{9}{4096}\dfrac{F_{ABC}^8}{|\beta|^8}\geq& \dfrac{12}{1728}\dfrac{F_{ABC}^4}{|\beta|^4}C_{B(AC)}^6\notag\\
	\implies	F_{ABC}^4\geq& \frac{16384}{81} |\beta|^{10}(1-\modsq{\beta})^3
	\label{f_geq_ineq_a1}
\end{align}
Therefore, the roots of the quadratic equation (\ref{eq_t_a1}) are given by
%\begin{small}
\begin{eqnarray}
	t=\frac{\dfrac{3F_{ABC}^4}{64|\beta|^4}-\dfrac{2}{27}C_{B(AC)}^6\pm \sqrt{\dfrac{9}{4096}\dfrac{F_{ABC}^8}{|\beta|^8}-\dfrac{12}{1728}\dfrac{F_{ABC}^4}{|\beta|^4}C_{B(AC)}^6}}{2}
\end{eqnarray}
%\end{small}
The two roots of (\ref{eq_t_a1}) are $u^3$ and $v^3$, which can be given as 
%\begin{small}
\begin{align}
	\begin{split}
		u^3=\dfrac{\dfrac{3F_{ABC}^4}{64|\beta|^4}-\dfrac{2}{27}C_{B(AC)}^6+ \sqrt{\dfrac{9}{4096}\dfrac{F_{ABC}^8}{|\beta|^8}-\dfrac{12}{1728}\dfrac{F_{ABC}^4}{|\beta|^4}C_{B(AC)}^6}}{2}\\
		v^3=\dfrac{\dfrac{3F_{ABC}^4}{64|\beta|^4}-\dfrac{2}{27}C_{B(AC)}^6-\sqrt{\dfrac{9}{4096}\dfrac{F_{ABC}^8}{|\beta|^8}-\dfrac{12}{1728}\dfrac{F_{ABC}^4}{|\beta|^4}C_{B(AC)}^6}}{2}
	\end{split}
\end{align}
%\end{small}
The three cube roots of $u^3$ are $u,u\omega,u\omega^2$ and those of $v^3$ are $v,v\omega,v\omega^2$, where $\omega=(-1\pm i\sqrt{3})/2$ are the cube root of unity \cite{hari_2022_book}. Therefore, we get
%\begin{small}
\begin{equation}
	\begin{split}
		u=\dfrac{\dfrac{3F_{ABC}^4}{64|\beta|^4}-\dfrac{2}{27}C_{B(AC)}^6+ \sqrt{\dfrac{9}{4096}\dfrac{F_{ABC}^8}{|\beta|^8}-\dfrac{12}{1728}\dfrac{F_{ABC}^4}{|\beta|^4}C_{B(AC)}^6}}{2}\\
		v=\dfrac{\dfrac{3F_{ABC}^4}{64|\beta|^4}-\dfrac{2}{27}C_{B(AC)}^6-\sqrt{\dfrac{9}{4096}\dfrac{F_{ABC}^8}{|\beta|^8}-\dfrac{12}{1728}\dfrac{F_{ABC}^4}{|\beta|^4}C_{B(AC)}^6}}{2}
		\label{u_v_val}
	\end{split}
\end{equation}
%\end{small}
Finally, by substituting the values of $u$ and $v$ from (\ref{u_v_val}) and $C_{B(AC)}$ by using (\ref{c2bac}) in the expression of $P_s=u+v$, we have
\begin{equation}
	\begin{split}
		P_s= \frac{3}{64}\frac{F_{ABC}^4}{|\beta|^4}-\frac{128}{27}|\beta|^6(1-\modsq{\beta})^3
	\end{split}
	\label{ps_for f range}
\end{equation}
with the following restriction, 
\begin{eqnarray}
	F_{ABC}\geq \bigg(\frac{16384}{81}|\beta|^{10}(1-\modsq{\beta})^3\bigg)^{1/4}
	\label{f_geq_restriction}
\end{eqnarray}
Using the equation (\ref{ps_for f range}), the upper bound of $F_{ABC}$ can be calculated as
\begin{align}
	\frac{3}{64}\frac{F_{ABC}^4}{|\beta|^4}-\frac{128}{27}|\beta|^6(1-\modsq{\beta})^3\leq 1\notag\\
	%\frac{3}{64}\frac{F_{ABC}^4}{|\beta|^4}-1\leq \frac{128}{27}|\beta|^6(1-\modsq{\beta})^3\notag\\
	F_{ABC}^4\leq \bigg(\frac{8192}{81}|\beta|^{10}(1-\modsq{\beta})^3+\frac{64}{3}|\beta|^4\bigg)
	\label{ub_fabc}
\end{align}
Thus, combining (\ref{f_geq_restriction}) and (\ref{ub_fabc}), we get
\begin{eqnarray}
	\bigg(\frac{16384}{81}|\beta|^{10}(1-\modsq{\beta})^3\bigg)^\frac{1}{4} \leq F_{ABC}\leq \bigg(\frac{8192}{81}|\beta|^{10}(1-\modsq{\beta})^3+\frac{64}{3}|\beta|^4\bigg)^\frac{1}{4}
	\label{f_inequality_for_ps}
	\end{eqnarray}
It may be observed that the upper bound of the concurrence fill $F_{ABC}$ for the W class of state has been achieved for the state $\ket{W}=\frac{1}{\sqrt{3}}(\ket{001}+\ket{010}+\ket{100})$. The concurrence fill for this state is given by $0.88889$. Therefore, the upper bound of $F_{ABC}$ given in (\ref{f_inequality_for_ps}) must be less than or equal to 0.88889. This gives the range of $\modsq{\beta}$ as $(0,0.17)$. For the given value of $\modsq{\beta}$ lying in the interval $(0,0.17)$, we have drawn $P_s-F_{ABC}$ graph, which is given in Figure \ref{ps_f_figure}. \\
\\ \ \\
\noindent The facts that can be observed from Figure \ref{ps_f_figure} are given below.\\
	\textbf{Observation-1:} For the value of $\modsq{\beta}=0.017$, we observe that $P_s$ increases slowly but approaches to 1 for a very small range of $F_{ABC}$.\\
	\textbf{Observation-2:} For $\modsq{\beta}=0.17$, we observe that $P_s$ increases rapidly from 0 to 1 for a greater range of $F_{ABC}$ as compared to the first case.
	%The maximum value of the concurrence fill $F_{ABC}$ for a three-qubit W class of state is attained for the state $\ket{W}=\frac{1}{\sqrt{3}}(\ket{001}+\ket{010}+\ket{100})$, and is given by $F_{ABC}=0.88889$. Therefore, the upper bound of $F_{ABC}$ in (\ref{f_inequality_for_ps}) must satisfy $F_{ABC}\leq0.88889$, which restricts the parameter $\modsq{\beta}$ to lie in the interval $(0,0.17)$. For $\modsq{\beta}$ in this range, the relationship between the probability of success $P_s$ and the concurrence fill $F_{ABC}$ has be plotted, as shown in Figure \ref{ps_f_figure}. 

	\section{Discussion}
	\noindent In this section, we present the comparison of our study with the existing work. We also present the pros and cons of our study. Further, we provide a detailed discussion on various internal and external attacks that may be possible on the proposed QSDC scheme.
	\subsection{Comparison with the existing works}
	\noindent There are many works, for the development of QSDC scheme, available in the literature. We, therefore, compare our QSDC protocol with the others, which are given below:
	
	\begin{table}[H]
		\begin{tabular}{|p{0.5\linewidth}|p{0.5\linewidth}|}
			\hline
			\multicolumn{1}{|c|}{Existing Works} & \multicolumn{1}{c|}{Our Work} \\ \hline
			Recently, in 2023, Liu et. al \cite{Liu_2023} proposed two QSDC protocols based on three-qubit W states that are developed under collective dephasing and rotation noise with the efficiency of $37.5\%$.  & Our proposed QSDC protocol uses a three-qubit W class of states as a quantum channel and we find, for a particular case, our protocol proves to be $66.6\%$ efficient.\\ \hline
			Cao and Song \cite{cao_2006} proposed a QSDC protocol using four-qubit W state in which two users can communicate using Bell state measurements and classical communications. Later, in 2009, Dong et. al \cite{dong_2009} introduced the QSDC protocol using four qubit W class of states in a noisy channel.& Our protocol is better in the sense that it uses three-qubit W class of states instead of a four-qubit state, which are much more challenging to prepare. \\
			\hline
			Various other works have been done towards QSDC protocols based on particular type of three-qubit state known as GHZ states \cite{gianni_2021}. & Since three-qubit W states are much more robust than the three-qubit GHZ states, we used W class of states in our proposed QSDC scheme.\\ \hline
			As far as we know, there does not exist any work that uses QCM in a controlled QSDC protocol. & We have introduced the use of quantum cloning transformations in controlled QSDC protocols, which have not been included in existing QSDC protocols. We use quantum cloning transformation in our proposed QSDC protocol because it will help the receiver to extract the information sent by the sender.\\ \hline
		\end{tabular}
	\end{table}	
	% \begin{itemize}
		% 	\item[(i)] Recently, in 2023, Liu et. al \cite{Liu_2023} proposed two QSDC protocols based on three-qubit W states that are developed under collective dephasing and rotation noise with the efficiency of $37.5\%$, whereas our proposed QSDC protocol uses three-qubit W class of states as a quantum channel and we find, for a particular case, our protocol proves to be $66.6\%$ efficient.
		% 	\item [(ii)] Cao and Song \cite{cao_2006} proposed a QSDC protocol using four-qubit W state in which two users can communicate using Bell state measurements and classical communications. Later, in 2009, Dong et. al \cite{dong_2009} introduced the QSDC protocol using four qubit W class of states in a noisy channel. Our protocol is better in the sense that it uses three-qubit W class of states instead of a four-qubit state, which are much more challenging to prepare. 
		% 	\item[(iii)] Various other works have been done towards QSDC protocols based on particular type of three-qubit state known as GHZ states \cite{kao_2011, gao_2010, wang_2006}, but since three-qubit W states are much more robust than the three-qubit GHZ states, we used W class of states in our proposed QSDC scheme.
		% 	\item[(iv)] Further, we have introduced the use of quantum cloning transformations in a controlled QSDC protocols which has not been included in existing QSDC protocols. We use quantum cloning transformation in our proposed QSDC protocol because it will help the receiver in extracting the information sent by the sender.
		% \end{itemize}

	\subsection{Pros and Cons of the proposed QSDC protocol}
\noindent The pros and cons of our study are given below.

\begin{table}[H]
	\begin{tabular}{|p{0.5\linewidth}|p{0.5\linewidth}|}
		\hline
		\multicolumn{1}{|c|}{Pros} & \multicolumn{1}{c|}{Cons} \\ \hline
		The proposed QSDC protocol proves to be 66.6\% efficient for a particular choice of the parameters of the shared state between three parties, which is better than the earlier proposed QSDC scheme \cite{Liu_2023}. & In the proposed controlled QSDC protocol the receiver makes use of a quantum cloning machine (QCM) to retrieve Alice's secret. The QCM is described by an unitary transformation which require huge cost to implement it in the experiment.   \\ \hline
		Our QSDC protocol requires the use of minimum of three-qubit W class of states as a quantum channel. Three-qubit states are less challenging to prepare as compared to the four-qubit W class of states.& In a multi-party setting ($n>3$), as the number of receivers increases, the proposed QSDC protocol will become more complicated. This may decrease the efficiency of the proposed protocol. \\ \hline
		Since three-qubit W class of states are more robust than the three-qubit GHZ class of states, in terms of particle loss, so it can be advantageous to use them in the proposed controlled QSDC scheme. & For the execution of the proposed QSDC protocol, we require four classical bits that can be transmitted using classical technologies. Thus, it can be considered as a drawback of our QSDC protocol as there may exist other QSDC protocol which require fewer number of classical bits in comparison to ours. \\ \hline
	\end{tabular}
\end{table}	

\section{Security Analysis}
\noindent In the literature, there are two types of attacks, internal and external, on QSDC protocols. Generally, the inside attacker is more powerful than the outside attacker in terms of the availability of quantum resources of the protocol. Therefore, it can be concluded that if the protocol is safe from inside attackers, then it would be safer than outside attackers as well \cite{Xin_2024}. Thus, it would be interesting to discuss the various internal and external attacks on our proposed QSDC protocol. The proposed QSDC protocol is considered to be safe against any inside and outside attacks. 

\subsection{Inside attacks}
\noindent For the proposed controlled QSDC protocol, the insider attacks are of two types: attack by the receiver and attack by the controller, which are discussed below. 
\begin{enumerate}
	\item[1.] \textbf{Attack by the receiver:} Let us assume that Charlie (receiver) is dishonest and tries to eavesdrop on the channel between Alice (sender) and Bob (controller). He somehow intercepts Bob's particle and performs a single-qubit measurement on it. By doing so, he tries to gain access to the controller's powers. Corresponding to the result obtained, Charlie obtains a single-qubit state and applies the prescribed QCM on it. There are four possible states that could collapse at Charlie's site (given in Table \ref{table_charlie qcm_new}). But, in order to retrieve Alice's secret, Charlie has to perform a single-qubit unitary operation on the collapsed state.\\
	In spite of stealing Bob's qubit, Charlie won't be able to get any useful information because he is unaware of the two classical bits shared by the sender Alice to the controller Bob, which are necessarily required by Charlie to apply the unitary operation.\\
	Therefore, our protocol can be considered as safe from the above discussed attack by the receiver.
	\item[2.] \textbf{Attacks by the controller:} Assume that Bob, the controller, is a dishonest participant and he does not share any information with the receiver Charlie about Alice's Bell state measurement results, i.e., the two classical bits. Then, Charlie won't be able to apply the correct unitary transformation in the last step of the protocol. But, this doesn't help Bob. The shared state parameters are only known to Alice and Charlie, and since Bob is unaware of the shared state parameters required for the construction of a quantum cloning machine, which restricts him from stealing the information.\\
	Therefore, the proposed protocol is safe from this type of attack by the controller.
\end{enumerate}

\subsection{Outside Attacks}
\noindent Let us assume that there is an outside attacker, say Eve. If Eve is present in between Bob and Charlie, she cannot achieve any useful information because there is no transmission of the qubit which carries secret message. Also, since the shared state parameters are only known to Alice and Charlie, she cannot clone Charlie's particle even if she intercepts it. \\
In summary, the proposed QSDC protocol is safe from both internal and external security damages and provides secure communication.

\section{Conclusion}	
\noindent To summarize, we have proposed a new controlled QSDC scheme between three parties, namely Alice, Bob, and Charlie, with the help of the W class of state and symmetric quantum cloning machine (QCM). In the proposed scheme, Alice wishes to send the secret information to Charlie via the controller Bob, who has partial information of the secret, i.e., to retrieve Alice's secret, Bob has to cooperate with Charlie. We have assumed that the shared state parameters are known only to Alice and Charlie in the proposed controlled QSDC scheme. On the other hand, if the shared state parameters are known to all three parties and in case if Charlie's qubit goes to Bob's place, then in this situation, Bob (if he is dishonest) can take advantage of it. He (Bob) may be able to construct a QCM and then perform all the steps of the proposed controlled QSDC scheme to find out Alice's secret without revealing the fact to Alice that Charlie is not present in the scheme. Therefore, it is necessary from the security point of view that only Alice and Charlie should know about the state parameters. Alice sends the Bell state measurement outcome to Bob and in this way, sharing partial information about the secret with Bob. On the other hand, the shared state parameters are only known to Alice and Charlie, which helps Charlie to prepare a symmetric QCM. Therefore, Bob and Charlie hold partial information related to Alice's secret encoded in a quantum state. Thus, when Bob and Charlie agree to cooperate, then only Charlie can obtain Alice's secret. Without getting cooperation from Bob, Charlie could not have extracted the information. Thus, Bob acting as the controller in the protocol. Being the controller, he cannot obtain any secret message from the decoding process.\\
The quality of the QCM was analyzed by studying the HS distance $D_a$. When an unknown input state is fed into the introduced QCM, the average HS distance $\overline{D_a^{(n)}}$ is found to be greater than or equal to $1/3$. Interestingly, if the parameters of the cloning machine tend towards 0, then the constructed QCM tends to the W-Z QCM. Further, we found that the proposed QCM may not be efficient for cloning in the sense that the average HS distance is not very small, but it plays a vital role in the introduced controlled QSDC scheme. Moreover, we observed that the probability of success of the proposed controlled QSDC scheme depends upon the parameters of the QCM. The ranges for success probability and state parameters were derived for which the QCM works better in the controlled QSDC scheme. In this regard, we have shown that there exist the values of the state parameters lying in the obtained ranges, for which $\overline{D_s^{(C)}}\leq 1/3$, making the constructed QCM by Charlie, a suitable choice for copying the input state for the proposed controlled QSDC protocol. Another interesting fact is that if we consider the shared state between the three parties of the form $\ket{\psi}=\alpha\ket{001}+\alpha\ket{010}+\beta\ket{100}$ with $2\modsq{\alpha}+\modsq{\beta}=1$, then we find that the shared state $\ket{\psi}$ will be useful for secret sharing but the HS distance $\overline{D_s^{(C)}}\geq 1/3$. Thus, in this case, the constructed QCM is not useful in copying the input state, but it can be used in the proposed controlled QSDC scheme to retrieve the secret.\\
Moreover, we have studied the concurrence fill $F_{ABC}$ that can be used as a measure of three-qubit entanglement for the shared W-class of state. We further derived the relationship between the probability of success ($P_{s}$) of the introduced controlled QSDC scheme and $F_{ABC}$. We found that as the value of $\modsq{\beta}$ increases, the value of $F_{ABC}$ also increases from 0 to $0.88889$. But in the perspective of $P_s$, we observed that as $\modsq{\beta}$ varies from 0.017 to 0.17, $P_s$ approaches towards unity very slowly for a very small range of $F_{ABC}$. For a wider range of $F_{ABC}$, we found that $P_s$ increases rapidly from 0 to 1.

\begin{center}
****************
\end{center}

		\chapter{Applications of Geometric Discord of Arbitrary Dimensional Bipartite System in Quantum Key Distribution} \label{ch5}
\vspace{-1.5cm}
\noindent\hrulefill

\noindent\emph{Entangled quantum states are regarded as a key resource in quantum key distribution (QKD) protocols. However, quantum correlations, other than entanglement can also play a significant role in the QKD protocols. In this chapter\;\footnote{This chapter is based on a communicated research paper "Geometric Discord of any arbitrary dimensional bipartite system and its application in quantum key distribution, (2025)".}, we will focus on one such measure of quantum correlation, known as geometric quantum discord (GQD). Firstly, we derive an analytical expression of GQD for two-qutrit quantum systems and further generalize it for $d_1\otimes d_2$ dimensional systems. Then, we apply the concept of GQD in studying QKD. In particular, if the shared resource state is an entangled state expressed as the linear combination of the tensor product of the Bell pair and a two-qubit state denoted by  $\sigma_i$'s, $i=0,1,2,3$, then we have shown that under some assumption on $\sigma_i$'s, the lower bound for a distillable secret key rate $K_D$ can be expressed in terms of GQD of $\frac{\sigma_0+\sigma_1}{2}$ and $\frac{\sigma_2+\sigma_3}{2}$. Thus, the distillable key rate depends upon the GQD of $\frac{\sigma_0+\sigma_1}{2}$ and $\frac{\sigma_2+\sigma_3}{2}$, when the communicating parties uses private states for generating a secret key in presence of an eavesdropper. Further, for a certain range of GQD of $\frac{\sigma_0+\sigma_1}{2}$ and $\frac{\sigma_2+\sigma_3}{2}$, we find that there exists some NPT entangled resource state for which the successful generation of the secret key may not be guaranteed. Moreover, we study the behavior of distillable key rate when the geometric discord of $\frac{\sigma_0+\sigma_1}{2}$ and $\frac{\sigma_2+\sigma_3}{2}$ increases, decreases or remains constant, with the help of a few examples. }

\noindent

\section{Introduction}
\noindent 	Quantum entangled states served as a resource state and plays a vital role in several tasks, namely, quantum teleportation \cite{benett_1995, verstraete_2003}, quantum key distribution \cite{gisin_2002} and superdense coding \cite{bennett_1992a}. Therefore, it is necessary to know whether a given state is entangled or separable, while performing such tasks. This entanglement detection problem is an important problem in quantum information theory. There are many criterion proposed in the literature for the detection of entangled states. One way of detecting entanglement is by introducing the measure of entanglement. If we are able to quantify the amount of entanglement then we can not only say that the state is entangled but also we can quantify how much the state is entangled simultaneously. The two most important type of entanglement measures are concurrence and negativity. The most preferable measure of entanglement is negativity because of the following two reasons: (i) it is very easy to calculate and (ii) it works in an arbitrary dimensional system. But entanglement is not the only type of quantum correlation. Beyond this particular type of quantum correlation, there may exist quantum correlation in a separable state as well. Naturally, one may ask a question on how to quantify the quantum correlation present in a separable state, as entanglement measure gives zero value for all separable states. Addressing the issue of the existence of quantum correlation in the composite system, Oliver and Zurek \cite{ollivier_2001} introduced the notion of quantum discord as a measure of quantum correlations, present either in an entangled system or in a separable system. The idea of quantum discord is to quantify all types of quantum correlations including those not captured by entanglement. Therefore, quantum discord is a measure of quantum correlation that may quantify the quantum correlation both in a separable as well as entangled state.\\
%Quantum discord is the measure of quantum correlations that a state may contain.
In the early 2000s, it was found that separable states contain correlations that are not entirely classical \cite{zurek_2000,henderson_2001,modi_2012}. It has been shown that almost all quantum states have non-zero quantum discord \cite{ferraro_2010}. \\
Mathematically, quantum discord for a bipartite state is defined as follows. Let $H_A$ and $H_B$ be the Hilbert spaces with dimensions $d_A$ and $d_B$, respectively, associated with systems $A$ and $B$ respectively. The quantum mutual information for the bipartite state $\rho_{AB}\in H_A\otimes H_B$ is given by \cite{ali_2010a, girolami_2011}
\begin{align}
	I(\rho_{AB})=S(\rho_A)+S(\rho_B)-S(\rho_{AB})
	\label{quantum_multual_information}
\end{align} 
where $\rho_A$ and $\rho_B$ are the reduced density matrices belong to the Hilbert spaces $H_A$ and $H_B$ respectively, and $S(\rho)=-\text{Tr}(\rho \log_2 \rho)$ is the von Neumann entropy of the state $\rho$. After a measurement on subsystem $A$ under projective operators $\{E_i^A\}$, the conditional state $\rho_i$ is given by \cite{nielsen_2000_book}
\begin{align}
	\rho_i=\frac{1}{p_i}(E_i^A\otimes I)\rho_{AB}(E_i^A\otimes I)
\end{align} 
with $p_i=\text{Tr}[(E_i^A\otimes I)\rho_{AB}(E_i^A\otimes I)]$, where $I$ is the identity operator. The classical mutual information, in this case, is quantified by
\begin{align}
	C_A(\rho_{AB})=S(\rho_B)-\min_{\{E_i^A\}}S(\rho_B|\{E_i^A\})
	\label{classical_mi}
\end{align}
The discrepancy between the quantum mutual information defined in (\ref{quantum_multual_information}) and the classical mutual information defined in (\ref{classical_mi}) defines the quantum discord as
\begin{align}
	D_A(\rho_{AB})=I(\rho_{AB})-C_A(\rho_{AB})
\end{align} 
The subscript $A$ in $D_A(\rho_{AB})$ means that the discord is calculated with respect to the subsystem $A$, and is called as left discord. It is interesting to note here that $D_A(\rho_{AB})$ is always non-negative and asymmetric with respect to subsystems $A$ and $B$ \cite{ollivier_2001}. Due to the complexity of calculating quantum discord of the state in higher dimensional systems, the concept of geometric quantum discord (GQD) has been introduced via the Hilbert-Schmidt norm.  Dakic et al. \cite{dakic_2010} introduced the geometric discord for the $2\otimes 2$ dimensional system described by the density operator $\rho_{AB}$. The two-qubit state $\rho_{AB}^{2\otimes 2}$ is given by
\begin{align}
	\begin{split}
		\rho_{AB}^{2\otimes 2}=&\frac{1}{4}\bigg(I_2\otimes I_2+\sum_{i=1}^{3}x_i \sigma_i\otimes I_2+ \sum_{i=1}^{3}y_i I_2 \otimes \sigma_i+\sum_{i,j=1}^{3}T_{ij}\sigma_i\otimes \sigma_j\bigg)
	\end{split}
\end{align}
where $\vb*{x}=(x_1,x_2,x_3)^T$, $\vb*{y}=(y_1,y_2,y_3)^T$, $T$ is the correlation matrix, $\sigma_i$'s are the Pauli matrices and $I_2$ is the identity matrix of order 2.\\
The geometric discord for two-qubit system can be defined as
\begin{align}
	D_G^{(2,2)}(\rho_{AB}^{2\otimes 2})=\min_{\chi_{AB}^{2\otimes 2}\in C} \normsq{\rho_{AB}^{2\otimes 2}-\chi_{AB}^{2\otimes 2}}_2=\min_{\chi_{AB}^{2\otimes 2}\in C}\text{Tr}[(\rho_{AB}^{2\otimes 2}-\chi_{AB}^{2\otimes 2})^2]
	\label{discord_general}
\end{align}
where $\normsq{A}_2=\text{Tr}(A^\dagger A)$, and $C$ denotes the set composed of all zero-discord states, i.e., classical-quantum states of the form
\begin{align}
\chi_{AB}^{2\otimes 2}=p_1\ket{\psi_1}\bra{\psi_1}\otimes \rho_1+(1-p_1)\ket{\psi_2}\bra{\psi_2}\otimes \rho_2
\end{align}
where $\{\ket{\psi_1},\ket{\psi_2}\}$ forms a single-qubit orthonormal basis, $\rho_1$ and $\rho_2$ are $2\times 2$ density matrices, and $p_1\geq0$. The Bloch vector representation of the zero-discord state $\chi_{AB}^{2\otimes 2}$ can be given as $\{t\vb*{e},\vb*{s_{+}},\vb*{e}\vb*{s_{-}^{T}}\}$, where $\norm{\vb*{e}}_2=1$, $\norm{\vb*{s_{\pm}}}_2\leq1$ and $t\in[-1,1]$. After solving the optimization problem given in (\ref{discord_general}), the parameters of the zero-discord state can be given as $t=\vb*{x}\vb*{e}$, $\vb*{s_{-}}=\vb*{y}$, and $\vb*{s_{+}}=T^T\vb*{e}$. Thus, the geometric discord of the two-qubit state described by the density operator $\rho_{AB}^{2\otimes 2}$ can be evaluated as
\begin{align}
	D_G^{(2,2)}(\rho_{AB}^{2\otimes 2})&=\frac{1}{4}(\normsq{\vb*{x}}_2+\normsq{T}_2-\lambda_{max})
\end{align}
where $\lambda_{max}$ is the largest eigenvalue of the matrix $\vb*{x}{\vb*{x}}^{T}+TT^T$.\\
Quantum discord is a useful concept with various applications in the areas related to quantum information theory, such as quantum teleportation \cite{adhikari_2012}, quantum cryptography \cite{Pirandola_2014}, remote state preparation \cite{pati_2000,dakic_2012}, and super dense coding \cite{shaukat_2022}. Recently, geometric discord has gained a lot of attention due its simple structure. In 2010, Luo and Fu calculated the simple and tight lower bound of geometric discord for an arbitrary state \cite{luo_2010}. Later, Wang et al. provided a lower bound, which is an approximation of GQD of the given two-qubit state \cite{wang_2024}.  Nevertheless, an exact analytical formula for geometric discord was put forward recently, in 2024, by Loubenets and Hanotel for arbitrary two qudits states \cite{loubenets_2024}. Various analytical formula of geometric discord for multipartite systems have already been proposed \cite{radhakrishnan_2020,zhu_2022,hassan_2024}. \\
On the practical aspects of QKD, including the measurement-free mediated semi-quantum protocols \cite{zhou_2024}, implementation security \cite{zapatero_2025}, measurement device independent QKD \cite{trenyi_2019}, and real-time microsatellite-based QKD \cite{li_2025}, which demonstrate the growing relevance of both experimental and theoretical advances in the field.  In addition to these, studies on noisy quantum channels have focused upon the critical impact of environmental noise on QKD \cite{teklu_2015,trapani_2015,ikuta_2016,adnane_2019}. Recently, it has been found that quantum discord plays a crucial role in quantum cryptography, specifically in quantum key distribution (QKD) \cite{Pirandola_2014}. In 2023, Lai et al. \cite{lai_2023} pointed out the importance of quantum correlations in ensuring secure communication.  Discord-based QKD protocols have also gained a lot of attention \cite{zhu_2022, wang_2024}. Gu et al. \cite{gu_2017} introduced the trusted noise QKD, and Bera et al. \cite{bera_2017} discussed the applications of quantum discord in the QKD. These results suggests that even in the absence of entanglement, quantum correlations like discord can still enable secure key distribution. However, despite all these studies, we observe that there is a gap where the role of GQD, has remained unnoticed in context of QKD. Thus, in this work, we will focus on the scenario where we make use of $2\otimes 2$ and $3\otimes 3$ dimensional private states, which securely carries the key part of the shared quantum state, and is responsible for the secure secret key generation \cite{Horodecki_2005_prl_94,Horodecki_2008}. \\
The aim of this study is two-fold. Firstly, we are interested in characterizing the GQD in case of two-qudit states. To do this, we derive an analytical expression of geometric discord for two-qutrit states and further generalize it for two-qudit systems. Using the analytical expression obtained, we quantify the quantum correlation present in a higher dimensional separable states, negative partial transpose entangled states (NPTES) and positive partial transpose entangled states (PPTES). We also study the relationship between the measure of entanglement, namely, negativity and the measure of general quantum correlation, namely, geometric discord. Secondly, we establish a new lower bound in terms of GQD on the distillable key rate. This will help in studying QKD protocols even when the communicating parties share a bipartite entangled composite system, with a separable subsystem having non-zero GQD. Therefore, if the distillable key rate, related with the GQD, is positive then it indicates the success of the key distribution protocol and in this way, we will be able to connect geometric discord directly to the privacy in quantum communication.

\section{Generalized geometric discord of a bipartite  system}
\noindent Brukner et.al. \cite{dakic_2010} derived the geometric discord for two-qubit system and in this section, we have adopted their strategy to derive the analytic expression of geometric discord for a two-qutrit system and then generalize it to the two-qudit system. Furthermore, we discuss a few examples where we used our derived formula to calculate the geometric discord of the separable states, the NPT entangled states (free entangled states) and the PPT entangled states (bound entangled states) respectively.

\subsection{Analytic expression for geometric discord of $3\otimes 3$ system}
\noindent To start with, we will first derive the expression of geometric discord of $3\otimes 3$ system and then find the expression of the geometric discord of $d_{1} \otimes d_{2}$ dimensional system. Let us consider the two-qutrit bipartite system described by the Hilbert space $\mathbb{H}_A\otimes \mathbb{H}_B$. Then a generalized two-qutrit state denoted by $\rho_{AB}^{3\otimes 3}$ can be expressed in a Bloch representation as \cite{ferraro_2010}
\begin{align}
	\begin{split}
		\rho_{AB}^{3\otimes 3}=&\frac{1}{9}\bigg(I_3 \otimes I_3 +\sum_{i=1}^{8} x_i \Lambda^{(i)}\otimes I_3 + \sum_{i=1}^{8} y_i I_3 \otimes \Lambda^{(i)} +\sum_{i,j=1}^{8}T_{ij} \Lambda^{(i)}\otimes \Lambda ^{(j)}\bigg)
	\end{split}
	\label{twoqutrit_our}
\end{align}
where $I_3$ denote the identity matrix of order 3 and $\Lambda^{(i)}, i\in \{1,2,\dots ,8\}$ represent the eight Gell-Mann matrices of order 3 given in (\ref{gellmann_basis}).
%\begin{align}
%\begin{split}
%	\Lambda^{(1)}=\begin{pmatrix}
%		0 & 1 & 0\\
%		1 &0 &0\\
%		0& 0&0
%	\end{pmatrix}; ~ \Lambda^{(2)}=\begin{pmatrix}
%		0 & 0 & 1\\
%		0 &0 &0\\
%		1& 0&0
%	\end{pmatrix}; ~ \Lambda^{(3)}=\begin{pmatrix}
%		0 & 0 & 0\\
%		0 &0 &1\\
%		0& 1&0
%	\end{pmatrix};\\
%	\Lambda^{(4)}=\begin{pmatrix}
%		0 & -i & 0\\
%		i &0 &0\\
%		0& 0&0
%	\end{pmatrix}; ~ \Lambda^{(5)}=\begin{pmatrix}
%		0 & 0 & -i\\
%		0 &0 &0\\
%		i& 0&0
%	\end{pmatrix}; ~ \Lambda^{(6)}=\begin{pmatrix}
%		0 & 0 & 0\\
%		0 &0 &-i\\
%		0& i&0
%	\end{pmatrix};\\
%	\Lambda^{(7)}=\begin{pmatrix}
%		1 & 0& 0\\
%		0 &-1 &0\\
%		0 & 0&0 
%	\end{pmatrix}; ~ \Lambda^{(8)}=\frac{1}{\sqrt{3}}\begin{pmatrix}
%		1 &0 & 0\\
%		0 & 1& 0\\
%		0 & 0 & -2
%	\end{pmatrix}	
%\end{split}
%\label{gell_mann_matrices}
%\end{align}
%The properties of the Gell-Mann matrices are defined in detail in chapter \ref{ch1}.\\
The coefficients $x_{i}$, $y_{i}$ and $T_{ij}$ of the state $\rho_{AB}^{3\otimes 3}$ can be calculated as 
\begin{align}
	\begin{split}
		x_i=&\text{Tr}[\rho_{AB}^{3\otimes 3}(\Lambda^{(i)}\otimes I_3)],~~i=1...8\\
		y_i=&\text{Tr}[\rho_{AB}^{3\otimes 3}(I_3 \otimes \Lambda^{(i)})],~~ i=1...8\\
		T_{ij}=&\text{Tr}[\rho_{AB}^{3\otimes 3}(\Lambda^{(i)}\otimes \Lambda^{(j)})],~~ i,j=1...8
	\end{split}
\end{align} 
If the coefficients $x_{i}$, $y_{i}$ denote the components of the Bloch vectors $\vb*{x}$, $\vb*{y}$ and $T_{ij}$ denote the components of the correlation tensor then the two-qutrit state $\rho_{AB}^{3\otimes 3}$ can be expressed in the form of the triplet as $\rho_{AB}^{3\otimes 3}=\{\vb*{x},\vb*{y}, T\}$. \\
Let $C$ be the set of two-qutrit zero-discord states, i.e., the set $C$ represent the set of two-qutrit classical-quantum states $\chi_{AB}^{(3\otimes3)}$, which can be expressed in the form as 
\begin{align}
	\chi_{AB}^{(3\otimes 3)}=p_1 \ket{\psi_1}\bra{\psi_1} \otimes \rho_1 +p_2 \ket{\psi_2}\bra{\psi_2} \otimes \rho_2 + p_3 \ket{\psi_3}\bra{\psi_3} \otimes \rho_3
\end{align}
where $p_1,~p_2$ and $p_3$ are non-negative numbers, such that $p_1+p_2+p_3=1$ and $\rho_k, ~ k=1,2,3$ denotes the single qutrit generalized density matrices, given by
\begin{align}
	\begin{split}
		\rho_1=\frac{1}{3} I_3 +\sum_{j=1}^{8} b_{j} \Lambda^{(j)} ,~ |\vb*{b}|\leq \sqrt{\frac{1}{3}}\\
		\rho_2=\frac{1}{3} I_3 +\sum_{j=1}^{8} c_{j} \Lambda^{(j)} ,~ |\vb*{c}|\leq \sqrt{\frac{1}{3}}\\
		\rho_3=\frac{1}{3} I_3 +\sum_{j=1}^{8} d_{j} \Lambda^{(j)} ,~ |\vb*{d}|\leq \sqrt{\frac{1}{3}}
	\end{split}
	\label{rho_k}
\end{align}
Here, $\vb*{b},\vb*{c}$ and $\vb*{d}$ are column vectors with each component $b_j=\frac{1}{2}\text{Tr}[\rho_1 \Lambda^{(j)}]$, $c_j=\frac{1}{2}\text{Tr}[\rho_2 \Lambda^{(j)}]$ and $d_j=\frac{1}{2}\text{Tr}[\rho_3 \Lambda^{(j)}]$ respectively.\\
The single-qubit states $\{\ket{\psi_1},\ket{\psi_2},\ket{\psi_3}\}$ forms an orthonormal basis, which satisfies the completeness relation i.e. $\ket{\psi_1}\bra{\psi_1}+\ket{\psi_2}\bra{\psi_2}+\ket{\psi_3}\bra{\psi_3}=I_3$. Let us choose the normalized states $\{\ket{\psi_1},\ket{\psi_2},\ket{\psi_3}\}$ as follows
\begin{align}
	\begin{split}
		\ket{\psi_1}&=\alpha \ket{0}+\beta \ket{1}+\gamma \ket{2}\\
		\ket{\psi_2}&=\frac{-\beta \ket{0}+\alpha \ket{1}}{\sqrt{\alpha^2+\beta^2}}\\
		\ket{\psi_3}&=\frac{-\alpha \gamma \ket{0}-\beta \gamma \ket{1}+(\alpha^2+\beta^2)\ket{2}}{\sqrt{\alpha^2+\beta^2}}
	\end{split}
	\label{psi}
\end{align}
where $\alpha,\beta,\gamma\in \mathbb{R}$ satisfy the normalization condition $\alpha^2+\beta^2+\gamma^2=1$.\\
In terms of triplet, the zero-discord state $\chi_{AB}^{3\otimes 3}$ can be expressed as $\chi_{AB}^{3\otimes 3}=\{a_1^{(i)}t_1+a_2^{(i)}t_2, \vb*{u}, S\}$. The first term of the triplet is given by
\begin{eqnarray}
	a_1^{(i)}t_1+a_2^{(i)}t_2=\sum_{k=1}^{2}a_{k}^{(i)}t_{k},~i=1,2,\dots,8
\end{eqnarray}
where $a_k^{(i)}=\bra{\psi_k}\Lambda^{(i)}\ket{\psi_k}$,
for $k=1,2$, and $t_1=p_1-p_3$, $t_2=p_2-p_3$.\\
The second term of the triplet is given by the eight component vector $\vb*{u}$ which can be written as
\begin{align}
	\begin{split}
		\vb*{u}=   \bigg(&\text{Tr}\left[\left(\sum_{k=1}^{3}p_k \rho_k\right)\Lambda^{(1)}\right],\text{Tr}\left[\left(\sum_{k=1}^{3}p_k\rho_k\right)\Lambda^{(2)}\right],\dots, \text{Tr}\left[\left(\sum_{k=1}^{3}p_k\rho_k\right)\Lambda^{(8)}\right]\bigg)
	\end{split}    
\end{align}
%We observe that $a_1^{(i)}t_1+a_2^{(i)}t_2$ and $\vb*{u}$ represent the components of the Bloch vectors with respect to the first and the second qubit respectively.
The elements of the third term of the triplet denoted by $S$ are given by
\begin{align}
	S^{(i,j)}=\vb*{a^{(i)}}\cdot \vb*{r^{(j)}}=\sum_{k=1}^{2}a_{k}^{(i)}r_{k}^{(j)},~ i,j=1...8
\end{align}
where $r_{1}^{(j)}$ and $r_{2}^{(j)}$ are given by 
\begin{eqnarray}
	&&r_{1}^{(j)}=\text{Tr}[(p_1\rho_1-p_3\rho_3)\Lambda^{(j)}],j=1...8\nonumber\\&&
	r_{2}^{(j)}=\text{Tr}[(p_2\rho_2-p_3\rho_3)\Lambda^{(j)}],j=1...8
\end{eqnarray}
It can be observed here that $S^{(i,j)}, i,j=1,2,\dots, 8$ denotes the matrix elements of a $8\times 8$ correlation matrix $S$ of the zero-discord state $\chi_{AB}^{3\otimes 3}$. Additionally, the components to the Bloch vectors of the state $\chi_{AB}^{3\otimes 3}$ have $\normsq{\vb*{a^{(i)}}}_2=\frac{4}{3}$, ~$\normsq{\vb*{u}}_2\leq\frac{1}{3}$,~ and $\normsq{S}_2\leq\frac{4}{9}$,~$k=1,2,3$,~$i=1,2,\dots, 8$.

\subsubsection{Determination of triplet $\{\vb*{a_1^{(i)}}t_1+\vb*{a_2^{(i)}}t_2, \vb*{u}, S\}$ of the $3 \otimes 3$ dimensional state $\chi_{AB}^{3\otimes 3}$}
\noindent We are now in a position to calculate the first, second and third component of the triplet such as $\vb*{a_1^{(i)}}t_1+\vb*{a_2^{(i)}}t_2$, $\vb*{u}$ and the matrix element of the correlation matrix of $S$.
\begin{enumerate}
\item[(i)] \textbf{Calculation of the first component of the triplet:}\\
Let us start with $\text{Tr}\left[\chi_{AB}^{3\otimes 3}(\Lambda^{(i)}\otimes I_3)\right]$, which represent the $i^{th}$ component of the local Bloch vector of the subsystem $A$. It is given by 
\begin{align}
		\text{Tr}\left[\chi_{AB}^{3\otimes 3}(\Lambda^{(i)}\otimes I_3)\right]=&p_1 \bra{\psi_1}\Lambda^{(i)}\ket{\psi_1}+p_2 \bra{\psi_2}\Lambda^{(i)}\ket{\psi_2}+p_3 \bra{\psi_3}\Lambda^{(i)}\ket{\psi_3},~i=1,2,\dots,8
		% \text{Tr}[(\ket{\psi_1}\bra{\psi_1}\Lambda^{(i)})\otimes\rho_1]\\&+p_2 \text{Tr}[(\ket{\psi_2}\bra{\psi_2}\Lambda^{(i)})\otimes\rho_2]\\
		%	&+p_3 \text{Tr}[(\ket{\psi_3}\bra{\psi_3}\Lambda^{(i)})\otimes\rho_3]
		\label{trchix}
\end{align}
Using the completeness relation $\ket{\psi_1}\bra{\psi_1}+\ket{\psi_2}\bra{\psi_2}+\ket{\psi_3}\bra{\psi_3}=I_3$, we have
\begin{align}
	\begin{split}
		%\ket{\psi_1}\bra{\psi_1}+\ket{\psi_2}\bra{\psi_2}+\ket{\psi_3}\bra{\psi_3}&=I_3\\	%\ket{\psi_1}\bra{\psi_1}\Lambda^{(i)}+\ket{\psi_2}\bra{\psi_2}\Lambda^{(i)}+\ket{\psi_3}\bra{\psi_3}\Lambda^{(i)}&=I_3 \Lambda^{(i)}\\	%\text{Tr}\left[\ket{\psi_1}\bra{\psi_1}\Lambda^{(i)}+\ket{\psi_2}\bra{\psi_2}\Lambda^{(i)}+\ket{\psi_3}\bra{\psi_3}\Lambda^{(i)}\right]&=\text{Tr}\left[\Lambda^{(i)}\right]=0\\	%\bra{\psi_1}\Lambda^{(i)}\ket{\psi_1}+\bra{\psi_2}\Lambda^{(i)}\ket{\psi_2}+\bra{\psi_3}\Lambda^{(i)}\ket{\psi_3}&=0\\
		\bra{\psi_3}\Lambda^{(i)}\ket{\psi_3}=-\bra{\psi_1}\Lambda^{(i)}\ket{\psi_1}-\bra{\psi_2}&\Lambda^{(i)}\ket{\psi_2},~i=1,2,\dots,8
	\end{split}
	\label{trchix_prop}
\end{align}
Let $a_k^{(i)}=\bra{\psi_k}\Lambda^{(i)}\ket{\psi_k}$ for $i=1,2,\dots, 8$ and $k=1,2$. \\
Using (\ref{trchix_prop}) in (\ref{trchix}), we get
\begin{align}
	\begin{split}
		\text{Tr}\left[\chi_{AB}^{3\otimes 3}(\Lambda^{(i)}\otimes I_3)\right]=&a_1^{(i)} (p_1-p_3)+a_2^{(i)}(p_2-p_3),~i=1,2,\dots,8
	\end{split}
	\label{ex5.2.12}
\end{align}
Further, substituting $t_1=p_1-p_3$ and $t_2=p_2-p_3$, the expression (\ref{ex5.2.12}) reduces to
\begin{align}
	\text{Tr}\left[\chi_{AB}^{3\otimes 3}(\Lambda^{(i)}\otimes I_3)\right]=& a_1^{(i)}t_1+a_2^{(i)}t_2\equiv \sum_{k=1}^2 a_k^{(i)} t_k, ~i=1,2,\dots,8
	\label{trchix_fin}
\end{align}
%where $\vb*{a^{(i)}}=(a_1^{(i)},a_2^{(i)})$ and $\vb*{t}=(t_1,t_2)^T$.\\
Now it can be seen that $a_1^{(i)}$ and $a_2^{(i)}$ take eight values when $i=1,2,\dots,8$. Therefore, $a_1^{(i)}$ and $a_2^{(i)}$ can be considered as a eight-component vector, which can be expressed as $\vb*{a_k^{(i)}}=(a_k^{(1)},a_k^{(2)},\dots, a_k^{(8)})^T,~k=1,2$. Using (\ref{psi}), the component of the vectors $\vb*{a_1^{(i)}}$ and $\vb*{a_2^{(i)}}$ can be calculated as
\begin{align}
	\begin{split}
		\vb*{a_1^{(i)}}&= \bigg(
		2 \alpha \beta~~~ 2 \alpha \gamma ~~~2 \beta \gamma	~~~0~~~0~~~0~~~\alpha^2-\beta^2~~~ \frac{1}{\sqrt{3}}(\alpha^2+\beta^2-2\gamma^2)\bigg)^T\\		
		\vb*{a_2^{(i)}}&=\bigg(\frac{-2 \alpha \beta}{\alpha^2+\beta^2}~~~0~~~0~~~0~~~0	~~~0~~~	\frac{\beta^2-\alpha^2}{\alpha^2+\beta^2}	~~~\frac{1}{\sqrt{3}}\bigg)^T\\
		%\vb*{a_3^{(i)}}&=\bigg(\frac{2 \alpha \beta \gamma^2}{\alpha^2+\beta^2}	~-2 \alpha \gamma~-2 \beta \gamma ~	0~0~0~\frac{(\alpha^2-\beta^2)\gamma^2}{\alpha^2+\beta^2}~\frac{\gamma^2-2(\alpha^2+\beta^2)}{\sqrt{3}}\bigg)^  T
	\end{split}
	\label{a_k^{(i)} vectors}
\end{align}
Thus, using (\ref{a_k^{(i)} vectors}), $\vb*{a_1^{(i)}}t_1+\vb*{a_2^{(i)}}t_2$ can be calculated as
%We are now in a position to calculate the norm of the vectors $\vb*{a_1^{(i)}}$ and $\vb*{a_2^{(i)}}$, using the normalization condition $\alpha^2+\beta^2+\gamma^2=1$.
% \begin{align}
	% 	\normsq{\vb*{a_1^{(i)}}}&=\text{Tr}~{\vb*{a_1^{(i)}}}^T \vb*{a_1^{(i)}}=\frac{4}{3}\\
	% 	\normsq{\vb*{a_2^{(i)}}}&=\text{Tr}~{\vb*{a_2^{(i)}}}^T \vb*{a_2^{(i)}}=\frac{4}{3}\\
	% %\normsq{\vb*{a_3^{(i)}}}&=\text{Tr}~\vb*{a_3^{(i)}}^T \vb*{a_3^{(i)}}=\frac{4}{3}
	% 	\label{norm a1 and a2}
	% \end{align}

%Now we can proceed to find $\normsq{\vb*{a^{(i)}}\cdot\vb{t}}_2$. From (\ref{a_k^{(i)} vectors}) we have $\vb*{a_1^{(i)}}$ and $\vb*{a_2^{(i)}}$. To find $\normsq{\vb*{a^{(i)}}\cdot\vb{t}}_2$, we first find $\vb*{a^{(i)}}\cdot\vb{t}$
\begin{align}
		\vb*{a_1^{(i)}}t_1+\vb*{a_2^{(i)}}t_2	=&\begin{pmatrix}
			2\alpha \beta \left(t_1-\frac{t_2}{\alpha^2+\beta^2}\right)	\\
			2 \alpha \gamma t_1	\\
			2 \beta \gamma t_1	\\
			0	\\
			0	\\
			0	\\
			(\alpha^2-\beta^2) \left(t_1-\frac{t_2}{\alpha^2+\beta^2}\right)	\\
			\frac{1}{\sqrt{3}}\left((\alpha^2+\beta^2-2\gamma^2)t_1+t_2\right)
		\end{pmatrix}
\end{align}
% Therefore, we get
% \begin{align}
	% 	\begin{split}
		% 		\normsq{a_1^{(i)}t_1+a_2^{(i)}t_2}_2=& \text{Tr}(a_1^{(i)}t_1+a_2^{(i)}t_2)^T (a_1^{(i)}t_1+a_2^{(i)}t_2)\\
		% 		=&4\alpha^2\beta^2 \left(t_1-\frac{t_2}{\alpha^2+\beta^2}\right)^2 +4\alpha^2\gamma^2 t_1^2 +4 \beta^2 \gamma^2 t_1^2 \\
		% 		&+(\alpha^2-\beta^2)^2 \left(t_1-\frac{t_2}{\alpha^2+\beta^2}\right)^2 \\
		% 		&+ \frac{1}{3} \left((\alpha^2+\beta^2-2\gamma^2)t_1+t_2\right)^2\\
		% 		=&(4\alpha^2\beta^2+(\alpha^2-\beta^2))\left(t_1-\frac{t_2}{\alpha^2+\beta^2}\right)^2 \\
		% 		&+4 \gamma^2t_1^2 (\alpha^2+\beta^2) +\frac{1}{3}((1-3\gamma^2)t_1+t_2)^2\\
		% 		=&(1-\gamma^2)^2 \left(t_1-\frac{t_2}{1-\gamma^2}\right)^2\\
		% 		&+4 \gamma^2 t_1^1 (1-\gamma^2) +\frac{1}{3}((1-3\gamma^2)t_1+t_2)^2\\
		% 		=&\frac{4}{3} (t_1^2+t_2^2-t_1 t_2)
		% 	\end{split}
	% 	\label{norm a1 t1+a2 t2}
	% \end{align}
\item[(ii)] \textbf{Calculation of the second component of the triplet:}\\
\noindent Let us now begin by considering $\text{Tr}\left[\chi_{AB}^{3\otimes 3}(I_3 \otimes \Lambda^{(i)})\right]$, which represent the $i^{th}$ component of the local Bloch vector of the subsystem $B$. It is given by 
\begin{align}
	\begin{split}
		\text{Tr}\left[\chi_{AB}^{3\otimes 3}(I_3 \otimes \Lambda^{(i)})\right]
		%p_1 \text{Tr}[\ket{\psi_1}\bra{\psi_1}\otimes \rho_1\Lambda^{(i)}]\\
		%	&+p_2 \text{Tr}[\ket{\psi_2}\bra{\psi_2}\otimes \rho_2\Lambda^{(i)}]\\
		%	&+p_3 \text{Tr}[\ket{\psi_3}\bra{\psi_3}\otimes \rho_3\Lambda^{(i)}]\\
		%&=p_1 \braket{\psi_1}{\psi_1} \text{Tr}(\rho_1\Lambda^{(i)})+p_2 \braket{\psi_2}{\psi_2} \text{Tr}(\rho_2\Lambda^{(i)})\\
		%	&+p_3 \braket{\psi_3}{\psi_3} \text{Tr}(\rho_3\Lambda^{(i)})\\
		%&=p_1 \text{Tr}(\rho_1\Lambda^{(i)})+p_2\text{Tr}(\rho_2\Lambda^{(i)})+p_3\text{Tr}(\rho_3\Lambda^{(i)})\\
		&=\text{Tr}\left[(p_1\rho_1+p_2\rho_2+p_3\rho_3)\Lambda^{(i)}\right]
		\label{trchiy}
	\end{split}
\end{align}
Let $u_i=\text{Tr}\left[(p_1\rho_1+p_2\rho_2+p_3\rho_3)\Lambda^{(i)}\right]$ represent $i^{th}$ component of a eight-component vector (say $\vb*{u}$). Therefore, we find that
%We can now find the general form and norm of the second component $\vb*{u}$, of the triplet associated with $\chi_{AB}^{3\otimes 3}$. We have
\begin{align}
		u_i=& \text{Tr}\left[(p_1\rho_1+p_2\rho_2+p_3\rho_3)\Lambda^{(i)}\right]\notag\\
		=&p_1 \text{Tr}(\rho_1 \Lambda^{(i)})+p_2 \text{Tr}(\rho_2 \Lambda^{(i)})+p_3 \text{Tr}(\rho_3 \Lambda^{(i)})\notag\\
		=& p_1 b_i +p_2 c_i +p_3 d_i
\end{align}
where $b_i=\frac{1}{2}\text{Tr}[\rho_1 \Lambda^{(i)}]$, $c_i=\frac{1}{2}\text{Tr}[\rho_2 \Lambda^{(i)}]$ and $d_i=\frac{1}{2}\text{Tr}[\rho_3 \Lambda^{(i)}], ~i=1,2,\dots, 8$.
%where $\rho_1, ~ \rho_2$ and $\rho_3$ are defined in (\ref{rho_k}).\\
Therefore, we obtain
\begin{align}
	\vb*{u}= \begin{pmatrix}
		p_1 b_1+p_2 c_1+p_3 d_1	\\
		p_1 b_2+p_2 c_2+p_3 d_2		\\
		p_1 b_3+p_2 c_3+p_3 d_3		\\
		p_1 b_4+p_2 c_4+p_3 d_4		\\
		p_1 b_5+p_2 c_5+p_3 d_5		\\
		p_1 b_6+p_2 c_6+p_3 d_6		\\
		p_1 b_7+p_2 c_7+p_3 d_7		\\
		p_1 b_8+p_2 c_8+p_3 d_8
	\end{pmatrix}
\end{align}
% Therefore, we obtain 
% \begin{align}
	% 	\begin{split}
		% 		\normsq{\vb*{u}}_2=&\text{Tr}(u^T u)=\sum_{i=1}^{8}(p_1 b_i +p_2 c_i +p_3 d_i)^2\\
		% 		=&p_1^2 \sum_{i=1}^{8} b_i^2 +p_2^2 \sum_{i=1}^{8} c_i^2 +p_3^2 \sum_{i=1}^{8} d_i^2 +2 p_1 p_2 \sum_{i=1}^{8} b_i c_i  \\
		% 		&+2 p_2 p_3 \sum_{i=1}^{8} c_i d_i +2p_1 p_2 \sum_{i=1}^{8} b_i d_i
		% 	\end{split}
	% \end{align}
% Now using $|\vb*{b}|\leq \sqrt{\frac{1}{3}},~|\vb*{c}|\leq \sqrt{\frac{1}{3}},~ |\vb*{d}|\leq \sqrt{\frac{1}{3}}$, and Cauchy-Schwarz inequality i.e.,\\
% $\left(\sum_{i=1}^{8}b_i c_i\right)^2\leq \left(\sum_{i=1}^{8}b_i^2\right)\left(\sum_{i=1}^{8}c_i^2\right)$,\\
% $\left(\sum_{i=1}^{8}c_i d_i\right)^2\leq \left(\sum_{i=1}^{8}c_i^2\right)\left(\sum_{i=1}^{8}d_i^2\right)$, and \\
% $\left(\sum_{i=1}^{8}b_i d_i\right)^2\leq \left(\sum_{i=1}^{8}b_i^2\right) \left(\sum_{i=1}^{8}d_i^2\right)$, we get
% \begin{align}
	% 	\begin{split}
		% 		\normsq{\vb*{u}}_2\leq& \frac{1}{3}p_1^2 +\frac{1}{3}p_2^2+ \frac{1}{3} p_3^2 +2 p_1 p_2 \sqrt{\left(\sum_{i=1}^{8}b_i^2\right)\left(\sum_{i=1}^{8}c_i^2\right)}\\
		% 		&+2 p_2 p_3 \sqrt{\left(\sum_{i=1}^{8}c_i^2\right)\left(\sum_{i=1}^{8}d_i^2\right)} \\
		% 		&+2 p_1 p_3 \sqrt{\left(\sum_{i=1}^{8}b_i^2\right)\left(\sum_{i=1}^{8}d_i^2\right)}\\
		% 		\leq & \frac{1}{3}p_1^2 +\frac{1}{3}p_2^2+ \frac{1}{3} p_3^2 +\frac{2}{3} p_1 p_2 +\frac{2}{3} p_2 p_3 +\frac{2}{3} p_1 p_3\\
		% 		\leq & \frac{1}{3} (p_1+p_2+p_3)^2=\frac{1}{3}
		% 	\end{split}
	% 	\label{norm s+}
	% \end{align}
% Therefore, we get $\normsq{u}\leq \frac{1}{3}$.
Thus, the second term of the triplet is given by the eight component vector $\vb*{u}$, which can be written as
\begin{align}
	\begin{split}
		\vb*{u}=   \bigg(&\text{Tr}\left[\left(\sum_{k=1}^{3}p_k \rho_k\right)\Lambda^{(1)}\right],\text{Tr}\left[\left(\sum_{k=1}^{3}p_k\rho_k\right)\Lambda^{(2)}\right],\dots, \text{Tr}\left[\left(\sum_{k=1}^{3}p_k\rho_k\right)\Lambda^{(8)}\right]\bigg)
	\end{split}    
\end{align}
%We observe that $a_1^{(i)}t_1+a_2^{(i)}t_2$ and $\vb*{u}$ represent the components of the Bloch vectors with respect to the first and the second qubit respectively.
\item[(iii)] \textbf{Calculation of the third component of the triplet, i.e. matrix element of the correlation matrix of $S$:}\\
\noindent Let us consider the term $\text{Tr}\left[\chi_{AB}^{3\otimes 3}(\Lambda^{(i)} \otimes \Lambda^{(j)})\right]$ which can be denoted as the $(i,j)^{th}$ term of the correlation matrix $S$. For all $i,j=1,2,\dots,8$, $\text{Tr}\left[\chi_{AB}^{3\otimes 3}(\Lambda^{(i)} \otimes \Lambda^{(j)})\right]$ is denoted by $S^{(i,j)}$, and can be expressed as
\begin{align}
		S^{(i,j)}=\text{Tr}\left[\chi_{AB}^{3\otimes 3}(\Lambda^{(i)} \otimes \Lambda^{(j)})\right]
		&=a_1^{(i)} \text{Tr}\left[(p_1\rho_1-p_3\rho_3)\Lambda^{(j)}\right]+a_2^{(i)}\text{Tr}\left[(p_2\rho_2-p_3\rho_3)\Lambda^{(j)}\right]\notag\\
		&=\sum_{k=1}^{2}a_k^{(i)} \text{Tr}[(p_k\rho_k-p_3\rho_k)\Lambda^{(j)}]
	\label{trchit}
\end{align}
Using (\ref{rho_k}), the matrix element of the correlation matrix given in (\ref{trchit}) reduces to
	\begin{align}
			S^{(i,j)}&=
			%a_1^{(i)}\text{Tr}\left[(p_1\rho_1-p_3\rho_3)\Lambda^{(j)}\right]+a_2^{(i)}\text{Tr}\left[(p_2\rho_2-p_3\rho_3)\Lambda^{(j)}\right]\\
			%=&a_1^{(i)}\text{Tr}\left[\left(p_1 \left(\frac{1}{3} I_3 +\sum_{i=1}^{8} b_i \Lambda^{(i)}\right)-p_3 \left(\frac{1}{3} I_3 +\sum_{i=1}^{8} d_i\Lambda^{(i)}\right)\right) \Lambda^{(j)}\right]+\\
			%&a_2^{(i)}\text{Tr}\left[\left(p_2\left(\frac{1}{3} I_3 +\sum_{i=1}^{8} c_i \Lambda^{(i)}\right)-p_3 \left(\frac{1}{3} I_3 +\sum_{i=1}^{8} d_i \Lambda^{(i)}\right)\right)\Lambda^{(j)}\right]\\
			a_1^{(i)} (p_1 b_j-p_3 d_j)+a_2^{(i)} (p_2 c_j-p_3 d_j)\notag\\
			&=\vb*{a^{(i)}}\cdot \vb*{r^{(j)}}=\sum_{k=1}^{2}a_{k}^{(i)}r_{k}^{(j)},~ i,j=1...8
	\end{align}
where $r_{1}^{(j)}$ and $r_{2}^{(j)}$ are given by 
\begin{eqnarray}
	&&r_{1}^{(j)}=\text{Tr}[(p_1\rho_1-p_3\rho_3)\Lambda^{(j)}],j=1...8\nonumber\\&&
	r_{2}^{(j)}=\text{Tr}[(p_2\rho_2-p_3\rho_3)\Lambda^{(j)}],j=1...8
\end{eqnarray}
It can be observed here that $S^{(i,j)}, i,j=1,2,\dots, 8$ denotes the matrix elements of a $8\times 8$ correlation matrix $S$ of the zero-discord state $\chi_{AB}^{3\otimes 3}$.
\end{enumerate}
\subsubsection{Geometric discord of $3\otimes 3$ dimensional system}
\noindent Now, we are in a position to calculate the geometric discord of a bipartite $3 \otimes 3$ system. Geometric discord of a bipartite $3 \otimes 3$ system described by the density operator $\rho_{AB}^{3\otimes 3}$ is defined as the  minimum Hilbert Schmidt distance between $\rho_{AB}^{3\otimes 3}$ and the zero discord state $\chi_{AB}^{3\otimes 3}$, which is given by \cite{witte_1999,left_discord} \vspace*{-3mm}
\begin{align}
		D^{(3,3)}_G(\rho_{AB}^{3\otimes 3})&=\min_{\chi_{AB}^{3\otimes 3}}\normsq{\rho_{AB}^{3\otimes 3}-\chi_{AB}^{3\otimes 3}}_2=\min_{\chi_{AB}^{3\otimes 3}} \text{Tr}(\rho_{AB}^{3\otimes 3}-\chi_{AB}^{3\otimes 3})^2\notag\\
		&=\min_{\chi_{AB}^{3\otimes 3}}(\normsq{\rho_{AB}^{3\otimes 3}}_2+\normsq{\chi_{AB}^{3\otimes 3}}_2-2\text{Tr}(\rho_{AB}^{3\otimes 3} \chi_{AB}^{3\otimes 3}))
	\label{norm_rho-chi_formula}
\end{align}
Recalling the two-qutrit density matrix $\rho_{AB}^{3\otimes 3}$, defined in (\ref{twoqutrit_our}), we have $\normsq{\rho_{AB}^{3\otimes 3}}_2=\text{Tr}[(\rho_{AB}^{3\otimes 3})^\dagger \rho_{AB}^{3\otimes 3}]=\text{Tr}[(\rho_{AB}^{3\otimes 3})^2]$. Using the properties of Gell-Mann matrices for the two-qutrit state $\rho_{AB}^{3\otimes 3}$ defined in (\ref{twoqutrit_our}), we have \vspace*{-3mm}
\begin{align}
		\normsq{\rho_{AB}^{3\otimes 3}}_2&=\frac{1}{81}\left(9+ 6 \sum_{i=1}^{8} x_i^2+6 \sum_{i=1}^{8} y_i^2+4 \sum_{i,j=1}^{8} T_{ij}^2\right)\notag\\
		&=\frac{1}{81}\left(9+ 6 \normsq{\vb*{x}}_2+6\normsq{\vb*{y}}_2+4 \normsq{T_{ij}}_2\right)
	\label{norm rho}
\end{align}
Proceeding analogously like $\normsq{\rho_{AB}^{3\otimes 3}}_2$, we can use the triplet form of the zero discord state $\chi_{AB}^{3\otimes 3}$ and then we can derive the value of $\normsq{\chi_{AB}^{3\otimes 3}}_2$ as follows.
%  We know that $\rho$ can be expressed in form a triplet $\{\vb*{x},\vb*{y},T\}$.  In a similar fashion, we can express the zero-discord state $\chi_{AB}^{3\otimes 3}$ by the triplet $\{\vb*{a_1^{(i)}}t_1+\vb*{a_2^{(i)}}t_2, \vb*{u},S\}$. Thus, we get $\normsq{\chi}_2$ as follows
\begin{align}
	\normsq{\chi_{AB}^{3\otimes 3}}_2=\frac{1}{81}\left(9+ 6 \normsq{\vb*{a_1^{(i)}}t_1+\vb*{a_2^{(i)}}t_2}_2+6\normsq{\vb*{u}}_2+4\normsq{S}_2\right)
	\label{norm chi}
\end{align}
%Now, substituting the value of $\normsq{\rho_{AB}^{3\otimes 3}}_2$ and $\normsq{\chi_{AB}^{3\otimes 3}}_2$ in terms of the triplets $\{\vb*{x},\vb*{y},T\}$ and $\{a_1^{(i)}t_1+a_2^{(i)}t_2, \vb*{u}, S\}$, 
Now we are in a position  to minimize $\normsq{\rho_{AB}^{3\otimes 3}-\chi_{AB}^{3\otimes 3}}_2$, over the parameters of the zero-discord state $\chi_{AB}^{3\otimes 3}$. To do this, the expression of $\normsq{\rho_{AB}^{3\otimes 3}-\chi_{AB}^{3\otimes 3}}_2$ can be written in the form as
\begin{align}
	\begin{split}
		\normsq{\rho_{AB}^{3\otimes 3}-\chi_{AB}^{3\otimes 3}}_2&=\frac{2}{81} \left(3 \normsq{\vb*{x}}_2+3\normsq{\vb*{y}}_2+2 \normsq{T}_2\right)+\frac{6}{81}\normsq{\vb*{u}}_2-\frac{12}{81}\vb*{y}\cdot\vb{u}+h+g
	\end{split}
	\label{rhomin_c1}
\end{align}
where $T$ is the correlation matrix of $\rho_{AB}^{3\otimes 3}$, and $h$ and $g$ are given by
\begin{align}
	\begin{split}
		h=&\frac{1}{81}\bigg(8(t_1^2+t_2^2-t_1t_2)-12(t_1{\vb*{x}}^T\vb{a_1^{(i)}}+t_2{\vb*{x}}^T \vb*{a_2^{(i)}})\bigg)\\
		g=&\frac{4}{81} \bigg(\normsq{\vb*{a_1^{(i)}}{\vb*{r_1^{(j)}}}^T}_2-\frac{2}{3} {\vb*{r_1^{(j)}}}^T\vb{r_2^{(j)}}-\frac{2}{3} {\vb*{r_2^{(j)}}}^T\vb{r_1^{(j)}}+\normsq{\vb*{a_2^{(i)}}{\vb*{r_2^{(j)}}}^T}_2\bigg)-\frac{8}{81} \bigg({\vb*{r_1^{(j)}}}^T T \vb*{a_1^{(i)}}+{\vb*{r_2^{(j)}}}^T T \vb*{a_2^{(i)}}\bigg)
	\end{split}
	\label{h_g_func}
\end{align}
The eight component vectors $\vb*{x},\vb*{y}$ and $\vb*{r_k^{(j)}}$ may be expressed in the form as
\begin{align}
\begin{split}
\vb*{x}=&(x_1~~~x_2~~~x_3~~~x_4~~~x_5~~~x_6~~~x_7~~~x_8)^T\\ \vb*{y}=&(y_1~~~y_2~~~y_3~~~y_4~~~y_5~~~y_6~~~y_7~~~y_8)^T\\ \vb*{r_k^{(j)}}=&(r_k^{(1)}~~~r_k^{(2)}~~~r_k^{(3)}~~~r_k^{(4)}~~~r_k^{(5)}~~~r_k^{(6)}~~~r_k^{(7)}~~~r_k^{(8)})^T
\end{split}
\end{align}
where $r_k^{(j)}=\text{Tr}[(p_k\rho_k-p_3\rho_k)\Lambda^{(j)}]$ for $k=1,2, ~j=1,2,\dots,8$. \\
%If the second derivative is positive, the minimum occurs at the points obtained by putting the first derivative equals to zero. Therefore, we
To minimize $\normsq{\rho_{AB}^{3\otimes 3}-\chi_{AB}^{3\otimes 3}}_2$, we calculate the partial derivative of $\normsq{\rho_{AB}^{3\otimes 3}-\chi_{AB}^{3\otimes 3}}_2$ with respect to the parameters $t_1,t_2,\vb*{u},\vb*{r_1^{(j)}}$ and $\vb*{r_2^{(j)}}$ and equate each partial derivative to zero.
\begin{align}
		\frac{\partial\normsq{\rho_{AB}^{3\otimes 3}-\chi_{AB}^{3\otimes 3}}_2}{\partial t_1}&=0
		%\frac{8}{81}2t_1-\frac{8}{81}t_2-\frac{2}{81}6{\vb*{x}}^T\vb{a_1^{(i)}}=0\\
		\implies4t_1-2t_2=3{\vb*{x}}^T\vb{a_1^{(i)}}\label{t1t2}\\
		\frac{\partial\normsq{\rho_{AB}^{3\otimes 3}-\chi_{AB}^{3\otimes 3}}_2}{\partial t_2}&=0
		%\frac{8}{81}2t_2-\frac{8}{81}t_1-\frac{2}{81}6{\vb*{x}}^T\vb{a_2^{(i)}}=0\\
		\implies4t_2-2t_1=3{\vb*{x}}^T\vb{a_2^{(i)}}\label{t2t1}\\
		\frac{\partial \normsq{\rho_{AB}^{3\otimes 3}-\chi_{AB}^{3\otimes 3}}_2}{\partial \vb*{u}}&=0
		%\frac{6}{81}2\vb{u}-\frac{2}{81}6\vb{y}=0\\
		\implies\vb{u}=\vb*{y}\label{s+y}\\
		\frac{\partial \normsq{\rho_{AB}^{3\otimes 3}-\chi_{AB}^{3\otimes 3}}_2}{\partial \vb*{r_1^{(j)}}}&=0
		%\implies\frac{8}{81}&\vb*{r_1^{(j)}}{\vb*{a_1^{(i)}}}^T\vb{a_1^{(i)}}-\frac{8}{81}T\vb{a_1^{(i)}}-\frac{16}{81\times 3}\vb*{r_2^{(j)}}=0\\
		\implies \vb*{r_2^{(j)}}=\frac{3}{2}(\vb*{r_1^{(j)}}{\vb*{a_1^{(i)}}}^T\vb{a_1^{(i)}}-T\vb{a_1^{(i)}})\label{s-2}\\
		\frac{\partial \normsq{\rho_{AB}^{3\otimes 3}-\chi_{AB}^{3\otimes 3}}_2}{\partial \vb*{r_2^{(j)}}}&=0
		%\implies \frac{8}{81}&\vb*{r_2^{(j)}}{\vb*{a_2^{(i)}}}^T\vb{a_2^{(i)}}-\frac{8}{81}T\vb{a_2^{(i)}}-\frac{16}{81\times 3}\vb*{r_1^{(j)}}=0\\
		\implies \vb*{r_1^{(j)}}=\frac{3}{2}(\vb*{r_2^{(j)}}{\vb*{a_2^{(i)}}}^T\vb{a_2^{(i)}}-T\vb{a_2^{(i)}})\label{s-1}
\end{align}
Solving the equations (\ref{t1t2}) and (\ref{t2t1}), we get
\begin{align}
	\begin{split}
		t_1=&{\vb*{x}}^T\vb{a_1^{(i)}}+\frac{1}{2}{\vb*{x}}^T\vb{a_2^{(i)}}\\
		t_2=&\frac{1}{2}{\vb*{x}}^T\vb{a_1^{(i)}}+{\vb*{x}}^T\vb{a_2^{(i)}}
	\end{split}
	\label{t1,t2 final}
\end{align}
% From (\ref{s+y}), we get
% \begin{align}
	% 	\vb*{u}=\vb*{y}
	% 	\label{s+y final}
	% \end{align}
Further, solving (\ref{s-2}) and (\ref{s-1}), we get
\begin{align}
	\begin{split}
		\vb*{r_1^{(j)}}=&\frac{3}{4} T\left(\vb*{a_1^{(i)}}\left({\vb*{a_2^{(i)}}}^T\vb{a_2^{(i)}}\right)+\frac{2}{3}\vb*{a_2^{(i)}}\right)\\
		\vb*{r_2^{(j)}}=&\frac{3}{4} T\left(\vb*{a_2^{(i)}}\left({\vb*{a_1^{(i)}}}^T\vb{a_1^{(i)}}\right)+\frac{2}{3}\vb*{a_1^{(i)}}\right)
	\end{split}
	\label{s-12 final}
\end{align}
%Using (\ref{s+y}), (\ref{t1,t2 final}) and (\ref{s-12 final}) in (\ref{rhomin_c1}) and (\ref{h_g_func}), we get
%\begin{align}
%	\begin{split}
%		\normsq{\rho_{AB}^{3\otimes 3}-\chi_{AB}^{3\otimes 3}}_2&=\frac{2}{81}\big(3\normsq{\vb*{x}}_2+2\normsq{T}_2\big)\\
%		&-\frac{2}{81}\bigg[{\vb*{a_1^{(i)}}}^T(3\vb{x}{\vb*{x}}^T+2T^T T)\vb*{a_1^{(i)}}+{\vb*{a_2^{(i)}}}^T(3\vb{x}{\vb*{x}}^T+2T^T T)\vb*{a_2^{(i)}}\bigg]\\
%		&-\frac{1}{81}\bigg[{\vb*{a_1^{(i)}}}^T(3\vb{x}{\vb*{x}}^T+2T^T T)\vb*{a_2^{(i)}}+{\vb*{a_2^{(i)}}}^T(3\vb{x}{\vb*{x}}^T+2T^T T)\vb*{a_1^{(i)}}\bigg]
%	\end{split}
%	\label{rho_chi_min_1}
%\end{align}
Thus, the problem of minimization of $\normsq{\rho_{AB}^{3\otimes 3}-\chi_{AB}^{3\otimes 3}}_2$ over all classical states is reduced to find the minimum value of the expression $\normsq{\rho_{AB}^{3\otimes 3}-\chi_{AB}^{3\otimes 3}}_2$ over $\vb*{a_1^{(i)}}$ and $\vb*{a_2^{(i)}}$. Therefore, the geometric discord given in (\ref{norm_rho-chi_formula}) can be re-expressed as
\begin{align}
%	\begin{split}
		D^{(3,3)}_G(\rho_{AB}^{3\otimes 3})&=\min_{\vb*{a_1^{(i)}},\vb*{a_2^{(i)}}}\frac{2}{81}\big(3\normsq{\vb*{x}}_2+2\normsq{T}_2\big)\notag\\
		&-\frac{2}{81}\bigg[{\vb*{a_1^{(i)}}}^TM\vb{a_1^{(i)}}+{\vb*{a_2^{(i)}}}^TM\vb{a_2^{(i)}}\bigg]-\frac{1}{81}\bigg[{\vb*{a_1^{(i)}}}^TM\vb{a_2^{(i)}}+{\vb*{a_2^{(i)}}}^TM\vb{a_1^{(i)}}\bigg]
%	\end{split}
	\label{norm_rho_chi_min}
\end{align}
where $M=3\vb{x}{\vb*{x}}^T+2T^T T$, which denotes the $8\times 8$ matrix having eight eigenvalues $\lambda_1,\lambda_2\dots \lambda_8$, taken in the order $\lambda_1\geq\lambda_2\geq \dots \geq\lambda_8$. The two largest eigenvalue of $M$ may be denoted by $\lambda_{max}^{(1)}$ and $\lambda_{max}^{(2)}$ respectively. Thus, we find that
%The minimum of the expression (\ref{norm_rho_chi}) can be obtained for the values of the parameters, which is given as 
%\begin{align}
%	\begin{split}
%		t_1=&{\vb*{x}}^T\vb{a_1^{(i)}}+\frac{1}{2}{\vb*{x}}^T\vb{a_2^{(i)}}\\
%		t_2=&\frac{1}{2}{\vb*{x}}^T\vb{a_1^{(i)}}+{\vb*{x}}^T\vb{a_2^{(i)}}\\
%		\vb*{u}=&\vb*{y}\\
%		\vb*{r_1^{(j)}}=&\frac{3}{4} T\left(\vb*{a_1^{(i)}}\left({\vb*{a_2^{(i)}}}^T\vb{a_2^{(i)}}\right)+\frac{2}{3}\vb*{a_2^{(i)}}\right)\\
%		\vb*{r_2^{(j)}}=&\frac{3}{4} T\left(\vb*{a_2^{(i)}}\left({\vb*{a_1^{(i)}}}^T\vb{a_1^{(i)}}\right)+\frac{2}{3}\vb*{a_1^{(i)}}\right)
%	\end{split}
%	\label{minimum_sol}
%\end{align}
%The solution obtained in (\ref{minimum_sol}) can be found in Appendix C.\\
%Using (\ref{minimum_sol}), the minimum value of the expression given in (\ref{norm_rho_chi}) can be obtained as
%\begin{align}
%	\begin{split}
%		D^{(3,3)}_G(\rho_{AB}^{3\otimes 3})&=\min_{\vb*{a_1^{(i)}},\vb*{a_2^{(i)}}}\frac{2}{81}\big(3\normsq{\vb*{x}}_2+2\normsq{T}_2\big)\\
%		&-\frac{2}{81}\bigg[{\vb*{a_1^{(i)}}}^TM\vb{a_1^{(i)}}+{\vb*{a_2^{(i)}}}^TM\vb{a_2^{(i)}}\bigg]-\frac{1}{81}\bigg[{\vb*{a_1^{(i)}}}^TM\vb{a_2^{(i)}}+{\vb*{a_2^{(i)}}}^TM\vb{a_1^{(i)}}\bigg]
%	\end{split}
%	\label{norm_rho_chi_min}
%\end{align}
%where $M=3\vb{x}{\vb*{x}}^T+2T^T T$, which denotes the $8\times 8$ matrix having eight eigenvalues $\lambda_1,\lambda_2\dots \lambda_8$, taken in order $\lambda_1\geq\lambda_2\geq \dots \geq\lambda_8$. The two largest eigenvalue of $M$ are denoted by $\lambda_{max}^{(1)}$ and $\lambda_{max}^{(2)}$ respectively.
\begin{align}
	\begin{split}
		{\vb*{a_k^{(i)}}}^TM \vb*{a_k^{(i)}}=&\frac{4}{3}\lambda_{max}^{(k)}, ~k=1,2\\
		{\vb*{a_k^{(i)}}}^TM \vb*{a_l^{(i)}}=&-\frac{2}{3}\lambda_{max}^{(l)}, ~k\neq l, ~k,l=1,2
	\end{split}
	\label{lambda_max terms}
\end{align}
Substituting (\ref{lambda_max terms}) in (\ref{norm_rho_chi_min}) and simplifying, we get
\begin{align}
	\begin{split}
		D^{(3,3)}_G(\rho_{AB}^{3\otimes 3})=&\frac{2}{81}\bigg[3\normsq{\vb*{x}}_2+2\normsq{T}_2-(\lambda_{max}^{(1)}+\lambda_{max}^{(2)})\bigg]
	\end{split}
	\label{discord_formula_our}
\end{align}
Therefore, $D_G^{(3\otimes 3)}(\rho_{AB}^{3\otimes 3})$ given in (\ref{discord_formula_our}) gives the formula for the geometric discord of any $3\otimes 3$ dimensional quantum state described by the density operator $\rho_{AB}^{3\otimes 3}$.
\subsection{Geometric discord of $d_1\otimes d_2$ dimensional system}
\noindent Now our task is to extend this idea for deriving the analytical expression of geometric discord to $d_1\otimes d_2$ dimensional system. To do this, let us consider the two-qudit state  $\rho_{AB}^{d_1\otimes d_2}$ in $d_{1}\otimes d_{2}$ dimensional system, which can be expressed as \cite{ferraro_2010}
\begin{align}
		\rho_{AB}^{d_1\otimes d_2}=&\frac{1}{d_1 d_2}\bigg[I_{d_1}\otimes I_{d_2}+ \sum_{i=1}^{d_1^2-1}x_i \Lambda^{(i)}\otimes I_{d_2}+I_{d_1} \otimes \sum_{i=1}^{d_2^2-1}y_i\Lambda^{(i)}+ \sum_{i=1}^{d_1^2-1}\sum_{j=1}^{d_2^2-1}T_{ij}(\Lambda^{(i)}\otimes\Lambda^{(j)})\bigg] 
	\label{rho_two_qudit}
\end{align}
where $I_{d_1}$ and $I_{d_2}$ are the identity matrices of order $d_1$ and $d_2$ respectively. $\Lambda^{(i)}$ represents the traceless operators. The coefficients $x_i$ and $y_i$ are the Bloch vectors corresponding to the first and the second qubit respectively, and $T_{ij}$ denotes the correlation matrix corresponding to the state $\rho_{AB}^{d_1\otimes d_2}$.\\
Following the similar procedure of calculating the geometric discord of the state in $3\otimes 3$ dimensional system, the geometric discord of the state $\rho_{AB}^{d_1\otimes d_2}$ can be calculated as 
\begin{align}
	\begin{split}
		D_G^{(d_1,d_2)}(\rho_{AB}^{d_1\otimes d_2})=& \frac{2}{d_1^2 d_2} \normsq{\vb*{x}}_2+\frac{4}{d_1^2 d_2^2} \normsq{T}_2-(\lambda_1+\lambda_2+\dots+\lambda_{d_1-1})
	\end{split}
	\label{gd_d1d2}
\end{align}
where $\lambda_1\geq \lambda_2...\geq \lambda_{d_1-1}\geq \lambda_{d_1}$ denotes the eigenvalues of the matrix $\frac{2}{d_1^2 d_2} \vb*{x}{\vb*{x}}^T+\frac{4}{d_1^2 d_2^2}T^TT$ of order $(d_1^2-1)\times (d_2^2-1)$.

\section{Examples}
\noindent In this section, we will present a few examples of different states lying in $3\otimes 3$ and $4\otimes 4$ dimensional quantum systems. In particular, we consider product states, diagonal states, separable states, NPT entangled states and PPT entangled states. For each of the states, we evaluate the corresponding geometric discord. 
 
\subsection{Geometric discord for product state}
\begin{example}
Let us first examine the general form of a two-qutrit product state described by the density operator
\begin{align}
	\rho_{prod}=\rho_1\otimes\rho_2
\end{align}
where $\rho_1=\frac{1}{3}I_3+\vb*{b}\cdot \vb*{\Lambda}$ and $\rho_2=\frac{1}{3}I_3+\vb*{c}\cdot \vb*{\Lambda}$, with $\vb*{b}=(b_1,b_2\dots, b_8)^T$, $\vb*{c}=(c_1,c_2\dots, c_8)^T$ and $\vb*{\Lambda}$ represents the eight Gell-Mann matrices given in (\ref{gellmann_basis}). Substituting these expressions, the product state can be written as
\begin{align}
	\rho_{prod}=&\frac{1}{9} I_3\otimes I_3 +\frac{1}{3} I_3 \otimes \vb*{c}\cdot \vb*{\Lambda}+\frac{1}{3}\vb*{b}\cdot\vb*{\Lambda}\otimes I_3 +\vb*{b}\cdot\vb*{\Lambda}\otimes \vb*{c}\cdot \vb*{\Lambda}
\end{align}
Using the formula of geometric discord given in (\ref{discord_formula_our}), we calculate the geometric discord of the product state $\rho_{prod}$ as
\begin{align}
	D^{(3,3)}_G(\rho_{prod})=0
\end{align}
This confirms the well-established fact that there does not exist any correlations in a product state.
\end{example}

\subsection{Geometric discord of separable states}
\begin{example}
Let us now consider a general two-qutrit diagonal state $\rho_{AB}^{diag}$ given by
\begin{align}
	\rho_{AB}^{diag}=\sum_{i,j=0}^{2}a_{ij}\ket{ij}_{AB}\bra{ij},~ \sum_{i,j=0}^{2}a_{ij}=1
	\label{rho_diag}
\end{align}
Such a state is diagonal in the computational basis and represents a classical mixture of orthogonal product states. For this example, we find that
\begin{align}
	%\begin{split}
	\vb*{x}&=\begin{pmatrix}
		0 \\ 0 \\ 0 \\ 0 \\ 0 \\ 0 \\ r_1 \\ r_2
	\end{pmatrix}^T,~~T=\begin{pmatrix}
		0 & 0 & 0 & 0 & 0 & 0 & 0 & 0 \\
		0 & 0 & 0 & 0 & 0 & 0 & 0 & 0 \\
		0 & 0 & 0 & 0 & 0 & 0 & 0 & 0 \\
		0 & 0 & 0 & 0 & 0 & 0 & 0 & 0 \\
		0 & 0 & 0 & 0 & 0 & 0 & 0 & 0 \\
		0 & 0 & 0 & 0 & 0 & 0 & 0 & 0 \\
		0 & 0 & 0 & 0 & 0 & 0 & t_{77} & t_{78} \\
		0 & 0 & 0 & 0 & 0 & 0 & t_{87} & t_{88}
	\end{pmatrix}
	%\end{split}
\end{align} \vspace*{-3mm}
where \vspace*{-5mm}
\begin{align}
	\begin{split}
	r_1&=a_{00}+a_{01}+a_{02}-a_{10}-a_{11}-a_{12}\\
	r_2&=\frac{1}{\sqrt{3}}(a_{00}+a_{01}+a_{02}+a_{10}+a_{11}+a_{12}-2a_{20}-2a_{21}-2a_{22})\\
	t_{77}&=a_{00}-a_{01}-a_{10}+a_{11}\\
	t_{78}&=\frac{1}{\sqrt{3}}(a_{00}+a_{01}-2a_{02}-a_{10}-a_{11}+2a_{12})\\
	t_{87}&=\frac{1}{\sqrt{3}}(a_{00}-a_{01}+a_{10}-a_{11}-2a_{20}+2a_{21})\\
	t_{88}&=\frac{1}{3}(a_{00}+a_{01}-2a_{02}+a_{10}+a_{11}-2(a_{12}+a_{20}+a_{21}-2a_{22}))
	\end{split}`
\end{align}
Therefore, we have $\normsq{\vb*{x}}_2=r_1^2+r_2^2$ and $\normsq{T}=t_{77}^2+t_{78}^2+t_{87}^2+t_{88}^2$. $\lambda_{max}^{(1)}$ and $\lambda_{max}^{(2)}$ denote the two largest eigenvalues of the matrix $3\vb{x}{\vb*{x}}^T+2T^T T$, which are given by 
\begin{align}
	\lambda_{max}^{(1)}=&\frac{1}{2}(3r_1^2+3r_2^2+2t_{77}^2+3t_{78}^2+2t_{87}^2+2t_{88}^2+\sqrt{a})\label{lammax1diag}\\
	\lambda_{max}^{(2)}=&\frac{1}{2}(3r_1^2+3r_2^2+2t_{77}^2+3t_{78}^2+2t_{87}^2+2t_{88}^2-\sqrt{a})\label{lammax2diag}
\end{align}
where $a=-8 (3 r_2^2 (t_{77}^2 + t_{87}^2) + 2 (t_{78} t_{87} - t_{77} t_{88})^2 -6 r_1 r_2 (t_{77} t_{78} + t_{87} t_{88}) + 3 r_1^2 (t_{78}^2 + t_{88}^2)) + (3 r_1^2 +3 r_2^2 + 2 (t_{77}^2 + t_{78}^2 + t_{87}^2 + t_{88}^2))^2$. \\
Thus, the geometric discord of the diagonal state $\rho_{AB}^{diag}$ is given by 
\begin{align}
	D^{(3,3)}_G(\rho_{AB}^{diag})=&\frac{2}{81}\bigg[3(r_1^2+r_2^2)+2(t_{77}^2+t_{78}^2+t_{87}^2+t_{88}^2)-(\lambda_{max}^{(1)}+\lambda_{max}^{(2)})\bigg]=0
\end{align}
where $\lambda_{max}^{(1)}$ and $\lambda_{max}^{(2)}$ are given by (\ref{lammax1diag}) and (\ref{lammax2diag}), respectively.\\
Hence, a general two-qutrit diagonal state does not possesses any quantum correlations.
\end{example} 

\begin{example}
Consider a family of two-qutrit isotropic states that are invariant under any unitary transformation $U$ of the form $U\otimes U^*$ \cite{horodecki_1999_1}. It is described by the density operator \cite{rudolph_2003}
\begin{align}
	\rho_{AB}^{(\beta)}=\beta\ket{\phi^+}_{AB}\bra{\phi^+}+\frac{1-\beta}{9} I_9, ~ -\frac{1}{8}\leq \beta \leq \frac{1}{3}
	\label{sep_rho_beta}
\end{align}
where $I_9$ represent an identity matrix of order 9 and $\ket{\phi^+}_{AB}$ represents the two-qutrit Bell-state, expressed as $\ket{\phi^+}_{AB}=\frac{1}{\sqrt{3}}(\ket{00}_{AB}+\ket{11}_{AB}+\ket{22}_{AB})$.  Recalling (\ref{twoqutrit_our}) and comparing it with $\ket{\phi^+}_{AB}\bra{\phi^+}$, we find that $\vb*{x}=(0~0~0~0~0~0~0~0)$ and $T=\frac{8\beta}{3}\sum_{i,j=0}^{2}\ket{ij}\bra{ij}$. Therefore, we have $\normsq{x}_2=0$ and $\normsq{T}_2=\frac{32\beta^2}{9}$. The eigenvalue of $3\vb{x}{\vb*{x}}^T+2T^T T$ is $\frac{8\beta^2}{9}$ with multiplicity 8, and thus we have, $\lambda_{max}^{(1)}=\lambda_{max}^{(2)}=\frac{8\beta^2}{9}$.\\
Hence, the geometric discord of $\rho_{AB}^{(\beta)}$ is given by
\begin{align}
	D_G^{(3,3)}(\rho_{AB}^{(\beta)})=&\frac{2}{81}\left(2\times\frac{32\beta^2}{9}-\left(\frac{8\beta^2}{9}+\frac{8\beta^2}{9}\right)\right)\notag\\
	=&\frac{32\beta^2}{9}, ~ \frac{-1}{8} \leq \beta \leq \frac{1}{3}
	\label{gd_sep_rho_isotropic}
\end{align} 
Here, we should note that the state represent a separable state when $\frac{-1}{8} \leq \beta \leq \frac{1}{3}$, but it possesses  quantum correlation. 
\vspace*{-2mm}
\begin{figure}[h]
	\centering
	\includegraphics[width=0.65\linewidth]{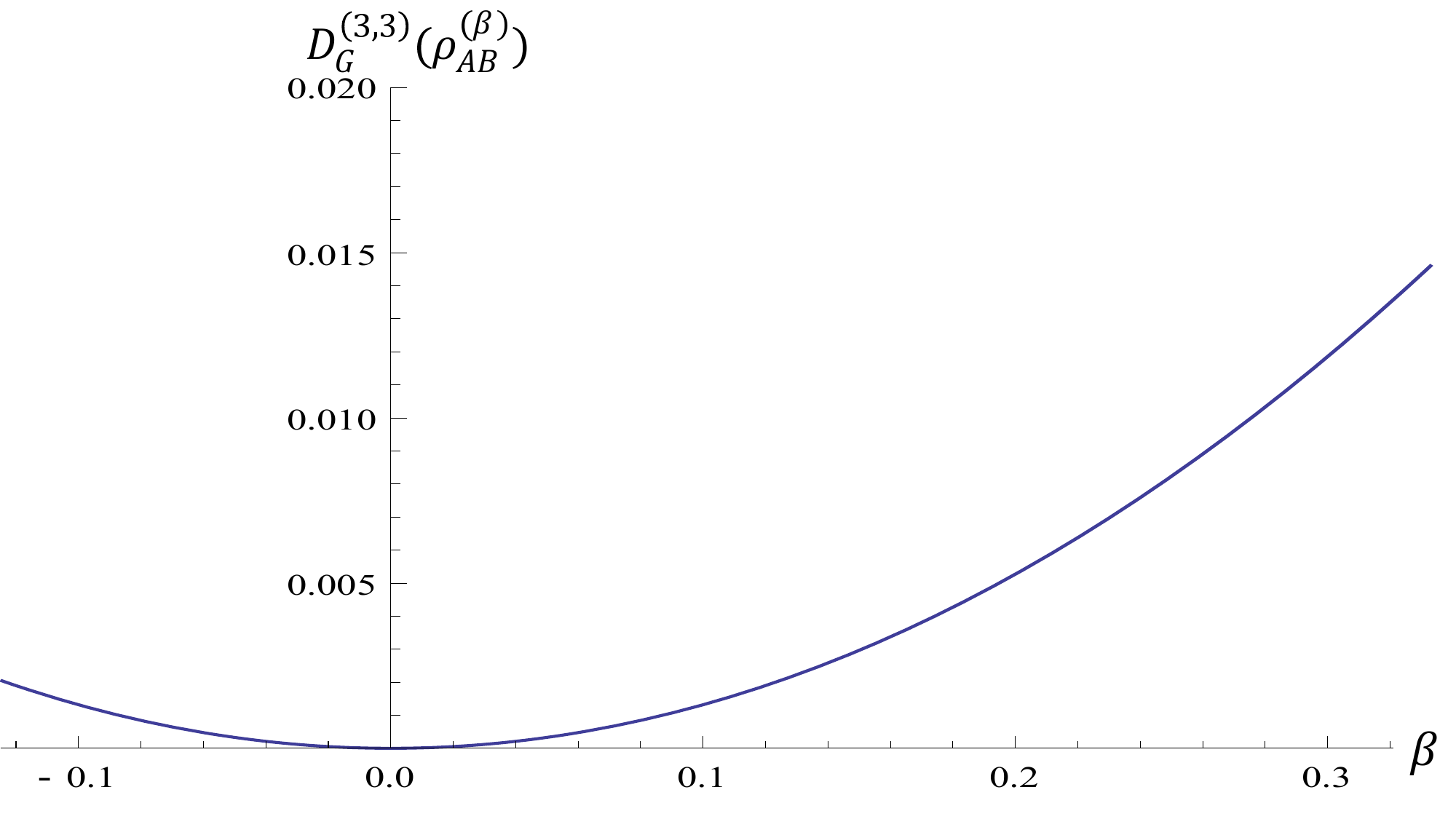}
	\caption{Geometric discord for the isotropic separable state $\rho_{AB}^{(\beta)}$, where $\frac{-1}{8}\leq \beta \leq \frac{1}{3}$. The $X$ axis represents the value of the state parameter $\beta$ lying between $\frac{-1}{8}$ and $\frac{1}{3}$, and the $Y$ axis represents the corresponding geometric discord $D_G^{(3,3)}(\rho_{AB}^{(\beta)})$ given by (\ref{gd_sep_rho_isotropic}).}
	\label{fig:1our_sep_isotropic}
\end{figure}

\noindent From (\ref{gd_sep_rho_isotropic}), it can be seen that the geometric discord of the separable state described by the density operator $\rho_{AB}^{(\beta)}$ is non-vanishing unless $\beta=0$. Also, it can be observed from Figure \ref{fig:1our_sep_isotropic} that as the state parameter $\beta$ varies from $-\frac{1}{8}$ to $0$, the geometric discord $D_G^{(3,3)}(\rho_{AB}^{(\beta)})$ to $\frac{1}{3}$, the geometric discord increases. At $\beta=0$, the state $\rho_{\beta}$ reduces to maximally mixed state, i.e., $I_9$, which also represents a diagonal state and thus, when $\beta=0$, the geometric discord reduces to zero.
\end{example}

\begin{example}
A $3\otimes 3$ dimensional separable quantum state described by the density operator $\rho^{(\alpha)}_{AB}$ is given by \cite{horodecki_1999}
\begin{align}
	\rho^{(\alpha)}_{AB}=&\frac{2}{7}\ket{\psi^+}_{AB}\bra{\psi^+}+\frac{\alpha}{7}\sigma^+_{AB}+\frac{5-\alpha}{7}\sigma^-_{AB},~ 2\leq \alpha\leq 3
	\label{alpha_state}
\end{align}
where $\ket{\psi^+}_{AB},~\sigma^+_{AB}$ and $\sigma^-_{AB}$ are given by 
\begin{align}
	\ket{\psi^+}_{AB}=&\frac{1}{\sqrt{3}} (\ket{00}_{AB}+\ket{11}_{AB}+\ket{22}_{AB})\\
	\sigma^+_{AB}=&\frac{1}{3}(\ket{01}_{AB}\bra{01}+\ket{12}_{AB}\bra{12}+\ket{20}_{AB}\bra{20})\\
	\sigma^-_{AB}=&\frac{1}{3}(\ket{10}_{AB}\bra{10}+\ket{21}_{AB}\bra{21}+\ket{02}_{AB}\bra{02})
\end{align}
%	\begin{align}
	%		\begin{cases*}
		%			\rho_{\alpha}~ \text{separable state} & %$2\leq \alpha \leq 3$\\
		%			\rho_{\alpha} ~\text{PPTES} & $3< \alpha %\leq 4$\\
		%			\rho_{\alpha} ~\text{NPTES} & $4< \alpha %\leq 5$
		%		\end{cases*}
	%	\end{align}
Comparing the state $\rho^{(\alpha)}_{AB}$ given in (\ref{alpha_state}) with the state $\rho_{AB}^{3\otimes 3}$ given in (\ref{twoqutrit_our}), we get $\vb*{x}$ as a zero vector and 
\begin{align}
	T=\begin{pmatrix}
		\frac{4}{21} & 0 & 0 & 0 & 0 & 0 & 0 & 0 \\
		0 & \frac{4}{21} & 0 & 0 & 0 & 0 & 0 & 0 \\
		0 & 0 & \frac{4}{21} & 0 & 0 & 0 & 0 & 0 \\
		0 & 0 & 0 & -\frac{4}{21} & 0 & 0 & 0 & 0 \\
		0 & 0 & 0 & 0 & -\frac{4}{21} & 0 & 0 & 0 \\
		0 & 0 & 0 & 0 & 0 & -\frac{4}{21} & 0 & 0 \\
		0 & 0 & 0 & 0 & 0 & 0 &  -\frac{1}{21} & \frac{-5+2\alpha}{7\sqrt{3}} \\
		0 & 0 & 0 & 0 & 0 & 0 & \frac{5-2\alpha}{7\sqrt{3}}& -\frac{1}{21}
	\end{pmatrix}
\end{align}
Therefore, we have $\normsq{x}_2=0$ and $\normsq{T}_2=\frac{8}{441} (31 + 3 (-5 + \alpha) \alpha)$. The eigenvalues of $3\vb{x}{\vb*{x}}^T+2T^T T$ are $\frac{32}{441}$ with multiplicity 6 and $\frac{8}{441}(19+3(-5+\alpha)\alpha)$ with multiplicity 2. We find that for $\alpha\in[2,3]$, we have $\lambda_{max}^{(1)}=\lambda_{max}^{(2)}=\frac{32}{441}$. Therefore, the geometric discord for the separable state $\rho^{(\alpha)}_{AB}$ is given by
\begin{align}
	D_G^{(3,3)}(\rho^{(\alpha)}_{AB})=&\frac{32}{11907}\bigg[\left(\alpha-\frac{5}{2}\right)^2+\frac{11}{4}\bigg],~ 2\leq \alpha \leq 3
	\label{gd_sep_rho_alpha}
\end{align}
\begin{figure}[h]
	\centering
	\includegraphics[width=0.65\linewidth]{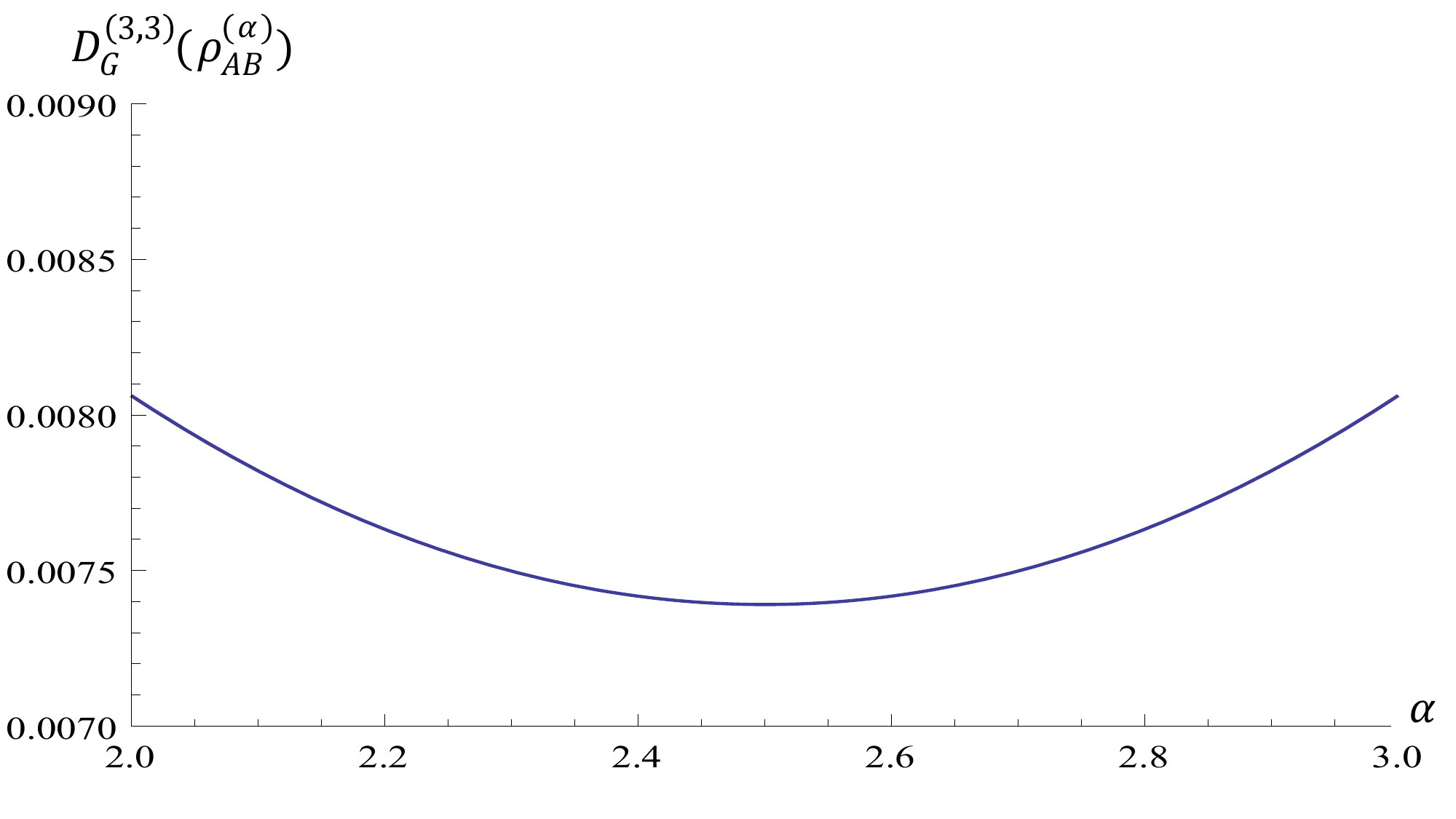}
	\caption{Geometric discord for the state $\rho^{(\alpha)}_{AB}$, where $2\leq \alpha \leq 3$ is plotted. The $X$ axis represents the value of the state parameter $\alpha$ lying in the interval $[2,3]$, and the $Y$ axis represents the corresponding geometric discord $D_G^{(3,3)}(\rho^{(\alpha)}_{AB})$ given by (\ref{gd_sep_rho_alpha}).}
	\label{fig:1our_sep_alpha}
\end{figure}
\noindent From (\ref{gd_sep_rho_alpha}), we can easily say that the geometric discord is non-zero for all $\alpha \in [2,3]$. Therefore, the separable state $\rho^{(\alpha)}_{AB}$ with non-zero discord possesses quantum correlation when $2\leq \alpha \leq 3$. Also, it can be observed from Figure \ref{fig:1our_sep_alpha} that the geometric discord shows a symmetric behavior about $\alpha=2.5$, in the range $2\leq \alpha \leq 3$. 
\end{example}

\begin{example}
Let us consider the two-qutrit separable state, given by \cite{bandhyopadhyay_2005}
\begin{align}
	\rho_{AB}^{(1)}(\gamma)=\gamma \ket{\psi_1}_{AB}\bra{\psi_1}+(1-\gamma)\rho_{AB}^{(\psi)},~ \frac{1}{5}\leq \gamma \leq 1
	\label{sep_rhogamma}
\end{align}
where 
\begin{align}
	\rho_{AB}^{(\psi)}=\frac{1}{4}\left(I_9-\sum_{i=1}^{5}\ket{\psi_i}_{AB}\bra{\psi_i}\right)
	\label{rho_psi}
\end{align}
and $\ket{\psi_i}_{AB}$ for $i=1,2,\cdots, 5$ are defined as
\begin{align}
	\begin{split}
		\ket{\psi_1}_{AB}=&\frac{1}{\sqrt{2}}\ket{0}_A\otimes(\ket{0}_B-\ket{1}_B)\\
		\ket{\psi_2}_{AB}=&\frac{1}{\sqrt{2}}(\ket{0}_A-\ket{1}_A)\otimes\ket{2}_B\\
		\ket{\psi_3}_{AB}=&\frac{1}{\sqrt{2}}\ket{2}_A\otimes (\ket{1}_B-\ket{2}_B)\\
		\ket{\psi_4}_{AB}=&\frac{1}{\sqrt{2}}(\ket{1}_A-\ket{2}_A)\otimes\ket{0}_B\\
		\ket{\psi_5}_{AB}=&\frac{1}{3}(\ket{0}_A+\ket{1}_A+\ket{2}_A)\otimes (\ket{0}_B+\ket{1}_B+\ket{2}_B)
	\end{split}
	\label{rho_psi_i}
\end{align}
The Bloch vector $\vb*{x}$ and the correlation matrix $T$ for the state $\rho_{AB}^{(1)}(\gamma)$ given in (\ref{sep_rhogamma}) can be expressed as \vspace*{-3mm}
\begin{small}
\begin{align}
	\vb*{x}=\begin{pmatrix}
		\frac{1}{5}(-1+\gamma)\\\frac{2}{5}(-1+\gamma)\\\frac{1}{5}(-1+\gamma)\\0\\0\\0\\\frac{1}{10}(1+9\gamma)\\\frac{1}{10\sqrt{3}}(-1+11\gamma)
	\end{pmatrix}, ~~T=(-1+\gamma)
	\begin{pmatrix}
		\frac{4}{15}& \frac{4}{15} & \frac{4}{15} & 0 & 0 & 0 & 0 & \frac{2}{5\sqrt{3}} \\
		\frac{4}{15}& \frac{4}{15} & \frac{4}{15} & 0 & 0 & 0 & 0 & 0 \\
		\frac{4}{15}& \frac{4}{15} & \frac{4}{15}& 0 & 0 & 0 & -\frac{1}{5} & -\frac{1}{5\sqrt{3}} \\
		0& 0 & 0 & 0 & 0 & 0 & 0 & 0 \\
		0& 0 & 0 & 0 & 0 & 0 & 0 & 0 \\
		0& 0 & 0 & 0 & 0 & 0 & 0 & 0 \\
		- \frac{6}{5}+\frac{1}{1-\gamma}& 0 & 0 & 0 & 0 & 0 & -\frac{1}{10} & -\frac{-1+3\gamma}{2\sqrt{3}(-1+\gamma)} \\
		-\frac{1-6\gamma}{4\sqrt{3}(-1+\gamma)}& 0 &\frac{2}{5\sqrt{3}}  & 0 & 0 & 0 & -\frac{1}{10\sqrt{3}} & \frac{1+\gamma}{6(-1+\gamma)}
	\end{pmatrix}
\end{align}
\end{small}
The quantities $\normsq{x}_2,\normsq{T}_2$ are given by
\begin{align}
\begin{split}
\normsq{x}_2=\frac{1}{75}(19+\gamma(-28+109\gamma))\\
\normsq{T}_2=\frac{2}{45}(22+\gamma(-61+79\gamma))
\end{split}
\end{align}
The eigenvalues $\lambda_{max}^{(1)}$ and $\lambda_{max}^{(2)}$ are the two largest roots of the polynomial equation given as
\begin{small}
\begin{align}
-1024 (-1 + \gamma)^6 (73 + \gamma (-878 + \gamma (4051 - 8760 \gamma + 8514 g^2))) +\notag \\
160 (-1 + \gamma)^4 (21578 + 
\gamma (-198782 + \gamma (863353 + \gamma (-2821672 + 5743023 \gamma)))) x -\notag\\ 
500 (-1 + \gamma)^2 (94076 + 
\gamma (-734364 + \gamma (3167711 + \gamma (-6862134 + 9869711 \gamma)))) x^2 + \notag\\
93750 (2582 + \gamma (-15648 + \gamma (55577 + \gamma (-83538 + 63527 \gamma)))) x^3 -\notag\\ 
703125 (611 + \gamma (-1472 + 2561 \gamma)) x^4 + 158203125 x^5=0
\end{align}
\end{small}
Therefore, the geometric discord of $\rho_{AB}^{(1)}(\gamma)$ is given by
\begin{align}
	D_G^{(3,3)}(\rho_{AB}^{(1)}(\gamma))=&\frac{2}{81}\left[\frac{4}{45} (22 + \gamma (-61 + 79 \gamma)) + \frac{1}{25}(19 + \gamma (-28 + 109 \gamma))-(\lambda_{max}^{(1)}+\lambda_{max}^{(2)})\right]\notag\\
	=&\frac{2}{81}\left[\frac{1}{225} (611 - 1472 \gamma+ 2561 \gamma^2)-(\lambda_{max}^{(1)}+\lambda_{max}^{(2)})\right]
	\label{gd_sep_rhogammai}
\end{align}
\begin{figure}[h]
	\centering
	\includegraphics[width=0.65\linewidth]{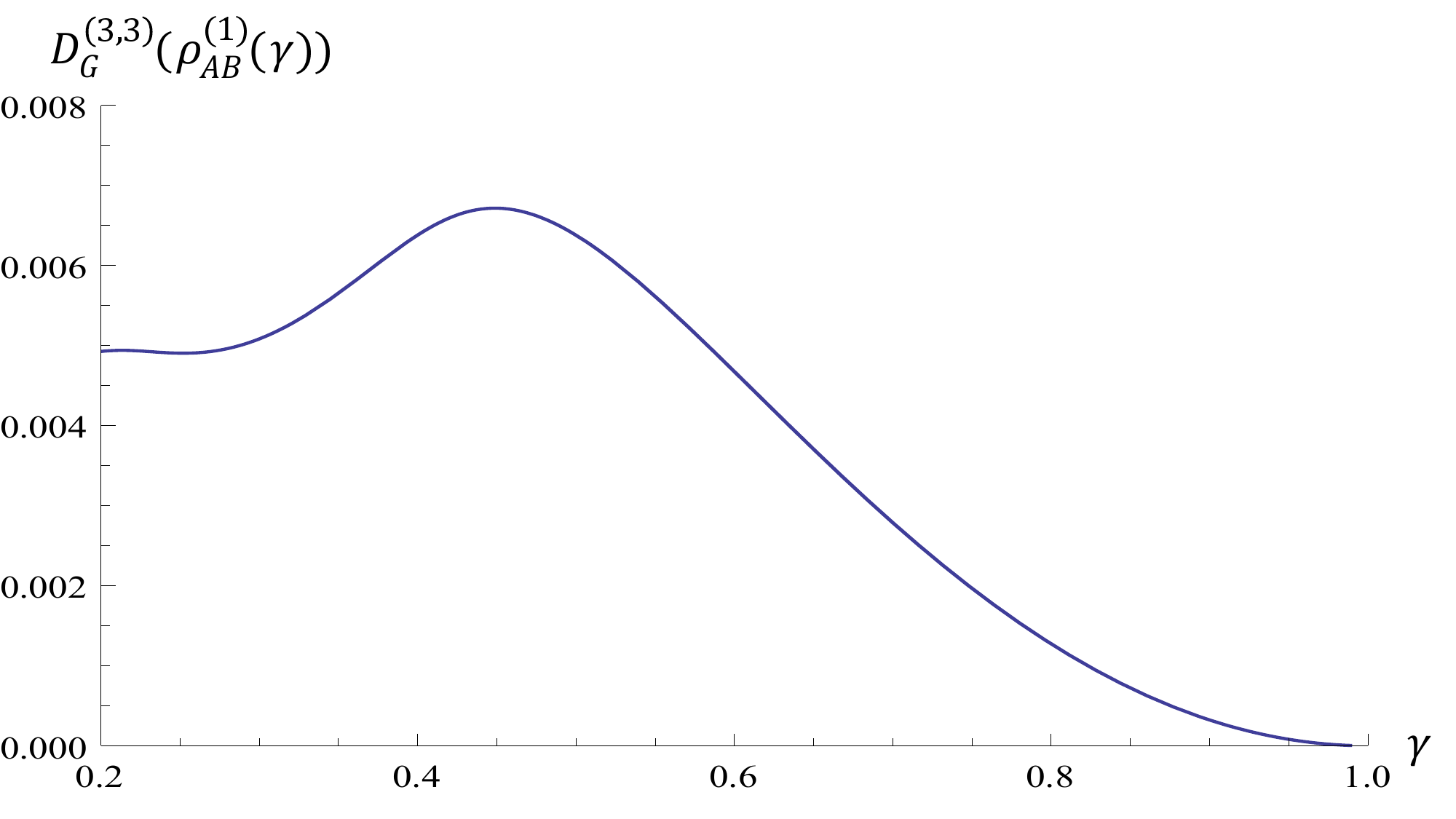}
	\caption{Geometric discord for the two-qutrit separable state $\rho_{AB}^{(1)}(\gamma)$, defined in (\ref{sep_rhogamma}) is plotted. The $X$ axis represents the range of the state parameter $\gamma\in [\frac{1}{5},1]$, and the $Y$ axis represents the corresponding geometric discord given by (\ref{gd_sep_rhogammai}).}
	\label{fig:1our_sep_rhogammai}
\end{figure}
\noindent It can be observed from Figure \ref{fig:1our_sep_rhogammai} that geometric discord may increase and decrease as the value of the state parameter varies from $\frac{1}{5}$ to 1.
\end{example}

\subsection{Geometric discord of NPT Entangled States}
\noindent Let us consider a few examples of NPTES, i.e., those states whose partial transposition matrix have at least one negative eigenvalue. We will now calculate the geometric discord of NPTES.

\begin{example}
Let us call back the isotropic state $\rho_{AB}^{(\beta)}$ 
\begin{align}
	\begin{split}
	\rho_{AB}^{(\beta)}=&\beta \ket{\phi^+}_{AB}\bra{\phi^+}+\frac{1-\beta}{9} I_9, ~\frac{1}{3}\leq \beta \leq 1
	\end{split}
	\label{nptes_rho_beta}
\end{align}
where $I_9$ denotes the $9\times 9$ identity matrix and $\ket{\phi^+}_{AB}$ represents the two-qutrit Bell-state, expressed as $\frac{1}{\sqrt{3}}(\ket{00}_{AB}+\ket{11}_{AB}+\ket{22}_{AB})$. The isotropic state $\rho_{AB}^{(\beta)}$ is a NPT entangled state when $\frac{1}{3}\leq \beta \leq 1$. The geometric discord of this particular state (\ref{nptes_rho_beta}) is given by 
\begin{align}
	D_G^{(3,3)}(\rho_{AB}^{(\beta)})=\frac{32}{243}\beta^2
	\label{gd_nptes_rho_isotropic}
\end{align}
\begin{figure}[h]
	\centering
	\includegraphics[width=0.6\linewidth]{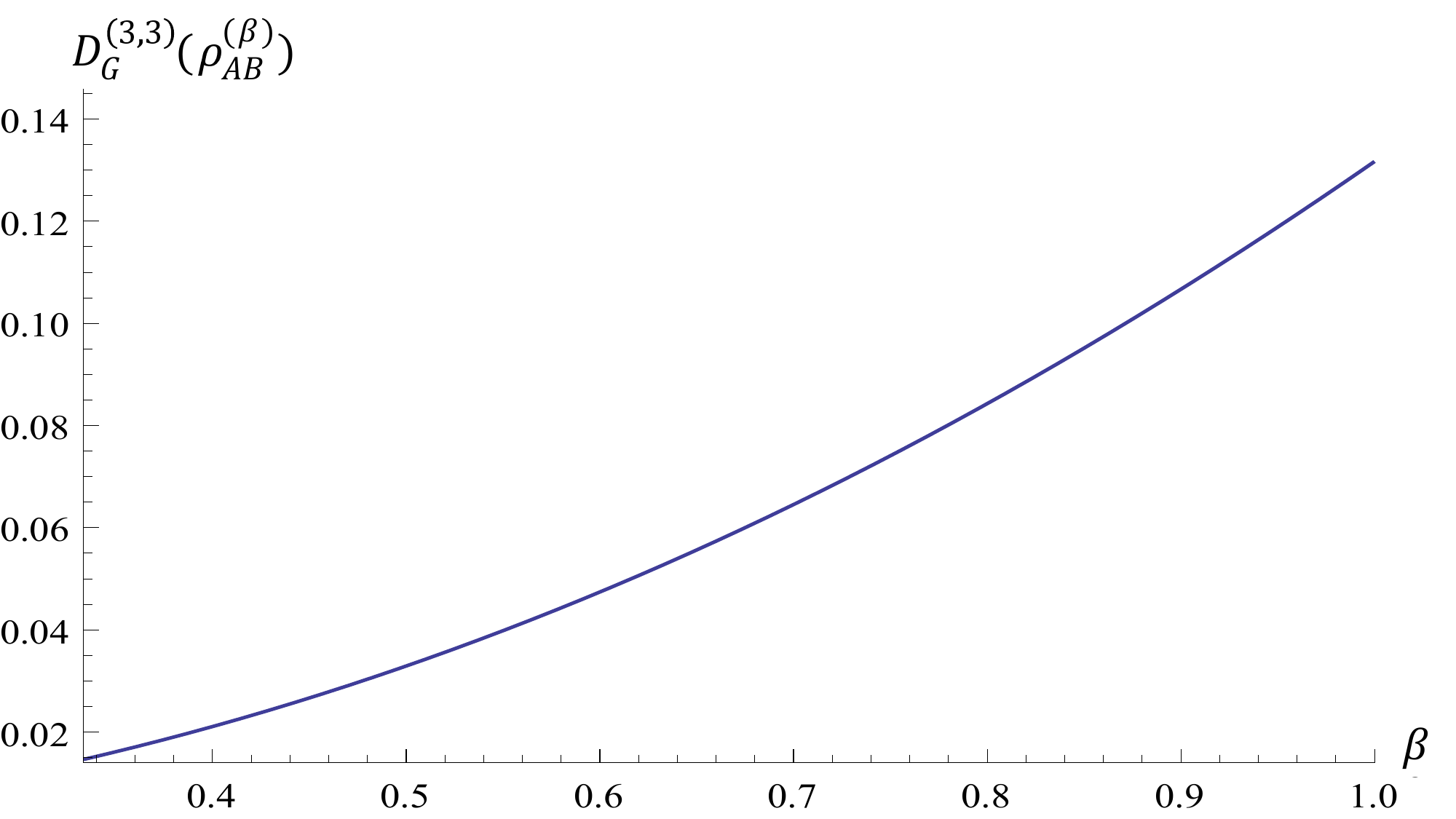}
	\caption{Geometric discord for the isotropic state described by the density operator $\rho_{AB}^{(\beta)}$, where $\beta\in [\frac{1}{3},1]$ is plotted. The $X$ axis represents the state parameter $\beta$ lying in the interval $[\frac{1}{3},1]$, and the $Y$ axis represents the corresponding geometric discord $D_G^{(3,3)}(\rho_{AB}^{(\beta)})$ given by (\ref{gd_nptes_rho_isotropic}).}
	\label{fig:1our_nptes_isotropic}
\end{figure}
\noindent In this case, we can see from Figure \ref{fig:1our_nptes_isotropic} that the geometric discord is an increasing function of the state parameter $\beta$.
\end{example}

\begin{example}
Let us recall the class of bipartite quantum state $\rho_{AB}^{(\alpha)}$, given in (\ref{alpha_state}). The state $\rho_{AB}^{(\alpha)}$ may now be defined for different range of $\alpha$, which is given as
\begin{align}
	\rho_{AB}^{(\alpha)}=&\frac{2}{7}\ket{\psi^+}_{AB}\bra{\psi^+}+\frac{\alpha}{7}\sigma^+_{AB}+\frac{5-\alpha}{7}\sigma^-_{AB},~ 4< \alpha\leq 5
	\label{4alpha}
\end{align}
The state $\rho_{AB}^{(\alpha)}$ is NPTES when $\alpha\in(4,5]$. In this case, $\lambda_{max}^{(1)}=\lambda_{max}^{(2)}=\frac{8}{441}(19+3(-5+\alpha)\alpha)$. \\
Thus, the geometric discord of the state $\rho_{AB}^{(\alpha)}$ is given by
\begin{align}
	D^{(3,3)}_G(\rho_{AB}^{(\alpha)})=&\frac{2}{81}\left[2\times \frac{8}{441} (31 + 3 (-5 +\alpha) \alpha)-\left(\frac{8}{441}(19+3(-5+a)a)+\frac{8}{441}(19+3(-5+\alpha)\alpha)\right)\right] \notag\\
	=&\frac{128}{11907},~ 4<\alpha\leq 5
	\label{gd_nptes_rho_alpha}
\end{align}
Here, it is interesting to observe the fact that the geometric discord of the state $\rho_{AB}^{(\alpha)}$ is independent of the state parameter $\alpha$, when $\alpha\in (4,5]$.
\end{example}

\begin{example}
Now, let us examine another two-qutrit state, described by the density operator  \vspace*{-3mm}
\begin{align}
	\begin{split}
		\rho_{AB}^{(a)}=&\frac{1}{5+2a^2}\sum_{i=1}^{3}\ket{\chi_i}_{AB}\bra{\chi_i},~\frac{1}{\sqrt{2}}\leq a\leq 1
	\end{split}
	\label{nptes_rhoa}
\end{align}
where $\ket{\chi_i}_{AB}=\ket{0i}_{AB}-a\ket{i0}_{AB},~i=1,2$ and $\ket{\chi_3}_{AB}=\sum_{j=0}^{2}\ket{jj}_{AB}$ denote the unnormalized state. In this example we can calculate the Bloch vector $\vb*{x}$ and the correlation matrix $T$ as \vspace*{-3mm}
\begin{align}
	\vb*{x}=\begin{pmatrix}
		0\\0\\0\\0\\0\\0\\\frac{2-a^2}{5+2a^2}\\\frac{2-a^2}{\sqrt{3}(5+2a^2)}
	\end{pmatrix}^T,~~
	T=\frac{1}{5+2a^2}\begin{pmatrix}
		A & 0 & 0 & 0 & 0 & 0 & 0 & 0 \\
		0 & A & 0 & 0 & 0 & 0 & 0 & 0 \\
		0 & 0 & 2 & 0 & 0 & 0 & 0 & 0 \\
		0 & 0 & 0 & -B & 0 & 0 & 0 & 0 \\
		0 & 0 & 0 & 0 & -B & 0 & 0 & 0 \\
		0 & 0 & 0 & 0 & 0 & -2 & 0 & 0 \\
		0 & 0 & 0 & 0 & 0 & 0 & 1-a^2 & -\frac{1+a^2}{\sqrt{3}} \\
		0 & 0 & 0 & 0 & 0 & 0 & -\frac{1+a^2}{\sqrt{3}} & \frac{5-a^2}{3}
	\end{pmatrix}
\end{align}
where $A=2(1-a)$ and $B=2(1+a)$. \\
Therefore, we get $\normsq{x}_2=\frac{4(-2+a^2)^2}{3(5+2a^2)^2}$ and $\normsq{T}_2=\frac{16(4+a^2)^2}{9(5+2a^2)^2}$. The eigenvalues of the matrix $3\vb{x}{\vb*{x}}^T+2T^T T$ are $\frac{4(38-44a^2+17a^4)}{9(5+2a^2)^2}$, $\frac{8}{(5+2a^2)^2}$ with multiplicity 3, $\frac{8(-1+a)^2}{(5+2a^2)^2}$ with multiplicity 2, $\frac{8(1+a)^2}{(5+2a^2)^2}$ with multiplicity 2. Therefore,  in the given range of the parameter $\alpha\in [\frac{1}{\sqrt{2}},1]$, we have $\lambda_{max}^{(1)}=\lambda_{max}^{(2)}=\frac{8(1+a)^2}{(5+2a^2)^2}$. \\
Thus, the geometric discord of the state $\rho_a$ given in (\ref{nptes_rhoa}) can be calculated as
\begin{align}
	D^{(3,3)}_G(\rho_{AB}^{(a)})=&\frac{8(128+a(17a^3-8a-72))}{729(5+2a^2)^2},~\frac{1}{\sqrt{2}}\leq a\leq 1
	\label{gd_nptes_rhoa}
\end{align}

\begin{figure}[h]
	\centering
	\includegraphics[width=0.7\linewidth]{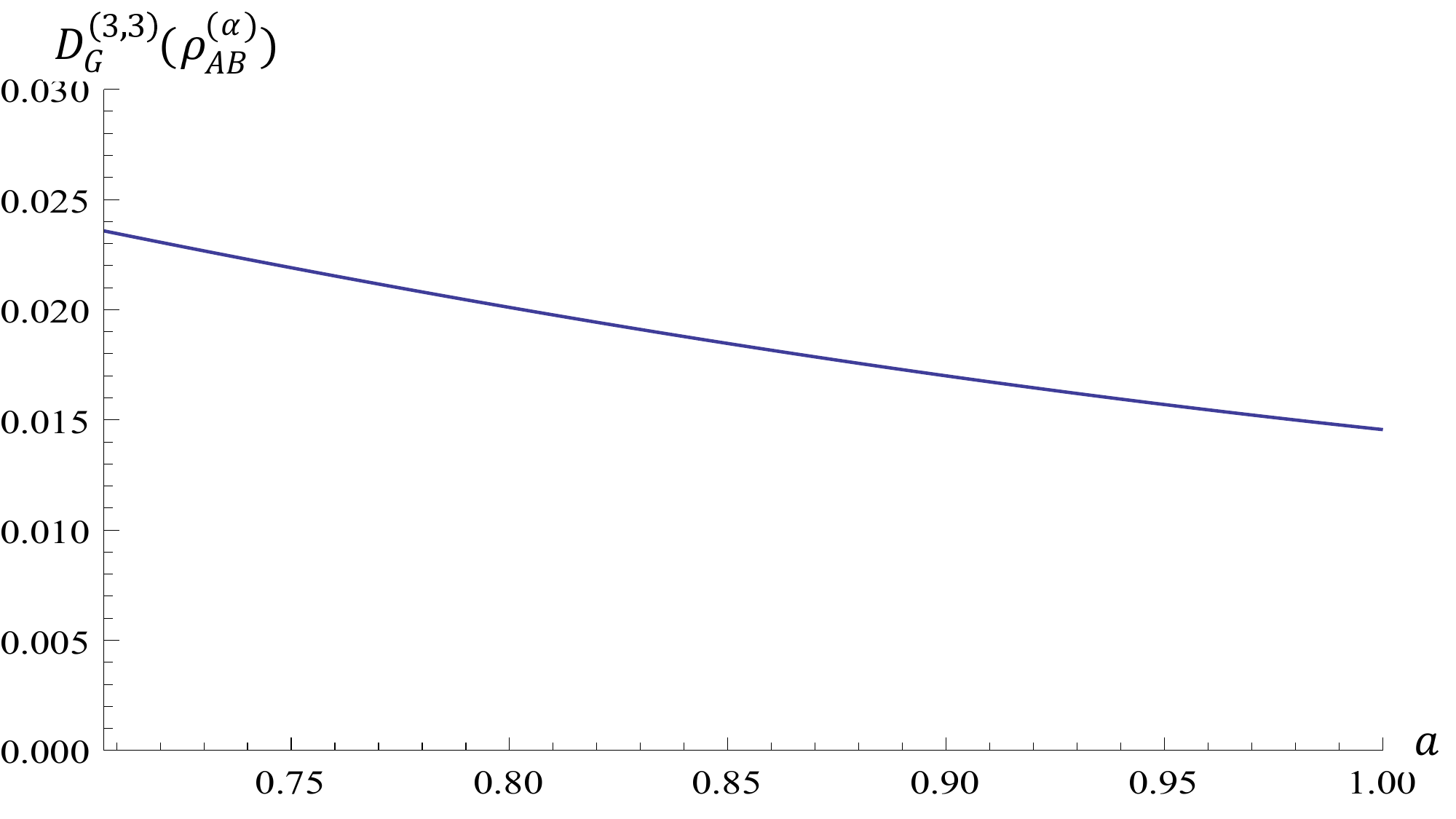}
	\caption{Geometric discord of the state $\rho_{AB}^{(a)}$ in the interval $\frac{1}{\sqrt{2}}\leq a\leq 1$, is plotted. The $X$ axis represents the state parameter $a$, and the $Y$ axis represents the corresponding geometric discord $D_G^{(3,3)}(\rho_{AB}^{(a)})$ given by (\ref{gd_nptes_rhoa}).}
	\label{fig:1our_nptes_rhoa}
\end{figure}
\noindent From Figure \ref{fig:1our_nptes_rhoa}, we can say that the quantum discord decreases continuously in the interval $a \in [\frac{1}{\sqrt{2}},1]$.
\end{example}

\begin{example}
Consider a $4\otimes 4$ dimensional composite system described by the density operator $\rho_{AB}^{(cons)}$ which is given by \cite{kumar_2026}
\begin{align}
	\rho_{AB}^{(cons)}=&\frac{1}{4}\left(\sum_{i,j=0}^{3}\ket{ii}_{AB}\bra{jj}\right)
	\label{rho4t4}
\end{align}
The HS norm of the Bloch vector and correlation matrix of the state $\rho_{AB}^{(cons)}$ are given by $\normsq{\vb*{x}}_2=0$ and $\normsq{T}_2=\frac{15}{4}$. The eigenvalues of the matrix $\frac{2}{4^3}\vb{x}{\vb*{x}}^T+\frac{4}{4^4}T^T T$ are $\frac{1}{256}$ with multiplicity 15.\\
The geometric discord of the NPT entangled state $\rho_{AB}^{(cons)}$ is given by
\begin{align}
	D_G^{(4,4)}(\rho_{AB}^{(cons)})=&\frac{4}{4^4}\times\frac{15}{4}-\left(\frac{1}{256}+\frac{1}{256}+\frac{1}{256}\right)=\frac{3}{64}\end{align}
\noindent In the above discussed examples of various NPTES, we observe that the nature of geometric discord varies from state to state. It may be an increasing, decreasing or a constant function of the given state parameter. 
\end{example}

\subsection{Geometric discord of PPT Entangled States}
\noindent In this subsection, we will consider some entangled states whose partial transposition matrix does not have any negative eigenvalues, i.e., all eigenvalues of partial transposed matrix are positive. These states are known as the positive partial transpose entangled states (PPTES). Now, our task is to calculate the geometric discord of a few PPT entangled states.
\begin{example}
Let us consider the density operator $\rho_{AB}^{(c)}$, given by \cite{horodecki_1997}
\begin{align}
	\rho_{AB}^{(c)}=\frac{1}{8c+1}\begin{pmatrix}
		c & 0 & 0 & 0 & c & 0 & 0 & 0 & c \\
		0 & c & 0 & 0 & 0 & 0 & 0 & 0 & 0 \\
		0 & 0 & c & 0 & 0 & 0 & 0 & 0 & 0 \\
		0 & 0 & 0 & c & 0 & 0 & 0 & 0 & 0 \\
		c & 0 & 0 & 0 & c & 0 & 0 & 0 & c \\
		0 & 0 & 0 & 0 & 0 & c & 0 & 0 & 0 \\
		0 & 0 & 0 & 0 & 0 & 0 & \frac{1+c}{2} & 0 & \frac{\sqrt{1+c^2}}{2} \\
		0 & 0 & 0 & 0 & 0 & 0 & 0 & c & 0 \\
		c & 0 & 0 & 0 & c & 0 & \frac{\sqrt{1+c^2}}{2} & 0 & \frac{1+c}{2}
	\end{pmatrix}
\end{align}
We may note here that the state $\rho_{AB}^{(c)}$ is PPTES in the range $0< c< 1$. The Bloch vector $\vb*{x}$ and the correlation matrix $T$ of the state $\rho_{AB}^{(c)}$ are given by \vspace*{-3mm}
\begin{small}
\begin{align}
	\vb*{x}=\begin{pmatrix}
		0 \\ 0 \\ 0 \\ 0 \\ 0 \\ 0 \\ 0 \\ \frac{2(-1+c)}{\sqrt{3}(1+8c)}
	\end{pmatrix}^T,~~T=\begin{pmatrix}
		c_1 & 0 & 0 & 0 & 0 & 0 & 0 & 0 \\
		0 & c_1 & 0 & 0 & 0 & 0 & 0 & 0 \\
		0 & 0 & c_1 & 0 & 0 & 0 & 0 & 0 \\
		0 & 0 & 0 & -c_1 & 0 & 0 & 0 & 0 \\
		0 & 0 & 0 & 0 & -c_1 & 0 & 0 & 0 \\
		0 & 0 & 0 & 0 & 0 & -c_1 & 0 & 0  \\
		0 & 0 & 0 & 0 & 0 & 0 & 0 & 0 \\
		0 & -\frac{4\sqrt{1-c^2}}{\sqrt{3}(2+16c)} & 0 & 0 & 0 & 0 & \frac{c_1}{\sqrt{3}}-c_2 & -\frac{c_1}{3}+\frac{c_2}{\sqrt{3}}
	\end{pmatrix}
\end{align}
\end{small}
where $c_1=\frac{2c}{1+8c}$ and $c_2=\frac{2(1+c)}{\sqrt{3}(2+16c)}$.\\
In this case, the HS norm of the Bloch vector $\vb*{x}$ and the correlation matrix $T$ are given by $\normsq{\vb*{x}}_2=\frac{4(-1+c)^2}{3(1+8c)^2}$ and $\normsq{T}_2=\frac{8(2+c(-1+29c))}{9(1+8c)^2}$. The eigenvalues of the matrix $3\vb{x}{\vb*{x}}^T+2T^T T$ are $\frac{8c^2}{(1+8c)^2}$ with multiplicity 5, and the remaining three eigenvalues are given by the roots of the cubic equation $C: ~x^3+(-34+44c-70c^2)x^2+(270-648c+1548c^2-2232c^3+1062c^4)x+(-1944c^2+7776c^3-11664c^4+7776c^5-1944c^6)=0$. Let $\alpha_1,\alpha_2$ and $\alpha_3$, be the three roots of the cubic equation $C$, such that $\alpha_1\geq \alpha_2\geq \alpha_3$.\\
Therefore, the geometric discord of $\rho_{AB}^{(c)}$ is given by
\begin{align}
	D_G^{(3,3)}(\rho_{AB}^{(c)})=\begin{cases}
		\frac{8(125c^2-22c+17)}{729(1+8c)^2}-\alpha_1-\alpha_2& 0 < c<0.4142\\
		\frac{8(107c^2-22c+17)}{729(1+c)^2}-\alpha_1 &0.4142<c < 1
	\end{cases}
	\label{gd_pptes_rhoc}
\end{align}
\begin{figure}[h]
	\centering
	\includegraphics[width=0.65\linewidth]{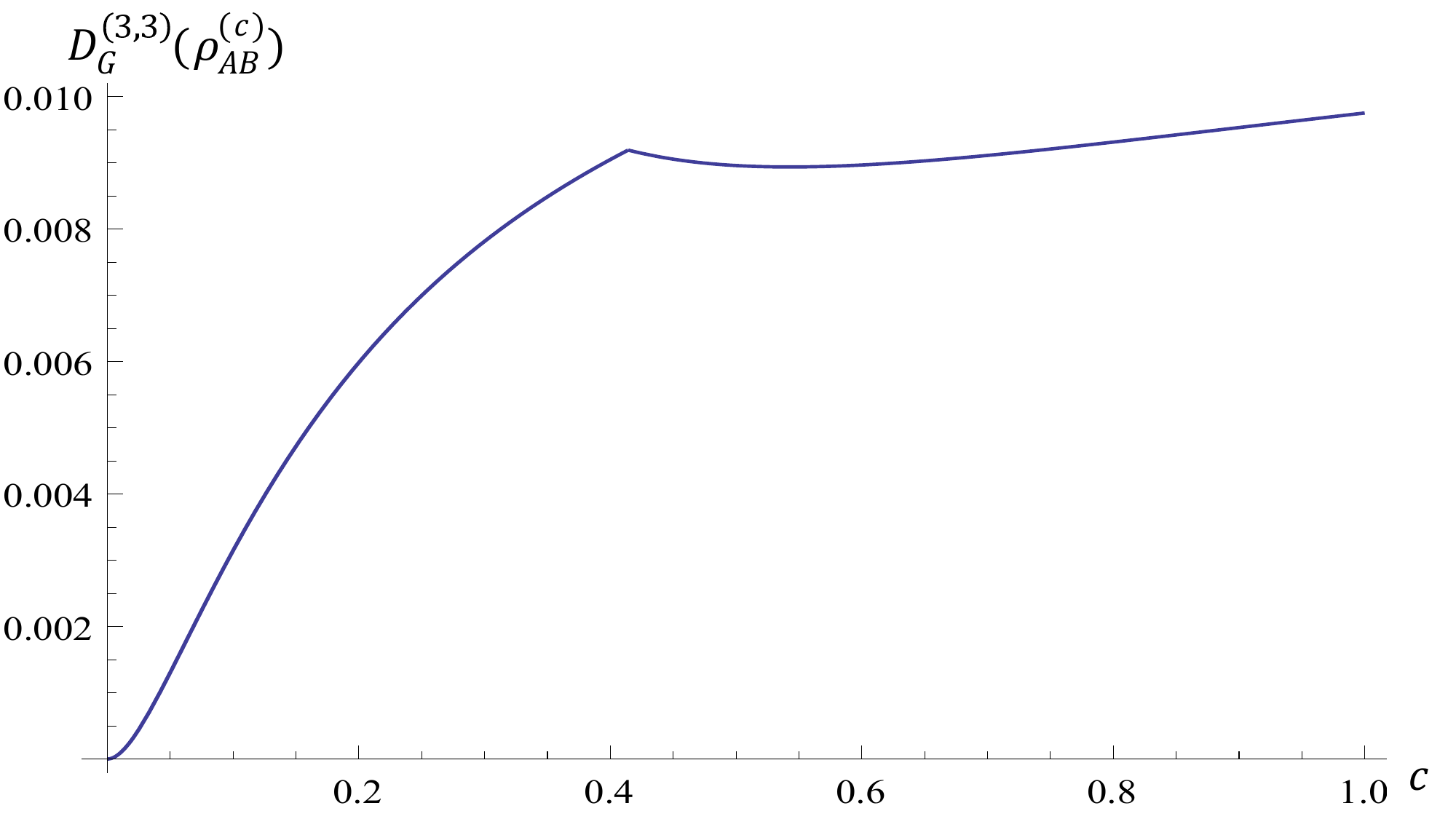}
	\caption{Geometric discord for the state $\rho_{AB}^{(c)}$, where $0<c<1$ is plotted. The $X$ axis represents the state parameter $c$ lying in the interval $(0,1)$, and the $Y$ axis represents the corresponding geometric discord $D_G^{(3,3)}(\rho_{AB}^{(c)})$ given by (\ref{gd_pptes_rhoc}).}
	\label{fig:1our_pptes_rhoc}
\end{figure}
\noindent It can be observed from Figure \ref{fig:1our_pptes_rhoc} that the curve representing geometric discord $D^{(3,3)}_G(\rho_{AB}^{(c)})$ increases when the state parameter $c\in(0,0.4142)$, but varies in the range $c\in(0.4142,1)$.
\end{example}

\begin{example}
Recalling the state $\rho_{AB}^{(\alpha)}$ defined in (\ref{alpha_state}) with different range of the parameter $\alpha$ as
\begin{align}
	\rho_{AB}^{(\alpha)}=&\frac{2}{7}\ket{\psi^+}_{AB}\bra{\psi^+}+\frac{\alpha}{7}\sigma^+_{AB}+\frac{5-\alpha}{7}\sigma^-_{AB},~ 3< \alpha\leq 4
\end{align}
In this case, the eigenvalues $\lambda_{max}^{(1)}$ and $\lambda_{max}^{(2)}$ are given by
\begin{align}
	\lambda_{max}^{(1)}=\lambda_{max}^{(2)}=	
	\begin{cases}
		\frac{32}{441}& 3 < \alpha \leq 3.618\\
		\frac{8}{441}(19+3\alpha(-5+\alpha)) & 3.618 <\alpha\leq 4
	\end{cases}
\end{align}
Therefore, the geometric discord of PPTES described by the density operator $\rho_{AB}^{(\alpha)}$ can be expressed as
\begin{align}
	D^{(3,3)}_G(\rho_{AB}^{(\alpha)})=
	\begin{cases}
		\frac{32}{11907}(\alpha^2-5\alpha+9)& 3< \alpha \leq 3.618\\
		\frac{128}{11907} & 3.618<\alpha\leq 4
	\end{cases}
	\label{gd_pptes_rho_alpha}
\end{align}
\begin{figure}[h]
	\centering
	\includegraphics[width=0.7\linewidth]{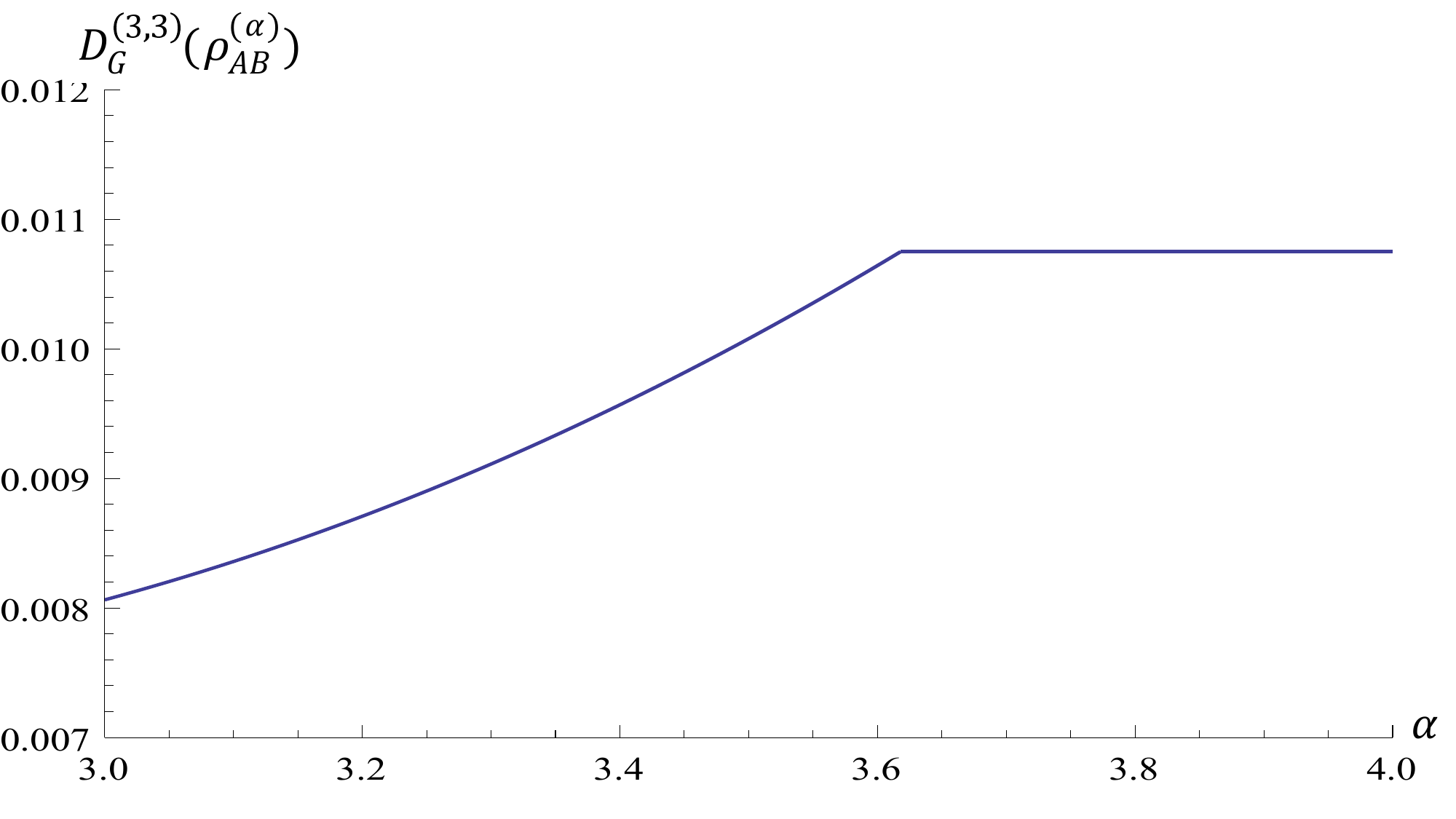}
	\caption{Geometric discord for the state $\rho_{AB}^{(\alpha)}$, where $3< \alpha \leq 4$ is plotted. The $X$ axis represents the value of the state parameter $\alpha$ lying in the interval $(3,4]$, and the $Y$ axis represents the corresponding geometric discord $D_G^{(3,3)}(\rho_{AB}^{(\alpha)})$ given by (\ref{gd_pptes_rho_alpha}).}
	\label{fig:1our_pptes_alpha}
\end{figure}
\noindent From Figure \ref{fig:1our_pptes_alpha}, we find that the geometric discord of the state $\rho_{AB}^{(\alpha)}$ increases when $\alpha\in (3,3.618]$, and it becomes constant when $\alpha\in(3.618,4]$.
\end{example}

\begin{example}
Let us take the following PPT entangled state, which can be described by the density operator $\rho_{AB}^{(abc)}$ as 
\begin{align}
	\rho_{AB}^{(abc)}=&\begin{pmatrix}
		a & 0 & 0 & 0 & b & 0 & 0 & 0 & b \\
		0 & c & 0 & 0 & 0 & 0 & 0 & 0 & 0 \\
		0 & 0 & a & 0 & 0 & 0 & 0 & 0 & 0 \\
		0 & 0 & 0 & a & 0 & 0 & 0 & 0 & 0 \\
		b & 0 & 0 & 0 & a & 0 & 0 & 0 & 0 \\
		0 & 0 & 0 & 0 & 0 & c & 0 & b & 0 \\
		0 & 0 & 0 & 0 & 0 & 0 & c & 0 & 0 \\
		0 & 0 & 0 & 0 & 0 & b & 0 & a & 0 \\
		b & 0 & 0 & 0 & 0 & 0 & 0 & 0 & a
	\end{pmatrix}
\end{align}
where $a=\frac{1+\sqrt{5}}{3+9\sqrt{5}}$, $b=\frac{-2}{3+9\sqrt{5}}$ and $c=\frac{-1+\sqrt{5}}{3+9\sqrt{5}}$. The Bloch vector $\vb*{x}$ and the correlation matrix $T$ for the state $\rho_{AB}^{(abc)}$ is given by \vspace*{-3mm}
\begin{small}
\begin{align}
	\vb*{x}=\begin{pmatrix}
		0\\0\\0\\0\\0\\0\\0\\0
	\end{pmatrix}^T,~~T=\begin{pmatrix}
		d & 0 & 0 & 0 & 0 & 0 & 0 & 0 \\
		0 & d & 0 & 0 & 0 & 0 & 0 & 0  \\
		0 & 0 & d & 0 & 0 & 0 & 0 & 0  \\
		0 & 0 & 0 & -d & 0 & 0 & 0 & 0 \\
		0 & 0 & 0 & 0 & -d & 0 & 0 & 0 \\
		0 & 0 & 0 & 0 & 0 & d & 0 & 0  \\
		0 & 0 & 0 & 0 & 0 & 0 & -\frac{d}{2} &  \frac{\sqrt{3}}{2}d  \\
		0 & 0 & 0 & 0 & 0 & 0 & -\frac{\sqrt{3}}{2}d & -\frac{d}{2} \\
	\end{pmatrix}
\end{align}
\end{small}
where $d=\frac{1}{33}(1-3\sqrt{5})$. For the density matrix $\rho_{AB}^{(abc)}$, we have $\normsq{\vb*{x}}_2=0$ and $\normsq{T}_2=\frac{8}{1089}(46-6\sqrt{5})$. The eigenvalue of $3\vb{x}{\vb*{x}}^T+2T^T T$ is $\frac{4}{1089}(23-3\sqrt{5})$ with multiplicity 8. The geometric discord of $\rho_{AB}^{(abc)}$ is given by
\begin{align}
	D_G^{(3,3)}(\rho_{AB}^{(abc)})=\frac{16(23-3\sqrt{5})}{29403}>0
\end{align}
\end{example}

\section{Relationship between geometric discord and negativity}
\noindent In this section, we aim to find whether there exists any relationship between negativity, which is a measure of entanglement, and geometric discord, which quantifies quantum correlations beyond entanglement. Since negativity is known to vanish for all PPTES, therefore our analysis is focused upon NPTES.\\
To proceed, let us first recall the definition of negativity for a $d\otimes d$-dimensional NPTES system represented by the density matrix $\rho^{NPTES}$. Mathematically, negativity can be expressed as 
\begin{align}
	N(\rho^{NPTES})&=\frac{||(\rho^{NPTES})^{T_B}||_1-1}{d-1}\nonumber\\
	&=\frac{2}{d-1}\sum_{\lambda_i<0}|\lambda_i((\rho^{NPTES})^{T_B})|
	\label{negativity}
\end{align}
where $||.||_1$ denotes the trace norm and $(\rho^{NPTES})^{T_B}$ is the matrix obtained by taking the partial transposition of $\rho^{NPTES}$.\\
It can be noted that various other measures of entanglement, namely Concurrence, Entanglement of formation \cite{wootters_1998, wootters_2001}, and Relative entropy of entanglement \cite{piani_2009, rubboli_2024} have been already proposed in the literature. However, in case of higher dimensional mixed systems, concurrence has no closed formula. On the contrary, unlike concurrence, negativity can be calculated using a simple formula, which works for any arbitrary dimensional bipartite system. In higher dimensional systems, other measures of entanglement are also difficult to calculate in comparison to negativity. 

\subsection{Examples}
\noindent Now we will discuss some examples to explore whether any qualitative relationship exists between the two distinct quantifiers of quantum correlations such as negativity and geometric discord. 
\begin{example}\label{ex5.13}
Let us recall $\alpha$ state, defined in (\ref{4alpha}). The state is NPTES in the interval $\alpha\in(4,5]$ and may be described by the density operator $\rho_{\alpha}^{NPTES}$. To quantify the amount of entanglement present in this state, we first compute the negative eigenvalues of partial transpose of $\rho_{\alpha}^{NPTES}$ in the range $\alpha\in (4,5]$ and then we use the formula (\ref{negativity}) to calculate the negativity. The negative eigenvalue of the state $(\rho_{\alpha}^{NPTES})^{T_B}$ i
is given by $\frac{1}{42}(5-\sqrt{41-20\alpha+4\alpha^2})$ with multiplicity 3. Therefore, the negativity of the state $\rho_{\alpha}^{NPTES}$ can be calculated as
\begin{align}
	N(\rho_{\alpha}^{NPTES})=\frac{1}{14}(5-\sqrt{41-20\alpha+4\alpha^2})
\end{align}
The geometric discord of the state $\rho_{\alpha}^{NPTES}$ is $D^{(3,3)}_G(\rho_{\alpha}^{NPTES})=\frac{128}{11907},~ 4<\alpha\leq 5$, which is given in (\ref{gd_nptes_rho_alpha}).
\begin{figure}[h]
	\centering
	\includegraphics[width=0.65\linewidth]{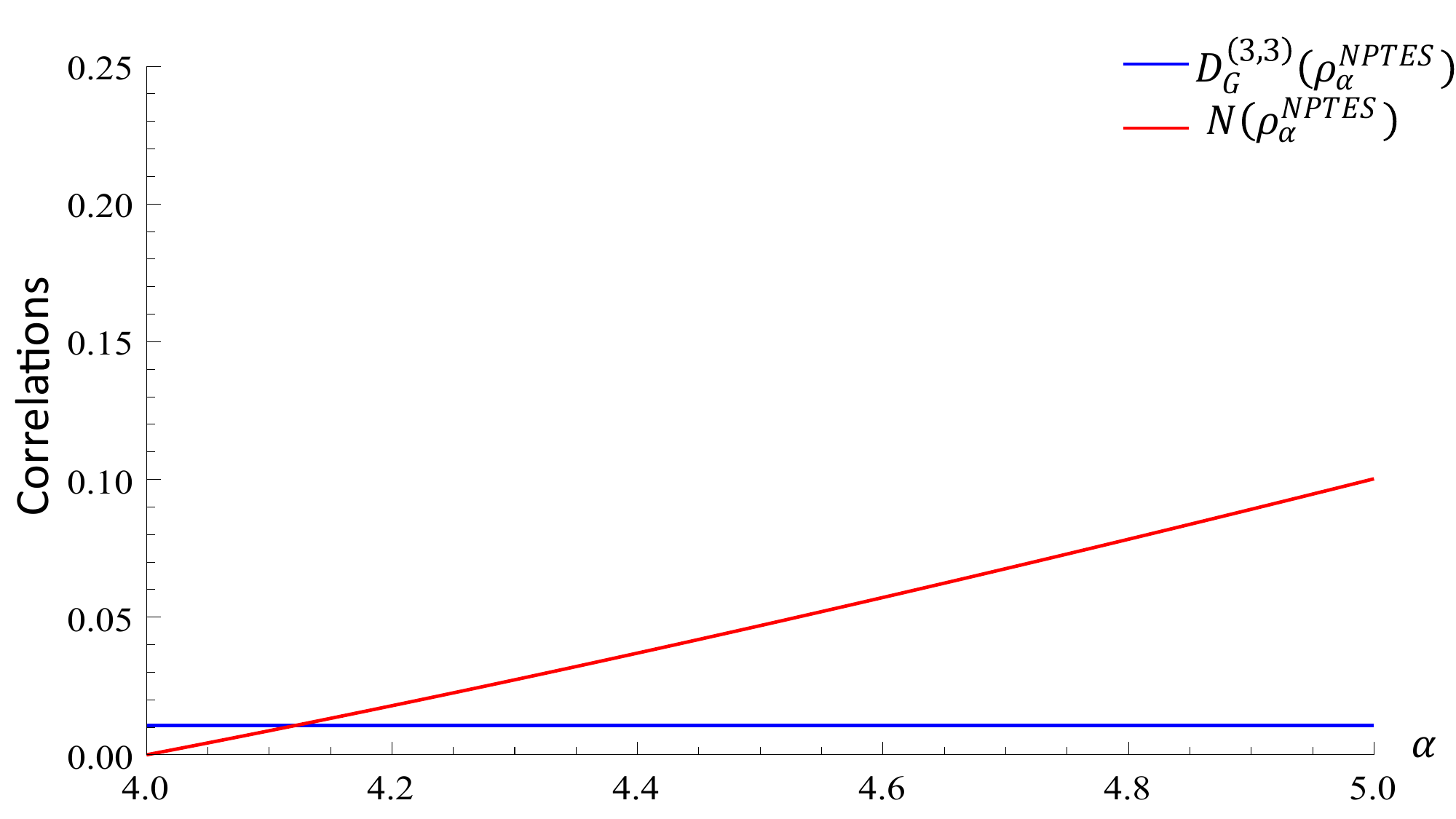}
	\caption{Graph depicting the curves for geometric discord and negativity for $\rho_{\alpha}^{NPTES}$ when $\alpha\in (4,5]$. In this plot, X-axis represents the state parameter $\alpha$. Y-axis represents the correlations measured either by negativity or geometric quantum discord. The red line represents the correlations measured by negativity and the blue line represents the correlations measured by geometric quantum discord.}
	\label{our_nptes_alpha}
\end{figure}
\noindent It can be clearly observed from Figure \ref{our_nptes_alpha} that in the range $\alpha\in (4,4.12)$, quantum discord exceeds negativity indicating general quantum correlation is greater than the correlation captured by negativity. On the contrary, for $\alpha\in (4.12,5]$, negativity becomes larger than quantum discord, indicating that entanglement is greater in this region. At the point $\alpha=4.12$, geometric discord and the negativity coincide.
\end{example}

\begin{example}
Consider the isotropic state defined in (\ref{nptes_rho_beta}) and it is denoted by $\rho_{\beta}^{NPTES}$ in this example. It is indeed a NPTES. Therefore, the geometric discord of $\rho_{\beta}^{NPTES}$ can be calculated as
\begin{align}
	D_G^{(3,3)}(\rho_{\beta}^{NPTES})=\frac{32}{243}\beta^2
\end{align}
Since the state $\rho_{\beta}$ is a NPTES, we can quantify its entanglement using negativity. The negative eigenvalue of partial transpose of $\rho_{\beta}$ is $\frac{1-4\beta}{9}$ with multiplicity 2. Therefore, we have 
\begin{align}
	N(\rho_{\beta}^{NPTES})=\frac{2}{9}(1-4\beta)
\end{align}
\vspace*{-5mm}
\begin{figure}[h]
	\centering
	\includegraphics[width=0.65\linewidth]{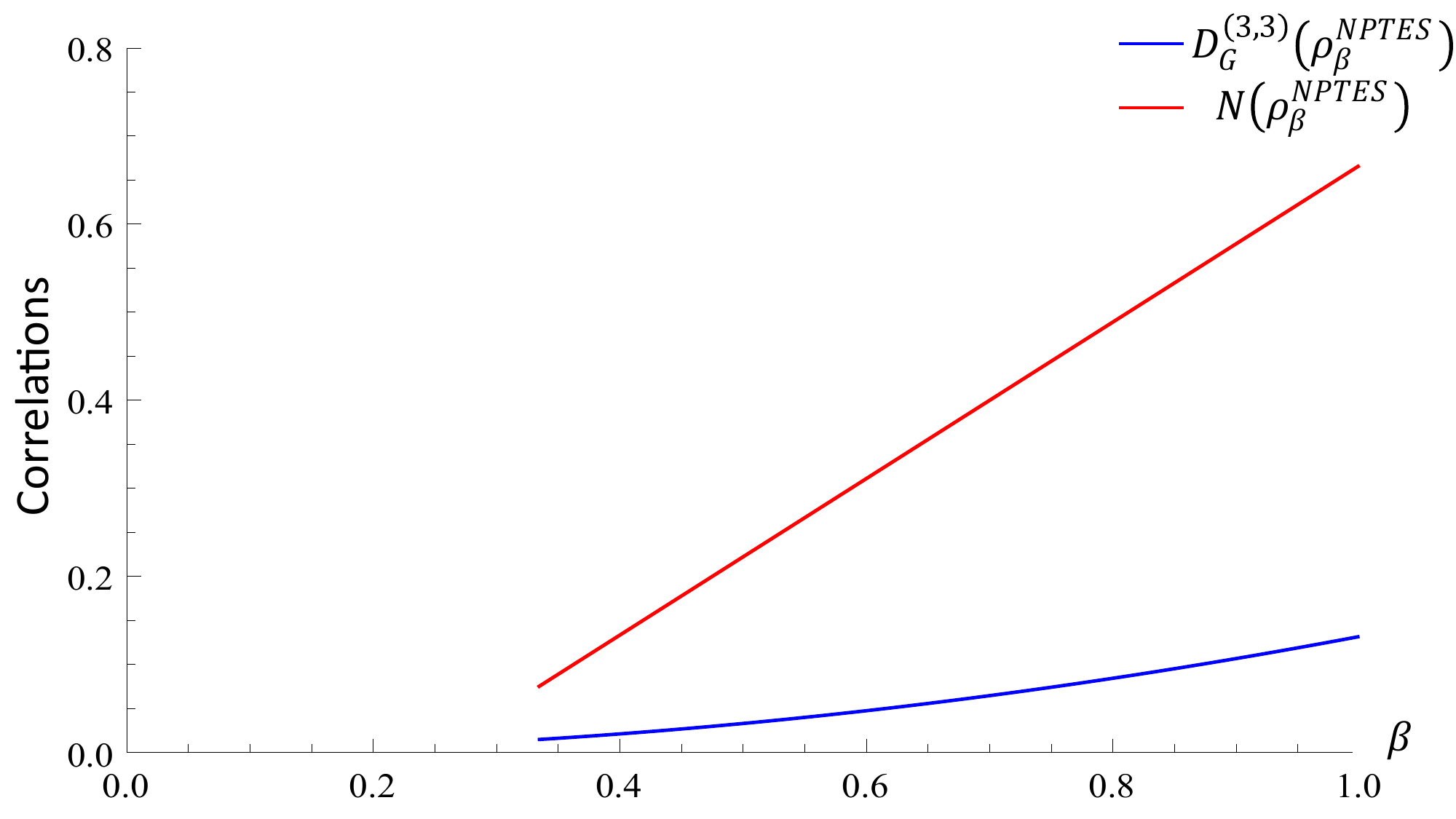}
	\caption{Graph depicts the comparison between geometric discord and negativity for $\rho_{\beta}$. Here, X-axis represents the state parameter $\beta$. Y-axis represents the correlations measured either by negativity or geometric quantum discord. The red line represents the correlations measured by negativity and the blue line represents the correlations measured by geometric quantum discord.}
	\label{our_nptes_isotropic}
\end{figure}

\noindent In this case, it can be observed that the two measures, i.e., negativity and geometric discord never coincide throughout the range of $\beta$, unlike in Example \ref{ex5.13}. Moreover, in this case, the negativity is always greater than the geometric discord.
\end{example}

\begin{example}
Let us consider the state defined in (\ref{nptes_rhoa}) and it may be renamed as $\rho_a^{NPTES}$. The geometric discord of the state $\rho_a^{NPTES}$ is given by
\begin{align}
	D^{(3,3)}_G(\rho_a^{NPTES})=&\frac{8(128+a(17a^3-8a-72))}{729(5+2a^2)^2},~\frac{1}{\sqrt{2}}\leq a\leq 1
\end{align}
Further, we find that there are two negative eigenvalues of partial transpose of $\rho_a^{NPTES}$ and they are listed as $\frac{1-\sqrt{2}a}{5+2a^2}$ and $\frac{1+a^2-\sqrt{5-2a^2+a^4}}{2(5+2a^2)}$. Therefore, we get
\begin{align}
	N(\rho_a^{NPTES})=\frac{1-\sqrt{2}a}{5+2a^2}+\frac{1+a^2-\sqrt{5-2a^2+a^4}}{2(5+2a^2)}
\end{align} \vspace*{-5mm}
\begin{figure}[h]
	\centering
	\includegraphics[width=0.7\linewidth]{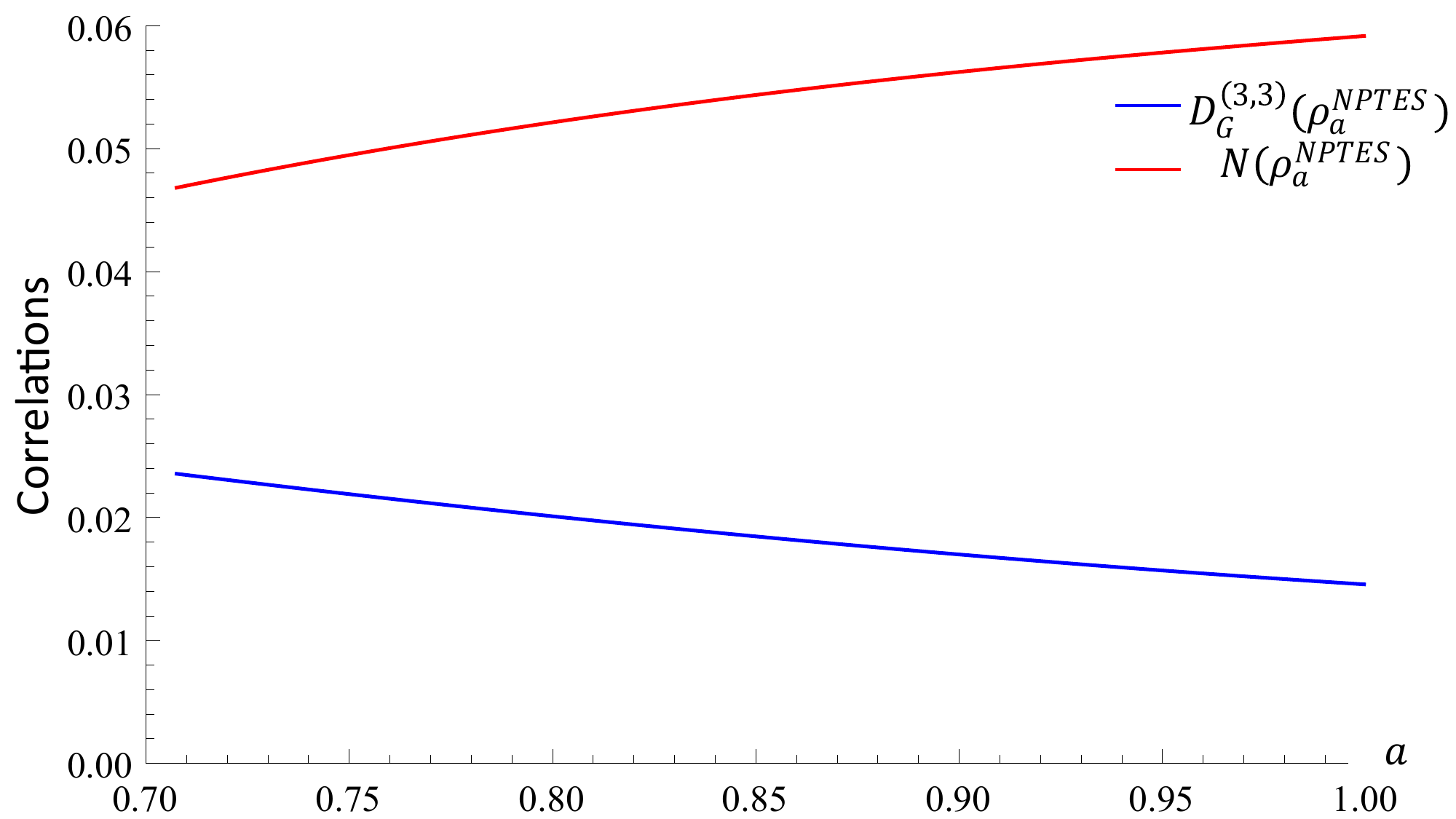}
	\caption{Geometric discord and negativity has been studied for $\rho_a^{NPTES}$. The value of the parameter $a$ goes along the X-axis. Y-axis represents the correlations measured either by negativity or geometric quantum discord. The red line represents the correlations measured by negativity and the blue line represents the correlations measured by geometric quantum discord.}
	\label{our_nptes_rhoa}
\end{figure}

\noindent From Figure \ref{our_nptes_rhoa}, it can be seen that negativity increases, whereas the geometric discord decreases as the state parameter $\alpha$ increases from $\frac{1}{\sqrt{2}}$ to $1$. Thus, we can conclude for this example that negativity remains consistently greater than the geometric discord.
\end{example}

\section{Applications}
\noindent In a QKD protocol, the aim of two distant parties is to establish a secret key using quantum channel in the presence of an eavesdropper. In this section, we will focus on an important application of GQD in the context of QKD protocols. In particular, we will discuss the case where the communicating parties make use of private states for generation of the secret key. 

\subsection{Security in quantum states}
\noindent It is well known that the two distant parties, namely Alice and Bob, can share a secret using QKD scheme when they share a singlet state \cite{ekert_1991}. In this case, Alice and Bob perform local operations on the part of the singlet state in their possession and obtain a secret random sequence of bits, known as the key. This key is completely uncorrelated with any noise that maybe present in the environment. The key distribution is also possible when the shared state between Alice and Bob is a mixed state and the key is hidden in a part of the shared state \cite{Horodecki_2008}.\\
Consider the four-qubit mixed state described by the density operator $\rho_{ABA'B'}\in B(\mathbb{C}^d\otimes \mathbb{C}^d \otimes \mathbb{C}^d \otimes \mathbb{C}^d)$ shared between Alice and Bob, where the qubits $A$ and $A'$ belong to Alice and the qubits $B$ and $B'$ are possessed by Bob. The four-qubit mixed state $\rho_{ABA'B'}$ with respect to a basis $B_1\equiv\{\ket{e_if_j}_{AB}\}_{i,j=1}^{d-1}$ can be expressed in the form \cite{Horodecki_2008}
\begin{align}
	\rho_{ABA'B'}=\sum_{i,j,k,l=0}^{d-1}\ket{e_if_j}_{AB}\bra{e_kf_l} \otimes (A_{ijkl})_{A'B'}
	\label{rho ABA'B'}
\end{align}
The subsystem $AB$ of the composite system described by the density operator $\rho_{ABA'B'}$ is known as the \textit{key part}, from which the secret key can be obtained after von Neumann measurements are performed on the local subsystems. The subsystem $A'B'$ is known as the \textit{shield} of the state, which provides the security to the key part from an eavesdropper. In order to extract the key from the shared state $\rho_{ABA'B'}$, Alice and Bob perform local measurements on the subsystem $AB$ and discuss their outcomes through the public channel.\\
The classical-classical-quantum (ccq) state associated with the state $\rho_{ABA'B'}$ is given by \cite{Horodecki_2008}
\begin{align}
	\rho_{ABE}^{ccq(ideal)}=\sum_{i,j=0}^{d-1}\frac{1}{d}\ket{e_if_j}_{AB}\bra{e_if_j}\otimes \rho_E
\end{align}
where $\rho_E$ denote the density operator possessed by the eavesdropper, namely Eve.\\
Now, consider an unitary operator $U$ of the form
\begin{align}
	U=\sum_{k,l=0}^{d-1}\ket{e_kf_l}_{AB}\bra{e_kf_l}\otimes U^{kl}_{A'B'}
\end{align}
This operator is known as \textit{twisting} operator which is controlled by the basis $B_1$ \cite{Horodecki_2005_prl_94}.\\
For every state $\rho_{ABA'B'}$, there exists a twisting operator $U$ such that upon applying it to the given state, and tracing out $A'B'$, we obtain $\rho_{AB}=\text{Tr}_{A'B'}[U\rho_{ABA'B'}U^\dagger]$. This operation is called privacy-squeezing, and the output state $\rho_{AB}$ is known as the privacy-squeezed state.\\
The state obtained after applying the privacy-squeezing is given by \cite{Horodecki_2018}
\begin{align}
	\sigma_{ABA'B'}=\frac{1}{d} \sum_{i,j=0}^{d-1}\ket{e_if_j}_{AB}\bra{e_if_j}\otimes U_i \sigma_{A'B'}U_j^\dagger
	\label{ps_sigma_aba'b'}
\end{align}
This state is known as the \textit{private state}. These states possesses the property that the secret key can be accessed by performing measurement on the key part, i.e., $AB$ subsystem in the computational basis. The ccq state obtained after privacy squeezing operation is such that Eve's system is in product state with the key part. Therefore, the ccq state of (\ref{ps_sigma_aba'b'}) obtained after privacy squeezing is given by
\begin{align}
	\sigma_{ABE}^{ccq(squeezing)}=\sum_{i,j=0}^{d-1}p_{ij}\ket{e_if_j}_{AB}\bra{e_if_j}\otimes \rho_{E}
\end{align}
The benefit of employing private states in a QKD protocol is that the secret key can also be extracted from the bound entangled states, from which no singlets can be distilled. This explains the fact that non-distillable entangled states can have a great cryptographic value. The quantitative relation between secrecy and entanglement can be given using the private states \cite{Horodecki_2018}. Here, we aim to extend this approach to a broader class of quantum correlations, specifically GQD. In the following subsection, we establish a connection between the distillable key and the geometric discord.

\subsection{Relationship between distillable key rate $K_D$ and geometric discord of a part of the composite system described by $\sigma_i$}
\noindent Let the four-qubit unnormalized state $\rho_{ABA'B'}\in B(\mathbb{C}^2\otimes \mathbb{C}^2 \otimes \mathbb{C}^d \otimes \mathbb{C}^d)$ shared between Alice and Bob is of the form 
\begin{align}
	\begin{split}
		\rho_{ABA'B'}=&\ket{\phi^+}_{AB}\bra{\phi^+}\otimes (\sigma_0)_{A'B'} +\ket{\phi^-}_{AB}\bra{\phi^-}\otimes (\sigma_1)_{A'B'} +\\
		&\ket{\psi^+}_{AB}\bra{\psi^+}\otimes (\sigma_2)_{A'B'} +\ket{\psi^-}_{AB}\bra{\psi^-}\otimes (\sigma_3)_{A'B'}
	\end{split}
	\label{shared state kd}
\end{align}
where $\ket{\phi^\pm}_{AB}=\frac{1}{\sqrt{2}}(\ket{00}\pm \ket{11})$ and $\ket{\psi^\pm}_{AB}=\frac{1}{\sqrt{2}}(\ket{01}\pm \ket{10})$ are the Bell states in $\mathbb{C}^2\otimes \mathbb{C}^2$. Further, $\sigma_i$'s $(i=0,1,2,3)$ denote the $d^2$-dimensional density matrices. The qubits $A$ and $A'$ belongs to Alice and the qubits $B$ and $B'$ belongs to Bob. The subsystem $AB$ contains the key part, which is protected by the shield provided by subsystem $A'B'$.\\
In this section, we establish a relationship between the distillable key rate given by $K_D$ and geometric discord of $\frac{\sigma_0+\sigma_1}{2}$ and $\frac{\sigma_2+\sigma_3}{2}$, where $\sigma_i$'s, $i=0,1,2,3$, are the parts of the composite system $\rho_{ABA'B'}$ given in (\ref{shared state kd}).\\
The state (\ref{shared state kd}) can be re-expressed in the matrix form as
\begin{align}
	\rho_{ABA'B'}=\frac{1}{2} \begin{bmatrix}
		\sigma_0+\sigma_1 & 0 & 0 & \sigma_0-\sigma_1  \\
		0 & \sigma_2+\sigma_3  & \sigma_2-\sigma_3  & 0 \\
		0 & \sigma_2-\sigma_3  & \sigma_2+\sigma_3  & 0 \\
		\sigma_0-\sigma_1 	& 0 & 0 & \sigma_0+\sigma_1 
	\end{bmatrix}
\end{align}
Let us now apply twisting operation on the subsystem $A'B'$ and then after tracing out the subsystem $A'B'$, the privacy squeezed (p-squeezed) state $\sigma_{AB}$ of the state $\rho_{ABA'B'}$ is given by \vspace*{-3mm}
\begin{align}
	\sigma_{AB}=\frac{1}{2} \begin{bmatrix}
		\left|\left|\sigma_0+\sigma_1\right|\right|_1 & 0 & 0 & \left|\left|\sigma_0-\sigma_1\right|\right|_1  \\
		0 & \left|\left|\sigma_2+\sigma_3\right|\right|_1  & \left|\left|\sigma_2-\sigma_3\right|\right|_1  & 0 \\
		0 & \left|\left|\sigma_2-\sigma_3\right|\right|_1  & \left|\left|\sigma_2+\sigma_3\right|\right|_1  & 0 \\
		\left|\left|\sigma_0-\sigma_1\right|\right|_1	& 0 & 0 & \left|\left|\sigma_0+\sigma_1\right|\right|_1
	\end{bmatrix}
\end{align} 	
where $\left|\left|.\right|\right|_1$ denotes the trace norm.\\
In order to check the security of the privacy squeezed state described by the density operator $\sigma_{AB}$, let us consider the purification of $\sigma_{AB}$. We can add the ancillary state as eavesdropper's state, who tries to access the key part in such a way that the privacy squeezed state is purified and therefore, its purification is given by \vspace*{-2mm}
\begin{align}
	\begin{split}
		\ket{\psi}_{ABE}=&\sqrt{x}\ket{\phi^+}_{AB}\ket{e_0}_E+\sqrt{y}\ket{\phi^-}_{AB}\ket{e_1}_E+\sqrt{z}\ket{\psi^+}_{AB}\ket{e_2}_E+\sqrt{w}\ket{\psi^-}_{AB}\ket{e_3}_E
	\end{split}
	\label{purify_psiabe}
\end{align}
where $\{\ket{e_0}_E,\ket{e_1}_E,\ket{e_2}_E,\ket{e_3}_E\}$ form an orthonormal basis for the subsystem $E$ possessed by the eavesdropper and
\begin{align}
	\begin{split}
		x=&\frac{1}{2}(\left|\left|\sigma_0+\sigma_1\right|\right|_1+\left|\left|\sigma_0-\sigma_1\right|\right|_1)\\
		y=&\frac{1}{2}(\left|\left|\sigma_0+\sigma_1\right|\right|_1-\left|\left|\sigma_0-\sigma_1\right|\right|_1)\\
		z=&\frac{1}{2}(\left|\left|\sigma_2+\sigma_3\right|\right|_1+\left|\left|\sigma_2-\sigma_3\right|\right|_1)\\
		w=&\frac{1}{2}(\left|\left|\sigma_2+\sigma_3\right|\right|_1-\left|\left|\sigma_2-\sigma_3\right|\right|_1)
	\end{split}
	\label{xyzw_chi}
\end{align}
The purified state $\ket{\psi}_{ABE}$ can be re-expressed as a ccq-state as \cite{chi_2007}
\begin{align}
	\sigma_{ABE}^{ccq}=\frac{1}{2}\sum_{i,j=0}^{1}\ket{ij}_{AB}\bra{ij}\otimes (P_{ij})_{E}
\end{align}
where the subsystem $AB$ can be expressed in terms of the computational basis \\
$\{\ket{00}_{AB},\ket{01}_{AB},\ket{10}_[AB],\ket{11}_{AB}\}$ and  $(P_{ij})_{E},i,j=0,1$ denote the projectors of the eavesdropper's system. The projectors $(P_{00})_{E}, (P_{01})_{E}, (P_{10})_{E}$ and $(P_{11})_{E}$ are given by
\begin{align}
	\begin{split}
		(P_{00})_{E}=\sqrt{x}\ket{e_0}_E+\sqrt{y}\ket{e_1}_E\\
		(P_{01})_{E}=\sqrt{x}\ket{e_0}_E-\sqrt{y}\ket{e_1}_E\\
		(P_{10})_{E}=\sqrt{z}\ket{e_2}_E+\sqrt{w}\ket{e_3}_E\\
		(P_{11})_{E}=\sqrt{z}\ket{e_2}_E-\sqrt{w}\ket{e_3}_E
	\end{split}
\end{align}
where $x,y,z,w$ are given in (\ref{xyzw_chi}).\\
Now we are in a position to derive the relationship between the distillable secret key rate $K_D$ and the geometric discord of $\frac{\sigma_0+\sigma_1}{2}$ and $\frac{\sigma_2+\sigma_3}{2}$, where $\sigma_i$'s, $i=0,1,2,3$, are the parts of the composite system $\rho_{ABA'B'}$ given in (\ref{shared state kd}). To start the derivation, we need to use the following mathematical result:\\
\textbf{Result-1 \cite{Bhatia_1997_book, peng_2015}:} For any two linear operators $C$ and $D$, the relation between the trace norm $\normsq{C}_1$ and the Hilbert-Schmidt norm $\normsq{D}_2$ is given by 
\begin{eqnarray}
	\normsq{C}_1\geq \normsq{D}_2
	\label{result1}
\end{eqnarray}
Choose $d\otimes d$ dimensional operators $\sigma_{0}$,$\sigma_{1}$,$\sigma_{2}$ and $\sigma_{3}$ in such a way that it satisfies the following:\\
O1. $\sigma_{i}$ is hermitian for each $i=0,1,2,3$.\\
O2. $\sigma_{i}$ is positive operators, for each $i=0,1,2,3$.\\
O3. $\text{Tr}(\sigma_{i})=1$, for each $i=0,1,2,3$.\\
O4. $\left|\left|\sigma_0+\sigma_1\right|\right|_1=\left|\left|\sigma_0-\sigma_1\right|\right|_1$ and $\left|\left|\sigma_2+\sigma_3\right|\right|_1=\left|\left|\sigma_2-\sigma_3\right|\right|_1$. \label{operator_sigmai}\\
Therefore, using the result (\ref{result1}), the expression of $x,y,z,w$ given in (\ref{xyzw_chi}) reduces to
\begin{align}
	x=& \frac{1}{2}(\left|\left|\sigma_0+\sigma_1\right|\right|_1+\left|\left|\sigma_0+\sigma_1\right|\right|_1)=\left|\left|\sigma_0+\sigma_1\right|\right|_1\geq \left|\left|\sigma_0+\sigma_1\right|\right|_2 \label{xval}\\
	y=&\frac{1}{2}(\left|\left|\sigma_0+\sigma_1\right|\right|_1-\left|\left|\sigma_0+\sigma_1\right|\right|_1)=0\\
	z=& \frac{1}{2}(\left|\left|\sigma_2+\sigma_3\right|\right|_1+\left|\left|\sigma_2+\sigma_3\right|\right|_1)=\left|\left|\sigma_2+\sigma_3\right|\right|_1\geq \left|\left|\sigma_2+\sigma_3\right|\right|_2 \label{zval}\\
	w=&\frac{1}{2}(\left|\left|\sigma_2+\sigma_3\right|\right|_1-\left|\left|\sigma_2+\sigma_3\right|\right|_1)=0
\end{align}
To express $x$ and $z$ in terms of geometric discord of $\frac{\sigma_0+\sigma_1}{2}$ and $\frac{\sigma_2+\sigma_3}{2}$, let us rewrite (\ref{xval}) and (\ref{zval}) as
\begin{align}
	\frac{x}{2}\geq& \frac{\left|\left|\sigma_0+\sigma_1\right|\right|_2}{2}\\
	\frac{z}{2}\geq& \frac{\left|\left|\sigma_2+\sigma_3\right|\right|_2}{2}
\end{align}
Now, if there exists some $\sigma_{cl}\in C$, where $C$ is the set of zero-discord states, for which $\left|\left|\frac{\sigma_0+\sigma_1}{2}\right|\right|_2\geq \left|\left|\frac{\sigma_0+\sigma_1}{2}-\sigma_{cl}\right|\right|_2$, then we have
\begin{align}
	\begin{split}
		\frac{x}{2}\geq& \left|\left|\frac{\sigma_0+\sigma_1}{2}-\sigma_{cl}\right|\right|_2	\geq  \min_{\sigma_{cl}\in C}\left|\left|\frac{\sigma_0+\sigma_1}{2}-\sigma_{cl}\right|\right|_2
	\end{split}
	\label{gdsigma}
\end{align}
Using the definition of geometric discord given in (\ref{discord_general}) for the state $\frac{\sigma_0+\sigma_1}{2}$ and simplifying (\ref{gdsigma}), we get
\begin{align}
	x\geq& 2\sqrt{D_G^{(d,d)}\left(\frac{\sigma_0+\sigma_1}{2}\right)}\\
	x\log_2 x\geq& 2\sqrt{D_G^{(d,d)}\left(\frac{\sigma_0+\sigma_1}{2}\right)}\log_2 \left(2\sqrt{D_G^{(d,d)}\left(\frac{\sigma_0+\sigma_1}{2}\right)}\right)
\end{align}
Similarly, for the state $\frac{\sigma_{2}+\sigma_{3}}{2}$, we have
\begin{align}
	z\geq& 2\sqrt{D_G^{(d,d)}\left(\frac{\sigma_2+\sigma_3}{2}\right)}\\
	z\log_2 z\geq& 2\sqrt{D_G^{(d,d)}\left(\frac{\sigma_2+\sigma_3}{2}\right)} \log_2 \left(2\sqrt{D_G^{(d,d)}\left(\frac{\sigma_2+\sigma_3}{2}\right)}\right)
\end{align}
Therefore, the distillable key rate $K_D$ can be calculated as 
\begin{align}
		K_D=&1+x\log_2x+y\log_2y+z\log_2z+w\log_2w\notag\\
		=&1+x\log_2x+z\log_2z\notag\\
		\geq& 1+ 2\sqrt{D_G^{(d,d)}\left(\frac{\sigma_0+\sigma_1}{2}\right)}\log_2\left(2\sqrt{D_G^{(d,d)}\left(\frac{\sigma_0+\sigma_1}{2}\right)}\right)\notag\\
		&+2\sqrt{D_G^{(d,d)}\left(\frac{\sigma_2+\sigma_3}{2}\right)}\log_2\left(2\sqrt{D_G^{(d,d)}\left(\frac{\sigma_2+\sigma_3}{2}\right)}\right)\notag\\ 
		=& 1+2D_{1} \log_2 2D_1+2D_{2} \log_2 2D_2
	\label{kd_formula_discord}
\end{align}
In the second line of the expression of $K_D$, given in (\ref{kd_formula_discord}), we have used $0\log_20=0$. Also, for the convergence, we introduce the notation $D_{1}=\sqrt{D_G^{(d,d)}\left(\frac{\sigma_0+\sigma_1}{2}\right)}$ and $D_2=\sqrt{D_G^{(d,d)}\left(\frac{\sigma_2+\sigma_3}{2}\right)}$.\\
It can be clearly seen from (\ref{kd_formula_discord}) that the lower bound of $K_D$ depends upon the geometric discord of the $d^2$ dimensional states described by the density operator $\sigma_i$'s for $i=0,1,2,3$. One can observe that the lower bound of the key rate $K_D$ derived in (\ref{kd_formula_discord}) can be negative sometime and thus does not assure the successful key generation always. Therefore, our task will be to find the intervals of geometric discord $D_{1}$ and $D_{2}$ for which $K_D$ is non-negative, i.e., we need to calculate the intervals of $D_{1}$ and $D_{2}$ for which successful generation of the secret key is guaranteed. To achieve this, we put the restriction on $D_{1}$ and $D_{2}$ for which the following inequality holds
\begin{align}
	1+2 D_1 \log_2 2D_1 +2D_2\log_2 2D_2&\geq 0
	\label{kdg0_1}
\end{align}
Without any loss of generality, let us assume that $D_1\leq D_2$. Then, the inequality (\ref{kdg0_1}) reduces to
\begin{align}
	\begin{split}
		\frac{-1}{4}&\leq D_1 \log_2 2D_1\\
		2^{-\frac{1}{4}}&\leq (2D_1)^{D_1}
	\end{split}
	\label{d1interval}
\end{align}
Therefore, there exist states $\sigma_{0}$ and $\sigma_{1}$ for which the inequality (\ref{d1interval}) holds when 
\begin{align}
	\begin{split}
		&D_1\in [0,0.125)\cup (0.25,1]\\
		\implies& D_G^{(d,d)}\left(\frac{\sigma_0+\sigma_1}{2}\right)\in [0,0.015625)\cup (0.0625,1]
		\label{da_interval}
	\end{split}
\end{align}
It may be observed that the distillable key rate depends upon the behavior of the states $\sigma_i$'s. Therefore, the question arises that whether $\sigma_i$'s chosen by Alice and Bob can be separable, PPTES or NPTES, such that the secret key is generated successfully between the two communicating parties. In the next step, we will consider a few examples in which the two cases (i) $K_D> 0$ (ii) $K_D< 0$ holds. This implies the fact that in the first case, the secret key is distributed between Alice and Bob and in the second case, the two distant parties fail to generate the secure secret key.
\begin{example}\label{ex5.16}
	Let us start with the state $\varrho_{ABA'B'}^{(1)}\in B(\mathbb{C}^2\otimes \mathbb{C}^2\otimes \mathbb{C}^2 \otimes \mathbb{C}^2)$ of the form (\ref{shared state kd})
\begin{align}
	\begin{split}
		\varrho_{ABA'B'}^{(1)}=&\ket{\phi^+}_{AB}\bra{\phi^+}\otimes (\sigma_0)_{A'B'} +\ket{\phi^-}_{AB}\bra{\phi^-}\otimes (\sigma_1)_{A'B'} +\\
		&\ket{\psi^+}_{AB}\bra{\psi^+}\otimes (\sigma_2)_{A'B'} +\ket{\psi^-}_{AB}\bra{\psi^-}\otimes (\sigma_3)_{A'B'}
	\end{split}
		\label{rhokd2t2}
	\end{align}
	where $\ket{\phi^\pm}_{AB}=\frac{1}{\sqrt{2}}(\ket{00}_{AB}\pm\ket{11}_{AB})$ and $\ket{\psi^\pm}_{AB}=\frac{1}{\sqrt{2}}(\ket{01}_{AB}\pm \ket{10}_{AB})$. Further we define
	\begin{align}
		\begin{split}
			(\sigma_0)_{A'B'}=\begin{pmatrix}
				\frac{q}{2}	 & 0 & 0 & 0 \\
				0	& \frac{1-q}{2} & \frac{\sqrt{1-q}}{2} & 0 \\
				0& \frac{\sqrt{1-q}}{2} & \frac{1}{2} & 0  \\
				0	& 0 & 0 & 0
			\end{pmatrix};~&	(\sigma_1)_{A'B'}=\begin{pmatrix}
				\frac{1}{2} & 0&0&\frac{\sqrt{1-q}}{2}\\
				0&q &0&0\\
				0&0&0&0\\
				\frac{\sqrt{1-q}}{2}&0&0&\frac{1-q}{2}
			\end{pmatrix};\\
			(\sigma_2)_{A'B'}= \begin{pmatrix}
				\frac{1}{2}&0&0&\frac{\sqrt{1-r}}{2}\\
				0&0&0&0\\
				0&0&0&0\\
				\frac{\sqrt{1-r}}{2}&0&0&\frac{1}{2}
			\end{pmatrix};~&		(\sigma_3)_{A'B'}=\begin{pmatrix}
				0&0&0&0\\
				0&\frac{1}{2}&0&0\\
				0&0&\frac{1}{2}&0\\
				0&0&0&0
			\end{pmatrix}
		\end{split}
		\label{rhokd2t21}
	\end{align}
It should be noted that the operators $(\sigma_{i})_{A'B'},i=0,1,2,3$ defined above satisfy the properties $O_{j},j=1,2,3$ when $q\in (0,0.4]$ and $r\in(0,0.4]$ and thus they represent the $2\otimes 2$ density matrices. Also, one can find that the operators $(\sigma_0)_{A'B'}, (\sigma_1)_{A'B'}$ and $(\sigma_2)_{A'B'}$ are NPT entangled states and $(\sigma_3)_{A'B'}$ is a separable state. These states are taken such that $\left|\left|(\sigma_0)_{A'B'}+(\sigma_1)_{A'B'}\right|\right|_1=\left|\left|(\sigma_0)_{A'B'}-(\sigma_1)_{A'B'}\right|\right|_1$ and $\left|\left|(\sigma_2)_{A'B'}+(\sigma_3)_{A'B'}\right|\right|_1=\left|\left|(\sigma_2)_{A'B'}-(\sigma_3)_{A'B'}\right|\right|_1$ (taken upto 5 decimal places) holds.\\
We choose a classical state described by the density operator $\sigma_{cl}$ of the following form
\begin{align}
	\sigma_{cl}=p_1(\ket{\psi_1}\bra{\psi_1}\otimes \rho_1)+(1-p_1)(\ket{\psi_2}\bra{\psi_2}\otimes \rho_2), ~0\leq p_1\leq 1
	\label{sigma_cl_ex1}
\end{align} 
where $\ket{\psi_1}=\alpha\ket{0}+\beta\ket{1}$ and $\ket{\psi_2}=\alpha\ket{1}-\beta\ket{0}$, $|\alpha|^2+|\beta|^2=1,~\alpha,\beta\in \mathbb{C}$. Further, $\rho_k=\frac{1}{2}(I_2+\sum_{i=x,y,z} r_{ki}\lambda_i)$ such that $\sum_i r_{ki}^{2}\leq 1$, $k=1,2$. $\lambda_i$ denotes the Pauli matrices for $i=x,y,z$, and $I_2$ denotes the identity matrix of order 2. \\
For $r_{1x}=r_{1y}=r_{2x}=r_{2y}=\sqrt{0.1}$ and $r_{1z}=r_{2z}=0$; $\alpha=0.345$, $\beta=0.938603$ and $p_{1}=0.24$, we find that there exist a classical state $\sigma_{cl}$ for which the inequalities $\left|\left|\frac{(\sigma_0)_{A'B'}+(\sigma_1)_{A'B'}}{2}\right|\right|_2\geq \left|\left|\frac{(\sigma_0)_{A'B'}+(\sigma_1)_{A'B'}}{2}-\sigma_{cl}\right|\right|_2$ and $\left|\left|\frac{(\sigma_2)_{A'B'}+(\sigma_3)_{A'B'}}{2}\right|\right|_2\geq \left|\left|\frac{(\sigma_2)_{A'B'}+(\sigma_3)_{A'B'}}{2}-\sigma_{cl}\right|\right|_2$ are satisfied. Therefore, we get
\begin{align}
	\begin{split}	D_G^{(2,2)}\left(\frac{(\sigma_0)_{A'B'}+(\sigma_1)_{A'B'}}{2}\right)&=\frac{1-q}{16}\\
		D_G^{(2,2)}\left(\frac{(\sigma_2)_{A'B'}+(\sigma_3)_{A'B'}}{2}\right)&=\frac{1}{16}r^2
	\end{split}
\end{align}
Using the above values of $D_G^{(2,2)}\left(\frac{(\sigma_0)_{A'B'}+(\sigma_1)_{A'B'}}{2}\right)$ and $D_G^{(2,2)}\left(\frac{(\sigma_2)_{A'B'}+(\sigma_3)_{A'B'}}{2}\right)$, the lower bound of the distillable key rate $K_D$ obtained in (\ref{kd_formula_discord}) for the state $\rho^{(1)}_{ABA'B'}$ can be calculated as 
\begin{align}
	\begin{split}
		K_D&\geq 1+\frac{1}{2}\sqrt{1-q}\log_2 \left(\frac{1}{4}\sqrt{1-q}\right)+\frac{r}{2}\log_2\left( \frac{r}{4}\right)
	\end{split}
\end{align}
\begin{figure}[ht]
	\centering
	\includegraphics[width=0.9\linewidth]{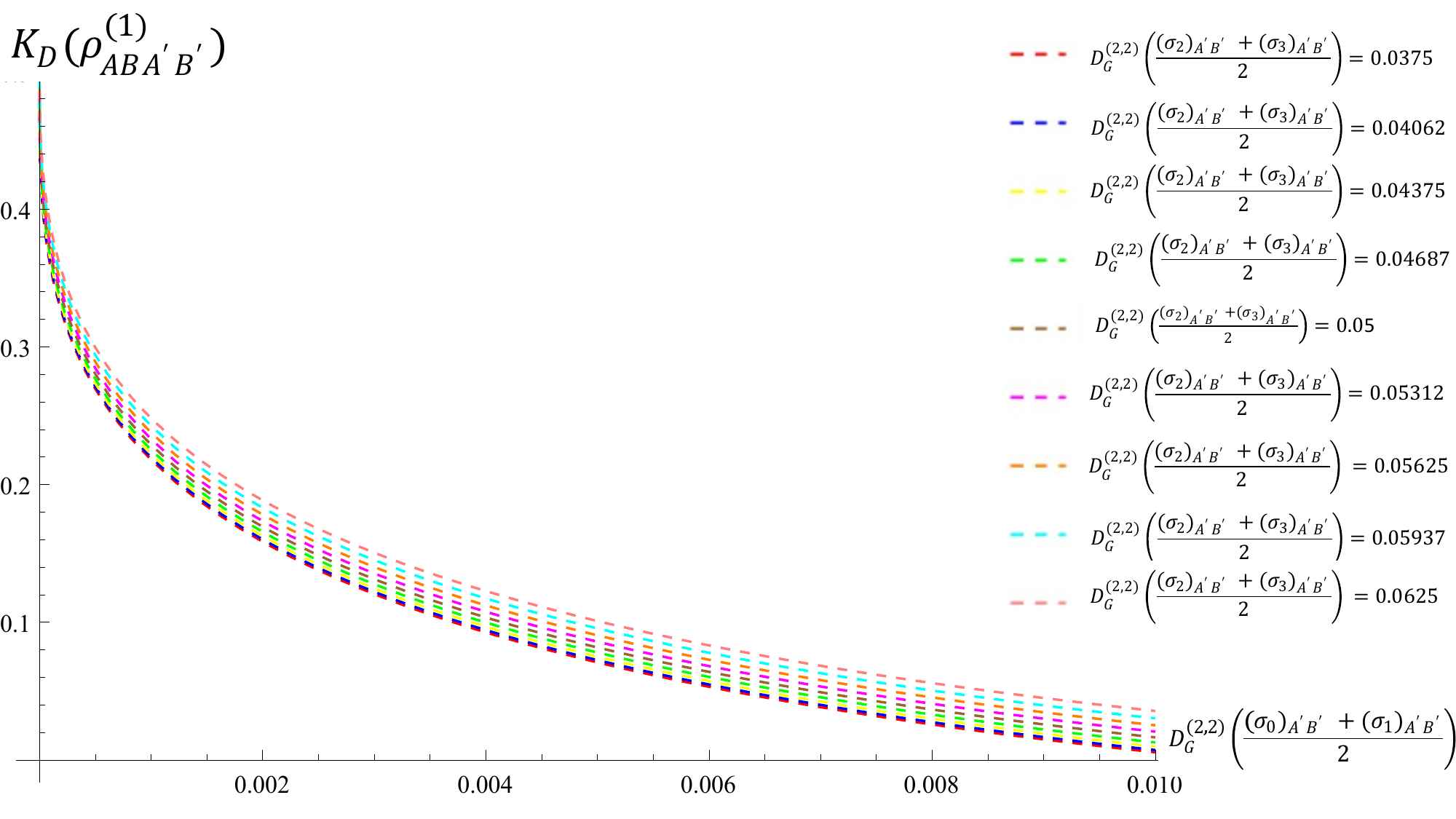}
	\caption{Distillable key rate $K_D$ is plotted against the geometric quantum discord $D_G^{(2,2)}\left(\frac{(\sigma_0)_{A'B'}+(\sigma_1)_{A'B'}}{2}\right)$. The Y-axis represents the distillable key rate $K_D(\rho_{ABA'B'}^{(1)})$ and X-axis represents the range of $D_G^{(2,2)}\left(\frac{(\sigma_0)_{A'B'}+(\sigma_1)_{A'B'}}{2}\right)$. The graph depicts different values of $K_D$ corresponding to different values of $D_G^{(2,2)}\left(\frac{(\sigma_2)_{A'B'}+(\sigma_3)_{A'B'}}{2}\right)$.}
	\label{fig_kd2t2}
\end{figure}
The following insights can be drawn from the graph obtained in Figure \ref{fig_kd2t2}:
\begin{enumerate}
\item[(i)] For some fixed value of $D_G^{(2,2)}\left(\frac{(\sigma_2)_{A'B'}+(\sigma_3)_{A'B'}}{2}\right)$, which can be taken from the interval $(0.0375,0.0625]$, we find that, as the value of $D_G^{(2,2)}\left(\frac{(\sigma_0)_{A'B'}+(\sigma_1)_{A'B'}}{2}\right)\in (0,0.01]$ increases, the lower bound of $K_D(\varrho_{ABA'B'}^{(1)})$ decreases. 
\item[(ii)] For some fixed value of $D_G^{(2,2)}\left(\frac{(\sigma_0)_{A'B'}+(\sigma_1)_{A'B'}}{2}\right)$, which lies in the interval $(0,0.01]$, we observe that the  lower bound of distillable key rate increases as $D_G^{(2,2)}\left(\frac{(\sigma_2)_{A'B'}+(\sigma_3)_{A'B'}}{2}\right)\in (0.0375,0.0625]$ increases.
\end{enumerate}
Therefore, the value of $K_D$ is positive for the example \ref{ex5.16}.
\end{example}
%It can be observed from fig.(\ref{fig_kd2t2}) that for a given value of $r$ and $q\in(0,1)$, the lower bound of $K_D$ is lying in the interval $(0,1]$. Therefore, the value of $K_D$ is positive for this example.\\

\begin{example}
	Let us choose the state $\varrho_{ABA'B'}^{(2)}\in B(\mathbb{C}^2\otimes \mathbb{C}^2\otimes \mathbb{C}^2 \otimes \mathbb{C}^2)$, which can be given by
	\begin{align}
		\begin{split}
		\varrho_{ABA'B'}^{(2)}=&\ket{\phi^+}_{AB}\bra{\phi^+}\otimes (\sigma_0)_{A'B'} +\ket{\phi^-}_{AB}\bra{\phi^-}\otimes (\sigma_1)_{A'B'} +\\
		&\ket{\psi^+}_{AB}\bra{\psi^+}\otimes (\sigma_2)_{A'B'} +\ket{\psi^-}_{AB}\bra{\psi^-}\otimes (\sigma_3)_{A'B'}
	\end{split}
		\label{rhokd2t2sep}
	\end{align}
	where $\ket{\phi^\pm}_{AB}$ and $\ket{\psi^\pm}_{AB}$ are the two-qubit Bell states. In this case, let us take
	\begin{align}
		\begin{split}
			(\sigma_0)_{A'B'}=\begin{pmatrix}
				0.5 & 0.25 & 0.25 & 0 \\
				0.25	& 0.25 & 0& 0 \\
				0.25& 0 & 0.25 & 0  \\
				0	& 0 & 0 & 0
			\end{pmatrix};~&	(\sigma_1)_{A'B'}=\begin{pmatrix}
				0 & 0&0&0\\
				0&0 &0&0\\
				0&0&0&0\\
				0&0&0&1
			\end{pmatrix};\\
			(\sigma_2)_{A'B'}= \begin{pmatrix}
				\frac{m}{2}&0&\frac{\sqrt{1-m}}{2}&0\\
				0&\frac{1-m}{2}&0&0\\
				\frac{\sqrt{1-m}}{2}&0&\frac{1}{2}&0\\
				0&0&0&0
			\end{pmatrix}
			;~&		(\sigma_3)_{A'B'}=\begin{pmatrix}
				0 & 0&0&0\\
				0&0 &0&0\\
				0&0&0&0\\
				0&0&0&1
			\end{pmatrix}
		\end{split}
	\end{align}
	where $m\in[0,0.5]$. It can be observed here that the operators $(\sigma_0)_{A'B'}$ and $(\sigma_2)_{A'B'}$ are PPT entangled states with $D_G^{(2,2)}((\sigma_0)_{A'B'})=0.625$ and $D_G^{(2,2)}((\sigma_2)_{A'B'})=\frac{1}{8}(-1+m)(-3+m+\sqrt{5+(-2+m)m})$, whereas the operators $(\sigma_1)_{A'B'}$ and $(\sigma_3)_{A'B'}$ are separable states with zero discord. These operators satisfies the condition $\left|\left|(\sigma_0)_{A'B'}+(\sigma_1)_{A'B'}\right|\right|_1=\left|\left|(\sigma_0)_{A'B'}-(\sigma_1)_{A'B'}\right|\right|_1$ and $\left|\left|(\sigma_2)_{A'B'}+(\sigma_3)_{A'B'}\right|\right|_1=\left|\left|(\sigma_2)_{A'B'}-(\sigma_3)_{A'B'}\right|\right|_1$.\\
	Let us recall the classical state $\sigma_{cl}$ as given in (\ref{sigma_cl_ex1}). We find that, for $r_{1x}=r_{1y}=r_{2x}=r_{2y}=\sqrt{0.1}$ and $r_{1z}=r_{2z}=0$; $\alpha=0.345$, $\beta=0.938603$ and $p_{1}=0.24$, there exist a classical state $\sigma_{cl}$ for which the inequalities $\left|\left|\frac{(\sigma_0)_{A'B'}+(\sigma_1)_{A'B'}}{2}\right|\right|_2\geq \left|\left|\frac{(\sigma_0)_{A'B'}+(\sigma_1)_{A'B'}}{2}-\sigma_{cl}\right|\right|_2$ and $\left|\left|\frac{(\sigma_2)_{A'B'}+(\sigma_3)_{A'B'}}{2}\right|\right|_2\geq \left|\left|\frac{(\sigma_2)_{A'B'}+(\sigma_3)_{A'B'}}{2}-\sigma_{cl}\right|\right|_2$ holds. Thus, we have
	\begin{align}
		\begin{split}
			D_G^{(2,2)}\bigg(\frac{(\sigma_0)_{A'B'}+(\sigma_1)_{A'B'}}{2}\bigg)&=0.0275614\\
			D_G^{(2,2)}\bigg(\frac{(\sigma_2)_{A'B'}+(\sigma_3)_{A'B'}}{2}\bigg)&=\frac{1}{32}(3+(-2+m)m+\sqrt{5+m(-4+2m+m^3)})
		\end{split}
	\end{align}
	Therefore, the distillable secret key rate $K_D$ can be illustrated as given in Figure \ref{fig_kd2t2sep}.
	\begin{figure}[ht]
		\centering
		\includegraphics[width=0.9\linewidth]{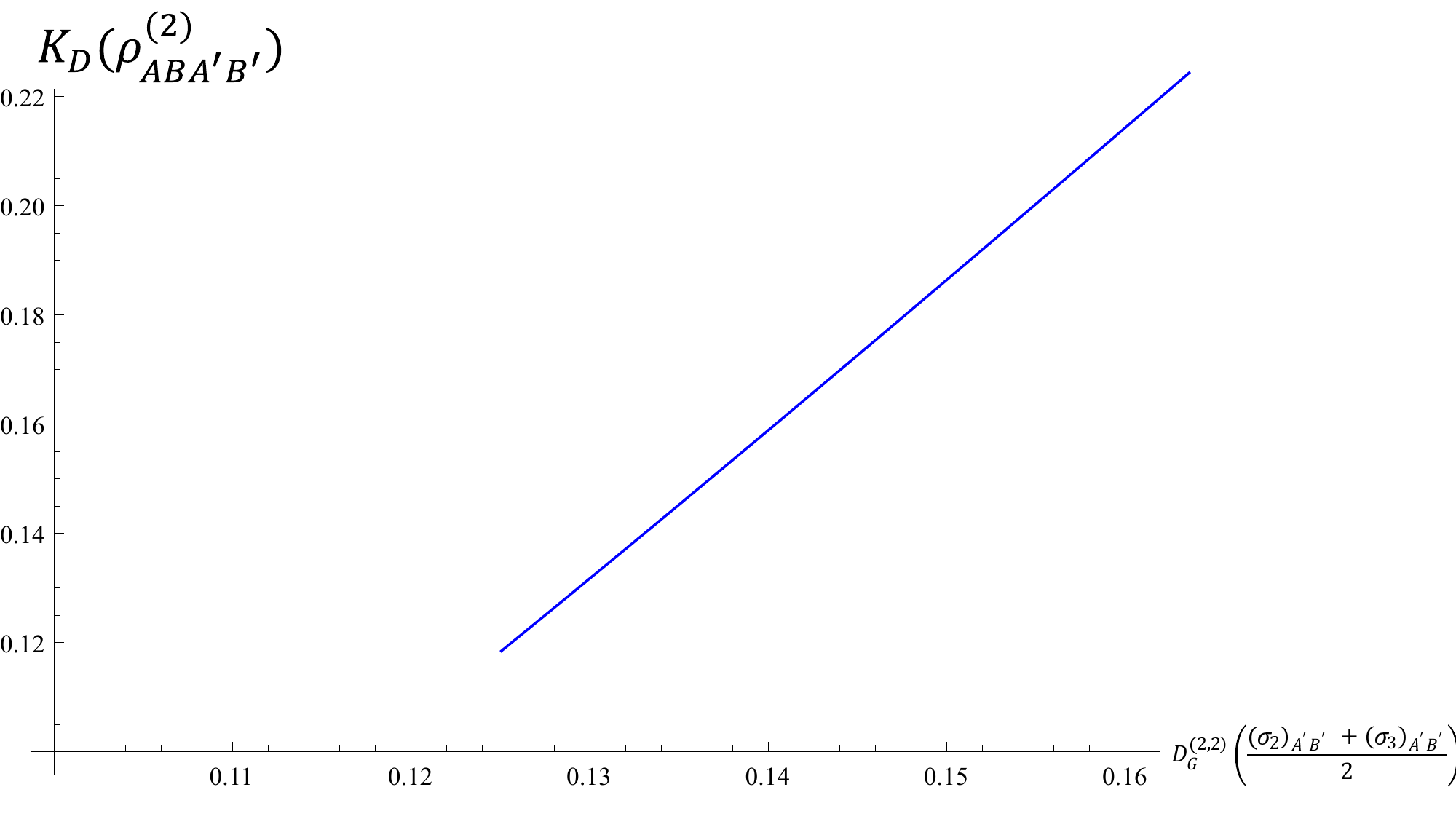}
		\caption{Distillable key rate $K_D$ is plotted against the geometric quantum discord $D_G^{(2,2)}\left(\frac{(\sigma_2)_{A'B'}+(\sigma_3)_{A'B'}}{2}\right)$, where $D_G^{(2,2)}\left(\frac{(\sigma_2)_{A'B'}+(\sigma_3)_{A'B'}}{2}\right)\in[0.125,0.163627]$. The X-axis represents $D_G^{(2,2)}\left(\frac{(\sigma_2)_{A'B'}+(\sigma_3)_{A'B'}}{2}\right)$ and Y-axis represents the corresponding distillable key rate $K_D(\varrho_{ABA'B'}^{(2)})$.}
		\label{fig_kd2t2sep}
	\end{figure}
	From Figure \ref{fig_kd2t2sep} it can be observed that for an increasing value of $D_G^{(2,2)}\left(\frac{(\sigma_2)_{A'B'}+(\sigma_3)_{A'B'}}{2}\right)$, the lower bound of the distillable key rate $K_D(\varrho_{ABA'B'}^{(2)})$ increases and is always positive for the given state $\varrho_{ABA'B'}^{(2)}$. It is important to note that even though the density operators $(\sigma_i)_{A'B'}$'s are taken such that they are either PPTES or separable states, the distillable key can still be generated successfully.
\end{example}
\begin{example}
	Let us consider the state $\varrho_{ABA'B'}^{(3)}\in B(\mathbb{C}^2\otimes \mathbb{C}^2\otimes \mathbb{C}^3 \otimes \mathbb{C}^3)$ defined as
	\begin{align}
		\begin{split}
			\varrho_{ABA'B'}^{(3)}=&\ket{\phi^+}_{AB}\bra{\phi^+}\otimes (\sigma_0)_{A'B'} +\ket{\phi^-}_{AB}\bra{\phi^-}\otimes (\sigma_1)_{A'B'} +\\
			&\ket{\psi^+}_{AB}\bra{\psi^+}\otimes (\sigma_2)_{A'B'} +\ket{\psi^-}_{AB}\bra{\psi^-}\otimes (\sigma_3)_{A'B'}
		\end{split}
		\label{rhokd3t3}
	\end{align}
	where $\ket{\phi^\pm}_{AB}$ and $\ket{\psi^\pm}_{AB}$ are the two-qubit Bell states, and 
	\begin{align}
		\begin{split}
			(\sigma_0)_{A'B'}=&\ket{\Psi}_{A'B'}\bra{\Psi};\\
			(\sigma_1)_{A'B'}=&\frac{1}{8}(I_9-\ket{\Psi}_{A'B'}\bra{\Psi});\\
			(\sigma_2)_{A'B'}=&\frac{1}{2}(\ket{01}_{A'B'}\bra{01}+\ket{11}_{A'B'}\bra{01}+\ket{01}_{A'B'}\bra{11}+\ket{11}_{A'B'}\bra{11});\\
			(\sigma_3)_{A'B'}=&\frac{1}{5}\ket{\eta}_{A'B'}\bra{\eta}
		\end{split}
	\end{align}
	are the $3\otimes 3$ density matrices, where $\ket{\Psi}_{A'B'}=\frac{1}{\sqrt{3}}(\ket{00}_{A'B'}+\ket{11}_{A'B'}+\ket{22}_{A'B'})$ and $\ket{\eta}_{A'B'}=\ket{00}_{A'B'}+\ket{02}_{A'B'}+\ket{10}_{A'B'}+\ket{12}_{A'B'}+\ket{22}_{A'B'}$. We find that the state $(\sigma_0)_{A'B'}$ and $(\sigma_3)_{A'B'}$ are NPT entangled states with $D_G^{(2,2)}((\sigma_0)_{A'B'})=0.131687$ and $D_G^{(2,2)}((\sigma_3)_{A'B'})=0.0301545$ respectively, the PPT entangled state $(\sigma_1)_{A'B'}$ has $D_G^{(2,2)}((\sigma_1)_{A'B'})=0.00205761$, and the separable state $(\sigma_2)_{A'B'}$ has zero discord. The states $(\sigma_0)_{A'B'}$, $(\sigma_1)_{A'B'}$, $(\sigma_2)_{A'B'}$ and $(\sigma_3)_{A'B'}$ are chosen in such a way that $O_{4}$ is satisfied.\\
	The geometric discord of the state $\varrho_{ABA'B'}^{(3)}$ is given by $  D_G(\varrho_{ABA'B'}^{(3)})=0.000931385$.\\
	Now, let us consider the zero discord state $\sigma_{cl}$ is of the form
	\begin{align}
		\sigma_{cl}=p_1 \ket{\psi_1}\bra{\psi_1} \otimes \rho_1 +p_2 \ket{\psi_2}\bra{\psi_2} \otimes \rho_2 +p_3\ket{\psi_3}\bra{\psi_3} \otimes \rho_3, ~0\leq p_i\leq 1,i=1,2,3
	\end{align}
	where $\sum_{i=1}^{3}p_i=1$ and $\ket{\psi_k}, ~k=1,2,3$ denote the orthogonal vectors given in the form
	\begin{align}
		\begin{split}
			\ket{\psi_1}&=\alpha \ket{0}+\beta \ket{1}+\gamma \ket{2}, ~~\alpha^2+\beta^2+\gamma^2=1\\
			\ket{\psi_2}&=\frac{-\beta \ket{0}+\alpha \ket{1}}{\sqrt{\alpha^2+\beta^2}}\\
			\ket{\psi_3}&=\frac{-\alpha \gamma \ket{0}-\beta \gamma \ket{1}+(\alpha^2+\beta^2)\ket{2}}{\sqrt{\alpha^2+\beta^2}}
		\end{split}
	\end{align}
Let us consider the single qutrit state described by the density operator $\rho_k=\frac{1}{3}I_3+\sum_{i}b_{ki}\Lambda^{(i)}$ for $k=1,2,3$ and $i=1,2,\dots, 8$, where $\Lambda^{(i)}$ denotes the Gell-Mann matrices of order 3 defined in (\ref{gellmann_basis}), and $I_3$ denote the identity matrix of order 3.\\
	We find that, for $b_{11}=b_{21}=b_{31}=b_{12}=b_{22}=b_{32}=b_{18}=\sqrt{0.1}$, $b_{14}=b_{24}=b_{34}=\sqrt{0.2}$, $b_{16}=b_{36}=\sqrt{0.5}$, $b_{28}=\sqrt{0.3}$, $p_1=0.084$, $p_2=0.866$, $p_3=0.05$, $\alpha=0.031$, $\beta=0.656$ and $\gamma=\sqrt{1-\alpha^2-\beta^2}$,  there exists a classical state $\sigma_{cl}$ such that\\ $\left|\left|\frac{(\sigma_0)_{A'B'}+(\sigma_1)_{A'B'}}{2}\right|\right|_2\geq \left|\left|\frac{(\sigma_0)_{A'B'}+(\sigma_1)_{A'B'}}{2}-\sigma_{cl}\right|\right|_2$ and $\left|\left|\frac{(\sigma_2)_{A'B'}+(\sigma_3)_{A'B'}}{2}\right|\right|_2\geq \left|\left|\frac{(\sigma_2)_{A'B'}+(\sigma_3)_{A'B'}}{2}-\sigma_{cl}\right|\right|_2$ holds. 
	Therefore, we have
	\begin{align}
		\begin{split}
			D_G^{(3,3)}\left(\frac{(\sigma_0)_{A'B'}+(\sigma_1)_{A'B'}}{2}\right)=&0.0252058\\
			D_G^{(3,3)}\left(\frac{(\sigma_2)_{A'B'}+(\sigma_3)_{A'B'}}{2}\right)=&0.0848299\\
		\end{split}
		\label{da3_example2}
	\end{align}
	Using (\ref{da3_example2}), we can calculate the value of the lower bound of the distillable key rate $K_D$ for the state $\varrho_{ABA'B'}^{(3)}$, given by
	\begin{align}
		\begin{split}
			K_D\geq& 1+2\sqrt{0.0252058}\log_2 (2\sqrt{0.0252058})\\
			&+2\sqrt{0.0848299}\log_2 (2\sqrt{0.0848299})\\
			=&0.0203274
		\end{split}
	\end{align}
	We observe that $K_D>0$, which implies that distillation of the secret key is possible in the case when Alice and Bob share the qubit-qubit-qutrit-qutrit system described by the density operator $\varrho_{ABA'B'}^{(3)}$ given by (\ref{rhokd3t3}).
\end{example}

\begin{example} 
	In this example, we consider a state $\varrho_{ABA'B'}^{(4)}\in B(\mathbb{C}^2\otimes \mathbb{C}^2 \otimes \mathbb{C}^2 \otimes \mathbb{C}^2)$ with geometric discord $D_G(\varrho_{ABA'B'}^{(4)})=0.000747035$. Here, $(\sigma_{i})_{A'B'},i=0,1,2,3$ can be expressed as
	\begin{align}
		\begin{split}
			(\sigma_0)_{A'B'}=\begin{pmatrix}
				0.5 & 0 & 0 & 0.25 \\
				0 & 0 & 0 & 0 \\
				0 & 0 & 0 & 0 \\
				0.25 & 0 & 0 & 0.5
			\end{pmatrix};~ & (\sigma_1)_{A'B'}=\begin{pmatrix}
				0 & 0 & 0 & 0 \\
				0 & 0.5 & 0.5 & 0\\
				0 & 0.5 & 0.5 & 0 \\
				0 & 0 & 0 & 0
			\end{pmatrix};\\
			(\sigma_2)_{A'B'}=\begin{pmatrix}
				0.5 & 0 & 0.5 & 0 \\
				0 & 0 & 0 & 0 \\
				0.5 & 0 & 0.5 & 0 \\
				0 & 0 & 0 & 0
			\end{pmatrix};~& (\sigma_3)_{A'B'}=\begin{pmatrix}
				0 & 0 & 0 & 0 \\
				0 & 0.25 & 0 & 0.1 \\
				0 & 0 & 0 & 0 \\
				0 & 0.1 & 0 & 0.75
			\end{pmatrix}
		\end{split}  
	\end{align}
	where the states $(\sigma_0)_{A'B'}$ and $(\sigma_1)_{A'B'}$ are NPT entangled states with $D_G^{(2,2)}((\sigma_0)_{A'B'})=0.125$ and $D_G^{(2,2)}((\sigma_1)_{A'B'})=0.5$ respectively, the state $(\sigma_2)_{A'B'}$ is a separable state with zero discord, and the state $(\sigma_3)_{A'B'}$ is a PPT entangled state with $D_G^{(2,2)}((\sigma_3)_{A'B'})=2.77556\times 10^{-17}$. We find that $D_G^{(2,2)}\left(\frac{(\sigma_0)_{A'B'}+(\sigma_1)_{A'B'}}{2}\right)=0.015625$ and $D_G^{(2,2)}\left(\frac{(\sigma_2)_{A'B'}+(\sigma_3)_{A'B'}}{2}\right)=0.041971$. Upon substituting these values in (\ref{kd_formula_discord}), we find that
	\begin{align}
		\begin{split}
			K_D\geq&1+(2\sqrt{0.015625}) \log_2 (2\sqrt{0.015625})\\
			&+(2\sqrt{0.041971}) \log_2 (2\sqrt{0.041971})\\
			=&-0.0274266
		\end{split}
	\end{align}
	Therefore, this example shows that if $D_G^{(2,2)}(\frac{(\sigma_0)_{A'B'}+(\sigma_1)_{A'B'}}{2})=0.015625\notin [0,0.156256)\cup (0.0625,1]$, then $K_D$ may be negative.
\end{example}

	\section{Comparison with the existing works}
\noindent There are many works, for the development of discord based QKD schemes, available in the literature \cite{dakic_2010, wang_2024,luo_2008,wu_2015,kim_2009,sterltsov_2013,debarba_2012}. We, therefore, compare	our QKD protocol with the others, which are as given below
\begin{table}[ht]
	\begin{tabular}{|p{0.5\linewidth}|p{0.5\linewidth}|}
		\hline
		\multicolumn{1}{|c|}{Existing Works} & \multicolumn{1}{c|}{Our Work} \\ \hline
		1. Dakic et al \cite{dakic_2010} introduced the idea of geometric discord with a closed form expression for $2\otimes 2$ systems. They did not provide any links with QKD and secure key rates. & 1. In our work, we introduce the concept of geometric discord in arbitrary dimensional bipartite systems along with its applications in QKD. \\ \hline			
		2. Recently, in 2024, Wang et. al \cite{wang_2024} proved that even in the absence of entanglement, discord guarantees some level of secrecy against eavesdropping in qubit based protocols. They provided a conceptual link between quantum discord and the secret key using quantum discord. & 2. 
		Calculation of quantum discord in higher dimensional systems might be complex \cite{luo_2008}. Therefore, in our work, we adopt the idea of using geometric quantum discord. We show how GQD contributes to private communication and key extraction in the presence of Eve. We have established an explicit relation between GQD and the distillable key rate $K_D$. \\ \hline
		3. Wu and Zhou, in 2013 studied geometric discord as a resource for improving QKD rates via twirling operations, focusing on two-qubit systems \cite{wu_2015}. 
		& 3. We provide a general idea on how geometric discord contributes to distillable key rates even in the presence of Eve, without relying on specific twirling operations. \\ \hline
		4. Kim and Sanders \cite{kim_2009} and Streltsov et al \cite{sterltsov_2013} showed that entanglement is not an compulsory requirement for secret key generation. Their works did not consider other correlations measured by discord and its contribution to the generation of secret key. & 4. Our work highlights the usefulness of geometric discord in successful generation of the secret key between two communicating parties, which goes beyond the limited scope of entanglement in previous works. \\
		\hline
		5. Most works focuses upon providing entanglement based bounds or numerical simulations for the same \cite{debarba_2012}.	& 5. We derive a lower bound for the distillable secret key rate $K_D$ in terms of geometric quantum discord providing an analytical tool for evaluation of the security of QKD protocols for arbitrary dimensional bipartite systems.\\
		\hline
	\end{tabular}
\end{table}	

\section{Conclusion}
\noindent To summarize, we have derived the analytical expression of geometric discord for a two-qutrit ($3\otimes 3$) system, and then generalized the analytical expression of geometric discord applicable to $d_1\otimes d_2$ dimensional system. Using the derived analytical formula for GQD, we analyzed a few examples of $3\otimes 3$ and $4\otimes 4$ dimensional systems and observed that GQD captures the presence of quantum correlations. For the states with no correlations, the GQD is zero. In case of separable states, the non-zero discord indicates the presence of quantum correlations.\\
Since geometric discord quantifies quantum correlations, we tried to see whether there exist any relationship between GQD and the amount of entanglement contained in a state measured by negativity. We found that there is a definite relationship between negativity and GQD for a given state but that relationship may not hold for all quantum states. With the help of a few examples, we found that GQD may be greater than or less than the negativity for a quantum state under consideration. Further, we use the concept of geometric discord in studying the QKD protocols. In particular, we derived the lower bound for the distillable key rate $K_D$ in terms of GQD of the $d^2$ dimensional density matrices $\sigma_i$, $(i=0,1,2,3)$, when two communicating parties make use of private state $\sigma_{AB}$ for generating a secret key in the presence of an eavesdropper. We find that when $\sqrt{D_G^{(d,d)}\left(\frac{\sigma_0+\sigma_1}{2}\right)}\in [0.125,0.25]$, then $K_D<0$ and therefore the successful generation of the secret key is not guaranteed. The choice of $\sigma_0$ and $\sigma_1$ depends upon the communicating parties, and they may select them in such a way that $K_D>0$. We then discuss a few examples for both the cases when (i) $K_D>0$, i.e., the secret key is distributed between the communicating parties and (ii) $K_D<0$, i.e., the two parties fail to successfully generate a secret key. We observe that even if $\sigma_i$'s are taken as PPTES or separable states, the distillable key can still be generated. \\
The idea of using geometric discord in a QKD protocol can offer a more effective approach because of the following reasons. First, 
our results reveal that generation of a secure key is possible even in the absence of entanglement in $\sigma_i$, $(i=0,1,2,3)$ suggesting that the correlations beyond entanglement plays a crucial role in successful generation of the secret key. This result highlights GQD as a valuable resource for QKD and expands the possibilities for secure quantum communications. Second, the derived lower bound of $K_D$ ensures the successful generation of secret key between two communicating parties using private states in certain intervals of $D_G^{(d,d)}\left(\frac{\sigma_0+\sigma_1}{2}\right)$, which we found were missing in earlier work \cite{chi_2007}. \\
%In future work, we would like to study the performance of GQD based QKD protocols under more realistic noisy quantum channels such as amplitude damping, phase damping and depolarizing channels. In addition to this, it would also be interesting to extend the presented work to multi-party scenario.
\begin{center}
	****************
\end{center}

		\chapter{Conclusion and Future scope}\label{ch6}
\vspace{-1.5cm}
\noindent\hrulefill 
\section{Conclusion}
\noindent In this thesis, we have explored various domains of quantum information theory, with a particular focus on quantum cryptography. We begin by analyzing various eavesdropping strategies and proposed a modified version of the six-states cryptographic protocol in which the eavesdropper may use entangled ancilla states for eavesdropping. Additionally, we have derived a lower bound on the key rate for a BB84-like QKD protocol under cloning-based attacks. We further introduced a controlled QSDC scheme involving a sender, a receiver and a controller, where the receiver makes use of a QCM for extracting the information transmitted by the sender, with the help of the controller. Moreover, we have derived a lower bound on the distillable key rate in terms of geometric quantum discord when the communicating parties use private states for key generation. \\
Chapter 1 provides an overview of some basic definitions and concepts of linear algebra and quantum mechanics that are required for our study. We have provided a brief introduction to cryptography where we discuss about the classical cryptography and its limitations along with the associated challenges in secure key distribution. Following the limitations in classical cryptography, the need of quantum cryptography is addressed. We have discussed the fundamental principles for the security of quantum cryptography and then we have discussed a few basic prepare-and-measure QKD protocols and entanglement-based QKD protocols for secret key distribution between two communicating parties.\\
In chapter 2, we have discussed a modified version of the six-state QKD protocol, which was originally proposed by Bruss \cite{bruss_1998}. In Bruss's protocol, the eavesdropper intercepts the qubit that is being transferred from the sender Alice, to the receiver Bob with the motivation to extract the secret information about the key. We observed that the eavesdropper attacked the protocol using an unitary transformation which uses ancilla states, not all entangled. This motivated us towards finding a solution to the question: if all the ancilla states are entangled, then what effect will it have on the mutual information between Alice and Bob, and Alice and Eve, and thus, on the distribution of the secret key. Therefore, we proposed the modification in the six-states protocol in the sense that the eavesdropper makes use of entangled ancilla states as part of her attacking strategy. In this work, we demonstrated that the presence of entangled ancilla states significantly affects the mutual information between the communicating and eavesdropping parties. We used concurrence for the quantification of entanglement present in Eve's ancilla states and found that the security of the six-states QKD protocol not only depends on the disturbance which may be introduced by the presence of the eavesdropper, but also on the amount of entanglement present in the ancilla states. Therefore, it becomes important to consider the entanglement based unitary transformation while designing and analyzing quantum cryptographic protocols. The benefit of studying the six states QKD protocol instead of four states is that as the inputs increases, it becomes difficult for the Eavesdropper to extract information from the intercepted state. Thus, by using the mutual information between the sender and the eavesdropper, the six-states protocol is found to be safer against the eavesdropper, than the BB84 scheme.\\
In chapter 3, we focused on the security of a BB84-like QKD protocol by reformulating the lower bound of the secret key rate proposed by Woodhead \cite{woodhead_2013}. We identified that this lower bound, though useful, may lead to the conclusion that the protocol is aborted whenever the bound becomes negative, indicating the presence of an eavesdropper or environment noise in the key distribution scheme. This motivated us towards the modification of Woodhead's lower bound depended upon the overlap between the Eve's states obtained after she applies a quantum cloning transformation on the intercepted state, and the errors introduced in the system. The modified lower bound is such that the success of the protocol is always assured. %Next, we have found the maximum possible upper bound on the introduced errors for Eve's cloning transformation in such a way that the communicating parties are still able to distill a secret key. 
To do this, we have explored two state dependent QCMs that maybe used by the eavesdropper to extract information from the intercepted state, namely the Wootters-Zurek QCM and a modified version of the Buzek-Hillery QCM. Further, we have related the efficiency of the QCM, that maybe used by the eavesdropper, with the secret key rate required for a successful QKD protocol, by adjusting the cloning machine parameters such that the protocol guarantees a positive key rate. \\
In chapter 4, we have proposed a controlled QSDC scheme based on the three-qubit W class of states shared among the communicating parties and symmetric QCM. The protocol is a setup between three parties, a sender, a receiver and a controller. The sender wishes to transmit a secret message to the receiver through the quantum channel. The protocol is designed in such a way that the secret can be extracted by the receiver only when the controller agrees to cooperate with him. The sender shares some amount of partial information about the secret with the controller. The motivation behind the proposed scheme is that it does not require the establishment of a prior key. It was shown that the secret is unveiled by the receiver using a QCM, which enhances the security of the protocol. The quality of the proposed QCM was analyzed by studying the Hilbert-Schmidt distance. It was found that the proposed QCM may not be efficient for cloning but it plays a vital role in the introduced controlled QSDC scheme. Through this analysis, we observed that the probability of success of the proposed protocol depends upon the parameters of the QCM. Moreover, we have studied the concurrence fill for measuring the entanglement of the three-qubit shared W class of state. We have also established the connection between the probability of success of the proposed QSDC protocol and the calculated concurrence fill. \\
In chapter 5, we extended the study of quantum correlations that may exist beyond entanglement by deriving a closed form analytical expression for GQD of two-qutrit systems. This result was further generalized for arbitrary dimensional bipartite systems. Using the derived analytical expression for GQD, we quantified the amount of quantum correlations that maybe present in higher-dimensional systems including separable states, NPTES, and PPTES. Next, we derived a relationship between a measure of entanglement, known as negativity and the geometric discord. We found that GQD maybe greater than or less than the negativity for a given quantum state. Further, applying this measure of quantum correlations to QKD, we derived a lower bound for a distillable secret key rate in terms of GQD in case when the communicating parties make use of private states for the generation of the secret key. This result implied that not only entangled states, but separable states possessing nonzero discord and PPT entangled states can also contribute to secure key generation. This indicates that entanglement is not the only resource for quantum communication, other correlations, such as the geometric discord can also play a vital role in key distribution protocols, highlighting that GQD serves as a valuable resource in QKD.\\
In conclusion, the results presented in this thesis provides a strong foundation for both theoretical and experimental quantum cryptography. The field of quantum cryptography is definitely worth following over the next decade since everything points toward significant advances.

\section{Future Scope}
\noindent A lot of works are available in the literature on quantum key distribution schemes, controlled quantum secure direct communication protocols, and admissible lower bounds of the key rate. But we still feel that there are many gaps that can be filled in the near future. We are mentioning below a few of these, which are related to this thesis:\\
\textbf{(1) Design and analyze the controlled QSDC protocol for biseparable three-qubit states and compare it with respect to the efficiency of the protocol}\\
As it is known that both GHZ and W class of states represent a class of genuine entangled states and thus can be used efficiently for communication purposes \cite{chen_2008,gianni_2021,liu_2023a,dong_2009,agarwal_2006, ghosh_2002,greenberger_1989}. Further, it is found that a biseparable state can also be used as a resource state in a controlled quantum teleportation protocol \cite{barasinski_2019}. But, as far as our knowledge, biseparable states are not explored in QSDC protocol. This may help in determining whether less correlated states such as biseparable states can also be employed in a controlled QSDC protocol. If it is possible, then we would like to investigate that how biseparable states affect the efficiency of the introduced controlled QSDC protocol as compared to the proposed protocol employing a three-qubit W class of state.\\
\textbf{(2) Multi-party extension of controlled QSDC protocol}\\
The controlled QSDC protocol, discussed in this thesis, mainly revolves around one sender, one controller and one receiver who share a three-qubit W class of state. It would be interesting to extend the controlled QSDC protocol to one sender, one controller and multiple receivers, or one sender, multiple controllers and one receiver, where it is necessary for all the involved parties to agree to co-operate with each other in order to extract the secret message that was intended by the sender. In such cases, the communicating parties may share multi-qubit entangled states for completion of the controlled QSDC protocol.\\
\textbf{(3) Derivation of GQD for multi-qubit system}\\
It would be interesting to derive the analytical expression of GQD for a multi-qubit system. This may help in analyzing the non-classical correlations existing in multi-qubit systems. Further, it could be helpful in studying the performance and security of multi-party quantum communication protocols. \\
\textbf{(4) Use of multi-qubit separable states with non-zero discord in a QKD protocol}\\
One can ask the question that can a four or more qubit separable state having non-zero GQD be used for the generation of a secret key between communicating parties? To answer this, we could use the derived analytical formula of GQD for studying QKD, when a four-qubit or multi-qubit separable state with non-zero GQD is shared between the sender and the receiver. This may prove/disprove the fact that key generation does not entirely rely on quantum entanglement but also on non-classical correlations present in the state.\\
\textbf{(5) Study the role of asymmetric QCM in cloning based attacks on QKD protocols}\\
(a) We have studied the efficiency of the symmetric QCMs such as the Wootters-Zurek QCM and the Buzek-Hillery QCM in cloning an arbitrary input state for cloning based eavesdropping strategies. An asymmetric QCM produces two different copies at the output. Therefore, it may be difficult for the eavesdropper to decide which output state she should keep and which one she should transfer to the receiver. Thus, it  would be interesting to study the effect on efficiency of cloning when the QCM is asymmetric in nature, such as the Pauli QCM, Heisenberg QCM and the optimal universal asymmetric Heisenberg cloning machine. \\
(b) In the proposed controlled QSDC protocol, the receiver applied a symmetric QCM to extract the secret sent by the sender. Therefore, we would like to find whether there exists an asymmetric QCM that the receiver may use for retrieving the secret message intended for him.

\section{Societal Impact and its linkage with different sustainable development goals (SDGs)}
\noindent The results presented in this work contribute to the development of secure and resource-efficient quantum communication technologies. In particular, my research on controlled QSDC demonstrates that secure information transfer can be achieved without the need of distributing a secret key between the communicating parties, thereby reducing protocol complexity, communication rounds, and overall quantum resources when compared to conventional QKD protocols. Additionally, the quantum correlations beyond entanglement, such as geometric quantum discord, highlights the possibility of secure communication even when entanglement is weak or absent. Since entanglement generation and distribution are costly, so the protocols depending on more general quantum correlations offer a cost-efficient approach. Collectively, these contributions support the deployment of secure quantum communication systems that are not only information-theoretically secure but also economically and technologically suited.\\
\textbf{SDG 9: Industry, Innovation and Infrastructure:} The reduction of resources in QSDC protocols, along with the use of quantum geometric discord instead of strict entanglement requirements, lowers technological barriers for industrial utilization. These advances promote innovation in both quantum communication hardware and software, enabling industries to integrate quantum secure communication in existing models more efficiently. This also supports the commercialization of quantum communication technologies for their applications in day-to-day life. \\
\textbf{SDG 17: Partnerships for the Goals:} Resource-efficient quantum cryptographic protocols facilitate broader collaborations between academics, industry, and government institutions. The theoretical insights provided by this work can be incorporated into joint research initiatives aimed at developing standardized, cost-effective quantum communication technologies, and thus strengthening national and international partnerships in the quantum ecosystem.\\
\textbf{SDG 16: Peace, Justice, and Strong Institutions:} The ability to achieve secure communication is highly required at government and public sector institutions. QSDC protocols reduce the need for separate key management infrastructures. This enables the feasibility of deploying quantum-secure channels for sensitive institutional communications, contributing to stronger, more resilient public and defense systems.\\
%\textbf{SDG 8: Decent Work and Economic Growth:} \\
\textbf{SDG 3: Good Health and Well-Being:} In healthcare sector, secure data transmission is a necessity that must be achieved under low costs. The reduced resource requirements of controlled QSDC protocols make them suitable for protecting sensitive medical data, such as electronic health records and telemedical communications.

\begin{center}
	****************
\end{center}

		%\input{Chapter6/Rashi_ch7}
		%\input{Chapter6/Rashi_ch8}
		%\input{Summary/Rashi_scope}
		%\bibliographystyle{amsplain}
		%\bibliographystyle{plain}
		%\bibliographystyle{unsrt}
		%\bibliography{thesis}
		%\renewcommand{\bibname}{Bibliography}
		%\renewcommand{\baselinestretch}{}
		%{\singlespacing}

\begin{center}
	****************
\end{center}

		\newpage
		\addcontentsline{toc}{chapter}{List of Publications}
\chapter*{List of Publications}
\begin{enumerate}
	
\item  {\bf\Student} and Satyabrata Adhikari; \emph{Modified Six State Cryptographic Protocol with Entangled Ancilla States}, The European Physical Journal D, {\bf78}, 145 (2024). \textbf{Impact Factor (1.5)}
\item {\bf\Student} and Satyabrata Adhikari; \emph{Quantum cloning transformation unlocks the potential of W class of states in a controlled quantum secure direct communication protocol}, Physica Scripta, {\bf100}, 035113 (2025). \textbf{Impact Factor (2.6)} 
\item {\bf\Student} and Satyabrata Adhikari; \emph{Geometric Discord of any arbitrary dimensional bipartite system and its application in quantum key distribution}, Physica Scripta, {\bf100}, 125102 (2025). \textbf{Impact Factor (2.6)}
\item {\bf\Student} and Satyabrata Adhikari; \emph{Condition for the generation of the secret key in a BB84 like quantum key distribution protocol}, The European Physical Journal D, {\bf80}, 104 (2026). \textbf{Impact Factor (1.5)}
\end{enumerate}

\begin{center}
	****************
\end{center}

		%\backmatter

		%for index
		%\markboth{Index}{Index}
		%\renewcommand{\chaptermark}[1]{%
			%\markboth{\thechapter.\ #1}{}}
		%\thispagestyle{plain}
		%\addcontentsline{toc}{chapter}{Index}
		%\balance
		%\printindex
		%
		
	\end{document}